\documentclass[a4paper,12pt]{article}

\usepackage[english]{babel}
\usepackage{authblk}
\usepackage{amsfonts}
\usepackage{mathrsfs}
\usepackage{amssymb}        
\usepackage{amsmath}
\usepackage{bm}
\usepackage{graphicx,caption}
\usepackage{float}
\usepackage[a4paper]{geometry} 
\usepackage{verbatim}
\usepackage{amsthm}
\usepackage{mathrsfs}
\usepackage{enumitem} 
\numberwithin{equation}{section}

\newtheorem{theorem}{Theorem}
\newtheorem{proposition}{Proposition}
\newtheorem{corollary}{Corollary}
\newtheorem{lemma}{Lemma}

\newtheorem{remark}{Remark}

\newtheorem{assumption}{Assumption}

\newcommand{\C}{\mathbb{C}}

\newcommand{\Z}{\mathbb{Z}}

\newcommand{\caA}{\mathcal A}

\newcommand{\E}{\mathsf E}
\newcommand{\Proba}{\mathsf P}
\newcommand{\imag}{\mathrm i}

\newcommand{\dist}{\mathrm{dist}}

\newcommand{\tree}{{\Upsilon}}

\newcommand{\mland}{{\bm l}}

\newcommand{\spot}{\bm s}

\newcommand{\sord}[1]{|#1|_{\mathrm{a}}}

\usepackage{xcolor}
\newenvironment{MBLred}{\begingroup\color{black}}{\endgroup}

\newcommand{\LastEdit}[1]{{#1}}

\begin{document}

\title{A Proof of Many-Body Localization\\
from the Limited Level Attraction Assumption}
\author{Wojciech De Roeck, Amirali Hannani, Francois Huveneers}
\date{\today}
\maketitle

\begin{abstract}
We consider the one-dimensional random-field paramagnet $H_0=\sum_x h_x Z_x$ perturbed by weak interactions whose strength decays exponentially with their range. 
We prove that the perturbed system exhibits many-body localization (MBL) throughout the spectrum under the assumption of limited level attraction (LLA). 
This assumption bounds the probability of anomalously small level spacings. 
{Our result builds on the seminal work of J.~Z.~Imbrie~(2016) and our previous work (2024).} 
We expect our proof to help settle the vigorous debate over the existence of MBL in one dimension.
\end{abstract}

\section*{Introduction}

It is a central tenet of statistical mechanics that systems of many
locally interacting degrees of freedom tend to thermal equilibrium,
even without coupling to an external bath. We refer to~\cite{d2016quantum,deutsch,rigol,srednicki}
for arguments and numerical verification in the language of modern
quantum many-body theory. One can certainly find exceptions to this
rule by fine-tuning the system. For a long time, however, it was widely believed that
such a failure to thermalize would not be robust under small, generic
perturbations.

Two seminal papers challenged this belief in 2005--2006.
Gornyi, Mirlin and Polyakov~\cite{Gornyi2005interacting} and Basko,
Aleiner and Altshuler~\cite{Basko2006} argued that, in disordered
quantum systems, Anderson localization~\cite{Anderson} can persist in
the presence of interactions and give rise to robust ergodicity breaking.
This phenomenon, known as many-body localization (MBL), was studied
intensively in the ensuing years. Early numerical studies found evidence
for MBL in disordered quantum chains~\cite{Bardarson2012,Luitz2015,oganesyan2007localization,pal2010many,Znidaric2008}.
A description in terms of local integrals of motion emerged
in~\cite{Huse2014,Serbyn2013}. See~\cite{RevModPhys.91.021001,sierant2025many}
for reviews.

A bit later, the extent of MBL was delimited by theoretical and numerical
arguments~\cite{DeRoeckHuveneers2014,luitz2017small}.
In particular, there emerged a partial consensus that, for systems with
short-range interactions, MBL might be stable only in one
dimension~\cite{CrowleyChandran2020,Roeck2016,Morningstar2020,Thiery2018,Goremykina2019,Morningstar2019,Dumitrescu2017}.
In higher dimensions, Griffiths regions of anomalously weak disorder
could lead to very slow thermalization of the full
system~\cite{Roeck2016,GopalakrishnanHuse2019,Potirniche2019}.

Then, in 2019, the existence of MBL was called into question even in
one dimension. In particular, as the length of the chain increased,
the apparent transition shifted towards stronger disorder~\cite{vsuntajs2020quantum}.
An intense debate followed, see~\cite{abanin2021distinguishing,Chavez2024,Cao2021,Ha2023,Kiefer2020,LuitzBarLev2020,PhysRevB.105.174205,Sajid2025,PhysRevB.106.L020202,SelsPolkovnikov2021,Sierant2020,Sirker2026,Weisse2025}.
We will not outline this debate. Suffice it to say that it does indeed seem
very difficult to extract a clear indication on the fate of MBL from
finite-size numerics~\cite{Crowley2022,Doggen2018,Khemani2017,Panda2019,PhysRevB.105.224203}.

To be clear, there was little doubt that strong disorder can slow down
relaxation dramatically~\cite{SlowQuantum2023,Long2023,McDonough2025}.
This happens even in classical systems~\cite{Basko2011,Dhar2008,Huveneers2013,Kumar2020,Oganesyan2009},
and also with thermal disorder replacing quenched disorder~\cite{ThermalDisorder2014,DeRoeckHuveneers2015}. The question at issue
for disordered quantum chains was whether local observables retain
some memory of the initial state forever or whether this memory is
eventually lost through a very slow, glassy relaxation.

Following the pioneering work of Imbrie~\cite{Imbrie2016b,Imbrie2016a},
we prove in this paper that limited level attraction (LLA) implies MBL
throughout the spectrum for a class of disordered quantum spin chains
with weak, exponentially decaying interactions. Our proof closely
follows the strategy of~\cite{DeRoeckEtAl2024}, where normal heat conduction
was ruled out but the possibility of slower transport was left open.
Proving LLA itself remains an open problem which we do not address here.



\section{Model and result}\label{sec: model and result}

\subsection{Model}\label{subsec: disorder model}
We consider a quantum spin chain of length $L$, where $L$ is a
positive integer, and write $\Lambda_L=\{1,\ldots,L\}$ for its set
of sites. The length $L$ is arbitrary but fixed, and we usually
suppress the dependence on $L$ in the notation. The Hilbert space
of the chain is
\begin{equation}\label{eq: basic hilbert space}
    \mathcal H=\mathcal H_L=\bigotimes_{x\in\Lambda_L}\C^2.
\end{equation}
At each site we fix an orthonormal basis $|1\rangle,|{-1}\rangle$
and define the Pauli matrices $Z$ and $X$ by
\[
    Z|s\rangle=s|s\rangle,
    \qquad
    X|s\rangle=|{-s}\rangle,
    \qquad s\in\{-1,1\}.
\]
The third Pauli matrix is $Y=\imag XZ$.
For $x\in\Lambda_L$,
we denote by $X_x$, $Y_x$ and $Z_x$ the corresponding operators on
$\mathcal H_L$, acting on the factor at $x$ and as the identity
on all other factors. A spin configuration
$\sigma=(\sigma_x)_{x\in\Lambda_L}\in\{-1,1\}^{\Lambda_L}$
labels the basis vector
\[
    |\sigma\rangle=\bigotimes_{x\in\Lambda_L}|\sigma_x\rangle.
\]
These vectors form the joint eigenbasis of $Z_1,\ldots,Z_L$.

An \emph{interval} of the chain is a set $I=\{u,u+1,\ldots,v\}$
with $1\leq u\leq v\leq L$. We write $|I|$ for its cardinality.

An operator $O$ on $\mathcal H_L$ is supported in $I$ if it can
be written as $O_I\otimes\mathbf 1_{I^c}$, where $O_I$ acts on
the tensor factors belonging to $I$ and $\mathbf 1_{I^c}$ is the
identity on the remaining factors. We write $\|O\|$ for its
operator norm.

For $B\subseteq\Lambda_L$ let $\mathcal I(B)$ denote the set of
nonempty intervals contained in $B$. For each $I\in\mathcal I(\Lambda_L)$
we fix a deterministic self-adjoint operator $W_I$ supported in $I$,
with $\|W_I\|\leq1$. We consider the Hamiltonian
\begin{equation}\label{eq: hamiltonian}
    H=\sum_{x\in\Lambda_L}h_x Z_x
      +\sum_{I\in\mathcal I(\Lambda_L)}\gamma^{|I|}\xi_I W_I,
      \qquad \gamma>0 .
\end{equation}
We impose free boundary conditions throughout. The second sum
includes intervals of length one and has no restriction on the
range other than the size of the chain.

The fields $h_x$ and the interaction amplitudes $\xi_I$ are all
independent and uniformly distributed on $[0,1]$. In particular,
$h_x$ and $\xi_{\{x\}}$ are independent. We write
\[
    \theta=(h,\xi)\in\Omega
    :=[0,1]^{\Lambda_L}\times[0,1]^{\mathcal I(\Lambda_L)}
\]
for the disorder. We equip $\Omega$ with its Borel $\sigma$-algebra
and product Lebesgue probability measure. We denote probability
and expectation by $\Proba$ and $\E$, respectively. Unless stated
otherwise, constants are independent of $\gamma$ and $L$.

By the disorder in $B$ we mean
\begin{equation}\label{eq: internal disorder}
    \theta|_B=\big((h_x)_{x\in B},(\xi_I)_{I\in\mathcal I(B)}\big).
\end{equation}
In particular, the restrictions to disjoint sets are independent.

\subsection{Limited level attraction}
For an interval $J$ we denote by $H_J$ the Hamiltonian on
$\bigotimes_{x\in J}\C^2$ with free boundary conditions,
\[
    H_J=\sum_{x\in J}h_x Z_x
      +\sum_{I\in\mathcal I(J)}\gamma^{|I|}\xi_I W_I .
\]
Thus $H_J$ depends only on $\theta|_J$. 
Denote the eigenvalues of $H_J$, counted with multiplicity, by
$E_1(J),\ldots,E_{2^{|J|}}(J)$.

\begin{assumption}[Limited level attraction]\label{ass: limited level attraction}
For the given $L$ and $\gamma$, we say that $H$ satisfies
$\mathrm{LLA}(C_0,\nu)$ if, for every interval $J\subseteq\Lambda_L$
and every $\epsilon>0$,
\begin{equation}\label{eq: LLA}
    \Proba\!\left(\min_{j\ne k}|E_j(J)-E_k(J)|<\epsilon\right)
    \leq C_0^{|J|}\epsilon^\nu .
\end{equation}
\end{assumption}
If $W_{I+x}$ is the translate of $W_I$ by $x$ sites whenever
$I,I+x\subseteq\Lambda_L$, the law of the spectrum of $H_J$ depends
only on $|J|$. In this case it suffices to check \eqref{eq: LLA}
for $J=\{1,\ldots,n\}$ with $1\leq n\leq L$.

\subsection{Result}

We describe the locality of the diagonalizing unitary in terms of a
single random set $\mathcal R\subseteq\Lambda_L$. For any set of
sites $S$ we write
\[
    \ell_{\mathcal R}(S)=|S\setminus\mathcal R|.
\]
Thus, in measuring how far an observable spreads, we count only
the sites outside $\mathcal R$. We denote by
$\operatorname{Comp}(\mathcal R)$ the connected components of
$\mathcal R$, i.e., the maximal intervals contained in $\mathcal R$.
All sums over intervals below are over nonempty intervals of
$\Lambda_L$.

\begin{theorem}[Many-body localization]\label{thm: many-body localization}
For every $0<C_0<\infty$ and $\nu>0$ there exist
$\gamma_0\in(0,1)$, $c>0$, $\alpha\in(0,1)$ and $C<\infty$
such that the following holds. Let $L\geq1$ and $0<\gamma<\gamma_0$.
Suppose that $H$ satisfies $\mathrm{LLA}(C_0,\nu)$.
Then there exist a random set $\mathcal R\subseteq\Lambda_L$ and a
measurable unitary $U=U(\theta)$ on $\mathcal H_L$ such that
$U^\dagger H U$ is diagonal in the basis $(|\sigma\rangle)_\sigma$
almost surely.

\begin{enumerate}[label=\textup{(\roman*)},leftmargin=*]
\item \emph{Law of $\mathcal R$.}
For each interval $I$ there is an event $\mathsf B_I$ depending
only on $\theta|_I$ such that
\begin{equation}\label{eq: law of the exceptional set}
    \mathcal R=\bigcup_{I:\,\theta\in\mathsf B_I} I,
    \qquad
    \Proba(\mathsf B_I)\leq\gamma^{c|I|^\alpha}.
\end{equation}
In particular, the events associated with disjoint intervals
are independent.

\item \emph{Locality of the diagonalizing unitary.}
Almost surely, for every interval $I$ and every operator $O$
supported in $I$, there are decompositions
\begin{equation}\label{eq: interval decompositions}
    U O U^\dagger=\sum_{J\supseteq I}O_J,
    \qquad
    U^\dagger O U=\sum_{J\supseteq I}O'_J,
\end{equation}
where $O_J$ and $O'_J$ are supported in $J$ and
\begin{equation}\label{eq: weighted locality}
    \sum_{J\supseteq I}
    \gamma^{-c\ell_{\mathcal R}(J\setminus I)}
       \max\{\|O_J\|,\|O'_J\|\}\leq C\|O\|.
\end{equation}
For fixed $O$ the terms can be chosen measurably in the disorder.

\item \emph{Structure of the diagonal Hamiltonian.}
Almost surely,
\begin{equation}\label{eq: structure of the diagonal Hamiltonian}
    U^\dagger H U
    =\sum_{x\notin\mathcal R}h_xZ_x
     +\sum_{B\in\operatorname{Comp}(\mathcal R)}D_B
     +\sum_{I\not\subseteq\mathcal R}D_I ,
\end{equation}
where $D_B$ and $D_I$ are measurable, diagonal, self-adjoint
operators supported in $B$ and $I$, respectively, with
\begin{equation}\label{eq: bounds on the diagonal Hamiltonian}
    \|D_B\|\leq C|B|,
    \qquad
    \sup_{x\in\Lambda_L}
    \sum_{\substack{I\ni x\\ I\not\subseteq\mathcal R}}
       \gamma^{-c|I|}\|D_I\|\leq C .
\end{equation}
\end{enumerate}
\end{theorem}

The same set $\mathcal R$ works for all initial intervals and for
both directions of conjugation. In~\eqref{eq: weighted locality}
decay is suspended inside $\mathcal R$. An interaction
in~\eqref{eq: structure of the diagonal Hamiltonian} that crosses
the boundary of a component of $\mathcal R$ decays in the full
length of its interval.

\begin{corollary}[Length occupied by $\mathcal R$]\label{cor: coverage of exceptional set}
Under the assumptions of Theorem~\ref{thm: many-body localization},
there exists $c'>0$ such that, for every interval $I\subseteq\Lambda_L$,
\begin{equation}\label{eq: coverage of exceptional set}
    \Proba\!\left(|I\cap\mathcal R|\geq \tfrac12|I|\right)
       \leq \gamma^{c'|I|^\alpha}.
\end{equation}
\end{corollary}

Applying this estimate on either side of $I$ and using
\eqref{eq: weighted locality}, we see that the disorder-averaged
error in restricting the sums in \eqref{eq: interval decompositions}
to $J\subseteq\{y\in\Lambda_L:\dist(y,I)\leq n\}$ decays stretched exponentially in $n$.

\subsection{Eigenstates}\label{subsec: consequences for eigenstates}

Under the assumptions of Theorem~\ref{thm: many-body localization},
let $U$ and $\mathcal R$ be as constructed in its proof. We write
\[
    \psi_\sigma=U|\sigma\rangle,\qquad
    \langle A\rangle_\sigma=\langle\psi_\sigma,A\psi_\sigma\rangle .
\]
By \eqref{eq: LLA} with $J=\Lambda_L$, the spectrum of $H$ is
almost surely simple. Thus the $\psi_\sigma$ exhaust the eigenstates
up to a phase.

\begin{corollary}[Decay of eigenstate correlations]\label{cor: eigenstate correlations}
Let $A$ and $B$ be operators with disjoint supports separated by
an interval $I$. Then, almost surely,
\begin{equation}\label{eq: eigenstate correlations}
    \max_\sigma
    \big|\langle AB\rangle_\sigma
       -\langle A\rangle_\sigma\langle B\rangle_\sigma\big|
    \leq C\|A\|\|B\|\,\gamma^{c\ell_{\mathcal R}(I)} .
\end{equation}
In particular,
\begin{equation}\label{eq: averaged eigenstate correlations}
    \E\max_\sigma
    \big|\langle AB\rangle_\sigma
       -\langle A\rangle_\sigma\langle B\rangle_\sigma\big|
    \leq C\|A\|\|B\|\,\gamma^{c'|I|^\alpha} .
\end{equation}
\end{corollary}

\begin{corollary}[Failure of eigenstate thermalization]\label{cor: eigenstate polarization}
There exists $b>0$ such that, almost surely, for every
$x\notin\mathcal R$,
\begin{equation}\label{eq: eigenstate polarization}
    \max_\sigma\big|\langle Z_x\rangle_\sigma-\sigma_x\big|
       \leq C\gamma^b .
\end{equation}
\end{corollary}

Thus every eigenstate is almost fully polarized at each site outside
$\mathcal R$. For any given $x$, Corollary~\ref{cor: coverage of exceptional set}
gives $\Proba(x\in\mathcal R)\leq\gamma^{c'}$.

For background on the eigenstate thermalization hypothesis, see
\cite{d2016quantum,deutsch,rigol,srednicki}.

The proofs of Corollaries~\ref{cor: eigenstate correlations}
and~\ref{cor: eigenstate polarization} are given in
Section~\ref{subsec: proofs for eigenstates}.

\section{Landscapes}\label{sec: landscapes}

For $k\in\Z_{\ge 0}$, let us define the lengthscales 
\[
L_k=(1+\beta)^k, \qquad  0<\beta<1.
\]
We also fix a constant $K>2$, for the whole text.  
The \emph{physical length} $\ell_p(I)$ of an interval $I$ is the number of sites contained in $I$.

\subsection{Metaspins and active spots} \label{sec: mands}

We will need a concept that we call a \emph{metaspin}, or
occasionally, a \emph{treated spot}.
Abstractly, a metaspin $m$ is a sextuplet $m= (k,J_0,J_1,J_2,J_3,J_4)$ consisting of a creation scale
$k(m)\in\Z_{\geq0}$ and a collection of $5$ nested
intervals
\[
    J_0(m)\subseteq J_1(m)\subseteq J_2(m)
    \subseteq J_3(m)\subseteq J_4(m) \subset \Lambda_L.
\]
To avoid clutter, we will often write $m$ for its underlying interval
$J_4(m)$.
We impose the following \emph{non-bisection rule}:
If two distinct metaspins $m,m'$ intersect, then,
up to interchanging $m$ and $m'$, we have either
\LastEdit{\[
    m\subseteq J_0(m')
    \qquad\text{or}\qquad
    m\subseteq J_i(m')\backslash J_{i-1}(m')
    \quad\text{for some }i\in\{1,2,3,4\}.
\]}

Another object of interest is the  \emph{active spot}.
An active spot $s$ consists of an interval together
with a nonnegative integer, called its \emph{order}
and denoted by $\sord{s}$.
We also write $s$ for its underlying interval
whenever there is no risk of confusion.
Unlike metaspins, active spots do not have any internal structure.

\subsection{Landscapes}

For $k\in\frac12\Z_{\geq0}$, a landscape at scale
$k$ is a pair
\[
    (\mland_k,\spot_k),
\]
where $\mland_k$ is a collection of metaspins with
creation scales strictly smaller than $k$, and
$\spot_k$ is a collection of active spots, such that the following rules are satisfies
\begin{enumerate}
    \item The metaspins $m\in \mland_k$ satisfy the non-bisection rule stated in Section \ref{sec: mands}.
    \item The $s\in \spot_k$ are disjoint.
    \item For every $s\in\spot_k$ and $m\in\mland_k$,
\begin{equation}\label{eq: compatibility m and s}
    \LastEdit{m\cap s=\varnothing
    \qquad\text{or}\qquad m\subseteq s.}
\end{equation}
\end{enumerate}
The landscape at scale zero is
\[
    (\mland_0,\spot_0)
    =
    (\varnothing,\varnothing).
\]

\subsection{Hybrid length}\label{subsec: hybrid length}
At scale $k$, we call \emph{generalized spins} the original
spins $x\in\Lambda_L$ and the metaspins $m\in\mland_k$.
We identify an original spin with the singleton $\{x\}$.

Besides the physical length, we introduce a notion of length that depends on the metaspin landscape, called the \emph{hybrid length}.
The weight of a generalized spin is defined by  
\begin{equation}\label{eq: weight}
    w(x)=1,\qquad w(m)=\frac12 L_{k(m)},
\end{equation}
where $x$ denotes an original spin and $m$ a metaspin.
Given an interval $I$, we define
\begin{equation}\label{eq: hybrid length}
    \ell_h(I)=\ell_h(I,k):=\sum_{q\in\mathcal M_k(I)}w(q).
\end{equation}
Here $\mathcal M_k(I)$ is the collection of maximal generalized
spins contained in $I$ at scale $k$, where maximality is with
respect to inclusion among generalized spins contained in $I$.
By the non-bisection rule, these form a partition of $I$.
We use the convention $\ell_h(\varnothing,k)=0$ and extend
$\ell_h$ to disconnected sets by summing over interval components.

\subsection{Construction of collars}\label{subsec: construction collars}

Let $k\in\Z_{\geq0}$, let $\mland_k$ be a metaspin landscape, and let $s$ be an active spot satisfying the compatibility condition \eqref{eq: compatibility m and s} with respect to $\mland_k$.
We associate four collars to this spot,
defined in terms of a collection of nested intervals
\[
    s=J_0(s)\subseteq J_1(s)\subseteq J_2(s)
    \subseteq J_3(s)\subseteq J_4(s)\subseteq\Lambda_L.
\]
For $i=1,\ldots,4$, we also define the $i$-th collar of $s$ by
\[
    \mathrm{col}_i(s):=J_i(s)\backslash J_{i-1}(s).
\]
We also write
\begin{equation}\label{eq: total collar}
    \mathrm{col}(s)
    :=\bigcup_{i=1}^4\mathrm{col}_i(s)
    =J_4(s)\backslash s.
\end{equation}

The collars $\mathrm{col}_{i}(s)$, for $1\leq i\leq 4$ are the unions of a left and right collar, and these are constructed independently.
We describe the construction of $\mathrm{col}_{i+1}(s)$ on the right.
Let $q_1,q_2,\ldots$ be the successive maximal generalized
spins at scale $k$ lying entirely to the right of $J_i(s)$,
ordered from left to right. Here maximality is with respect
to inclusion among all generalized spins at scale $k$.
\LastEdit{We include $q_1$ in the collar, if it exists.}
Suppose that $q_1,\ldots,q_n$ have already been included.
If $q_{n+1}$ exists, it is also included if and only if
\begin{equation}\label{eq: hybrid distance collar}
    \ell_h\left(\bigcup_{j=1}^n q_j,k\right)<L_{k+1}.
\end{equation}
The procedure stops when this condition fails or the list
of generalized spins is exhausted. The analogous construction
on the left completes the definition of $\mathrm{col}_{i+1}(s)$.

By construction, neither endpoint of $J_{i+1}(s)$
bisects a metaspin in $\mland_k$. Each one-sided component
of the collar has hybrid length at least $L_{k+1}$ unless
its outer endpoint is a physical endpoint of the chain.
In particular, if an interval meets $J_i(s)$ and extends
beyond $J_{i+1}(s)$ on one side, it contains a one-sided
component of the collar of hybrid length at least $L_{k+1}$.
Moreover, if $J_4(s)\ne\Lambda_L$, all four collars have
hybrid length at least $L_{k+1}$ on at least one common
side of $s$. In particular,
\[
    \LastEdit{\ell_h(J_4(s),k)\geq 4 L_{k+1}.}
\]

\section{Admissible sequences of landscapes}
\label{subsec: admissible landscapes}

In this section, we define sequences of landscapes
\[
    (\mland_k,\spot_k)_{k\in\frac12\Z_{\geq0},\ k\leq k_{\max}},
\]
where $k_{\max}\in(\frac12+\Z_{\geq0})\cup\{+\infty\}$.
All sequences start from the initial landscape
\[
    (\mland_0,\spot_0)=(\varnothing,\varnothing).
\]
Such a sequence is called \emph{admissible} if it is obtained by successive applications of the procedure described below, and the maximal scale $k_{\max}$ is determined by the stopping rule specified below.

\subsection{From scale $k$ to scale $k+\frac12$}
\label{subsec: transition half scale}
\label{subsec: activation spots}

Suppose that a landscape $(\mland_k,\spot_k)$ at integer scale $k$ is given, together with a collection of pairwise disjoint intervals $s$ \LastEdit{satisfying \eqref{eq: compatibility m and s}: $m\cap s=\varnothing$ or $m\subseteq s$ for every $m\in\mland_k$.}
We refer to these intervals as newly activated spots, and they constitute the only additional input needed to construct the landscape at scale $k+\frac12$.
To each such spot $s$, we assign the order
\begin{equation}\label{eq: order newly created spot}
    \sord{s}:=\max\{\lceil L_k\rceil,\ell_p(s)\}.
\end{equation}

We add the newly activated spots to $\spot_k$ and
fuse the spots whose intervals overlap. More precisely,
for each connected component $\{s_1,\ldots,s_n\}$
of the intersection graph of the spots, we define
a single active spot
\[
    s':=\bigcup_{j=1}^n s_j,
\]
whose order is given by
\begin{equation}\label{eq: activation fusion order}
    \sord{s'}:=\sum_{j=1}^n\sord{s_j}.
\end{equation}
We denote the resulting collection of pairwise
disjoint active spots by $\spot_{k+\frac12}$.
No metaspins are created during this transition, so that
\[
    \mland_{k+\frac12}=\mland_k.
\]
This defines the landscape at scale $k+\frac12$.
\LastEdit{The compatibility condition~\eqref{eq: compatibility m and s} is preserved by fusion: every metaspin meeting the union of overlapping active spots is contained in at least one of them.}

\subsection{From scale $k+\frac12$ to scale $k+1$}
\label{subsec: transition full scale}

Suppose that the landscape $(\mland_{k+\frac12},\spot_{k+\frac12})$ is given, for integer $k$.
We will determine which active spots in $\spot_{k+\frac12}$ can give rise to a new metaspin in $\mland_{k+1}$. Such spots are called \emph{treatable} spots. 
For each treatable spot, we are given a treatment outcome: either success, in which case a metaspin is created, or failure, in which case the spot remains active and is enlarged. 
These outcomes constitute the only additional input needed to construct the landscape at scale $k+1$.

\medskip
\noindent\textbf{Step 1. Fusion of spots with intersecting collars.}
We construct the collars of all active spots in $\spot_{k+\frac12}$ using
the metaspin landscape $\mland_k$, as described in
Section~\ref{subsec: construction collars}.
Whenever the collared intervals of distinct active
spots intersect, we fuse the corresponding spots.
More precisely, for each connected component
$\{s_1,\ldots,s_n\}$, with $n\geq2$, of the
intersection graph of the collared intervals
$J_4(s)$, we replace the spots $s_1,\ldots,s_n$
by the smallest interval $s'$ containing their
union, with order
\begin{equation}\label{eq: general fusion order}
    \sord{s'}
    :=
    \sum_{j=1}^n\sord{s_j}
    +
    \ell_p\left(
        s'\backslash\bigcup_{j=1}^n s_j
    \right).
\end{equation}
We construct the collars of the resulting spots
and repeat this operation until all collared
intervals are pairwise disjoint. This procedure
terminates since each fusion strictly decreases
the number of active spots.

If one of the resulting collared intervals equals
$\Lambda_L$, the sequence of landscapes terminates
at scale $k_{\max}=k+\frac12$. Otherwise, we proceed
to Step~2.

\medskip
\noindent\textbf{Step 2. Identification of treatable spots.}
Spots resulting from a fusion in Step~1 are not treatable at the current scale. 
Among the other spots, we also exclude from treatment those satisfying
\begin{equation}\label{eq: size restriction spots}
    \ell_p(s)>L_{k+1}.
\end{equation}
The intervals and orders of all spots excluded
so far are left unchanged.

Among the remaining spots, we say that a spot $s$
has a \emph{bad collar} if
\begin{equation}\label{eq: spot bound physical spins no}
    \ell_p(J_4(s))>KL_k.
\end{equation}
Since $\ell_p(s)\leq L_{k+1}$, a spot with a bad collar satisfies
\begin{equation}\label{eq: spot collar bound physical spins}
    \ell_p(\mathrm{col}(s))>(K-2)L_k.
\end{equation}
We exclude such a spot from treatment and replace
it by the enlarged active spot $s':=J_4(s)$,
with order
\begin{equation}\label{eq: order bad collar spot}
    \sord{s'}:=\sord{s}+\ell_p(\mathrm{col}(s)).
\end{equation}

The spots that have not been excluded from treatment
are the treatable spots. In particular, every
treatable spot $s$ satisfies
\begin{equation}\label{eq: treatable spot size}
    \ell_p(s)\leq L_{k+1},
\end{equation}
and
\begin{equation}\label{eq: spot bound physical spins}
    \ell_p(J_4(s))\leq KL_k.
\end{equation}
Moreover, the collared intervals of the treatable
spots are pairwise disjoint and do not intersect
any other active spot.

\medskip
\noindent\textbf{Step 3. Treatment of treatable spots.}
For each treatable spot $s$, we proceed according
to the given treatment outcome.

If the treatment succeeds, we remove $s$ from the
collection of active spots and create a new metaspin
$m$, with creation scale and internal structure
given by
\[
    k(m)=k,\qquad
    J_i(m):=J_i(s),\quad i=0,\ldots,4.
\]
In particular, $J_0(m)=s$ and $m=J_4(s)$.

If the treatment fails, we replace $s$ by the
enlarged active spot $s':=J_4(s)$, whose order
is defined by
\begin{equation}\label{eq: order LLA failure}
    \sord{s'}:=\max\{\lceil L_k\rceil,\ell_p(s')\}.
\end{equation}

{Note that in Steps~2 and~3, we use the collars constructed
at the end of Step~1, and we do not contruct any new collars}

\medskip

The collection $\mland_{k+1}$ consists of all
metaspins in $\mland_k$ together with the metaspins
created in Step~3. The collection $\spot_{k+1}$
consists of all remaining active spots, with their
intervals and orders as determined by the above
procedure. This defines the landscape
$(\mland_{k+1},\spot_{k+1})$.

\section{Properties of landscapes}

We now establish properties of the hybrid length and
the spot order that follow from the construction of
admissible sequences of landscapes.

\subsection{Properties of hybrid length}
\label{subsec: properties hybrid length}

We establish the following properties.


\begin{enumerate}

    \item \textbf{Comparison with physical length.}
    For every interval $I$,
    \begin{equation}\label{eq: comparison lengths intervals}
        \ell_h(I,k)\leq\ell_p(I)
        \leq 2K\ell_h(I,k).
    \end{equation}

    \item \textbf{Monotonicity.}
    The hybrid length is non-increasing
    with the scale:
    \begin{equation}\label{eq: monotonicity hybrid length}
        \ell_h(I,k+1)\leq\ell_h(I,k).
    \end{equation}
    Moreover,
    $\ell_h(I,k+\frac12)=\ell_h(I,k)$.

    \item \textbf{Subadditivity.}
    The hybrid length is subadditive.
    For intervals $I_1,\ldots,I_n$ whose union
    is an interval, we have
    \begin{equation}\label{eq: subadditivity hybrid length}
        \ell_h\left(\bigcup_{j=1}^n I_j,k\right)
        \leq\sum_{j=1}^n\ell_h(I_j,k).
    \end{equation}

    \item \textbf{Additivity.}
    If $I_1,\ldots,I_n$ form a partition
    of an interval $I$ and no maximal generalized
    spin contained in $I$ is bisected by this
    partition, then
    \begin{equation}\label{eq: additivity hybrid length}
        \ell_h(I,k)=\sum_{j=1}^n\ell_h(I_j,k).
    \end{equation}

\end{enumerate}

\begin{proof}

We first note that whenever a metaspin $m$ is created
in the step from scale $k$ to scale $k+1$, its weight
$w(m)$, defined in \eqref{eq: weight}, satisfies
\begin{equation}\label{eq: weight compression}
    w(m)\leq\ell_h(m,k).
\end{equation}
Indeed, by the stopping rule, $J_4(m)\ne\Lambda_L$,
so all four collars are complete on at least one
common side of $J_0(m)$. By the construction of
collars and the definition of the weight,
\[
    \ell_h(m,k)\geq L_{k+1}\geq w(m).
\]
\medskip
\noindent\textbf{Monotonicity.}
Consider the creation of a new metaspin $m$.
If $m\not\subseteq I$, the maximal generalized spins
contained in $I$ are unchanged. If $m\subseteq I$,
the maximal generalized spins previously contained
in $m$ are replaced by $m$ itself.
By \eqref{eq: weight compression}, this replacement
cannot increase the hybrid length of $I$.
This establishes \eqref{eq: monotonicity hybrid length}.
The equality at half-integer scales follows from
$\mland_{k+\frac12}=\mland_k$.

\medskip
\noindent\textbf{Comparison with physical length.}
Since $\ell_h(I,0)=\ell_p(I)$, monotonicity yields
\[
    \ell_h(I,k)\leq\ell_p(I).
\]
For the converse bound, recall that a metaspin can
only be created from a treatable spot. Hence, by
the restriction on the physical length of the
collared interval of a treatable spot,
\[
    \ell_p(m)\leq KL_{k(m)}=2Kw(m).
\]
The inequality $\ell_p(q)\leq 2Kw(q)$ thus holds
for every generalized spin $q$, including original
spins. Recall that $\mathcal M_k(I)$ denotes the
collection of maximal generalized spins contained
in $I$ at scale $k$. Since these form a partition
of $I$, {we obtain \eqref{eq: comparison lengths intervals} because}
\[
    \ell_p(I)
    =\sum_{q\in\mathcal M_k(I)}\ell_p(q)
    \leq 2K\sum_{q\in\mathcal M_k(I)}w(q)
    =2K\ell_h(I,k).
\]

\medskip
\noindent\textbf{Subadditivity.}
By \eqref{eq: weight compression}, replacing a
metaspin by its immediate constituents in the
metaspin hierarchy cannot decrease the total weight. 
Iterating this observation, we conclude that for
any partition of a metaspin $m$ into smaller
generalized spins $q_1,\ldots,q_n$, we have
\[
    w(m)\leq\sum_{i=1}^n w(q_i).
\]
Let $I=\bigcup_{j=1}^n I_j$.
The generalized spins in the collections
$\mathcal M_k(I_j)$ together cover $I$.
By the non-bisection rule, retaining only the
distinct maximal elements of this covering
yields a partition of $I$ that refines
$\mathcal M_k(I)$.
Applying the preceding weight inequality to
each element of $\mathcal M_k(I)$, we obtain
\[
    \ell_h(I,k)
    \leq\sum_{j=1}^n
        \sum_{q\in\mathcal M_k(I_j)}w(q)
    =\sum_{j=1}^n\ell_h(I_j,k).
\]

\medskip
\noindent\textbf{Additivity.}
Under the stated assumption on the partition,
we have
\[
    \mathcal M_k(I)
    =\bigsqcup_{j=1}^n\mathcal M_k(I_j).
\]
The result \eqref{eq: additivity hybrid length} then follows directly from the
definition of hybrid length.
\end{proof}

\subsection{Properties of the spot order}
\label{sec: property spot order}

We check that the construction preserves the
lower bound on the order of active spots.

\begin{lemma}\label{lem: lower bound spot order}
    For any admissible sequence of landscapes,
    any $k\in\Z_{\geq0}$ with
    $k+\frac12\leq k_{\max}$, and any active spot
    $s\in\spot_k\cup\spot_{k+\frac12}$,
    we have
    \begin{equation}\label{eq: lower bound spot order}
        \sord{s}\in\Z_{\geq0},
        \qquad
        \sord{s}\geq
        \max\left\{
            \frac12 L_k,\ell_p(s)
        \right\}.
    \end{equation}
\end{lemma}

\begin{proof}
Integrality of the spot orders follows directly
from their construction. Indeed, newly activated
spots and spots resulting from failure of treatment
have integer orders by
\eqref{eq: order newly created spot} and
\eqref{eq: order LLA failure}, respectively.
Fusion and enlargement due to bad collars involve
only addition of integer orders and physical lengths.

We prove the lower bound by induction on $k$.
At scale zero, the assertion is vacuous since
$\spot_0=\varnothing$.

\medskip
\noindent\textbf{From scale $k$ to scale $k+\frac12$.}
Suppose that the assertion holds at scale $k$.
Every newly activated spot $s$ satisfies
\[
    \sord{s}
    =\max\{\lceil L_k\rceil,\ell_p(s)\}
    \geq
    \max\left\{
        \frac12 L_k,\ell_p(s)
    \right\}.
\]
If $s'$ is obtained by fusing overlapping active
spots $s_1,\ldots,s_n$, then by
\eqref{eq: activation fusion order},
\[
    \sord{s'}
    =\sum_{j=1}^n\sord{s_j}
    \geq\sum_{j=1}^n\ell_p(s_j)
    \geq\ell_p(s').
\]
Moreover,
\[
    \sord{s'}
    \geq\sum_{j=1}^n\sord{s_j}
    \geq\frac12 L_k.
\]
This establishes the assertion at scale
$k+\frac12$.

\medskip
\noindent\textbf{From scale $k+\frac12$ to scale $k+1$.}
Suppose that the sequence of landscapes does not
terminate at scale $k+\frac12$.
We need to verify that every active spot at scale
$k+1$ satisfies
\[
    \sord{s}\geq
    \max\left\{
        \frac12 L_{k+1},\ell_p(s)
    \right\}.
\]
There are four cases to consider.

\medskip
\noindent\emph{Case 1: The spot results from a fusion
due to intersecting collars.}
Suppose that $s'$ is obtained by fusing $n\geq2$
active spots $s_1,\ldots,s_n$.
By \eqref{eq: general fusion order},
\begin{align*}
    \sord{s'}
    &=
    \sum_{j=1}^n\sord{s_j}
    +
    \ell_p\left(
        s'\backslash\bigcup_{j=1}^n s_j
    \right)\\
    &\geq
    \sum_{j=1}^n\ell_p(s_j)
    +
    \ell_p\left(
        s'\backslash\bigcup_{j=1}^n s_j
    \right)\\
    &=\ell_p(s'),
\end{align*}
where the last equality follows from the
disjointness of the spots being fused.
Furthermore,
\[
    \sord{s'}
    \geq\sum_{j=1}^n\sord{s_j}
    \geq\frac n2 L_k
    \geq L_k
    >\frac12 L_{k+1},
\]
where we used $0<\beta<1$.
These bounds are preserved under subsequent
fusions at the same scale.

\medskip
\noindent\emph{Case 2: The spot is carried over
without change.}
An active spot that is neither fused nor enlarged
and is not treated necessarily satisfies
\eqref{eq: size restriction spots}. Hence,
\[
    \sord{s}\geq\ell_p(s)>L_{k+1}
    >\frac12 L_{k+1}.
\]

\medskip
\noindent\emph{Case 3: The spot is enlarged because
of bad collars.}
By \eqref{eq: order bad collar spot},
\begin{align*}
    \sord{s'}
    &=
    \sord{s}+\ell_p(\mathrm{col}(s))\\
    &\geq
    \ell_p(s)+\ell_p(\mathrm{col}(s))\\
    &=\ell_p(s').
\end{align*}
Moreover, by the bad-collar condition,
\[
    \sord{s'}
    \geq\ell_p(s')
    >KL_k
    >\frac12 L_{k+1}.
\]

\medskip
\noindent\emph{Case 4: The spot is enlarged because
of failure of treatment.}
By \eqref{eq: order LLA failure},
\[
    \sord{s'}
    =\max\{\lceil L_k\rceil,\ell_p(s')\}
    \geq
    \max\left\{
        \frac12 L_{k+1},\ell_p(s')
    \right\},
\]
where we used again $0<\beta<1$.

These four cases exhaust the active spots present
at scale $k+1$ and complete the induction.
\end{proof}

\section{Diagrams and Triads}

We fix an admissible sequence of landscapes $(\mland_k,\spot_k)_{k\in\frac12\Z_{\ge 0},\ k\leq k_{\max}}$ for this section.

\subsection{Matrix bases}
For any finite set of sites $I$, let
\[
E(I)=\{\alpha=(\sigma,\tau):\sigma,\tau\in\{-1,1\}^{I}\}.
\]
To a label $\alpha=(\sigma,\tau)\in E(I)$ we associate the matrix unit
\[
O_\alpha=|\sigma\rangle\langle\tau|
=\bigotimes_{i\in I}|\sigma_i\rangle\langle\tau_i|.
\]
These matrix units form the standard basis of
$\bigotimes_{i\in I}\mathrm{End}(\C^2)$. We call $\alpha$ diagonal if
$\sigma=\tau$, and off-diagonal otherwise. 
For $J\subseteq I$, the restriction of $\alpha$ to $J$ is
$\alpha_J=(\sigma|_J,\tau|_J)\in E(J)$. If $I=I_1\sqcup I_2$, we write
$\alpha=\alpha_{I_1}\alpha_{I_2}$ for concatenation of labels; on the
operator level this means
$O_\alpha=O_{\alpha_{I_1}}\otimes O_{\alpha_{I_2}}$.
For the empty set, $E(\varnothing)$ contains a single empty label, whose
matrix unit is the scalar identity.

\subsection{Diagrams}\label{subsec: aximatic diagrams}

Let $k\in\frac12\Z_{\geq0}$ with $k\leq k_{\max}$.
We let $\mathcal G^{(k)}$ be a set whose elements are
called \emph{diagrams at scale} $k$.
This set will be defined inductively in $k$.
Diagrams have several attributes that we list now.

\begin{enumerate}

    \item
    Each diagram $g\in\mathcal G^{(k)}$ has an
    \emph{order}, denoted by $|g|$.
    It is a positive real number.

    \item
    Each diagram $g\in\mathcal G^{(k)}$ has a
    \emph{bare order}, denoted by $\|g\|$.

    \item
    To each diagram $g\in\mathcal G^{(k)}$ is
    associated a \emph{domain}
    \[
        I(g)\subset\Lambda_L.
    \]
    We also write $\ell_p(g)=\ell_p(I(g))$ and
    $\ell_h(g)=\ell_h(I(g),k)$.

    \item
    A diagram $g\in\mathcal G^{(k)}$ is called \emph{crowded} if
    \begin{equation}\label{eq: crowded condition}
    \beta |g|\geq\ell_h(I(g),k),
    \end{equation}
    and non-crowded otherwise.

    \item
    Each diagram carries a label
    $\alpha(g)=(\sigma(g),\tau(g))\in E(I(g))$.
    Its active sites are
    \[
        \caA(g)=
        \{x\in I(g):\sigma_x(g)\ne\tau_x(g)\}.
    \]
    Activity refers to physical sites, including
    sites in collars.
    The label set is unchanged; no identity labels
    are added.

    \item
    A diagram $g\in\mathcal G^{(k)}$ is
    \emph{diagonal} if $\mathcal A(g)$ is empty,
    otherwise it is \emph{off-diagonal}.

    \item
    To each diagram $g\in\mathcal G^{(k)}$ is
    associated a \emph{diagram factorial},
    denoted by $g!$.
    This is a positive integer.

    \item
    If $g$ is crowded, off-diagonal and such that
    $|g|<L_{k+1}$, its \emph{reduced order} is
    denoted by $|g|_{\mathrm r}$ and is defined
    to be equal to
    \begin{equation}\label{eq: norm jump diagram}
        |g|_{\mathrm r}
        =
        \max\{\ell_h(g,k),\beta L_k\}.
    \end{equation}
    For any off-diagonal diagram $g$ at scale $k$
    with $|g|<L_{k+1}$, we write
    \[
        |g|_{(\mathrm r)}:=
        \begin{cases}
            |g|, & \text{if $g$ is non-crowded},\\
            |g|_{\mathrm r}, & \text{if $g$ is crowded}.
        \end{cases}
    \]

\end{enumerate}

\subsection{Diagrams at Scale $k=0$}
\label{sec: diagrams at scale zero}

A diagram $g\in\mathcal G^{(0)}$ is a couple
$g=(I,(\alpha_i)_{i\in I})$ with
$I\subseteq\Lambda_L$ a non-empty interval,
and $\alpha_i$ is an element of $E(\{i\})$,
the label set for the canonical basis of
$2\times2$ matrices.
Two of these basis elements are diagonal,
and two are off-diagonal.

We define
\begin{enumerate}
    \item $|g|=|I|$,
    \item $\|g\|=|g|$,
    \item $I(g)=I$,
    \item
    $\caA(g)=\{i\in I:
        \alpha_i\text{ is off-diagonal}\}$,
    \item $g!=1$.
\end{enumerate}
We notice that $|g|=|I(g)|$ and that all diagrams in $\mathcal G^{(0)}$ are thus non-crowded.

\subsection{Diagrams to be eliminated}\label{subsec: elimination diagrams}

In order to define recursively the sets
$\mathcal G^{(k)}$ for $k\geq 1$, we need some
intermediate definitions.
Let $k\geq 0$ be an integer with $k+\frac12\leq k_{\max}$.

{We first define the set $\mathcal G_{e,0}^{(k)}$ of
\emph{candidate diagrams to be eliminated} by the conditions}
\begin{enumerate}
    \item $L_k\leq |g|<L_{k+1}$,
    \item $g$ is off-diagonal,
    \item $I(g)\cap\bigcup_{s\in\spot_k}s=\varnothing$.
\end{enumerate}
{These conditions depend only on the sequence of landscapes up to scale $k$.}
Then, we define the set  of diagrams to be eliminated, $\mathcal G_e^{(k)} \subset \mathcal G_{e,0}^{(k)}$, as the diagrams that satisfy the additional constraint
\[
    I(g)\not\subseteq s
    \qquad\text{for every }s\in\spot_{k+\frac12},
\]
Note that this constraint depends on the sequence of landscapes up to scale $k+\frac12$.

\subsection{Triads}\label{subsec: triads}
The notion of triads will be very helpful to define diagrams inductively.
First, let us consider a set
\begin{equation}\label{eq: form of Dk}
    \mathcal D^{(k)}
    \subset
    \bigcup_{j=0}^{k-1}
    \left\{
        g\in\mathcal G^{(j)}:
        g\text{ is diagonal}
    \right\}
\end{equation}
to be defined recursively in Section~\ref{sec: definition Dk}.


Let us now consider $g\in\LastEdit{\mathcal G_{e,0}^{(k)}}$ and build a \emph{candidate triad} on it
We  define first (${\mathrm l}, {\mathrm r}$ stand for `left', `right')
\begin{equation}\label{eq: left gap diagrams}
    \mathcal D_{\mathrm l}^{(k)}(g)
    =
    \left\{
        g'\in\mathcal D^{(k)}:
        \mathcal A(g)\cap I(g')\ne\varnothing,\,
        \min I(g')<\min I(g)
    \right\}
    \cup\{\varnothing\}.
\end{equation}
Second, given also some
$g'\in\mathcal D_{\mathrm l}^{(k)}(g)$, we define
\begin{multline}\label{eq: right gap diagrams}
    \mathcal D_{\mathrm r}^{(k)}(g,g')
    =
    \big\{
        g''\in\mathcal D^{(k)}:
        \mathcal A(g)\cap I(g'')\ne\varnothing,
        \\
        \min I(g'')\geq\min I(g'),\,
        \max I(g'')>\max I(g)
    \big\}
    \cup\{\varnothing\}
\end{multline}
with the convention
$\min I(g')=\min I(g)$ if $g'=\varnothing$.

Given $g$ as above, given
$g'\in\mathcal D_{\mathrm l}^{(k)}(g)$ and
$g''\in\mathcal D_{\mathrm r}^{(k)}(g,g')$, we say that
the triplet $t=(g,g',g'')$ is a \LastEdit{\emph{candidate triad}}
at scale $k$, provided it satisfies the following compatibility condition between $\alpha$-labels.
For each nonempty $f\in\{g',g''\}$, require that its diagonal label\footnote{Since $g',g''$ are diagonal diagrams, their $\alpha$-label is of the form $\alpha=(\tau,\tau)$. We then refer to $\tau$ as the diagonal label} on $I(f)\cap I(g)$ agrees with either $\sigma(g)$ or $\tau(g)$ restricted to that intersection. Require also that the two gap labels agree on $(I(g')\cap I(g''))\backslash I(g)$, when both are nonempty. 

The set of \LastEdit{candidate triads} at scale $k$ is denoted by
$\LastEdit{\mathcal T_0^{(k)}}$.
We also define three functions
$\mathsf c,\mathsf l,\mathsf r$ on
$\LastEdit{\mathcal T_0^{(k)}}$; for 
$t=(g,g',g'')\in\LastEdit{\mathcal T_0^{(k)}}$, we set 
\[
    \mathsf c(t)=g,\qquad
    \mathsf l(t)=g',\qquad
    \mathsf r(t)=g''.
\]
We sometimes call $g$ the central diagram and $g'$ and $g''$ the left and right gap diagrams, respectively.

    A \LastEdit{candidate} triad $t=(g,g',g'')$ has attributes similar
to diagrams:
\begin{enumerate}

    \item
    The order of $t$ is denoted by $|t|$
    and is given by
    \[
        {|t|=|g|_{(\mathrm r)}+|g'|+|g''|.}
    \]

    \item
    The bare order of $t$ is defined to be
    \[
        \|t\|=\|g\|+\|g'\|+\|g''\|.
    \]

    \item
    The domain of $t$ is denoted by $I(t)$
    and is given by
    \[
        I(t)=I(g)\cup I(g')\cup I(g'').
    \]

    \item
    The set of active spins of $t$ is equal
    to the set of active spins of $g$, and
    is denoted by $\mathcal A(t)$.

    \item
    The associated factorial is defined by
    \[
        t!=g!g'!g''!.
    \]

    \item
    Let us define the $\alpha$-label of a
    triad.
    By the compatibility condition, we identify
    a unique configuration $\tau^c$ on
    $I(t)\backslash I(g)$.
    The $\alpha$-label of the triad is
    \[
        \alpha(t)=
        (\sigma(g)\tau^c,\tau(g)\tau^c).
    \]

\end{enumerate}
In the above definitions, we have used the
conventions
\[
    |\varnothing|=\|\varnothing\|=0,\qquad
    I(\varnothing)=\varnothing,\qquad
    \varnothing!=1.
\]
{Finally, the set of triads at scale $k$ is
\[
    \mathcal T^{(k)}
    =\{t\in\mathcal T_0^{(k)}:
        \mathsf c(t)\in\mathcal G_e^{(k)}\}.
\]}

\subsection{From diagrams at scale $k$ to diagrams at scale $k+1/2$}

Assume $k+\frac12\leq k_{\max}$.
Let us define $\mathcal G^{(k+1/2)}$.
First, we add all diagrams in $\mathcal G^{(k)}$
that are not in
\[
    \mathcal G^{(k)}_e
    \cup
    \{g\text{ diagonal},\,|g|<L_{k+1}\}
\]
without changing any of their attributes.

The other (truly new) diagrams in
$\mathcal G^{(k+1/2)}$ consist of the
following data
\begin{equation}\label{eq: concatenation}
    g=(g_0,(\zeta_1,t_1),\dots,(\zeta_n,t_n))
\end{equation}
for some $n>0$,
where $g_0\in\mathcal G^{(k)}$, where
$t_j\in\mathcal T^{(k)}$ for $1\leq j\leq n$,
and where $\zeta_1,\ldots,\zeta_n\in\{l,r\}$
(these labels encode whether we append from
the left or the right), and such that the
following conditions are satisfied:

\begin{enumerate}

    \item
    For all $1\leq j\leq n$, there exists
    $0\leq i<j$ such that
    \begin{equation}\label{eq: locality constraint diagrams}
        \left(\caA(t_i)\cap I(t_j)\right)
        \cup
        \left(\caA(t_j)\cap I(t_i)\right)
        \ne\varnothing.
    \end{equation}
    with the convention $t_0=g_0$.

    \item
    The corresponding operator is nonzero, in the sense that the product of matrix units determined by the labels of $g_0,t_1,\ldots,t_n$ and by the choices $\zeta_1,\ldots,\zeta_n$ is nonzero (this is also explained below).

\end{enumerate}

Given
$g=(g_0,(\zeta_1,t_1),\dots,(\zeta_n,t_n))
\in\mathcal G^{(k+1/2)}$,
we say that  $t_i,t_j$
are \emph{adjacent} if they satisfy the
constraint
\eqref{eq: locality constraint diagrams}.

Let
$g=(g_0,(\zeta_1,t_1),\dots,(\zeta_n,t_n))$
be such a diagram in $\mathcal G^{(k+1/2)}$
for some $k\geq 0$.
We define

\begin{enumerate}

    \item
    The order of $g$:
    \[
        |g|=|g_0|+|t_1|+\dots+|t_n|.
    \]

    \item
    The bare order of $g$:
    \[
        \|g\|=\sum_{j=0}^n\|t_j\|.
    \]

    \item
    The domain of $g$:
    \[
        I(g)=I(g_0)\cup I(t_1)\cup\dots\cup I(t_n).
    \]

    \item
The $\alpha$-label of $g$ is determined as follows.
Set $\alpha^{(0)}=\alpha(g_0)$ and $I_0=I(g_0)$.
For $1\leq j\leq n$, set
$I_j=I_{j-1}\cup I(t_j)$ and define
$\alpha^{(j)}=(\sigma^{(j)},\tau^{(j)})$ on $I_j$.

On $I_{j-1}\backslash I(t_j)$, we retain the label
$\alpha^{(j-1)}$, and on $I(t_j)\backslash I_{j-1}$,
we take the label $\alpha(t_j)$.

For $x\in I_{j-1}\cap I(t_j)$, we distinguish
two cases:
\begin{enumerate}
    \item If $\zeta_j=l$, we require
    $\tau_x(t_j)=\sigma_x^{(j-1)}$ and set
    \[
        \alpha_x^{(j)}
        =(\sigma_x(t_j),\tau_x^{(j-1)}).
    \]
    \item If $\zeta_j=r$, we require
    $\tau_x^{(j-1)}=\sigma_x(t_j)$ and set
    \[
        \alpha_x^{(j)}
        =(\sigma_x^{(j-1)},\tau_x(t_j)).
    \]
\end{enumerate}
If any of these compatibility conditions fails,
the corresponding operator vanishes and the diagram
is not included in $\mathcal G^{(k+\frac12)}$.
Otherwise, we set
\[
    \alpha(g)=\alpha^{(n)}.
\]

    \item
    The diagram factorial of $g$:
    \[
        g!=n!\,g_0!\prod_{j=1}^n t_j!.
    \]

\end{enumerate}

\subsection{From diagrams at scale $k+1/2$ to diagrams at scale $k+1$}
\label{subsec: diagrams after treatment}

Assume $k+1\leq k_{\max}$.
We now define $\mathcal G^{(k+1)}$.
Below, we say that a metaspin is
\emph{newly created} if it was absent in
$\mland_k$ but is present in $\mland_{k+1}$.

We distinguish three cases for $g\in\mathcal G^{(k+1/2)}$:

\begin{enumerate}

    \item
    $I(g)\cap J_3(m)=\varnothing$ for any newly created $m$.
    Such a diagram is carried over into $\mathcal G^{(k+1)}$ with all its attributes unchanged.

    \item
    $I(g)\subset J_1(m)$ for some newly
    created $m$.
    Such a diagram is removed: it does not
    feature in $\mathcal G^{(k+1)}$.

    \item
    None of the above.
    The diagram $g$ itself will be removed,
    i.e.\@ it will not be an element of
    $\mathcal G^{(k+1)}$, but we will generate
    new diagrams in $\mathcal G^{(k+1)}$
    to be described now.

\end{enumerate}

Take $g\in\mathcal G^{(k+1/2)}$ such that
the third option is realized.
There exist newly created metaspins
$m_1,\dots,m_q$, for some $q\geq1$, ordered
from left to right, such that
$J_3(m_i)\cap I(g)\ne\varnothing$ for all
$i=1,\dots,q$, and such that
$I(g)\not\subset J_1(m_1)$.

The diagrams generated from $g$ and included in
$\mathcal G^{(k+1)}$ are of the form
\[
    g_\alpha=
    \bigl(g;(m_1,\alpha_1),\ldots,(m_q,\alpha_q)\bigr),
    \qquad \alpha_i\in E(m_i),
\]
where $\alpha=\alpha_1\cdots\alpha_q$. We now describe the admissible choices for $\alpha_i$:  For each $i=1,\ldots,q$, construct $\alpha_i\in E(m_i)$ as follows.
\begin{enumerate}
    \item Restrict $\alpha(g)$ to $I(g)\cap m_i$ and extend it
    to $m_i$ by arbitrary diagonal labels.
    \item If
    \[
        I(g)\cap J_1(m_i)\ne\varnothing
        \qquad\text{or}\qquad
        \mathcal A(g)\cap J_2(m_i)\ne\varnothing,
    \]
    allow arbitrary modifications of the resulting label
    on $J_1(m_i)$.  
\end{enumerate}
These conditions will become logical when we study the treatment unitaries, in Section~\ref{sec: Hamiltonians}.
Finally, the attributes of $g_\alpha$ are
\[
    I(g_\alpha)=I(g)\cup\bigcup_{i=1}^q m_i,
    \qquad
    |g_\alpha|=|g|,
    \qquad
    \|g_\alpha\|=\|g\|,
    \qquad
    g_\alpha!=g!.
\]
The $\alpha$-label of $g_\alpha$ is the concatenation
of $\alpha_1,\ldots,\alpha_q$ and the restriction of
$\alpha(g)$ to $I(g)\backslash(m_1\cup\cdots\cup m_q)$.

\subsection{Defining $\mathcal D^{(k)}$ recursively}\label{sec: definition Dk}

First $\mathcal D^{(0)}=\varnothing$.
Let then $k\geq0$, assume that
$\mathcal D^{(k)}$ has been defined, and
define $\mathcal D^{(k+1)}$ as the union
of two sets.

First, take all diagrams in
\[
    \left\{
        g\in\mathcal D^{(k)}:
        I(g)\not\subset J_2(m)
        \text{ for any newly created metaspin }m
    \right\}
\]
with the notion of newly created metaspin
defined in the previous subsection.

Second, add all diagrams in
\[
    \left\{
        g\in\mathcal G^{(k)}:
        g\text{ diagonal},\,
        |g|<L_{k+1},\,
        I(g)\not\subset J_2(m)
        \text{ for any newly created metaspin }m
    \right\}.
\]

Observe that $\mathcal D^{(k)}$ is a set
of the type \eqref{eq: form of Dk}.
Moreover, every $f\in\mathcal D^{(k)}$
satisfies
\begin{equation}\label{eq: upper bound order diagonal diagrams}
    |f|<L_k.
\end{equation}
Indeed, if $j+1$ is the smallest scale such that
$f\in\mathcal D^{(j+1)}$, then $j<k$ and
$|f|<L_{j+1}\leq L_k$.

\section{Properties of diagrams and triads}
\label{subsec: properties diagrams triads}

We collect here some properties of diagrams and triads that will be used throughout the construction.

\subsection{Properties of diagrams}

For every $k\in\Z_{\geq0}$ with $k\leq k_{\max}$ and $g\in\mathcal G^{(k)}$, we have the following properties.

\begin{enumerate}

    \item
    If $I(g)$ does not intersect any active
    spot at scale $k$, then
    \begin{equation}\label{eq: lower bound norm diagram}
        |g|\geq L_k.
    \end{equation}

    \item
    The bare order is bounded below by the order:
    \begin{equation}\label{eq: relation order bare order}
        \|g\|\geq |g|.
    \end{equation}

    \item
    The order is bounded below by the hybrid
    length of the domain:
    \begin{equation}\label{eq: bound length of I}
        |g|\geq\ell_h(I(g)).
    \end{equation}

    \item
    The domain $I(g)$ is a non-empty interval.

    \item
    The physical and hybrid lengths of the
    domain satisfy
    \begin{equation}\label{eq: comparison physical hybrid length}
        \ell_h(I(g))
        \leq\ell_p(I(g))
        \leq 2K\ell_h(I(g)).
    \end{equation}

\end{enumerate}

The properties above also hold for diagrams $g\in\mathcal G^{(k+\frac12)}$, with the following modification of the first property: if $I(g)$ does not intersect any active spot at scale $k+\frac12$, then
\begin{equation}\label{eq: lower bound order half scale}
    |g|\geq L_{k+1}.
\end{equation}
In particular, we have
\begin{equation}\label{eq: physical length bound diagrams}
    \ell_p(g)\leq 2K|g|\leq 2K\|g\|
\end{equation}
for every diagram at integer or half-integer scale.

\subsection{Properties of triads}

For every $k\in\Z_{\geq0}$ with $k+\frac12 \leq k_{\max}$ and $t\in\mathcal T^{(k)}$, we have the following properties.

\begin{enumerate}

    \item
    The order of $t$ satisfies
    \begin{equation}\label{eq: bound on order triads}
        \beta L_k
        \leq |t|
        <L_{k+1}+2L_k
        <3L_{k+1}.
    \end{equation}

    \item
    The hybrid length of the domain satisfies
    \begin{equation}\label{eq: bound on extended support triads}
        \ell_h(I(t))
        \leq |t|
        <3L_{k+1}.
    \end{equation}

    \item
    The bare order satisfies
    \begin{equation}\label{eq: bare order triads}
        \|t\|\geq |t|.
    \end{equation}

    \item
    The domain $I(t)$ is a non-empty interval.

\end{enumerate}

In particular, the physical length of a triad
is bounded by
\begin{equation}\label{eq: physical length triads}
    \ell_p(I(t))
    \leq 2K|t|
    <6KL_{k+1}.
\end{equation}

\subsection{Proofs of the properties of diagrams and triads}
\label{subsec: proofs diagrams triads}

We first establish two preliminary results.
Throughout this subsection, we use the properties of
hybrid length established in
Section~\ref{subsec: properties hybrid length}.
We start with two preliminary results. 

\begin{lemma}\label{lem: reduced order bounds}
    Let $g\in\mathcal G_e^{(k)}$ be crowded.
    Then
    \begin{equation}\label{eq: bounds reduced order}
        \beta L_k\leq |g|_{\mathrm r}
        \leq\beta |g|,
        \qquad
        \ell_h(I(g))\leq |g|_{\mathrm r}.
    \end{equation}
\end{lemma}

\begin{proof}
    By definition,
    \[
        |g|_{\mathrm r}
        =\max\{\ell_h(I(g)),\beta L_k\}.
    \]
    The lower bounds follow immediately.
    Since $g$ is crowded and $|g|\geq L_k$,
    both terms in the maximum are bounded above
    by $\beta|g|$.
\end{proof}

\begin{lemma}\label{lem: geometric treatment}
    Let $I$ be an interval and let $m$ be a
    metaspin created in the transition from
    scale $k+\frac12$ to scale $k+1$.
    Then the following holds:

    \begin{enumerate}
        \item If $I\cap J_0(m)\ne\varnothing$
        and $I\not\subseteq J_1(m)$, then
        \[
            \ell_h(I,k)\geq L_{k+1}.
        \]

        \item If $I\cap J_3(m)\ne\varnothing$
        and $I\not\subseteq m$, then
        \[
            \ell_h(I\cap m,k)\geq L_{k+1}.
        \]

        \item If $I\subseteq m$ and $I$ intersects
        an active spot at scale $k+\frac12$,
        then
        \[
            I\cap J_0(m)\ne\varnothing.
        \]
    \end{enumerate}
\end{lemma}

\begin{proof}
For the first assertion, since $I$ intersects $J_0(m)$ but is not contained in $J_1(m)$, it contains the entire first collar on at least one side of $J_0(m)$.
On that side, the collar cannot be truncated by the physical boundary, since $I$ extends beyond $J_1(m)$.
Its hybrid length is therefore at least $L_{k+1}$, and so is that of $I$.

Similarly, for the second assertion, since $I$ intersects $J_3(m)$ but extends beyond $J_4(m)=m$, the interval $I\cap m$ contains the entire fourth collar on at least one side of $J_3(m)$.
Again, the collar cannot be truncated by the physical boundary on that side, and its hybrid length is at least $L_{k+1}$.

For the third assertion, recall that $m$ results from the successful treatment of an active spot $s=J_0(m)$ at scale $k+\frac12$. 
Since $s$ is treatable, it has not been fused with any other active spot during the collar fusion procedure.
Moreover, at the end of that procedure, its collared interval $J_4(s)=m$ is disjoint from all other collared intervals. 
Since fusion only enlarges active spots, $m$ cannot intersect any active spot at scale $k+\frac12$ other than $s$.
Thus, if $I\subseteq m$ intersects an active spot at that scale, it necessarily intersects $J_0(m)$.
\end{proof}

We now prove the properties of diagrams and triads simultaneously by induction on $k$.
At scale zero, all the diagram properties follow immediately from the definitions, since
\[
    \|g\|=|g|=\ell_h(I(g))=\ell_p(I(g))\geq1=L_0
\]
and $I(g)$ is a non-empty interval.
Assume now that the diagram properties hold at all integer scales up to and including scale $k$.
We first establish the triad properties at scale $k$ and then the diagram properties at scales $k+\frac12$ and $k+1$.

\medskip
\noindent\textbf{Triad property 1: Bounds on the order.}

Let $t=(g,g',g'')\in\mathcal T^{(k)}$.
{By definition,
\[
    |t|=|g|_{(\mathrm r)}+|g'|+|g''|.
\]}

By the elimination conditions and
Lemma~\ref{lem: reduced order bounds},
\[
    \beta L_k\leq{|g|_{(\mathrm r)}}\leq |g|<L_{k+1}.
\]
Moreover, by the construction of $\mathcal D^{(k)}$,
\[
    |g'|<L_k,\qquad |g''|<L_k.
\]
Consequently,
\[
    \beta L_k\leq |t|
    <L_{k+1}+2L_k<3L_{k+1},
\]
which proves \eqref{eq: bound on order triads}.

\medskip \noindent\textbf{Triad property 2: Hybrid length.}

By the induction hypothesis and
Lemma~\ref{lem: reduced order bounds},
\[
    \ell_h(I(g),k)\leq{|g|_{(\mathrm r)}}.
\]
For the gap diagrams, the induction hypothesis
and monotonicity of hybrid length in the scale
yield
\[
    \ell_h(I(g'),k)\leq |g'|,
    \qquad
    \ell_h(I(g''),k)\leq |g''|.
\]
Hence, by subadditivity of hybrid length,
\begin{align*}
    \ell_h(I(t),k)
    &\leq \ell_h(I(g),k)
        +\ell_h(I(g'),k)
        +\ell_h(I(g''),k)\\
    &\leq \textcolor{ black}{|g|_{(\mathrm r)}}+|g'|+|g''|\\
    &=|t|.
\end{align*}
This proves \eqref{eq: bound on extended support triads}.

\medskip \noindent\textbf{Triad property 3: Bare order.}

By the induction hypothesis and the inequality
$\textcolor{ black}{|g|_{(\mathrm r)}}\leq |g|$, we have
\[
    \|t\|
    =\|g\|+\|g'\|+\|g''\|
    \geq |g|+|g'|+|g''|
    \geq |t|.
\]

\medskip \noindent\textbf{Triad property 4: Interval domain.}

By the induction hypothesis, the domains of the
constituent diagrams are intervals.
Since every non-empty gap diagram intersects
the domain of the central diagram, their union
$I(t)$ is a non-empty interval.

\medskip \noindent\textbf{Diagram property 1: Lower bound on the order.}

We first consider $g\in\mathcal G^{(k+\frac12)}$
whose domain does not intersect any active spot
at scale $k+\frac12$.

If $g$ is carried over from scale $k$, then its
domain also avoids all active spots at scale $k$.
By the induction hypothesis, $|g|\geq L_k$.
If we had $|g|<L_{k+1}$, then $g$ would have been
removed in the transition to scale $k+\frac12$:
either because it is diagonal, or because it
satisfies the elimination conditions.
Hence $|g|\geq L_{k+1}$.

If $g$ is a truly new diagram, we write
\[
    g=(g_0,(\zeta_1,t_1),\ldots,(\zeta_n,t_n)),
    \qquad n\geq1.
\]
Since $I(g_0)\subseteq I(g)$, the induction
hypothesis yields $|g_0|\geq L_k$.
Using the lower bound on triad orders, we obtain
\[
    |g|=|g_0|+\sum_{j=1}^n|t_j|
    \geq L_k+\beta L_k=L_{k+1}.
\]

We next consider $g'\in\mathcal G^{(k+1)}$
whose domain does not intersect any active spot
at scale $k+1$.
Let $g\in\mathcal G^{(k+\frac12)}$ be its precursor,
so that
\[
    |g'|=|g|,
    \qquad I(g)\subseteq I(g').
\]

If $I(g)$ avoids the active spots at scale
$k+\frac12$, the preceding argument yields
$|g'|=|g|\geq L_{k+1}$.

Otherwise, $I(g)$ intersects an active spot
at scale $k+\frac12$.
Since $I(g')$ avoids the surviving active spots,
the spot in question must have been incorporated
into the core $J_0(m)$ of a newly created metaspin.

Since $g$ survives treatment, we have
$I(g)\not\subseteq J_1(m)$.
By Lemma~\ref{lem: geometric treatment}, item 1,
\[
    |g'|=|g|\geq\ell_h(I(g),k)\geq L_{k+1},
\]
where we have used the hybrid-length bound at
scale $k+\frac12$, proved independently below.

This establishes \eqref{eq: lower bound norm diagram}
and its half-scale analogue.

\medskip \noindent\textbf{Diagram property 2: Bare order.}

For diagrams carried over from scale $k$ to
scale $k+\frac12$, the bound follows from the
induction hypothesis.

For a truly new diagram, we have
\[
    \|g\|=\|g_0\|+\sum_{j=1}^n\|t_j\|
    \geq |g_0|+\sum_{j=1}^n|t_j|
    =|g|.
\]

Since both order and bare order are preserved
in the transition from scale $k+\frac12$ to
scale $k+1$, this establishes
\eqref{eq: relation order bare order}.

\medskip \noindent\textbf{Diagram property 3: Hybrid length.}

First consider the transition from scale $k$
to scale $k+\frac12$.
The hybrid length is unchanged for diagrams
carried over from scale $k$.
For a truly new diagram, subadditivity yields
\begin{align*}
    \ell_h(I(g),k)
    &\leq \ell_h(I(g_0),k)
        +\sum_{j=1}^n\ell_h(I(t_j),k)\\
    &\leq |g_0|+\sum_{j=1}^n|t_j|\\
    &=|g|.
\end{align*}

Next consider the transition from scale
$k+\frac12$ to scale $k+1$.

For diagrams whose domain is unchanged, the
bound follows from monotonicity of hybrid length
in the scale.

Let $g_\alpha$ be obtained by re-expressing $g$ at the newly
created metaspins $m_1,\ldots,m_q$, with $q\geq1$.
We distinguish two cases.

\medskip
\noindent
\emph{Internal incorporation: $I(g)\subseteq m_i$
for some $i$.}

In this case, $q=1$ since the newly created
metaspins are mutually disjoint. We write $m=m_1$.

If $I(g)$ avoids the active spots at scale
$k+\frac12$, the half-scale order bound proved
above yields $|g|\geq L_{k+1}$.

Otherwise, by Lemma~\ref{lem: geometric treatment},
item 3, we have $I(g)\cap J_0(m)\ne\varnothing$.
Since $g$ survives treatment,
$I(g)\not\subseteq J_1(m)$.
Hence, by item 1 of the same lemma,
\[
    |g|\geq\ell_h(I(g),k)\geq L_{k+1}.
\]

In either case, since $I(g_\alpha)=m$, we obtain
\[
    \ell_h(I(g_\alpha),k+1)
    =w(m)\leq L_{k+1}\leq |g|=|g_\alpha|.
\]

\medskip
\noindent
\emph{External incorporation: $I(g)\not\subseteq m_i$
for all $i$.}

We set $M=\bigcup_{i=1}^q m_i$.
Since $I(g)\cap J_3(m_i)\ne\varnothing$ for every $i$,
Lemma~\ref{lem: geometric treatment}, item 2,
yields
\[
    \ell_h(I(g)\cap m_i,k)\geq L_{k+1}
    \geq w(m_i).
\]

Since the boundaries of the newly created metaspins
do not bisect any old metaspin, the partition of
$I(g)$ into $I(g)\backslash M$ and the intersections
$I(g)\cap m_i$ is additive for the hybrid length
at scale $k$. Hence,
\begin{align*}
    \ell_h(I(g_\alpha),k+1)
    &\leq \ell_h(I(g)\backslash M,k)
        +\sum_{i=1}^q w(m_i)\\
    &\leq \ell_h(I(g)\backslash M,k)
        +\sum_{i=1}^q\ell_h(I(g)\cap m_i,k)\\
    &=\ell_h(I(g),k)\\
    &\leq |g|=|g_\alpha|.
\end{align*}
Here, hybrid length on a disconnected set is
understood as the sum of the hybrid lengths
of its interval components.

This establishes \eqref{eq: bound length of I}.

\medskip \noindent\textbf{Diagram property 4: Interval domain.}

In the transition from scale $k$ to scale
$k+\frac12$, the locality constraint
\eqref{eq: locality constraint diagrams} ensures
that the domain of each appended triad intersects
the union of the domains of the preceding
constituents.
Hence the domain of the resulting diagram is
a non-empty interval.

In the transition from scale $k+\frac12$ to
scale $k+1$, the domain is either unchanged
or enlarged by taking its union with metaspins
that intersect it.
Thus the interval property is preserved.

\medskip \noindent\textbf{Diagram property 5: Physical and hybrid lengths.}

The inequalities
\[
    \ell_h(I(g))\leq\ell_p(I(g))
    \leq 2K\ell_h(I(g))
\]
follow directly from
\eqref{eq: comparison lengths intervals}.

This completes the induction.

\section{Hamiltonians}\label{sec: Hamiltonians}\label{sec: Hamiltonian H k}

We fix an admissible sequence of landscapes and construct
a sequence of unitarily equivalent Hamiltonians
\[
    H^{(j)},\qquad
    j\in\frac12\Z_{\geq0},\quad j\leq k_{\max},
\]
starting from the original Hamiltonian $H^{(0)}=H$.

\subsection{Structure of the inductive construction}\label{sec: sturcture hamiltonians}
At every integer scale $k$, the Hamiltonian takes the form
\begin{equation}\label{eq: Hk = Ek + Vk}
    H^{(k)}=E^{(k)}+V^{(k)},
\end{equation}
where $E^{(k)}$ is diagonal and
\begin{equation}\label{eq: generic form V k}
    V^{(k)}=\sum_{g\in\mathcal G^{(k)}}V^{(k)}(g).
\end{equation}
Here and below, operators associated with diagrams are
scalar multiples of matrix units:
\begin{equation}\label{eq: diagram operator}
    F(g)=f(g)O_{\alpha(g)}.
\end{equation}

The diagonal part of the Hamiltonian is of the form
\begin{equation}\label{eq: diagonal part decomposition}
    E^{(k)}
    =E_{\mathrm m}^{(k)}
    +\sum_{g\in\mathcal D^{(k)}}E^{(k)}(g),
    \qquad
    E_{\mathrm m}^{(k)}=\sum_q E(q).
\end{equation}
To specify the sum defining $ E_{\mathrm m}^{(k)}$, we associate to each generalized spin an \emph{energy support}
\begin{equation}\label{eq: energy support}
    S(x)=\{x\},\qquad S(m)=J_2(m),
\end{equation}
and sum over generalized spins at scale $k$ that are
maximal with respect to inclusion of their energy supports.
\textcolor{ black}{These maximal energy supports form a partition
of the chain, which we call the \emph{energy partition} at scale $k$.}
For an original spin $x$, we have $E(x)=h_xZ_x$.
For a metaspin $m$, the operator $E(m)$ is obtained by diagonalizing a Hamiltonian $H_2(m)$ defined in Subsection~\ref{subsec: spot Hamiltonians} and supported on $J_2(m)$ :
\[
    E(m)=
    \sum_{\eta\in\{-1,1\}^{J_2(m)}}
        \lambda_\eta(m) O_{(\eta,\eta)}.
\]
For $g\in\mathcal D^{(k)}$, we set
\[
    E^{(k)}(g)=V^{(i)}(g),
\]
where $i<k$ is the unique integer such that $g\in\mathcal D^{(i+1)}\backslash\mathcal D^{(i)}$.

At scale zero, the representation \eqref{eq: Hk = Ek + Vk} is obtained by expanding the interactions of the original Hamiltonian in matrix units, as described in Section~\ref{subsec: Hamiltonian H 0}.
The construction from scale $k$ to scale $k+1$ consists of two successive unitary conjugations.

\medskip
\noindent\textbf{From scale $k$ to scale $k+\frac12$.}
We set
\[
    H^{(k+\frac12)}
    =
    e^{A^{(k+\frac12)}}H^{(k)}e^{-A^{(k+\frac12)}},
\]
where the anti-Hermitian generator $A^{(k+\frac12)}$
is chosen to eliminate to first order the terms
associated with diagrams in $\mathcal G_e^{(k)}$,
see \eqref{eq: definition of A k+1}.
The resulting Hamiltonian takes the form
\[
    H^{(k+\frac12)}
    =
    E^{(k)}
    +
    \sum_{\substack{g\in\mathcal G^{(k)}\\
                    g\text{ diagonal},\ |g|<L_{k+1}}}
        V^{(k)}(g)
    +
    \sum_{g\in\mathcal G^{(k+\frac12)}}
        V^{(k+\frac12)}(g).
\]
The coefficients of the perturbation at scale
$k+\frac12$ are given by
\eqref{eq: V half scale carried over}
and \eqref{eq: coefficient V half scale}.
They are expressed in terms of the coefficients
at scale $k$ and those of the generator in its
expansion over triads,
\[
    A^{(k+\frac12)}
    =
    \sum_{t\in\mathcal T^{(k)}}
        a^{(k+\frac12)}(t)O_{\alpha(t)}.
\]
This expansion and the coefficients
$a^{(k+\frac12)}(t)$ are derived in
Section~\ref{sec: generators}.

\medskip
\noindent\textbf{From scale $k+\frac12$ to scale $k+1$.}
In Subsection~\ref{subsec: spot Hamiltonians}, we define the Hamiltonians associated with treatable spots and, for each newly created metaspin $m$, construct a unitary $U(m)$ on $J_2(m)$ satisfying
\[
    U^\dagger(m)H_2(m)U(m)=E(m).
\]
In Subsection~\ref{sec: Hamiltonian k+1/2 to k+1}, we set
\[
    H^{(k+1)}
    =
    (U^{(k+\frac12)})^\dagger
    H^{(k+\frac12)}
    U^{(k+\frac12)},
    \qquad
    U^{(k+\frac12)}
    =
    \prod_{m\in\mland_{k+1}\backslash\mland_k}U(m).
\]
We recover the representation \eqref{eq: Hk = Ek + Vk}
at scale $k+1$, with the diagonal part given by
\eqref{eq: energy after treatment} and the perturbation
coefficients given by
\eqref{eq: V integer scale carried over}
and \eqref{eq: coefficient V after treatment}.

Throughout this construction, we assume that the
denominators entering the generators are nonzero and
that the diagram expansions converge absolutely.
Conditions ensuring these properties will be
established in the subsequent sections.

\subsection{Initialization}
\label{subsec: Hamiltonian H 0}

At scale zero there are no metaspins and
$\mathcal D^{(0)}=\varnothing$. We have
\[
    H^{(0)}=E^{(0)}+V^{(0)},
\]
with
\begin{equation}\label{eq: bare energy}
    E^{(0)}=\sum_{x=1}^L h_x Z_x,
    \qquad
    V^{(0)}=\sum_{g\in\mathcal G^{(0)}}V^{(0)}(g).
\end{equation}
For a diagram $g\in\mathcal G^{(0)}$ with $I(g)=I$ and
$\alpha(g)=(\sigma,\tau)$, we set
\begin{equation}\label{eq: initial matrix coefficient}
    v^{(0)}(g)=\gamma^{|I|}\xi_I\langle\sigma|W_I|\tau\rangle.
\end{equation}
which defines $V^{(0)}(g)$ via \eqref{eq: diagram operator}.
The $4^{|I|}$ labels on $I$ give separate diagrams, all
with the same random amplitude $\xi_I$. Since $W_I$ is
self-adjoint, interchanging $\sigma$ and $\tau$ conjugates
the coefficient.

Before proceeding to the next scale, we record some notation and elementary bounds that will be useful in the inductive estimates in Section~\ref{sec: inductive bounds}.
To this end, we group the disorder variables by site.
Let $c(I)=\lfloor(\min I+\max I)/2\rfloor$ and set
\begin{equation}\label{eq: disorder groups}
    \theta_x=\big(h_x,(\xi_I)_{c(I)=x}\big).
\end{equation}
We denote by
\[
    \partial_{\theta_x}F
    =\big(\partial_{h_x}F,
          (\partial_{\xi_I}F)_{c(I)=x}\big)
\]
the vector of partial derivatives of $F$ with respect
to the variables in $\theta_x$. 
Since $c(I)\in I$, a function of $\theta|_B$ has zero derivative with respect to $\theta_x$ for $x\notin B$.

We use the norm
\[
    \|\partial_{\theta_x}F\|
    :=
    \|\partial_{h_x}F\|
    +
    \sum_{I:\,c(I)=x}\|\partial_{\xi_I}F\|
\]
and write $|\partial_{\theta_x}F|$ for this norm when $F$ is scalar-valued.
Since $\|W_I\|\leq1$, \eqref{eq: initial matrix coefficient} yields
\begin{equation}\label{eq: initial coefficient bounds}
    |v^{(0)}(g)|,\ 
    |\partial_{\theta_x}v^{(0)}(g)|
    \leq\gamma^{|g|}.
\end{equation}

\subsection{From scale $k$ to scale $k+\frac12$}\label{sec: hamiltonian h k+1}

We split the perturbation into
\[
    V^{(k)}=V_{\mathrm{per}}^{(k)}+V_{\mathrm{non}}^{(k)},
    \qquad
    V_{\mathrm{per}}^{(k)}
    =\sum_{g\in\mathcal G_e^{(k)}}V^{(k)}(g).
\]
We set
\[
    H^{(k+\frac12)}
    =e^{A^{(k+\frac12)}}H^{(k)}e^{-A^{(k+\frac12)}},
\]
where the anti-Hermitian generator $A^{(k+\frac12)}$ solves
\begin{equation}\label{eq: definition of A k+1}
    V_{\mathrm{per}}^{(k)}
    +[A^{(k+\frac12)},E^{(k)}]=0.
\end{equation}
In Section~\ref{sec: generators}, we derive an expansion of $A^{(k+\frac12)}$ in terms of triads of the form
\begin{equation}\label{eq: decomposition A into triads}
    A^{(k+\frac12)}
    =\sum_{t\in\mathcal T^{(k)}}A^{(k+\frac12)}(t),
    \qquad
    A^{(k+\frac12)}(t)
    =a^{(k+\frac12)}(t)O_{\alpha(t)}.
\end{equation}

\medskip
\noindent\textbf{Expansion of the conjugation.}
Using the cancellation \eqref{eq: definition of A k+1},
we obtain
\begin{align}
    H^{(k+\frac12)}
    &=\textcolor{black}{\exp\!\bigl(\mathrm{ad}_{A^{(k+\frac12)}}\bigr)}\,H^{(k)}
      \nonumber\\
    &= E^{(k)}
       +\sum_{n\geq1}\frac{n}{(n+1)!}
         \mathrm{ad}_{A^{(k+\frac12)}}^n V_{\mathrm{per}}^{(k)}
    +\sum_{n\geq0}\frac{1}{n!}
         \mathrm{ad}_{A^{(k+\frac12)}}^n V_{\mathrm{non}}^{(k)}.
    \label{eq: natural expansion for H k+1}
\end{align}
For each $g_0\in\mathcal G^{(k)}$ and $n\geq1$,
\begin{equation}\label{eq: expansion nested commutators}
    \mathrm{ad}_{A^{(k+\frac12)}}^n V^{(k)}(g_0)
    =
    \sum_{t_1,\ldots,t_n\in\mathcal T^{(k)}}
       [A^{(k+\frac12)}(t_n),
       [\ldots,[A^{(k+\frac12)}(t_1),V^{(k)}(g_0)]\ldots]].
\end{equation}
We can restrict the sum to sequences satisfying
\eqref{eq: locality constraint diagrams}: if a triad
commutes with all preceding constituents, its commutator
with their nested commutator vanishes. In particular, this
happens when its active sites avoid their domains and
its domain avoids their active sites.

Expanding the nested commutators into ordered products
of matrix units yields precisely the concatenations
\eqref{eq: concatenation}. At the $j$-th multiplication,
the matrix unit of $t_j$ is appended from the left if
$\zeta_j=l$ and from the right if $\zeta_j=r$, with signs
\[
    \epsilon(l)=1,\qquad\epsilon(r)=-1.
\]
The products that vanish are omitted; every remaining
product is the matrix unit $O_{\alpha(g)}$ on $I(g)$,
with the label defined in the construction of concatenated
diagrams.

\medskip
\noindent\textbf{Coefficients at scale $k+\frac12$.}
The diagrams carried over from scale $k$ correspond
to the $n=0$ term in the last sum of
\eqref{eq: natural expansion for H k+1}.
For each such diagram $g$, we set
\begin{equation}\label{eq: V half scale carried over}
    V^{(k+\frac12)}(g)=V^{(k)}(g).
\end{equation}
For a concatenation
$g=(g_0,(\zeta_1,t_1),\ldots,(\zeta_n,t_n))$, we set
\begin{equation}\label{eq: V half scale new diagram}
    V^{(k+\frac12)}(g)=v^{(k+\frac12)}(g)O_{\alpha(g)},
\end{equation}
where
\begin{equation}\label{eq: coefficient V half scale}
    v^{(k+\frac12)}(g)=
    c_n(g_0)v^{(k)}(g_0)
    \prod_{j=1}^n\epsilon(\zeta_j)a^{(k+\frac12)}(t_j),
\end{equation}
with
\begin{equation}\label{eq: Taylor coefficient half scale}
    c_n(g_0)=
    \begin{cases}
        \displaystyle\frac{n}{(n+1)!},
        &g_0\in\mathcal G_e^{(k)},\\[2mm]
        \displaystyle\frac{1}{n!},
        &g_0\notin\mathcal G_e^{(k)}.
    \end{cases}
\end{equation}
In particular,
\begin{equation}\label{eq: bound coefficient V half scale}
    |v^{(k+\frac12)}(g)|
    \leq\frac1{n!}|v^{(k)}(g_0)|
       \prod_{j=1}^n|a^{(k+\frac12)}(t_j)|.
\end{equation}

The diagonal diagrams at scale $k$ of order smaller than
$L_{k+1}$ appear in the zeroth-order term of the last sum in
\eqref{eq: natural expansion for H k+1}. They are collected
separately, rather than included in $\mathcal G^{(k+\frac12)}$.
We have thus obtained
\begin{equation}\label{eq: H k + 1/2}
    H^{(k+\frac12)}
    =E^{(k)}
    +\sum_{\substack{g\in\mathcal G^{(k)}\\
                     g\text{ diagonal},\ |g|<L_{k+1}}}
         V^{(k)}(g)
    +\sum_{g\in\mathcal G^{(k+\frac12)}}
         V^{(k+\frac12)}(g).
\end{equation}

\subsection{Spot Hamiltonians and their diagonalization}
\label{subsec: spot Hamiltonians}

For each treatable spot $s$ at scale $k+\frac12$, we associate four Hamiltonians $H_i(s)$, $i=1,\ldots,4$, acting on the intervals $J_i(s)$.
We first rewrite \eqref{eq: H k + 1/2} in a form convenient for defining these Hamiltonians.
For use throughout this half-step, we write
\[
    \mathcal D_+^{(k)}
      =\mathcal D^{(k)}
      \cup\{g\in\mathcal G^{(k)}:
                  g\text{ diagonal},\ |g|<L_{k+1}\},
    \qquad
    F^{(k)}(g)=
    \begin{cases}
        E^{(k)}(g),&g\in\mathcal D^{(k)},\\
        V^{(k)}(g),&g\notin\mathcal D^{(k)}.
    \end{cases}
\]
Hence \eqref{eq: H k + 1/2} reads
\begin{equation}\label{eq: H half scale before treatment}
    H^{(k+\frac12)}
    =E_{\mathrm m}^{(k)}
     +\sum_{g\in\mathcal D_+^{(k)}}F^{(k)}(g)
     +\sum_{g\in\mathcal G^{(k+\frac12)}}
          V^{(k+\frac12)}(g).
\end{equation}

Fix a treatable spot $s$. For $i=1,\ldots,4$, let $H_i(s)$
be the Hamiltonian obtained by retaining the following terms
of \eqref{eq: H half scale before treatment}:
\begin{enumerate}
    \item the energy terms $E(q)$ in $E_{\mathrm m}^{(k)}$ with $S(q)\subseteq J_i(s)$;
    \item the diagonal terms $F^{(k)}(g)$ with $I(g)\subseteq J_i(s)$;
    \item the perturbation terms $V^{(k+\frac12)}(g)$ with $I(g)\subseteq J_1(s)$ \textcolor{black}{(for all four values of $i$)}.
\end{enumerate}
We view $H_i(s)$ as an operator on $J_i(s)$. If the treatment
of $s$ succeeds, we write $H_i(m)=H_i(s)$ for the resulting
metaspin $m$.

\noindent\textcolor{black}{\textbf{First collar property.} For} any $g\in\mathcal G^{(k+\frac12)}$ such that $I(g)\subseteq J_4(s)$ and $|g|<L_{k+1}$, we have $I(g)\subseteq J_1(s)$.

\noindent\textcolor{black}{\textbf{Second collar property.} For} any $g\in\mathcal D_+^{(k)}$ such that $I(g)\cap J_1(s)\ne\varnothing$, we have $I(g)\subseteq J_2(s)$.

Both properties follow from the construction of the collars and the bounds \eqref{eq: lower bound order half scale} and \eqref{eq: bound length of I}.

\medskip
\noindent\textbf{Diagonalization of the spot Hamiltonians.}
For each $m\in \mland_{k+1}\backslash\mland_k$,
we choose a unitary $U(m)$ on $J_2(m)$ such that
\[
    U^\dagger(m)H_2(m)U(m)=E(m).
\]
Since all off-diagonal terms of $H_2(m)$ are supported in
$J_1(m)$, we have
\[
    [H_2(m),Z_x]=0
    \qquad (x\in J_2(m)\backslash J_1(m)).
\]
We can therefore diagonalize $H_2(m)$ separately in each
sector of fixed spins in the second collar, choosing $U(m)$
such that
\begin{equation}\label{eq: U m preserves collar spins}
    [U(m),Z_x]=0
    \qquad (x\in J_2(m)\backslash J_1(m)).
\end{equation}
Equivalently,
\[
    U(m)=\sum_{\eta\in\{-1,1\}^{J_2(m)\backslash J_1(m)}}
      U_\eta(m)\otimes O_{(\eta,\eta)}, 
\]
where each $U_\eta(m)$ acts on $J_1(m)$. {\color{black}In particular, if
$\alpha=(\sigma,\tau)\in E(I)$ satisfies
\begin{equation}\label{eq: condition unchanged by U m}
    I\cap J_1(m)=\varnothing,
    \qquad
    \{x\in I:\sigma_x\ne\tau_x\}\cap J_2(m)=\varnothing,
\end{equation}
then $O_\alpha$ commutes with $U(m)$, since it acts trivially on
$J_1(m)$ and diagonally on $J_2(m)\setminus J_1(m)$.}

For $i=3,4$, the terms in $H_i(m)$ not included in $H_2(m)$
are diagonal and commute with $U(m)$. Indeed, every retained
perturbation term is supported in $J_1(m)$. An energy term
$E(q)$ not contained in $J_2(m)$ is disjoint from it, because
the endpoints of $J_2(m)$ do not bisect any old metaspin.
Finally, a diagonal diagram not contained in $J_2(m)$ is
disjoint from $J_1(m)$ by the second collar \textcolor{black}{property} above.
Consequently, extending $U(m)$ by the identity, we have
\[
    U^\dagger(m)H_i(m)U(m)
      =E(m)+H_i(m)-H_2(m),\qquad i=3,4,
\]
which is diagonal.
In particular, the same unitary diagonalizes $H_2(m)$, $H_3(m)$ and $H_4(m)$.

\subsection{From scale $k+\frac12$ to scale $k+1$}\label{sec: Hamiltonian k+1/2 to k+1}

Using the unitaries $U(m)$ constructed in
Subsection~\ref{subsec: spot Hamiltonians}, we set
\[
    U^{(k+\frac12)}=\prod_{m\in\mland_{k+1}\backslash\mland_k}U(m),
    \qquad
    H^{(k+1)}
    =(U^{(k+\frac12)})^\dagger H^{(k+\frac12)}
          U^{(k+\frac12)}.
\]
The factors commute since the newly created metaspins have
disjoint domains. It remains to identify the energy and
perturbation terms after this conjugation.

\medskip
\noindent\textbf{The diagonal part $E^{(k+1)}$.}
For each newly created metaspin $m$, all the terms entering
$H_2(m)$ are replaced by the diagonal operator $E(m)$.

An old energy term $E(q)$ not included in any $H_2(m)$
has support disjoint from all the $J_2(m)$, as observed above.
It is left unchanged. The sum of the new and remaining
generalized-spin energies is therefore $E_{\mathrm m}^{(k+1)}$.

The remaining terms $F^{(k)}(g)$ are exactly those with
$I(g)\not\subseteq J_2(m)$ for every newly created $m$.
By the second collar \textcolor{black}{property} in Subsection~\ref{subsec: spot Hamiltonians},
they are disjoint from each
$J_1(m)$, and being diagonal they commute with every $U(m)$.
\textcolor{black}{By the recursive definition of
$\mathcal D^{(k+1)}$, these terms correspond precisely to the
diagrams in $\mathcal D^{(k+1)}$.} We set
\begin{equation}\label{eq: propagation diagonal coefficients}
    E^{(k+1)}(g)=F^{(k)}(g),
    \qquad g\in\mathcal D^{(k+1)}.
\end{equation}
This gives the required diagonal part:
\begin{equation}\label{eq: energy after treatment}
    E^{(k+1)}=
    E_{\mathrm m}^{(k+1)}
    +\sum_{g\in\mathcal D^{(k+1)}}E^{(k+1)}(g).
\end{equation}

\medskip
\noindent\textbf{The perturbation $V^{(k+1)}$.}
We consider the terms $V^{(k+\frac12)}(g)$ in the three cases distinguished in the construction of diagrams from scale $k+\frac12$ to scale $k+1$, in Section~\ref{subsec: diagrams after treatment}.

First, consider diagrams that are carried over. 
If $I(g)$ is disjoint from $J_3(m)$ for every newly
    created metaspin $m$, it is disjoint from the support
    of every treatment unitary. We set
    \begin{equation}\label{eq: V integer scale carried over}
        V^{(k+1)}(g)=V^{(k+\frac12)}(g).
    \end{equation}

Second, consider diagrams absorbed into a metaspin energy.
The perturbation terms entering $H_2(m)$ are precisely
    those with $I(g)\subseteq J_1(m)$, by the first collar
    \textcolor{black}{property} in Subsection~\ref{subsec: spot Hamiltonians}. They have already been included in $E(m)$
    and give no diagrams in $\mathcal G^{(k+1)}$.

\textcolor{black}{Third, consider the remaining diagrams,
    i.e.\@ those falling under case~3 of Section~\ref{subsec: diagrams after treatment}.
    We will extend their domains to include the corresponding newly created
    metaspins and re-express the operators in the new basis.
    Let} $m_1,\ldots,m_q$ be the newly
    created metaspins with $I(g)\cap J_3(m_i)\ne\varnothing$,
    ordered from left to right. Set $M=\bigcup_{i=1}^q m_i$
    and $I^*=I(g)\cup M$. On $m_i$ define
    \[
        B_i(g)=O_{\alpha(g)_{I(g)\cap m_i}}
                   \otimes 1_{m_i\backslash I(g)}.
    \]
    Extending $O_{\alpha(g)}$ to $I^*$, we have
    \begin{equation}\label{eq: factorization before treatment}
        O_{\alpha(g)}
           =O_{\alpha(g)_{I(g)\backslash M}}
                 \otimes\bigotimes_{i=1}^q B_i(g).
    \end{equation}
    The only treatment unitaries acting on this product
    nontrivially are those associated with the $m_i$.
    For $\alpha_i=(\sigma_i,\tau_i)\in E(m_i)$, set
    \begin{equation}\label{eq: coefficient local treatment}
        b_i(g,\alpha_i)=
        \langle\sigma_i|U^\dagger(m_i)B_i(g)U(m_i)|\tau_i\rangle,
    \end{equation}
    with $U(m_i)$ extended by the identity outside $J_2(m_i)$.
    By expansion in the basis of matrix units on each $m_i$,
    we obtain
    \begin{equation}\label{eq: expansion after treatment}
        (U^{(k+\frac12)})^\dagger V^{(k+\frac12)}(g)
                                   U^{(k+\frac12)}
        =\sum_{\alpha}
           v^{(k+\frac12)}(g)
           \left(\prod_{i=1}^q b_i(g,\alpha_i)\right)
           O_{\alpha(g)_{I(g)\backslash M}\,\alpha_1\cdots\alpha_q},
    \end{equation}
    where the sum is over $\alpha=\alpha_1\cdots\alpha_q$
    with $\alpha_i\in E(m_i)$. Tensor factors and labels are
    ordered according to their physical positions.
    Thus for each valid diagram
    \[
        g_\alpha=(g;(m_1,\alpha_1),\ldots,(m_q,\alpha_q))
    \]
    we set $V^{(k+1)}(g_\alpha)=
    v^{(k+1)}(g_\alpha)O_{\alpha(g_\alpha)}$, with
    \begin{equation}\label{eq: coefficient V after treatment}
        v^{(k+1)}(g_\alpha)=v^{(k+\frac12)}(g)
                    \prod_{i=1}^q b_i(g,\alpha_i).
    \end{equation}
    Since $\|B_i(g)\|=1$ and $U(m_i)$ is unitary,
    $|b_i(g,\alpha_i)|\leq1$. In particular,
    \begin{equation}\label{eq: bound V after treatment}
        |v^{(k+1)}(g_\alpha)|\leq |v^{(k+\frac12)}(g)|.
    \end{equation}

\medskip
\noindent\textbf{Restrictions on the new labels.}
{\color{black}We verify that all terms in \eqref{eq: expansion after treatment}
excluded by the prescription of Section~\ref{subsec: diagrams after treatment} vanish.

Before conjugation, the expansion of $B_i(g)$ in matrix units gives
precisely the labels obtained in step~1 of that prescription, since
the identity is the sum of all diagonal matrix units.

By the block form of $U(m_i)$, conjugation can only modify these
labels on $J_1(m_i)$. Moreover, if
\[
    I(g)\cap J_1(m_i)=\varnothing,\qquad
    \mathcal A(g)\cap J_2(m_i)=\varnothing,
\]
then \eqref{eq: condition unchanged by U m} yields
\[
    U^\dagger(m_i)B_i(g)U(m_i)=B_i(g).
\]
Hence all labels with nonzero coefficient are obtained by the two
steps of Section~\ref{subsec: diagrams after treatment}.}

Collecting the terms yields
\[
    H^{(k+1)}=E^{(k+1)}+V^{(k+1)},\qquad
    V^{(k+1)}=\sum_{g\in\mathcal G^{(k+1)}}V^{(k+1)}(g),
\]
which completes the inductive construction at scale $k+1$.

\section{Generators}\label{sec: generators}

In this section, we derive the expansion in terms of triads of the generator $A^{(k+\frac12)}$ introduced in Section~\ref{sec: Hamiltonians}.
The cancellation equation \eqref{eq: definition of A k+1}
is solved by writing
\[
    A^{(k+\frac12)}
    =\sum_{g\in\mathcal G_e^{(k)}}A_g^{(k+\frac12)},
    \qquad
    V^{(k)}(g)+[A_g^{(k+\frac12)},E^{(k)}]=0.
\]
For $g\in\mathcal G_e^{(k)}$ with
$\alpha(g)=(\sigma,\tau)$ and a configuration $\eta$
on $\Lambda_L\backslash I(g)$, we set
\begin{equation}\label{eq: generator matrix element}
    \langle\sigma\eta|A_g^{(k+\frac12)}|\tau\eta\rangle
    =
    \frac{v^{(k)}(g)}
         {E^{(k)}(\sigma\eta)-E^{(k)}(\tau\eta)},
\end{equation}
assuming that the denominator is nonzero, and set all other matrix elements to zero. Here $E^{(k)}(\sigma)$ denotes the diagonal entry at configuration $\sigma$.

Unlike $V^{(k)}(g)$, the operator $A_g^{(k+\frac12)}$ need not be supported on $I(g)$, since its denominator can depend on the exterior configuration $\eta$.
Our aim in this section is to re-express the generator in terms of triads: 
\begin{equation}\label{eq: generator decomposition fixed g}
    A_g^{(k+\frac12)}
    =
    \sum_{\substack{t\in\mathcal T^{(k)}:\\
                    \mathsf c(t)=g}}
        a^{(k+\frac12)}(t)O_{\alpha(t)}.
\end{equation}
justifying the representation \eqref{eq: decomposition A into triads} announced in the previous section. 

In Section~\ref{sec: energy difference}, we identify the terms of $E^{(k)}$ contributing to the energy difference in \eqref{eq: generator matrix element}.
In Section~\ref{sec: expanding denominators}, we derive an expansion of its inverse in terms of truncated denominators, see \eqref{eq: expansion resolvent}.
In Section~\ref{sec: triad representation}, we use this expansion to obtain the coefficients $a^{(k+\frac12)}(t)$ in \eqref{eq: decomposition A into triads} or \eqref{eq: generator decomposition fixed g}.

\subsection{Energy differences}\label{sec: energy difference}

Let $g\in\mathcal G_e^{(k)}$ with
$\alpha(g)=(\sigma,\tau)$.
Given a diagonal operator $F$, we define
$\partial_g F$ as the function on configurations
$\eta$ on $\Lambda_L\backslash I(g)$ given by
\begin{equation}\label{eq: diagram derivative}
    (\partial_g F)(\eta)
    :=
    F(\sigma\eta)-F(\tau\eta).
\end{equation}
If $F$ is supported on a set $J$, then $\partial_g F$
depends only on the configuration on $J\backslash I(g)$
and vanishes identically if
$J\cap\mathcal A(g)=\varnothing$.
With this notation, \eqref{eq: generator matrix element}
reads
\[
    \langle\sigma\eta|A_g^{(k+\frac12)}|\tau\eta\rangle
    =
    \frac{v^{(k)}(g)}{(\partial_g E^{(k)})(\eta)}
\]
and, using the decomposition of $E^{(k)}$ given in \eqref{eq: diagonal part decomposition}, we obtain
\begin{equation}\label{eq: decomposition energy difference}
    \partial_g E^{(k)}
    =
    \partial_g E_{\mathrm m}^{(k)}
    +
    \sum_{\substack{f\in\mathcal D^{(k)}:\\
        I(f)\cap\mathcal A(g)\ne\varnothing}}
    \partial_g(E^{(k)}(f)).
\end{equation}

The first term, $(\partial_g E_{\mathrm m}^{(k)})(\eta)$, is actually independent of the configuration $\eta$ outside $I(g)$: all energy terms $E(q)$ contributing to this difference have their energy support contained in $I(g)$.
Indeed, by the construction of diagrams and the non-bisection rule, the domain of a diagram contains $J_2(m)$ whenever its active set intersects $J_2(m)$.
Hence, for every generalized spin $q$ at scale $k$,
\begin{equation}\label{eq: locality metaspin gaps}
    \mathcal A(g)\cap S(q)\ne\varnothing
    \quad\Longrightarrow\quad
    S(q)\subseteq I(g)
\end{equation}
where $S$ is the energy support defined in \eqref{eq: energy support}.

In contrast, the terms in the sum in \eqref{eq: decomposition energy difference} may depend on the configuration outside $I(g)$. 
For a diagonal diagram $f\in\mathcal D^{(k)}$ with $\alpha(f)=(\sigma(f),\sigma(f))$, we have
\[
    (\partial_g(E^{(k)}(f)))(\eta)
    =
    \begin{cases}
        e^{(k)}(f),
        &\text{if }(\sigma\eta)|_{I(f)}=\sigma(f)
        \text{ and }(\tau\eta)|_{I(f)}\ne\sigma(f),\\
        -e^{(k)}(f),
        &\text{if }(\tau\eta)|_{I(f)}=\sigma(f)
        \text{ and }(\sigma\eta)|_{I(f)}\ne\sigma(f),\\
        0,&\text{otherwise}.
    \end{cases}
\]
In particular,
\[
    |\partial_g(E^{(k)}(f))|\leq |e^{(k)}(f)|.
\]

\subsection{Expanding denominators}\label{sec: expanding denominators}

Fix $g\in\mathcal G_e^{(k)}$. 
Using the decomposition \eqref{eq: decomposition energy difference}, we now expand the inverse of $\partial_g E^{(k)}$ into terms depending only on the configuration on $I(g)$ and on the domains of at most two diagonal diagrams.

For integers $u,v\geq0$, let
\[
    I_{u,v}
    :=
    [\min I(g)-u,\max I(g)+v]\cap\Lambda_L
\]
and define
\begin{equation}\label{eq: truncated gap diagrams}
    \mathcal D(u,v)
    :=
    \left\{
        f\in\mathcal D^{(k)}:
        I(f)\cap\mathcal A(g)\ne\varnothing,\ 
        I(f)\subseteq I_{u,v}
    \right\}.
\end{equation}
We introduce the truncated denominators
\begin{equation}\label{eq: truncated denominators}
    D_{u,v}
    :=
    \partial_g E_{\mathrm m}^{(k)}
    +
    \sum_{f\in\mathcal D(u,v)}
        \partial_g(E^{(k)}(f)).
\end{equation}
For $u\geq1$ and $v\geq0$, respectively $u\geq0$
and $v\geq1$, we define
\begin{align*}
    \mathcal D(\underline u,v)
    &:=
    \mathcal D(u,v)\backslash\mathcal D(u-1,v),\\
    \mathcal D(u,\underline v)
    &:=
    \mathcal D(u,v)\backslash\mathcal D(u,v-1),
\end{align*}
as well as
\begin{align}
    D_{\underline u,v}
    &:=
    \sum_{f\in\mathcal D(\underline u,v)}
        \partial_g(E^{(k)}(f))
    =
    D_{u,v}-D_{u-1,v},
    \label{eq: left increment}\\
    D_{u,\underline v}
    &:=
    \sum_{f\in\mathcal D(u,\underline v)}
        \partial_g(E^{(k)}(f))
    =
    D_{u,v}-D_{u,v-1}.
    \label{eq: right increment}
\end{align}
By construction, $D_{u,v}$ depends only on the configuration on $I_{u,v}\backslash I(g)$.
For $R\geq L$, we have $I_{R,R}=\Lambda_L$ and hence
\begin{equation}\label{eq: full denominator}
    D_{R,R}=\partial_g E^{(k)}.
\end{equation}
Moreover, the increments $D_{\underline u,v}$ and $D_{u,\underline v}$ vanish for $u>\min I(g)-1$ and $v>L-\max I(g)$, respectively.

In the following expansions, we assume that all denominators are nonzero.

\begin{lemma}\label{lem: expansion resolvent}
For any integer $R\geq1$, we have
\begin{align}
    \frac{1}{D_{R,R}}
    &=
    \frac{1}{D_{0,0}}
    -\sum_{v=1}^R
    \frac{D_{0,\underline v}}
         {D_{0,v}D_{0,v-1}}
    -\sum_{u=1}^R
    \frac{D_{\underline u,R}}
         {D_{u,0}D_{u-1,0}}
    \nonumber\\
    &\quad+
    \sum_{u,v=1}^R
    \frac{D_{\underline u,R}D_{u,\underline v}}
         {D_{u,v}D_{u,v-1}D_{u-1,v}}
    + \sum_{u,v=1}^R
    \frac{D_{\underline u,R}D_{u-1,\underline v}}
         {D_{u,v-1}D_{u-1,v}D_{u-1,v-1}}.
    \label{eq: expansion resolvent}
\end{align}
\end{lemma}

\begin{proof}
By successive applications of the resolvent identity,
we obtain
\[
    \frac{1}{D_{R,R}}
    =
    \frac{1}{D_{0,R}}
    -
    \sum_{u=1}^R
    \frac{D_{\underline u,R}}
         {D_{u,R}D_{u-1,R}},
\]
and similarly
\[
    \frac{1}{D_{0,R}}
    =
    \frac{1}{D_{0,0}}
    -
    \sum_{v=1}^R
    \frac{D_{0,\underline v}}
         {D_{0,v}D_{0,v-1}}.
\]
Next, for any $u\geq1$, we write
\[
    \frac{1}{D_{u,R}D_{u-1,R}}
    =
    \frac{1}{D_{u,0}D_{u-1,0}}
    \quad-
    \sum_{v=1}^R
    \left(
        \frac{D_{u,\underline v}}
             {D_{u,v}D_{u,v-1}D_{u-1,v}}
         +
        \frac{D_{u-1,\underline v}}
             {D_{u,v-1}D_{u-1,v}D_{u-1,v-1}}
    \right).
\]
Combining these three identities yields the claim.
\end{proof}

\subsection{Representation in terms of triads}
\label{sec: triad representation}

Applying \eqref{eq: expansion resolvent} to the denominator
in \eqref{eq: generator matrix element}, we will obtain
the representation \eqref{eq: generator decomposition fixed g}.
We first give the coefficients and then verify this identity.

\medskip
\noindent\textbf{Coefficients.}
Let $t=(g,g',g'')\in\mathcal T^{(k)}$.
We define the left and right offset indices of $t$ by
\begin{align*}
    r=r(t)&:=\min I(g)-\min I(g'),\\
    s=s(t)&:=\max I(g'')-\max I(g),
\end{align*}
with the convention that $r=0$ if $g'=\varnothing$
and $s=0$ if $g''=\varnothing$.
We set
\begin{equation}\label{eq: coefficient A triad}
    a^{(k+\frac12)}(t)
    =
    v^{(k)}(g)\rho^{(k)}(t),
\end{equation}
where $\rho^{(k)}(t)$ is defined below.
All energy differences and truncated denominators
are evaluated on the configurations specified by $\alpha(t)$.

If $g'=g''=\varnothing$, we set
\begin{equation}\label{eq: triad coefficient no gap}
    \rho^{(k)}(t)=\frac{1}{D_{0,0}}.
\end{equation}
If $g'=\varnothing$ and $g''\ne\varnothing$, we set
\begin{equation}\label{eq: triad coefficient right gap}
    \rho^{(k)}(t)
    =
    -\frac{\partial_g(E^{(k)}(g''))}
          {D_{0,s}D_{0,s-1}}.
\end{equation}
If $g'\ne\varnothing$ and $g''=\varnothing$, we set
\begin{equation}\label{eq: triad coefficient left gap}
    \rho^{(k)}(t)
    =
    -\frac{\partial_g(E^{(k)}(g'))}
          {D_{r,0}D_{r-1,0}}.
\end{equation}
Finally, if $g'\ne\varnothing$ and $g''\ne\varnothing$,
we set
\begin{equation}\label{eq: triad coefficient two gaps}
    \rho^{(k)}(t)
    =
    \partial_g(E^{(k)}(g'))
    \partial_g(E^{(k)}(g''))
    \left(
        \frac{1}
             {D_{r,s}D_{r,s-1}D_{r-1,s}}
        +
        \frac{\mathbf 1_{\min I(g'')>\min I(g')}}
             {D_{r,s-1}D_{r-1,s}D_{r-1,s-1}}
    \right).
\end{equation}

\medskip
\noindent\textbf{Verification of the expansion.}
Let $\alpha(g)=(\sigma,\tau)$ and let $\eta$ be a
configuration on $\Lambda_L\backslash I(g)$.
By \eqref{eq: generator matrix element}, we have
\[
    \langle\sigma\eta|
        A_g^{(k+\frac12)}
    |\tau\eta\rangle
    =
    \frac{v^{(k)}(g)}
         {(\partial_g E^{(k)})(\eta)}.
\]
Taking $R$ large enough so that \eqref{eq: full denominator}
holds, we expand the inverse of the denominator using
\eqref{eq: expansion resolvent}.

The first term in \eqref{eq: expansion resolvent}
corresponds to the triad $(g,\varnothing,\varnothing)$.
Expanding the numerator $D_{0,\underline v}$ in the
second term yields the triads $(g,\varnothing,g'')$,
with $\min I(g'')\geq\min I(g)$ and
$\max I(g'')=\max I(g)+v$.
Similarly, expanding the numerator $D_{\underline u,R}$
in the third term yields the triads $(g,g',\varnothing)$,
with $\min I(g')=\min I(g)-u$.
Expanding both numerators in each of the last two terms
yields pairs of gap diagrams $g',g''$ satisfying
\[
    \min I(g')=\min I(g)-u,
    \qquad
    \max I(g'')=\max I(g)+v.
\]
The additional constraint on $g''$ is
$\min I(g'')\geq\min I(g')$ in the first of these
two terms and $\min I(g'')>\min I(g')$ in the second.
This accounts for the indicator function in
\eqref{eq: triad coefficient two gaps}.

It remains to check the compatibility of the labels
and the dependence on $\eta$.
The energy difference associated with a gap diagram
can be nonzero only if its label agrees with either
$\sigma\eta$ or $\tau\eta$ on its domain.
Since these configurations coincide outside $I(g)$,
the compatibility conditions in the definition of
triads follow. Conversely, for a given triad $t$,
the energy differences associated with its gap diagrams
can be simultaneously nonzero only if $\sigma\eta$
and $\tau\eta$ agree with the configurations specified
by $\alpha(t)$ on $I(t)$.

All truncated denominators entering $\rho^{(k)}(t)$
depend only on the configuration on $I(t)$, since their
truncation intervals are contained in $I(t)$.
Thus the contribution associated with $t$ is
$v^{(k)}(g)\rho^{(k)}(t)$ on configurations compatible
with $\alpha(t)$ and zero otherwise.
This is precisely the matrix element of
$a^{(k+\frac12)}(t)O_{\alpha(t)}$, which establishes
\eqref{eq: generator decomposition fixed g}.

Summing \eqref{eq: generator decomposition fixed g} over $g\in\mathcal G_e^{(k)}$ establishes
\eqref{eq: decomposition A into triads}, with
\[
    A^{(k+\frac12)}(t)
    =a^{(k+\frac12)}(t)O_{\alpha(t)}.
\]
In particular, $A^{(k+\frac12)}(t)$ is supported on $I(t)$ and $\mathcal A(t)=\mathcal A(g)$.

\section{Counting diagrams}
\label{subsec: counting diagrams}

We fix an admissible sequence of landscapes. Throughout this
subsection we assume that
\begin{equation}\label{eq: beta counting}
    \frac{\sqrt{3}-1}{2}<\beta<1.
\end{equation}
All constants in this subsection may depend on $\beta$ and $K$.
We use $C$ for a constant whose value may change from one
occurrence to the next.

\begin{proposition}\label{prop: diagram counting}
There exists a constant $C_{\mathrm{comb}}<\infty$, independent
of the scale, the landscape and the volume, such that
\begin{equation}\label{eq: assumed diagram counting}
    \sum_{\substack{g\in\mathcal G^{(j)}\\
                    x\in I(g),\,\|g\|=w}}
        \frac{1}{g!}
    \leq C_{\mathrm{comb}}^w
\end{equation}
for every $j\in\frac12\Z_{\geq0}$, $x\in\Lambda_L$ and integer
$w\geq1$.
\end{proposition}

At each metaspin $m$ at which a diagram is re-expressed, there
are at most $4^{\ell_p(m)}$ choices of the new label. Each choice
preserves the bare order and the factorial of the diagram.
To control the accumulation of these factors, we assign to each
diagram an auxiliary weight. We choose this weight so that its
decrease upon re-expression compensates for the number of choices
of the new labels.

\subsection{An auxiliary weight}

Set $\lambda=1/(2(1+\beta))$. By \eqref{eq: beta counting},
$\lambda<\beta$. We can thus choose $\eta$ and $d$ such that
\begin{equation}\label{eq: counting parameters}
    \lambda<\eta<\beta,\qquad
    0<d<\min\left\{
        \eta-\lambda,\,
        \frac{\beta-\eta}{2},\,
        \frac{\eta(1-\beta)}{3}
    \right\}.
\end{equation}
For $g\in\mathcal G^{(j)}$, let
\begin{align}
    F_j(g)&=\max\big\{\ell_h(I(g),j),\,
                     \eta|g|-dL_{\lfloor j\rfloor}\big\},
        \label{eq: counting F}\\
    P_j(g)&=F_j(g)+d\beta\,\ell_h(I(g),j).
        \label{eq: counting P}
\end{align}
The two terms in the maximum serve different purposes. When a
diagram extends outside each metaspin at which it is re-expressed,
its hybrid length decreases. When its domain is contained in a
new metaspin, its hybrid length may increase. In this case we
will use the change in the term $\eta|g|-dL_{\lfloor j\rfloor}$.

For a nonempty gap diagram $f\in\mathcal D^{(k)}$, let $j(f)<k$
be the smallest integer $j$ such that $f\in\mathcal D^{(j+1)}$.
By construction, $f\in\mathcal G^{(j(f))}$. We call $j(f)$ the
extraction scale of $f$.

For $t=(g,g',g'')\in\mathcal T^{(k)}$, set
\[
    P_k^{\mathrm T}(t)
    =P_k(g)+P_{j(g')}(g')+P_{j(g'')}(g'').
\]
Here and below, we omit terms corresponding to empty gap diagrams.
If the same diagram occurs in both gap positions, we count it twice.

\begin{lemma}\label{lem: counting weight}
Let $k\in\Z_{\geq0}$.
\begin{enumerate}

    \item For a diagram
    $G=(g_0,(\zeta_1,t_1),\ldots,(\zeta_n,t_n))$
    obtained by concatenation at scale $k+\frac12$, we have
    \begin{equation}\label{eq: counting concatenation}
        P_{k+\frac12}(G)
        \leq P_k(g_0)+\sum_{i=1}^n P_k^{\mathrm T}(t_i).
    \end{equation}

    \item If $g_\alpha$ is obtained by re-expressing
    $g\in\mathcal G^{(k+\frac12)}$ at $q\geq1$ newly created
    metaspins, then
    \begin{equation}\label{eq: counting treatment}
        P_{k+1}(g_\alpha)
        \leq P_{k+\frac12}(g)-cqL_k,\qquad c=\frac{d\beta}{2}.
    \end{equation}

    \item In either transition, $P$ does not increase for
    diagrams carried over unchanged.

\end{enumerate}
\end{lemma}

\begin{proof}
{\color{black}Recall that for $t=(g,g',g'')\in\mathcal T^{(k)}$,
\[
    |t|=|g|_{(\mathrm r)}+|g'|+|g''|.
\]}
We first show that
\begin{equation}\label{eq: counting central diagram}
    F_k(g)\geq \eta\textcolor{black}{|g|_{(\mathrm r)}}+2dL_k.
\end{equation}
Indeed, if $g$ is non-crowded, we have, since $|g|\geq L_k$,
\[
    F_k(g)\geq\ell_h(I(g),k)>\beta|g|
    \geq \eta|g|+(\beta-\eta)L_k.
\]
If $g$ is crowded, we use \eqref{eq: bounds reduced order} to obtain
\[
    F_k(g)\geq \eta|g|-dL_k
    \geq \eta|g|_{\mathrm r}
          +\big(\eta(1-\beta)-d\big)L_k.
\]
In both cases \eqref{eq: counting central diagram} follows from
\eqref{eq: counting parameters}.

For either nonempty gap diagram $f$, we have
$F_{j(f)}(f)\geq\eta|f|-dL_k$. Hence
\[
    F_k(g)+F_{j(g')}(g')+F_{j(g'')}(g'')
    \geq \eta|t|.
\]
Summing over the triads in $G$ and using
$F_k(g_0)\geq\eta|g_0|-dL_k$, we see that the sum of the $F$'s
of all the constituent diagrams is at least $\eta|G|-dL_k$.
Notice that the term $2dL_k$ in \eqref{eq: counting central diagram}
compensates for the two possible deficits $dL_k$ of the gap
diagrams. No lower bound on $|g_0|$ is needed.

By subadditivity of the hybrid length and its monotonicity in the
scale, the sum of the hybrid lengths of the same constituents,
each evaluated at its own scale, is at least
$\ell_h(I(G),k+\frac12)$. In particular, the sum of the $F$'s
is bounded below by this quantity as well. Taking the maximum
of the two lower bounds gives $F_{k+\frac12}(G)$. Adding the
contributions of the second term in \eqref{eq: counting P}
proves \eqref{eq: counting concatenation}.

We next prove \eqref{eq: counting treatment}. Let
$m_1,\ldots,m_q$ be the metaspins at which $g$ is re-expressed.
Write $I=I(g)$, $M=\bigcup_{i=1}^q m_i$ and recall that
$I(g_\alpha)=I\cup M$ and $|g_\alpha|=|g|$.

Suppose first that $I\not\subseteq m_i$ for every $i$.
Since $I$ intersects $J_3(m_i)$, item~2 of
Lemma~\ref{lem: geometric treatment} gives
$\ell_h(I\cap m_i,k)\geq L_{k+1}$. The boundaries of the $m_i$
do not bisect any old metaspin. Thus, by
\eqref{eq: additivity hybrid length},
\begin{align*}
    \ell_h(I,k)
    &=\ell_h(I\backslash M,k)
        +\sum_{i=1}^q\ell_h(I\cap m_i,k),\\
    \ell_h(I\cup M,k+1)
    &\leq\ell_h(I\backslash M,k)+\frac q2 L_k.
\end{align*}
In the second line we used subadditivity, monotonicity in the
scale and $w(m_i)=L_k/2$. The hybrid length therefore decreases
by at least $q(L_{k+1}-L_k/2)$. Both entries in the maximum
in \eqref{eq: counting F} decrease. The decrease of the last
term in \eqref{eq: counting P} alone is at least $cqL_k$.

Suppose next that $I\subseteq m_i$ for some $i$. Then $q=1$
and we write $m=m_1$. We recall why $|g|\geq L_{k+1}$ in this
case. If $I$ avoids all active spots at scale $k+\frac12$, this
follows from \eqref{eq: lower bound order half scale}. Otherwise,
item~3 of Lemma~\ref{lem: geometric treatment} implies that $I$
intersects $J_0(m)$. Since $g$ survives treatment, we have
$I\not\subseteq J_1(m)$. Item~1 of the same lemma then gives
$|g|\geq\ell_h(I,k)\geq L_{k+1}$.

It follows from \eqref{eq: counting parameters} that
\[
    \ell_h(I(g_\alpha),k+1)=\frac12L_k
    =\lambda L_{k+1}
    <(\eta-d)L_{k+1}
    \leq\eta|g|-dL_{k+1}.
\]
Thus $F_{k+1}(g_\alpha)=\eta|g|-dL_{k+1}$, and
\begin{align*}
    P_{k+\frac12}(g)-P_{k+1}(g_\alpha)
    &\geq d(L_{k+1}-L_k)-\frac{d\beta}{2}L_k\\
    &=cL_k.
\end{align*}
This proves the second assertion. The last assertion follows
directly from \eqref{eq: counting F}--\eqref{eq: counting P}
and monotonicity of the hybrid length in the scale.
\end{proof}

\subsection{Proof of Proposition~\ref{prop: diagram counting}}

Fix $D>0$ sufficiently large that $Dc\geq K\log 4+1$, with $c$
as in Lemma~\ref{lem: counting weight}. For $x\in\Lambda_L$,
$j\in\frac12\Z_{\geq0}$ and integer $w\geq1$, let
\[
    N(x,j,w)=
    \sum_{\substack{g\in\mathcal G^{(j)}\\
                    x\in I(g),\,\|g\|=w}}
        \frac{\exp(DP_j(g))}{g!}.
\]
We will construct a non-decreasing bounded sequence $(B_j)$
such that
\begin{equation}\label{eq: counting induction}
    N(x,j,w)\leq B_j^w.
\end{equation}
Since $P_j(g)\geq0$, this proves the proposition with
$C_{\mathrm{comb}}=\sup_j B_j$.

At scale zero, there are at most $w$ intervals of length $w$
containing $x$, and $4^w$ labels on each such interval.
Moreover, $g!=1$ and $P_0(g)=(1+d\beta)w$. Hence we may take
$B_0=8\exp(D(1+d\beta))$.

\medskip \noindent\textbf{From scale $k$ to scale $k+\frac12$.}

Assume \eqref{eq: counting induction} up to and including scale
$k$. The contribution of diagrams carried over from scale $k$
is at most $B_k^w$. Consider now a concatenation $G$ as in
Lemma~\ref{lem: counting weight}, with $n\geq1$ and
$t_i=(g_i,g_i',g_i'')$. Since $\|g_i\|\geq|g_i|\geq L_k$
for $1\leq i\leq n$, we have
\[
    w=\|g_0\|+\sum_{i=1}^n
        \big(\|g_i\|+\|g_i'\|+\|g_i''\|\big)
    \geq nL_k.
\]
We bound the number of choices of the parameters needed to
apply the induction hypothesis to the constituent diagrams.

\begin{enumerate}

    \item The $3n+1$ bare orders are nonnegative integers
    summing to $w$. Allowing zero in every position gives at
    most $\binom{w+3n}{3n}$ choices. A gap of bare order zero
    is empty.

    \item The left endpoints of $I(g_0),\ldots,I(g_n)$ all
    belong to $I(G)$, an interval containing $x$ of length
    at most $2Kw$ by \eqref{eq: physical length bound diagrams}.
    This gives at most $(Cw)^{n+1}$ choices.

    \item For each nonempty gap diagram $f$ of $t_i$, we
    specify its extraction scale and the left endpoint of
    $I(f)$. Both $\min I(f)$ and $\min I(g_i)$ belong to
    $I(t_i)$, whose physical length is less than $6KL_{k+1}$
    by \eqref{eq: physical length triads}. Once $\min I(g_i)$
    is fixed, there are at most $CL_k$ choices of $\min I(f)$.
    There are at most $k$ choices of the extraction scale.
    Since $1+k\leq C L_k$, the total number of choices for
    the gaps is at most $(C L_k^2)^{2n}$.

    \item There are $2^n$ choices of $\zeta_1,\ldots,\zeta_n$.

\end{enumerate}

For fixed parameters, we bound the sum over each constituent
diagram with prescribed left endpoint $y$ by allowing all
diagrams of the same scale and bare order whose domain contains
$y$. By \eqref{eq: counting concatenation} and the definition
of the diagram factorial, the weight of $G$ is at most $1/n!$
times the product of the weights of its constituents. Dropping
the remaining constraints, we can sum these weights independently.
The induction hypothesis and additivity of the bare order bound
the product of the sums by $B_k^w$. We obtain
\begin{equation}\label{eq: counting half step sum}
    \frac{N(x,k+\frac12,w)}{B_k^w}
    \leq 1+
    \sum_{n=1}^{\lfloor w/L_k\rfloor}
        \frac{2^n}{n!}\binom{w+3n}{3n}
        (Cw)^{n+1}(C L_k^2)^{2n}.
\end{equation}

For $1\leq n\leq w$, we have
\[
    \binom{w+3n}{3n}\leq\left(\frac{Cw}{n}\right)^{3n},
    \qquad
    \frac{(Cw)^{n+1}}{n!}
    \leq\left(\frac{Cw}{n}\right)^{2n},
\]
where in the second bound we used $n!\geq(n/e)^n$ and
$w=n(w/n)\leq 2^n(w/n)^n$. Thus the $n$-th summand in
\eqref{eq: counting half step sum} is bounded by
\[
    \left[C L_k^4\left(\frac wn\right)^5\right]^n.
\]
Setting $u=nL_k/w\in(0,1]$, we find
\begin{align*}
    n\log\left[C L_k^4\left(\frac wn\right)^5\right]
    &=\frac{w}{L_k}
      \left(u\log(C L_k^9)+5u\log(1/u)\right)\\
    &\leq C\frac{w}{L_k}(1+\log L_k).
\end{align*}
Here we used $u\log(1/u)\leq 1/e$.
Since $1+\lfloor w/L_k\rfloor\leq\exp(w/L_k)$, this proves
\eqref{eq: counting induction} at scale $k+\frac12$ with
\begin{equation}\label{eq: counting constant half}
    B_{k+\frac12}=B_k
        \exp\left(C\frac{1+\log L_k}{L_k}\right).
\end{equation}

\medskip \noindent\textbf{From scale $k+\frac12$ to scale $k+1$.}

Fix a precursor $g$ re-expressed at $m_1,\ldots,m_q$, $q\geq1$.
These are precisely the newly created metaspins $m$ for which
$I(g)\cap J_3(m)\ne\varnothing$, listed from left to right.
Thus their choice is determined by $I(g)$ and the landscape.
Since $\ell_p(m_i)\leq KL_k$, there are at most $4^{KqL_k}$
choices of the labels, even if we allow every label in $E(m_i)$
for each $i$. Re-expression preserves both the bare order and
the factorial. By \eqref{eq: counting treatment} and the choice
of $D$,
\[
    \sum_\alpha\frac{\exp(DP_{k+1}(g_\alpha))}{g_\alpha!}
    \leq
    4^{KqL_k}e^{-DcqL_k}
    \frac{\exp(DP_{k+\frac12}(g))}{g!}
    \leq
    e^{-L_k}\frac{\exp(DP_{k+\frac12}(g))}{g!}.
\]
If $x\in I(g_\alpha)$, there exists $y\in I(g)$ with
$|x-y|\leq KL_k$, since each $m_i$ intersects $I(g)$.
Including also the diagrams carried over unchanged, we conclude
that
\begin{align*}
    N(x,k+1,w)
    &\leq N(x,k+\tfrac12,w)
       +e^{-L_k}
        \sum_{\substack{y\in\Lambda_L\\ |y-x|\leq KL_k}}
            N(y,k+\tfrac12,w)\\
    &\leq B_{k+\frac12}^w
        \big(1+(2KL_k+1)e^{-L_k}\big).
\end{align*}
As $w\geq1$, we may therefore take
\[
    B_{k+1}=B_{k+\frac12}\big(1+(2KL_k+1)e^{-L_k}\big).
\]
Finally, $L_k=(1+\beta)^k$ implies that
\[
    \sum_{k\geq0}
    \left(\frac{1+\log L_k}{L_k}+(2KL_k+1)e^{-L_k}\right)
    <\infty.
\]
Together with \eqref{eq: counting constant half}, this yields
$\sup_j B_j<\infty$ and completes the proof.

\section{Inductive bounds}\label{sec: inductive bounds}

In this section, we establish bounds on the coefficients
of the perturbation and the generators, as well as on
their derivatives with respect to the disorder.
We also show that these bounds extend to suitable
neighbourhoods of the set on which the non-resonance
conditions are satisfied.

Throughout this section, we fix an admissible sequence
of landscapes. In particular, when varying the disorder,
we do not modify the collections of diagrams and triads,
nor the decisions concerning the treatment of active
spots.

We will often omit the scale superscripts on operators
and their coefficients. Since $V(g)$ and $A(t)$ are
scalar multiples of matrix units, their norms coincide
with the absolute values of their coefficients.

\subsection{Non-resonance conditions}
\label{subsec: non resonance conditions}

For a diagram or a triad $z$, we introduce the weights
\begin{align}
    B(z)
    &:=
    \frac{1}{z!}
    \delta^{\|z\|-|z|}
    \left(\frac{\gamma}{\varepsilon}\right)^{|z|},
    \label{eq: inductive weight}\\
    B_{\mathrm r}(z)
    &:=
    \frac{1}{z!}
    \delta^{\|z\|-|z|}\gamma^{|z|}.
    \label{eq: reduced inductive weight}
\end{align}
Both weights are set equal to one for the empty diagram.

Let $t=(g,g',g'')\in\mathcal T^{(k)}$, and let
$r=r(t)$ and $s=s(t)$ be its left and right offset
indices. We introduce the denominator products
\begin{align}
    D_1(t)
    &:=
    D_{r,s}D_{r,s-1}D_{r-1,s},
    \nonumber\\
    D_2(t)
    &:=
    D_{r,s-1}D_{r-1,s}D_{r-1,s-1},
    \label{eq: denominator operators 1 and 2}
\end{align}
\textcolor{black}{where the denominators are as in
\eqref{eq: triad coefficient no gap}--\eqref{eq: triad coefficient two gaps},
with the convention that denominators with a negative index are equal to one.}

We also set
\begin{equation}\label{eq: denominator operator}
    R(t)=\frac{1}{D_1(t)}+\frac{\chi(t)}{D_2(t)},
\end{equation}
where $\chi(t)=1$ if both gap diagrams are nonempty
and $\min I(g'')>\min I(g')$, and $\chi(t)=0$
otherwise. The second term is omitted when
$\chi(t)=0$; in this case we set $D_2(t)=1$.

With these conventions, the expressions for the
generator coefficients derived in
Section~\ref{sec: generators} take the form
\begin{equation}\label{eq: compact generator coefficient}
    a(t)=
    (-1)^{\delta_{r,0}+\delta_{s,0}}
    v(g)
    \partial_g(E^{(k)}(g'))
    \partial_g(E^{(k)}(g''))
    R(t),
\end{equation}
where the factors corresponding to empty gap diagrams
are set equal to one.

\textcolor{black}{We now introduce three non-resonance conditions,
which we identify with the subsets of the disorder space $\Omega$,
defined in Section~\ref{subsec: disorder model}, on which they are satisfied.}

\medskip \noindent\textbf{Non-resonance condition I.}

We set
\begin{equation}\label{eq: NR I}
    \mathrm{NR}_{\mathrm I}(t)
    :=
    \left\{
        |D_i(t)|\geq\varepsilon^{|g|},
        \quad i=1,2
    \right\}.
\end{equation}

\medskip \noindent\textbf{Non-resonance condition II.}

If the central diagram $g$ is non-crowded, we set
\begin{equation}\label{eq: NR II}
    \mathrm{NR}_{\mathrm{II}}(t)
    :=
    \left\{
        |a(t)|\leq\frac14 B(t)
    \right\}.
\end{equation}
Otherwise, we set $\mathrm{NR}_{\mathrm{II}}(t)=\Omega$.

\medskip \noindent\textbf{Non-resonance condition III.}

Let $s$ be a treatable spot in the transition from
scale $k+\frac12$ to $k+1$, and let
$\lambda_1(s),\ldots,\lambda_{d_2(s)}(s)$ be the
eigenvalues of the Hamiltonian $H_2(s)$ introduced
in Section~\ref{sec: Hamiltonians}, where
$d_2(s)=2^{\ell_p(J_2(s))}$.

We fix a constant $a>0$ and set
\begin{equation}\label{eq: NR III}
    \mathrm{NR}_{\mathrm{III}}(s)
    :=
    \left\{
        \min_{p\ne q}
        |\lambda_p(s)-\lambda_q(s)|
        \geq\varepsilon^{aL_k}
    \right\}.
\end{equation}
This condition is needed only for the derivative
estimates.

\medskip \noindent\textbf{Relaxed non-resonance conditions.}

For the purpose of controlling variations of the
disorder, we introduce the relaxed conditions
\begin{align}
    \mathrm{NR}_{\mathrm I}^{+}(t)
    &:=
    \left\{
        |D_i(t)|\geq\frac12\varepsilon^{|g|},
        \quad i=1,2
    \right\},
    \label{eq: relaxed NR I}\\
    \mathrm{NR}_{\mathrm{II}}^{+}(t)
    &:=
    \left\{
        |a(t)|\leq\frac12 B(t)
    \right\},
    \label{eq: relaxed NR II}\\
    \mathrm{NR}_{\mathrm{III}}^{+}(s)
    &:=
    \left\{
        \min_{p\ne q}
        |\lambda_p(s)-\lambda_q(s)|
        \geq\frac12\varepsilon^{aL_k}
    \right\}.
    \label{eq: relaxed NR III}
\end{align}
As before, the second condition is imposed only
when the central diagram is non-crowded.

For $j\in\frac12\Z_{\geq0}$, we set
\begin{equation}\label{eq: cumulative NR set}
    \mathscr N_j
    :=
    \left(\bigcap_{\substack{k\in\Z_{\geq0}\\k<j}}
    \bigcap_{t\in\mathcal T^{(k)}}
    \left(
        \mathrm{NR}_{\mathrm I}(t)
        \cap
        \mathrm{NR}_{\mathrm{II}}(t)
    \right)\right)
    \mathbin{\textcolor{black}{\cap}}
    {\color{black}\bigcap_{m\in\mland_j}}
    \mathrm{NR}_{\mathrm{III}}(m).
\end{equation}
We define $\mathscr N_j^+$ analogously, using the
relaxed conditions.

{\color{black}Finally, for $\mathscr S\subseteq\Omega$,
we denote by $\mathscr S^{[r]}$ its neighbourhood of radius $r$ in $\Omega$
with respect to the distance
\[
    d_\infty(\theta,\theta')
    :=\|\theta-\theta'\|_\infty
    =\max\left\{
        \max_{x\in\Lambda_L}|h_x-h'_x|,
        \max_{I\in\mathcal I(\Lambda_L)}|\xi_I-\xi'_I|
    \right\}.
\]}

\subsection{Main result}
\label{subsec: main results on inductive bounds}

We use the counting bound \eqref{eq: assumed diagram counting}
of Proposition~\ref{prop: diagram counting}, with the constant
$C_{\mathrm{comb}}$ independent of the scale, the landscape and
the volume.

\begin{proposition}\label{pro: main inductive bounds}
Fix $0<\beta<1$, $K>2$ and $a>0$ \textcolor{black}{(see \eqref{eq: NR III} for $a$)}.
There exist constants $b_*,b,c>0$, independent of the
scale, the landscape and the volume, such that, for
$\varepsilon,\delta$ small enough and $\gamma$ small
enough for given $\varepsilon,\delta$, the following
holds.

\begin{enumerate}

    \item \emph{Bounds on the perturbation.}

    For $j\in\frac12\Z_{\geq0}$ and
    $g\in\mathcal G^{(j)}$, we have on $\mathscr N_j$
    \begin{align}
        \|V^{(j)}(g)\|
        &\leq B(g),
        \label{eq: inductive bound V}\\
        \|\partial_{\theta_x}V^{(j)}(g)\|
        &\leq B(g)\varepsilon^{-b_*|g|},
        \qquad x\in\Lambda_L.
        \label{eq: inductive bound derivative V}
    \end{align}

    \item \emph{Bounds on the generators.}

    For $t=(g,g',g'')\in\mathcal T^{(k)}$, we have
    on $\mathscr N_{k+\frac12}$
    \begin{align}
        \|A^{(k+\frac12)}(t)\|
        &\leq\frac12 B_{\mathrm r}(t)
        &&\text{if $g$ is crowded},
        \label{eq: inductive bound A crowded}\\
        \|A^{(k+\frac12)}(t)\|
        &\leq\frac14 B(t)
        &&\text{otherwise}.
        \label{eq: inductive bound A non crowded}
    \end{align}

    \item \emph{Locality in the disorder.}

    The operators $V^{(j)}(g)$ and $A^{(k+\frac12)}(t)$ depend
    only on $\theta|_{I(g)}$ and $\theta|_{I(t)}$, respectively.
    Similarly, the energy $E(m)$ and the diagonalizing unitary
    $U(m)$ associated with a metaspin $m$ depend only on
    $\theta|_{J_2(m)}$.

    \item \emph{Stability under variations of the disorder.}

    For $k\in\Z_{\geq0}$, set
    \begin{align}
        r_k^{\mathrm p}
        &:=
        \frac{c}{(k+2)^6L_k^3}
        \min\left\{
            \varepsilon^{bL_k+L_{k+1}},
            \varepsilon^{2L_{k+1}}
        \right\},
        \label{eq: stability radius perturbative}\\
        r_k^{\mathrm m}
        &:=
        \frac{c\varepsilon^{aL_k}}
             {(k+2)^2L_k}.
        \label{eq: stability radius treatment}
    \end{align}
    We define recursively
    \begin{align}
        R_{k+\frac12}
        &:=\min\{R_k,r_k^{\mathrm p}\},
        \nonumber\\
        R_{k+1}
        &:=\min\{R_{k+\frac12},r_k^{\mathrm m}\},
        \label{eq: cumulative stability radii}
    \end{align}
    with $R_0=+\infty$.

    \textcolor{black}{For every $\theta\in\mathscr N_j$,
    the operators appearing in item~3, up to and including scale~$j$,
    admit differentiable continuations to $\{\theta\}^{[R_j]}$
    (see the end of Section~\ref{subsec: non resonance conditions}
    for the notation). We have}
    \begin{equation}\label{eq: inclusion relaxed NR sets}
        \mathscr N_j^{[R_j]}\subseteq\mathscr N_j^+\textcolor{black}{.}
    \end{equation}
    \textcolor{black}{For these continuations, the bounds in items 1--3 remain valid,}
    except that the bound
    \eqref{eq: inductive bound A non crowded} is
    replaced by
    \begin{equation}\label{eq: extended non crowded bound}
        \|A^{(k+\frac12)}(t)\|\leq\frac12 B(t).
    \end{equation}

\end{enumerate}

\textcolor{black}{Finally, the coefficient bounds in items 1 and 2
do not require the non-resonance conditions of type III.
Hence, at each scale $j$, these bounds hold on the possibly larger set
obtained by omitting the type III conditions from the definition
of $\mathscr N_j$ in \eqref{eq: cumulative NR set}.}
\end{proposition}

\textcolor{black}{The derivative bounds in items 1 and 4 involve,
via the diagonalizing unitaries $U(m)$, derivatives of eigenvectors
of the spot Hamiltonians $H_2(m)$. These derivatives can be made
arbitrarily large by a disorder-dependent choice of phases.
The assertion is therefore that there exist local differentiable
choices of eigenvectors for which the stated bounds hold.}

The proof proceeds in three steps. We first introduce
the derivative weight that will be propagated in the
induction. We then establish the inductive bounds under
the relaxed non-resonance conditions. Finally, we show
that these conditions hold in the neighbourhoods
specified in item 4.

\subsection{Preliminaries}

\subsubsection{The last modification scale}
\label{subsec: last modification scale}

Unlike in the purely perturbative scheme, the root
diagram of a concatenation at scale $k$ need not have
order at least $L_k$. To control the derivative losses,
we therefore keep track of the scale at which the
coefficient of a diagram was last modified.

For a diagram $g$, let $j_*(g)$ be its last modification
scale. We set $j_*(g)=0$ for diagrams at scale zero.
This attribute is unchanged when a diagram is carried
over, and is set equal to $k+\frac12$ upon concatenation
and to $k+1$ upon re-expression at metaspins created
between scales $k+\frac12$ and $k+1$.

We introduce the interpolated scales
\begin{equation}\label{eq: interpolated scales}
    M_k=L_k,\qquad
    M_{k+\frac12}=\frac12(L_k+L_{k+1}).
\end{equation}
In particular,
\begin{equation}\label{eq: increments interpolated scales}
    M_{k+\frac12}-M_k
    =
    M_{k+1}-M_{k+\frac12}
    =
    \frac{\beta}{2}L_k.
\end{equation}

The derivative bound that we will propagate is
\begin{equation}\label{eq: refined derivative bound}
    |\partial_{\theta_x}v(g)|
    \leq B(g)\varepsilon^{-bM_{j_*(g)}}.
\end{equation}

\begin{lemma}\label{lem: last modification scale}
For every diagram $g$, we have
\begin{equation}\label{eq: last modification scale bound}
    M_{j_*(g)}
    \leq\frac{1+\beta}{\beta}|g|.
\end{equation}
\end{lemma}

\begin{proof}
The assertion holds at scale zero and is preserved
when a diagram is carried over.

If $g$ is obtained by concatenation between scales
$k$ and $k+\frac12$, at least one triad contributes
to its order, so that, by
\eqref{eq: bound on order triads},
\[
    |g|\geq\beta L_k.
\]
Hence
\[
    M_{j_*(g)}=M_{k+\frac12}
    \leq L_{k+1}
    \leq\frac{1+\beta}{\beta}|g|.
\]

If $g$ is obtained by re-expression between scales
$k+\frac12$ and $k+1$, the proof of the hybrid-length
bound for diagrams establishes that $|g|\geq L_{k+1}$,
both for internal and external incorporation.
Thus $M_{j_*(g)}=L_{k+1}\leq|g|$.
\end{proof}

Consequently, \eqref{eq: refined derivative bound}
implies \eqref{eq: inductive bound derivative V}
with
\begin{equation}\label{eq: definition derivative exponent}
    b_*=\frac{1+\beta}{\beta}b.
\end{equation}

\subsubsection{Locality in the disorder}

\begin{lemma}\label{lem: locality disorder}
The locality properties in item 3 of
Proposition~\ref{pro: main inductive bounds} hold
wherever the expressions defining the operators
are defined, with local choices of eigenvector labels
and gauges.
\end{lemma}

\begin{proof}
We argue by induction on the scale. At scale zero, $E(x)$
depends only on $h_x$, and $V^{(0)}(g)$ depends only on
$\xi_{I(g)}$ by \eqref{eq: initial matrix coefficient}. At
each subsequent step we use that $\theta|_B$ is a subcollection
of $\theta|_J$ whenever $B\subseteq J$.

The numerator of a generator coefficient $a(t)$
involves only coefficients of diagrams whose domains
are contained in $I(t)$. Each truncated denominator
involves diagonal diagrams contained in its truncation
interval, itself contained in $I(t)$, and \textcolor{black}{generalized-spin
energies whose supports} are contained in the domain
of the central diagram, by
\eqref{eq: locality metaspin gaps}.
This establishes the locality of $a(t)$.

The locality of the coefficients of concatenated
diagrams follows immediately from the corresponding
property for their constituents.

Next, $H_2(m)$ is a sum of diagram terms and \textcolor{black}{generalized-spin
energies whose domains} and supports are contained
in $J_2(m)$. Hence $H_2(m)$ depends only on the
disorder in $J_2(m)$, and its eigenvalues and
eigenvectors can be chosen locally as functions of
these variables.

Finally, the coefficient of a re-expressed diagram
depends only on the coefficient of its precursor
and the unitaries associated with the metaspins
at which it is re-expressed. Its domain contains
the domain of its precursor as well as these
metaspins.
\end{proof}

\subsubsection{Summability of the coefficients}

Choose $\delta$ small enough that
\begin{equation}\label{eq: smallness delta counting}
    C_{\mathrm{comb}}\delta\leq\frac12.
\end{equation}
By \eqref{eq: assumed diagram counting}, we have
\begin{equation}\label{eq: summability diagram weights}
    \sum_{\substack{g\in\mathcal G^{(j)}:\\x\in I(g)}}
    \frac{\delta^{\|g\|}}{g!}
    \leq
    \sum_{w\geq1}(C_{\mathrm{comb}}\delta)^w
    \leq2C_{\mathrm{comb}}\delta.
\end{equation}
Since the diagrams in $\mathcal D^{(k)}$ were
extracted from the collections $\mathcal G^{(j)}$,
$j<k$, we also have
\begin{equation}\label{eq: summability diagonal weights}
    \sum_{\substack{f\in\mathcal D^{(k)}:\\x\in I(f)}}
    \frac{\delta^{\|f\|}}{f!}
    \leq2kC_{\mathrm{comb}}\delta.
\end{equation}

Assume that the coefficient bound
\eqref{eq: inductive bound V} and the derivative bound
\eqref{eq: refined derivative bound} hold for the
diagrams under consideration.
Provided
\begin{equation}\label{eq: smallness Gamma derivative}
    \gamma\leq\delta\varepsilon^{1+b_*},
\end{equation}
Lemma~\ref{lem: last modification scale} yields
\begin{equation}\label{eq: summable coefficient derivative}
    |v(g)|,\,
    |\partial_{\theta_x}v(g)|
    \leq\frac{\delta^{\|g\|}}{g!}.
\end{equation}
The same bounds apply to the coefficients of diagonal
diagrams, evaluated at their extraction scale.

Combining these estimates with
Lemma~\ref{lem: locality disorder}, we obtain, for
any interval $J$,
\begin{align}
    \sum_{\substack{g\in\mathscr G:\\I(g)\subseteq J}}
    |v(g)|
    &\leq C_{\mathscr G}\delta\ell_p(J),
    \label{eq: local sum coefficient}\\
    \sum_{\substack{g\in\mathscr G:\\I(g)\subseteq J}}
    |\partial_{\theta_x}v(g)|
    &\leq C_{\mathscr G}\delta.
    \label{eq: local sum derivative}
\end{align}
Here $C_{\mathscr G}=2C_{\mathrm{comb}}$ for
$\mathscr G=\mathcal G^{(j)}$, and
$C_{\mathscr G}=2kC_{\mathrm{comb}}$ for
$\mathscr G=\mathcal D^{(k)}$, with $v(g)$ denoting
the corresponding energy coefficient in the latter
case.
Indeed, in \eqref{eq: local sum derivative} only diagrams with
$x\in I(g)$ contribute, since all coordinates of $\theta|_{I(g)}$
belong to groups indexed by sites in $I(g)$.

\subsection{Propagation of the inductive bounds}
\label{subsec: proof main inductive bounds}

We prove the coefficient and derivative bounds under
the relaxed non-resonance conditions.

In addition to \eqref{eq: inductive bound V} and
\eqref{eq: refined derivative bound}, we propagate
a bound on the \textcolor{black}{generalized-spin energies entering $E^{(k)}$}.
To this end, we set
\begin{equation}\label{eq: definition Qk}
    Q_k:=
    \max\left\{
        1,\,
        \textcolor{black}{\sup_q\frac{\|E(q)\|}{\ell_p(S(q))}},\,
        \textcolor{black}{\sup_{q,x}\|\partial_{\theta_x}E(q)\|}
    \right\},
\end{equation}
\begin{MBLred}
where the suprema run over the generalized spins contributing to $E^{(k)}$ (and sites $x$ in the second supremum). Recall that their energy supports $S(q)$ are mutually disjoint.
\end{MBLred}

We will establish
\begin{equation}\label{eq: bound Qk}
    Q_k\leq1+C_0(k+1)^2\delta.
\end{equation}

Throughout the proof, $C$ denotes a constant independent
of the scale, the landscape, the volume, $b$ and $\gamma$,
whose value may change from one occurrence to the next.
We take $\varepsilon\leq1/2$ and $\delta\leq1$.

\subsubsection{Initialization}

At scale zero, we have
\[
    |g|=\|g\|,\qquad g!=1,\qquad j_*(g)=0,
\]
and, by \eqref{eq: initial coefficient bounds},
\[
    |v(g)|,\,
    |\partial_{\theta_x}v(g)|
    \leq\gamma^{|g|}.
\]
Thus the coefficient and derivative bounds hold.
Moreover, $Q_0=1$.

\subsubsection{Bounds on the generators}

Assume that the inductive bounds hold up to scale $k$.
Let $t=(g,g',g'')\in\mathcal T^{(k)}$.

\medskip \noindent\textbf{Coefficient bounds.}

On $\mathrm{NR}_{\mathrm I}^{+}(t)$, we have
\begin{equation}\label{eq: relaxed resolvent bound}
    |R(t)|\leq4\varepsilon^{-|g|}.
\end{equation}

For a nonempty gap diagram $f$, the energy difference
$\partial_g(E^{(k)}(f))$ is either zero or a signed
single coefficient. Hence, by the induction hypothesis,
\begin{equation}\label{eq: bound gap coefficient}
    |\partial_g(E^{(k)}(f))|
    \leq|e^{(k)}(f)|\leq B(f).
\end{equation}
The same bound holds for the factor corresponding
to an empty gap diagram, by our conventions.

Suppose first that $g$ is crowded.
By \eqref{eq: compact generator coefficient},
\begin{equation}\label{eq: first crowded bound}
    |a(t)|
    \leq4\varepsilon^{-|g|}
        B(g)B(g')B(g'').
\end{equation}
Let $q=|g|-|g|_{\mathrm r}$. By the bound on reduced
orders, $q\geq(1-\beta)|g|$.
The definitions of the weights give
\[
    B(g)B(g')B(g'')
    =
    B_{\mathrm r}(t)
    \left(\frac{\gamma}{\delta}\right)^q
    \varepsilon^{-(|g|+|g'|+|g''|)}.
\]
Since $|g'|,|g''|<L_k\leq|g|$, we obtain
\[
    |a(t)|
    \leq4B_{\mathrm r}(t)
    \left[
        \left(\frac{\gamma}{\delta}\right)^{1-\beta}
        \varepsilon^{-4}
    \right]^{|g|}.
\]
Thus, provided
\begin{equation}\label{eq: smallness Gamma crowded}
    8\left(\frac{\gamma}{\delta}\right)^{1-\beta}
    \varepsilon^{-4}\leq1,
\end{equation}
we have $|a(t)|\leq\frac12 B_{\mathrm r}(t)$.

If $g$ is non-crowded, the condition
$\mathrm{NR}_{\mathrm{II}}^{+}(t)$ gives
$|a(t)|\leq\frac12 B(t)$ directly.

In particular, in both cases,
\begin{equation}\label{eq: common bound generator}
    |a(t)|\leq\frac12 B(t).
\end{equation}

\medskip \noindent\textbf{Derivative bounds.}

We first estimate the truncated denominators appearing
in $R(t)$.
Let $D$ be such a denominator and let $J$ be its
truncation interval.
Recall that
\[
    J\subseteq I(t),
    \qquad
    \ell_p(I(t))<6KL_{k+1}.
\]

Since the \textcolor{black}{generalized-spin energies have mutually disjoint}
supports, their total contribution to $|D|$ is at
most $2Q_k\ell_p(J)$.
Moreover, by locality, only the energy whose support contains
$x$ can contribute to the derivative with respect to $\theta_x$.
Using also \eqref{eq: local sum coefficient}
and \eqref{eq: local sum derivative} for the diagonal
diagrams, we obtain
\begin{align}
    |D|
    &\leq(2Q_k+Ck\delta)\ell_p(J)
    \leq C(k+2)^2L_k,
    \label{eq: upper bound individual denominator}\\
    |\partial_{\theta_x}D|
    &\leq2Q_k+Ck\delta
    \leq C(k+2)^2.
    \label{eq: derivative individual denominator}
\end{align}

Since $D_i(t)$ is a product of at most three such
denominators, it follows that
\begin{equation}\label{eq: derivative denominator products}
    |\partial_{\theta_x}D_i(t)|
    \leq C(k+2)^6L_k^2,
    \qquad i=1,2.
\end{equation}
Consequently, on $\mathrm{NR}_{\mathrm I}^{+}(t)$,
\begin{equation}\label{eq: bound derivative resolvent}
    |\partial_{\theta_x}R(t)|
    \leq C(k+2)^6L_k^2\varepsilon^{-2|g|}.
\end{equation}

Let $N(t)$ denote the numerator in
\eqref{eq: compact generator coefficient}, i.e.,
\[
    N(t)=
    v(g)\partial_g(E^{(k)}(g'))
        \partial_g(E^{(k)}(g'')).
\]
All the constituent diagrams of $t$ were last modified
at scales not exceeding $k$. By the induction
hypothesis, their coefficient derivatives are bounded
by their respective weights times $\varepsilon^{-bL_k}$.

The same statement holds for the derivatives of the
gap differences, since each is either zero or a signed
single coefficient, with the sign independent of the
disorder.

Thus
\begin{align*}
    |N(t)|
    &\leq B(g)B(g')B(g''),\\
    |\partial_{\theta_x}N(t)|
    &\leq3B(g)B(g')B(g'')\varepsilon^{-bL_k}.
\end{align*}
Moreover, setting $q=0$ if $g$ is non-crowded and
$q=|g|-|g|_{\mathrm r}$ otherwise, we have
\[
    B(g)B(g')B(g'')
    =
    B(t)\left(\frac{\gamma}{\delta\varepsilon}\right)^q
    \leq B(t).
\]

Combining these estimates with the bounds on $R(t)$
and its derivative yields
\begin{multline}\label{eq: derivative generator intermediate}
    |\partial_{\theta_x}a(t)|
    \leq CB(t)
    \big(
        \varepsilon^{-bL_k-|g|}
        \\
        {}+(k+2)^6L_k^2\varepsilon^{-2|g|}
    \big).
\end{multline}
Since $|g|<L_{k+1}<2L_k$ and $L_k$ grows
exponentially in $k$, there exists a constant $c_3>0$,
independent of $b$ and $\gamma$, such that
\begin{equation}\label{eq: derivative generator coefficients}
    |\partial_{\theta_x}a(t)|
    \leq B(t)\varepsilon^{-(b+c_3)L_k}.
\end{equation}

We stress that the derivative estimates
\eqref{eq: derivative generator intermediate}
and \eqref{eq: derivative generator coefficients}
require $\mathrm{NR}_{\mathrm I}^{+}(t)$ but not
$\mathrm{NR}_{\mathrm{II}}^{+}(t)$.
This observation will be used in the stability
argument.

\subsubsection{Propagation to scale $k+\frac12$}

The bounds for diagrams carried over unchanged
follow immediately from the induction hypothesis.

Let
\[
    g=(g_0,(\zeta_1,t_1),\ldots,(\zeta_n,t_n)),
    \qquad n\geq1,
\]
be a diagram obtained by concatenation.
By the construction of its coefficient,
\[
    v(g)=c(g)v(g_0)\prod_{i=1}^n a(t_i),
    \qquad |c(g)|\leq\frac1{n!},
\]
where $c(g)$ is independent of the disorder.

By the definitions of the diagram attributes,
\begin{equation}\label{eq: product diagram weights}
    \frac1{n!}B(g_0)\prod_{i=1}^nB(t_i)=B(g).
\end{equation}
Hence, by \eqref{eq: common bound generator},
\begin{equation}\label{eq: improved half scale bound}
    |v(g)|\leq2^{-n}B(g)\leq B(g).
\end{equation}

Differentiating the expression for $v(g)$ and using
the induction hypothesis together with
\eqref{eq: common bound generator} and
\eqref{eq: derivative generator coefficients},
we obtain
\begin{align*}
    |\partial_{\theta_x}v(g)|
    &\leq B(g)
    \left(
        2^{-n}\varepsilon^{-bL_k}
        +
        n2^{-(n-1)}
        \varepsilon^{-(b+c_3)L_k}
    \right)\\
    &\leq2B(g)\varepsilon^{-(b+c_3)L_k},
\end{align*}
where we used $n2^{-(n-1)}\leq1$.

Since $j_*(g)=k+\frac12$ and
$M_{k+\frac12}-L_k=\frac{\beta}{2}L_k$, this
establishes \eqref{eq: refined derivative bound}
provided
\begin{equation}\label{eq: derivative budget first half}
    \frac{b\beta}{2}\geq c_3+1.
\end{equation}

\subsubsection{Metaspin energies and treatment unitaries}

Let $m$ be a metaspin created in the transition from
scale $k+\frac12$ to scale $k+1$.

The Hamiltonian $H_2(m)$ is a sum of \textcolor{black}{generalized-spin energies
entering} $E^{(k)}$ and diagram terms taken from
$\mathcal D^{(k)}$, $\mathcal G^{(k)}$ and
$\mathcal G^{(k+\frac12)}$, with supports and domains
contained in $J_2(m)$.

Since the \textcolor{black}{supports of the generalized-spin energies} are
mutually disjoint, their total norm is bounded by
$Q_k\ell_p(J_2(m))$, and the norm of the derivative
of their sum with respect to $\theta_x$ is bounded
by $Q_k$.

Applying \eqref{eq: local sum coefficient} and
\eqref{eq: local sum derivative} to the diagram
terms yields
\begin{align}
    \|H_2(m)\|
    &\leq
    \bigl(Q_k+C_0(k+2)\delta\bigr)\ell_p(J_2(m)),
    \label{eq: norm H2}\\
    \|\partial_{\theta_x}H_2(m)\|
    &\leq Q_k+C_0(k+2)\delta.
    \label{eq: derivative H2}
\end{align}

Since $E(m)$ is unitarily equivalent to $H_2(m)$,
and by the Hellmann--Feynman formula,
\[
    \|E(m)\|=\|H_2(m)\|,
    \qquad
    \|\partial_{\theta_x}E(m)\|
    \leq\|\partial_{\theta_x}H_2(m)\|.
\]
Thus
\begin{equation}\label{eq: recursion Qk}
    Q_{k+1}\leq Q_k+C_0(k+2)\delta,
\end{equation}
which establishes \eqref{eq: bound Qk} upon
increasing $C_0$ if necessary.

We next estimate the derivatives of $U(m)$.
We choose the normalized eigenvectors locally by
\[
    u_p(\theta)
    =
    \frac{P_p(\theta)u_p(\theta^0)}
         {\|P_p(\theta)u_p(\theta^0)\|},
\]
where $P_p(\theta)$ is the spectral projection
associated with the eigenvalue $\lambda_p(\theta)$
and $\theta^0$ is a reference disorder realization.

On $\mathrm{NR}_{\mathrm{III}}^{+}(m)$,
the resolvent representation of the spectral
projection yields
\[
    \|\partial_{\theta_x}P_p\|
    \leq C\varepsilon^{-aL_k}
        \|\partial_{\theta_x}H_2(m)\|.
\]
Differentiating the expression for $u_p$,
in a neighbourhood where
$\|P_p(\theta)u_p(\theta^0)\|\geq1/2$, gives
\[
    \|\partial_{\theta_x}u_p\|
    \leq C\varepsilon^{-aL_k}
        \|\partial_{\theta_x}H_2(m)\|.
\]
Bounding the operator norm by the Hilbert--Schmidt
norm, we obtain
\begin{equation}\label{eq: derivative treatment unitary}
    \|\partial_{\theta_x}U(m)\|
    \leq C\sqrt{d_2(m)}\varepsilon^{-aL_k}
        \|\partial_{\theta_x}H_2(m)\|.
\end{equation}

Since $\ell_p(J_2(m))\leq KL_k$, we have
$d_2(m)\leq2^{KL_k}$.
By \eqref{eq: derivative H2} and
\eqref{eq: bound Qk}, we thus obtain
\[
    \|\partial_{\theta_x}U(m)\|
    \leq C(k+2)^2 2^{KL_k/2}\varepsilon^{-aL_k}.
\]
Consequently, for a constant $c_2>0$ independent
of $b$ and $\gamma$, we have
\begin{equation}\label{eq: simplified derivative unitary}
    \|\partial_{\theta_x}U(m)\|
    \leq\varepsilon^{-c_2L_k}.
\end{equation}

\subsubsection{Propagation to scale $k+1$}

Again, the bounds for diagrams carried over unchanged
follow immediately from the induction hypothesis.

Let $g_\alpha$ be a diagram obtained by re-expression
of a diagram $g\in\mathcal G^{(k+\frac12)}$ at metaspins
$m_1,\ldots,m_q$ created between scales $k+\frac12$
and $k+1$.

By the construction of the coefficients,
\[
    v(g_\alpha)=v(g)\prod_{i=1}^q b_i,
    \qquad
    b_i=
    \langle\sigma_i|
        U(m_i)^\dagger B_iU(m_i)
    |\tau_i\rangle,
\]
where $B_i$ is a matrix unit tensored with an identity
operator. In particular, $\|B_i\|=1$.

By unitarity, $|b_i|\leq1$.
Since re-expression preserves the order, bare order
and factorial, we obtain
\[
    |v(g_\alpha)|\leq|v(g)|\leq B(g)=B(g_\alpha).
\]

Moreover,
\[
    |\partial_{\theta_x}b_i|
    \leq2\|\partial_{\theta_x}U(m_i)\|.
\]
By locality, this derivative vanishes unless
$x\in J_2(m_i)$. Since the metaspins $m_i$ are
mutually disjoint, at most one factor $b_i$ has a
nonzero derivative with respect to $\theta_x$.

Using \eqref{eq: simplified derivative unitary},
we therefore obtain
\begin{align*}
    |\partial_{\theta_x}v(g_\alpha)|
    &\leq|\partial_{\theta_x}v(g)|
        +2|v(g)|\varepsilon^{-c_2L_k}\\
    &\leq B(g)
    \left(
        \varepsilon^{-bM_{k+\frac12}}
        +2\varepsilon^{-c_2L_k}
    \right).
\end{align*}
Provided $b\geq c_2$, the right-hand side is bounded
by $3B(g)\varepsilon^{-bM_{k+\frac12}}$.

Since $j_*(g_\alpha)=k+1$ and
$M_{k+1}-M_{k+\frac12}=\frac{\beta}{2}L_k$,
we obtain \eqref{eq: refined derivative bound}
provided
\begin{equation}\label{eq: derivative budget second half}
    \frac{b\beta}{2}\geq2.
\end{equation}

This completes the induction under the relaxed
non-resonance conditions.

\subsubsection{Choice of parameters}

We fix $\beta$, $K$ and $a$, and choose
$\varepsilon\leq1/2$ and $\delta\leq1$ satisfying
\eqref{eq: smallness delta counting}.
The constants $c_2$ and $c_3$ above can be chosen
independently of $b$ and $\gamma$.

We choose
\begin{equation}\label{eq: choice b}
    b\geq
    \max\left\{
        c_2,\,
        \frac{2(c_3+1)}{\beta},\,
        \frac4\beta
    \right\}
\end{equation}
and set $b_*=(1+\beta)b/\beta$.
Finally, we choose $\gamma$ small enough that
\begin{equation}\label{eq: final smallness conditions}
    \gamma\leq\delta\varepsilon^{1+b_*},
    \qquad
    8\left(\frac{\gamma}{\delta}\right)^{1-\beta}
        \varepsilon^{-4}\leq1.
\end{equation}

The coefficient and derivative bounds of
Proposition~\ref{pro: main inductive bounds} now
follow under the relaxed non-resonance conditions,
with the exception of the stronger bound
\eqref{eq: inductive bound A non crowded}, which
holds directly under $\mathrm{NR}_{\mathrm{II}}(t)$.

Notice also that the coefficient bounds alone can
be propagated without any derivative estimates,
and hence without the conditions of type III.

\subsection{Stability under variations of the disorder}
\label{subsec: stability inductive bounds}

It remains to establish item 4 of
Proposition~\ref{pro: main inductive bounds}.

For an operator-valued function $F$ of the disorder,
we write
\[
    |\nabla F|_1
    :=
    \sum_{x\in\Lambda_L}\|\partial_{\theta_x}F\|,
\]
with the analogous definition for scalar functions. The sum is
over sites, with the norm in each summand as specified after
\eqref{eq: disorder groups}. If the segment joining $\theta$ and
$\theta'$ lies in a region where $F$ is differentiable, then
\begin{equation}\label{eq: variation along disorder segment}
    \|F(\theta')-F(\theta)\|
    \leq d_\infty(\theta,\theta')
    \sup_{0\leq u\leq1}
    |\nabla F(\theta+u(\theta'-\theta))|_1.
\end{equation}
Indeed, along this segment the velocity in each group has
supremum norm at most $d_\infty(\theta,\theta')$. In particular,
if $F$ depends only on $\theta|_J$, the sum defining
$|\nabla F|_1$ has at most $\ell_p(J)$ nonzero terms.

We first collect the derivative estimates needed
below. These are direct consequences of the estimates
established in the preceding subsection and of
locality in the disorder.

For a triad $t=(g,g',g'')\in\mathcal T^{(k)}$,
using \eqref{eq: derivative denominator products},
\eqref{eq: derivative generator intermediate} and
$\ell_p(I(t))<6KL_{k+1}$, we obtain
\begin{align}
    |\nabla D_i(t)|_1
    &\leq C(k+2)^6L_k^3,
    \label{eq: gradient denominator products}\\
    |\nabla a(t)|_1
    &\leq CB(t)L_k
    \left(
        \varepsilon^{-bL_k-|g|}
        +(k+2)^6L_k^2\varepsilon^{-2|g|}
    \right).
    \label{eq: gradient generator coefficient}
\end{align}
The first estimate requires the inductive bounds
up to scale $k$, while the second requires in
addition $\mathrm{NR}_{\mathrm I}^{+}(t)$.

Similarly, using \eqref{eq: derivative H2} and
$\ell_p(J_2(m))\leq KL_k$, we obtain
\begin{equation}\label{eq: gradient treatment Hamiltonian}
    |\nabla H_2(m)|_1
    \leq C(k+2)^2L_k,
\end{equation}
provided the inductive bounds hold up to scale
$k+\frac12$.

We now argue by induction on the scale, constructing
the continuations from their values at a fixed
disorder realization $\theta^0$.

At scale zero, the coefficients are defined on the
whole parameter cube and satisfy the required bounds.

\medskip \noindent\textbf{Propagation from scale $k$ to scale
$k+\frac12$.}

Let $\theta^0\in\mathscr N_{k+\frac12}$ and set
\[
    \mathscr B
    :=
    \left\{
        \theta:
        d_\infty(\theta,\theta^0)<R_{k+\frac12}
    \right\}.
\]
Since $\mathscr N_{k+\frac12}\subseteq\mathscr N_k$
and $R_{k+\frac12}\leq R_k$, the induction hypothesis
ensures that the operators at scales not exceeding
$k$ are defined throughout $\mathscr B$ and satisfy
the inductive bounds there.

In particular, the denominator products associated
with triads at scale $k$ are defined throughout
$\mathscr B$.
By \eqref{eq: variation along disorder segment}
and \eqref{eq: gradient denominator products},
we have
\[
    |D_i(t;\theta)-D_i(t;\theta^0)|
    \leq C R_{k+\frac12}(k+2)^6L_k^3.
\]
Using the definition of $r_k^{\mathrm p}$ and
$|g|<L_{k+1}$, we see that the right-hand side is
bounded by $\frac12\varepsilon^{|g|}$, provided
$c$ is sufficiently small.

Since $\theta^0\in\mathrm{NR}_{\mathrm I}(t)$,
we conclude that
\[
    \mathscr B\subseteq\mathrm{NR}_{\mathrm I}^{+}(t)
    \qquad\forall t\in\mathcal T^{(k)}.
\]
Thus the generator coefficients are well defined
and differentiable throughout $\mathscr B$.

We may now apply \eqref{eq: gradient generator coefficient}
and obtain
\begin{multline*}
    |a(t;\theta)-a(t;\theta^0)|
    \leq CB(t)R_{k+\frac12}L_k
    \\
    {}\times
    \left(
        \varepsilon^{-bL_k-|g|}
        +(k+2)^6L_k^2\varepsilon^{-2|g|}
    \right).
\end{multline*}
By the definition of $r_k^{\mathrm p}$, the right-hand
side is bounded by $\frac14 B(t)$, upon decreasing
$c$ if necessary.

For triads with a non-crowded central diagram, we
have $|a(t;\theta^0)|\leq\frac14 B(t)$.
Consequently,
\[
    |a(t;\theta)|\leq\frac12 B(t),
    \qquad\theta\in\mathscr B.
\]
This establishes $\mathrm{NR}_{\mathrm{II}}^{+}(t)$
throughout $\mathscr B$.

All relaxed non-resonance conditions required in
the transition to scale $k+\frac12$ are therefore
satisfied throughout $\mathscr B$.
The inductive argument of the preceding subsection
applies to the original recursive expressions
defining the coefficients, and yields the desired
bounds at scale $k+\frac12$.

\medskip \noindent\textbf{Propagation from scale $k+\frac12$
to scale $k+1$.}

Let $\theta^0\in\mathscr N_{k+1}$ and set
\[
    \mathscr B'
    :=
    \left\{
        \theta:
        d_\infty(\theta,\theta^0)<R_{k+1}
    \right\}.
\]
Since $\mathscr N_{k+1}\subseteq\mathscr N_{k+\frac12}$
and $R_{k+1}\leq R_{k+\frac12}$, the preceding argument
applies throughout $\mathscr B'$.

In particular, the Hamiltonians $H_2(m)$ associated
with metaspins created between scales $k+\frac12$
and $k+1$ are defined throughout $\mathscr B'$.

By \eqref{eq: gradient treatment Hamiltonian},
\[
    \|H_2(m;\theta)-H_2(m;\theta^0)\|
    \leq C R_{k+1}(k+2)^2L_k.
\]
By the definition of $r_k^{\mathrm m}$, this is
bounded by $\frac18\varepsilon^{aL_k}$, provided
$c$ is sufficiently small.

Since $\theta^0\in\mathrm{NR}_{\mathrm{III}}(m)$,
Weyl's inequality gives
\[
    \min_{p\ne q}
    |\lambda_p(m;\theta)-\lambda_q(m;\theta)|
    \geq\frac34\varepsilon^{aL_k}.
\]
In particular,
$\mathrm{NR}_{\mathrm{III}}^{+}(m)$ holds throughout
$\mathscr B'$.

It remains to construct the continuation of the
diagonalizing unitary $U(m)$.
For brevity, write $H(\theta)=H_2(m;\theta)$ and
$\eta=\varepsilon^{aL_k}$.

Let $u_p^0$ be the normalized eigenvectors used in
the definition of $U(m;\theta^0)$.
For each $p$, let $\mathscr C_p$ be the circle of
radius $\eta/2$ centred at $\lambda_p(m;\theta^0)$.
The rank-one spectral projections
\[
    P_p(\theta)
    =
    \frac{1}{2\pi i}
    \oint_{\mathscr C_p}(z-H(\theta))^{-1}\,dz
\]
are well defined throughout $\mathscr B'$.

By the resolvent identity and the spectral theorem,
\begin{align*}
    \|P_p(\theta)-P_p(\theta^0)\|
    &\leq
    \frac{\eta}{2}
    \frac{8}{3\eta}
    \frac{2}{\eta}
    \|H(\theta)-H(\theta^0)\|\\
    &\leq\frac13.
\end{align*}
Consequently, $\|P_p(\theta)u_p^0\|\geq2/3$, and we
can define
\begin{equation}\label{eq: local eigenvector gauge}
    u_p(\theta)
    :=
    \frac{P_p(\theta)u_p^0}
         {\|P_p(\theta)u_p^0\|}.
\end{equation}

These vectors form a differentiable orthonormal eigenbasis throughout $\mathscr B'$ and agree with the original eigenvectors at $\theta^0$.
They also preserve the collar configurations, since $H(\theta)$ commutes with the corresponding $Z_x$ operators throughout $\mathscr B'$.

The unitary $U(m;\theta)$ with columns $u_p(\theta)$
thus gives the required continuation of $U(m)$.
By construction, it depends only on the disorder
in $J_2(m)$.

Since the relaxed spectral-gap condition holds,
the derivative estimate
\eqref{eq: simplified derivative unitary} applies
to this continuation.

All the hypotheses needed to propagate the inductive
bounds to scale $k+1$ are now satisfied throughout
$\mathscr B'$. Applying the preceding subsection
to the original expressions defining the coefficients
at scale $k+1$ completes the induction.

This establishes the stability assertion and
concludes the proof of
Proposition~\ref{pro: main inductive bounds}.

\section{Probabilistic estimates}
\label{sec: probabilistic estimates}

Throughout this section we fix an admissible sequence of landscapes.
All the probabilities below are taken with respect to the original
law of the disorder. In particular, we do not condition on the
realization of the prescribed sequence of landscapes. We use the
product law of the $h_x$ and $\xi_I$ specified in
Section~\ref{sec: model and result}. We assume
\eqref{eq: beta counting} and $K>2$.

\subsection{An equivalence relation}
\label{subsec: equivalence relation}

In estimating the probability that a non-resonance condition fails,
we will have to take a union over triads. There is an important
difference with the counting problem of
Section~\ref{subsec: counting diagrams}. In that section, a diagram
$g$ enters the sum with a factor $1/g!$, and the sum is performed
at fixed bare order $\|g\|$. Here we have no such factor at our
disposal, and the smallness of the probabilities will be expressed
in terms of the order. We will therefore group diagrams and triads
into equivalence classes and estimate the probability of a resonance
for a whole class at once.

\subsubsection{Descendants and colleagues}

We first introduce some terminology. To a diagram $g$ we associate
a rooted tree $\tree(g)$, with root labelled by $g$, by undoing
successively the operations entering its construction.
A diagram at scale zero has no children. A diagram carried over
unchanged has a single child, namely the same diagram at the
preceding scale. Likewise, a diagram $g_\alpha$ obtained by
re-expression has a single child, its precursor $g$.
Finally, the children of a diagram
\begin{equation}\label{eq: colleagues decomposition}
    g=(g_0,(\zeta_1,t_1),\ldots,(\zeta_n,t_n))
\end{equation}
obtained by concatenation are $g_0,t_1,\ldots,t_n$, in this order.

The children of a triad $t=(f,f',f'')\in\mathcal T^{(k)}$
are its central diagram $f$ at scale $k$ and its nonempty gap
diagrams $f',f''$, each at its extraction scale as defined in
Section~\ref{subsec: counting diagrams}. We distinguish the left
and right gap positions, also when only one of them is occupied.
These rules define $\tree(g)$ recursively, as well as the tree
$\tree(t)$ rooted at a triad $t$.

We identify vertices with their labels, with the understanding
that different occurrences of the same diagram or triad give
different vertices. We count a vertex among its own descendants.
Two vertices are in \emph{hierarchical relation} if one is a
descendant of the other. We call a diagram an $A$-diagram if it
occurs as the central diagram of a triad, a gap diagram if it
occurs in one of the two gap positions and a $V$-diagram otherwise.
These names refer to the occurrence of the diagram in the tree.

Given a diagram $g$, we say that a diagram descendant $f$ is
\emph{fully overlapping} if, for every $x\in I(f)$, there exists
a diagram descendant $\widetilde f$ of $g$ such that
$x\in I(\widetilde f)$ and $f,\widetilde f$ are not in hierarchical
relation. The diagram $\widetilde f$ may depend on $x$.

In \eqref{eq: colleagues decomposition}, put $t_0=g_0$ and
$\mathsf c(t_0)=g_0$. We call $t_0,\ldots,t_n$ \emph{colleagues}.
We use the same terminology for their central diagrams.
Adjacency of the latter refers to adjacency of the corresponding
$t_i$ in the sense of
\eqref{eq: locality constraint diagrams}.

\subsubsection{Relevant and irrelevant colleagues}

Let $g$ be as in \eqref{eq: colleagues decomposition}.
A colleague $t_i$, $1\leq i\leq n$, is \emph{irrelevant} if at
least one of the following conditions is satisfied.
\begin{enumerate}
    \item The diagram $\mathsf c(t_i)$ is crowded.
    \item The diagram $\mathsf c(t_i)$ is fully overlapping
    as a descendant of $g$.
    \item The triad $t_i$ is adjacent to a colleague $t_j$,
    $0\leq j\leq n$, $j\ne i$, such that $\mathsf c(t_j)$
    is fully overlapping as a descendant of $g$.
\end{enumerate}
All other colleagues are \emph{relevant}. In particular, $t_0$
is always relevant. In the first condition crowdedness is
evaluated at the scale of the triad. In the last two conditions
the reference tree is $\tree(g)$, even when $g$ occurs as a
descendant of a larger diagram.

We introduce the sets
\begin{equation}\label{eq: irrelevant region and overlap}
    E(g)=\bigcup_{t_i\ {\rm irrelevant}}I(t_i),
    \qquad
    O(g)=E(g)\cap\bigg(\bigcup_{t_i\ {\rm relevant}}I(t_i)\bigg).
\end{equation}
Here $E(g)$ denotes a set of sites. We will use $O(g)$ to record
where the irrelevant colleagues can affect the product of the
matrix units of the relevant ones.

\subsubsection{Equivalence of diagrams and triads}

We compare diagrams at the same scale. At scale zero two diagrams
are equivalent if and only if they are equal. At subsequent scales
we require that the diagrams have been obtained by the same
operation, and proceed as follows.
\begin{enumerate}
    \item Two diagrams carried over unchanged are equivalent
    if and only if they were equivalent at the preceding scale.

    \item Two diagrams obtained by re-expression are equivalent
    if and only if their precursors are equivalent and the
    ordered lists $(m_1,\alpha_1),\ldots,(m_q,\alpha_q)$ agree.

    \item Let $g,\widetilde g$ be obtained by concatenation,
    with decompositions as in \eqref{eq: colleagues decomposition}.
    We say that $g\sim\widetilde g$ if and only if
    \begin{enumerate}[label=(\roman*)]
        \item $|g|=|\widetilde g|$, $I(g)=I(\widetilde g)$,
        $\alpha(g)=\alpha(\widetilde g)$ and
        $O(g)=O(\widetilde g)$,
        \item $n=\widetilde n$ and $\zeta_i=\widetilde\zeta_i$
        for $1\leq i\leq n$,
        \item the sets of indices of the relevant colleagues
        agree, and $t_i\sim\widetilde t_i$ for every index
        in this set, including $i=0$.
    \end{enumerate}
\end{enumerate}
For triads at the same scale, we set
\begin{equation}\label{eq: equivalence triads}
    t\sim\widetilde t
    \quad\Longleftrightarrow\quad
    \mathsf c(t)\sim\mathsf c(\widetilde t),\quad
    \mathsf l(t)\sim\mathsf l(\widetilde t),\quad
    \mathsf r(t)\sim\mathsf r(\widetilde t).
\end{equation}
An empty gap is equivalent only to an empty gap. For nonempty
gaps we require equality of the extraction scales and equivalence
at that scale. We denote the classes of $g$ and $t$ by $[g]$ and
$[t]$, respectively.

Let us record a few consequences of these definitions. The order,
the domain and the entire $\alpha$-label of a diagram or a triad
are class functions. In particular, the active set and, for
diagrams, crowdedness are class functions. For a triad, the
offset indices $r,s$, the indicator $\chi(t)$ and the
configurations on which the truncated denominators are evaluated
are fixed by $[t]$. Hence, for a fixed landscape and a fixed
labelling of the energies,
\begin{equation}\label{eq: class denominator invariance}
    t\sim\widetilde t
    \quad\Longrightarrow\quad
    D_j(t)=D_j(\widetilde t)\quad(j=1,2),
    \qquad R(t)=R(\widetilde t).
\end{equation}
It follows that $\mathrm{NR}_{\mathrm I}(t)$ is a class event.
We make no such assertion for $\mathrm{NR}_{\mathrm{II}}(t)$.

It will also be convenient to introduce the tree
$\tree_{\mathrm{rel}}(g)$ obtained by omitting, at each
concatenation, the irrelevant colleagues together with all their
descendants. We keep the original indices of the remaining
colleagues. Equivalent diagrams give rise to canonically
isomorphic trees $\tree_{\mathrm{rel}}$, by matching the roots
and then matching recursively the children in corresponding
positions. Every triad retained in this tree has a non-crowded
central diagram.

\begin{remark}
The set $E(g)$ is itself a class function, since
\[
    E(g)=\bigg(I(g)\backslash
       \bigcup_{t_i\ {\rm relevant}} I(t_i)\bigg)\cup O(g).
\]
Once the classes of the relevant colleagues and \textcolor{black}{their orientations $\zeta_i$}
are fixed, the label of $g$ is determined on $I(g)\backslash E(g)$.
Indeed, at any such site only the relevant colleagues enter the
product of matrix units. Moreover,
\[
    \ell_p(E(g))
    \leq\sum_{t_i\ {\rm irrelevant}}\ell_p(I(t_i))
    \leq 2K\bigg(|g|-\sum_{t_i\ {\rm relevant}}|t_i|\bigg).
\]
Thus the number of choices of the label on $E(g)$ is at most
$4^{\ell_p(E(g))}$. This observation will be useful when we
count equivalence classes.
\end{remark}

\subsection{Probability of resonances for equivalence classes}
\label{subsec: probability of resonances}

We first specify the events on which we will estimate the
probability of a resonance. In addition to the non-resonance
conditions of types I and II at preceding scales, we will use
level spacings of the original Hamiltonian in certain intervals
of the chain.

\subsubsection{The preceding non-resonance conditions}

Recall that for an interval $B$ the Hamiltonian $H_B$ with
free boundary conditions is given by
\begin{equation}\label{eq: free box Hamiltonian}
    H_B=
    \sum_{x\in B}h_x Z_x
    +\sum_{I\in\mathcal I(B)}\gamma^{|I|}\xi_I W_I .
\end{equation}
For a Hermitian matrix $H$ with eigenvalues $\lambda_p$ counted
with multiplicity, write
$\operatorname{gap}(H)=\min_{p\ne q}|\lambda_p-\lambda_q|$.
For a metaspin $m$ of creation scale $i=k(m)$, set
\begin{align}
    \overline H_p(m)&:=H_{J_p(m)},\qquad p=2,3,
        \nonumber\\
    \mathrm{LLA}_p(m)&=
    \big\{\operatorname{gap}(\overline H_p(m))
                         \geq 2\varepsilon^{aL_i}\big\},
        \qquad p=2,3,
        \label{eq: LLA boxes}\\
    \mathrm{LLA}(m)&=\mathrm{LLA}_2(m)\cap\mathrm{LLA}_3(m).
        \nonumber
\end{align}
The bar distinguishes the original Hamiltonian on $J_p(m)$
from the effective Hamiltonian $H_p(m)$ of
Section~\ref{sec: Hamiltonians}. The constant $a$ is the one
entering \eqref{eq: NR III}.
We apply \eqref{eq: LLA} at the given coupling $\gamma$ to the
two intervals $J_2(m)$ and $J_3(m)$. Since $\ell_p(m)\leq KL_i$,
we obtain, for any fixed $a>0$ and $\varepsilon$ sufficiently small,
\begin{equation}\label{eq: LLA boxes probability}
    \Proba\big(\mathrm{LLA}(m)^c\big)
    \leq 2\max\{1,C_0\}^{KL_i}(2\varepsilon^{aL_i})^\nu
    \leq\varepsilon^{a\nu L_i/2}.
\end{equation}
The two boxes will play different roles. The first gives the
spectral gap needed in Section~\ref{sec: inductive bounds}.
The second will be used in the choice of an integration variable.

For $k\geq0$ and an interval $J$, let
\begin{equation}\label{eq: preceding local good event}
    \begin{split}
    \mathrm{NR}_{<k}(J)
    ={}&
    \bigcap_{0\leq i<k}
    \ \bigcap_{\substack{t'\in\mathcal T^{(i)}\\ I(t')\subseteq J}}
    \big(\mathrm{NR}_{\mathrm I}(t')\cap
         \mathrm{NR}_{\mathrm{II}}(t')\big)
    \ \cap\
    \bigcap_{\substack{m\in\mland_k\\m\subseteq J}}
    \mathrm{LLA}(m).
    \end{split}
\end{equation}
The first intersection is over integer scales. The last one
includes metaspins subsequently incorporated into other metaspins.
In particular, we have not imposed any condition on the level
spacings of the transformed Hamiltonians. We will show below
that the condition of type III follows from the conditions
in \eqref{eq: preceding local good event}.
We set $\mathrm{NR}_{<0}(J)=\Omega$. For a diagram or triad $z$
at integer scale $k$, we write
\[
    \mathrm{NR}(z)=\mathrm{NR}_{<k}(I(z)).
\]
This event is the same for all members of $[z]$, and will also
be denoted by $\mathrm{NR}([z])$.

The two estimates we seek are, for $[t]$ a class in
$\mathcal T^{(k)}$,
\begin{align}
    \Proba\bigg(
        \mathrm{NR}([t])\cap
        \bigcup_{\widetilde t\in[t]}
        \mathrm{NR}_{\mathrm I}(\widetilde t)^c
    \bigg)
    &\leq\varepsilon^{c|t|},
        \label{eq: class probability I}\\
    \Proba\bigg(
        \mathrm{NR}([t])\cap
        \bigcup_{\widetilde t\in[t]}
        \mathrm{NR}_{\mathrm{II}}(\widetilde t)^c
    \bigg)
    &\leq\varepsilon^{c|t|}.
        \label{eq: class probability II}
\end{align}
The constant $c>0$ is to be independent of the scale, the
landscape and the volume. We establish the first estimate in
this section. The second involves products of energy differences
at several scales and will be considered separately.

\begin{proposition}\label{prop: class probability I}
Assume \eqref{eq: beta counting}, $K>2$ and $0<a<1/3$.
For $\varepsilon,\delta$ sufficiently small and $\gamma$
sufficiently small for given $\varepsilon,\delta$, there exists
$c>0$ such that \eqref{eq: class probability I} holds for every
$k\geq0$ and every $t\in\mathcal T^{(k)}$.
\end{proposition}

The proof will require some preparations. We first compare
the Hamiltonians $H_2(m)$ and $H_3(m)$ with the Hamiltonians
in \eqref{eq: LLA boxes}. We then derive estimates comparing
the values of a diagonal coefficient at two points of the
non-resonance set. Finally, we introduce the variables with
respect to which the energy differences will be integrated.

\subsubsection{Restriction to an interval}

We will use the following strengthening of
\eqref{eq: locality metaspin gaps}. For any diagram
$f\in\mathcal G^{(j)}$ and $m\in\mland_j$,
\begin{equation}\label{eq: active implies full metaspin}
    \mathcal A(f)\cap J_2(m)\ne\varnothing
    \quad\Longrightarrow\quad m\subseteq I(f).
\end{equation}
Indeed, when $m$ is created, a surviving diagram with an active
site in $J_2(m)$ has been re-expressed at $m$. The assertion
is preserved under concatenation since every active site comes
from the root diagram or from the central diagram of a triad.
In a later re-expression, a newly active site in $J_2(m)$
belongs to a new metaspin intersecting $m$. By the construction
of the collars, the latter metaspin contains $m$.

For an interval $B$, we define the restriction of an expansion
of a Hamiltonian to $B$ by keeping the diagram terms with
$I(f)\subseteq B$ and \textcolor{black}{the generalized-spin energies $E(q)$ with $S(q)\subseteq B$.} We regard the resulting
operator as acting on the spins in $B$. We denote this operation
by $[\,\cdot\,]_B$. It refers to the specified expansion of the
Hamiltonian. In particular, it is performed before collecting
terms having the same matrix elements.

\begin{lemma}\label{lem: restriction to an interval}
Let $B$ be an interval whose endpoints do not bisect any
metaspin in $\mland_i$. Suppose that the expansions in $B$
are defined through scale $i+\frac12$ and converge absolutely.
Then $[H^{(i+\frac12)}]_B$ is unitarily
equivalent to $H_B$. The transformations giving this
equivalence use the decisions of the fixed sequence of landscapes.
\end{lemma}

\begin{proof}
At scale zero we retain the fields $h_x Z_x$ with $x\in B$ and,
by \eqref{eq: initial matrix coefficient}, all the matrix units of
$\gamma^{|I|}\xi_I W_I$ for each $I\subseteq B$. The remaining
intervals contribute no terms, even if some of their matrix
elements coincide with those of retained terms. This gives
\eqref{eq: free box Hamiltonian}. We check that restriction
commutes with each step of the construction up to scale
$i+\frac12$.

Consider first the perturbative step at scale $j\leq i$.
Use in $B$ the generator
\[
    A_B^{(j+\frac12)}
    =
    \sum_{\substack{t'\in\mathcal T^{(j)}\\ I(t')\subseteq B}}
        A^{(j+\frac12)}(t').
\]
Fix a central diagram $f\in\mathcal G_e^{(j)}$ with
$I(f)\subseteq B$, and put
\[
    u_B=\min I(f)-\min B,\qquad
    v_B=\max B-\max I(f).
\]
By \eqref{eq: active implies full metaspin}, \textcolor{black}{every generalized-spin
energy contributing} to the energy difference of $f$ is retained
in the restriction. The diagonal diagrams contributing to this
difference are precisely those in $\mathcal D(u_B,v_B)$.
Thus the energy difference computed with $[E^{(j)}]_B$ equals
$D_{u_B,v_B}$.

Apply the proof of Lemma~\ref{lem: expansion resolvent} to
$1/D_{u_B,v_B}$, stopping the two telescoping sums at $u_B$
and $v_B$, respectively. In particular, the left increment in
that proof is now $D_{\underline u,v_B}$. Expanding the increments
gives exactly the triads with central diagram $f$ and both gap
domains contained in $B$. Each denominator in the resulting
expression is unchanged, since its truncation interval is
contained in the domain of the triad. This proves the cancellation
\eqref{eq: definition of A k+1} for the restricted expansions.
Since the involution $f\mapsto f^*$ preserves the domain,
the generator in $B$ is again anti-Hermitian.

In the expansion of the nested commutators, a concatenation has
domain contained in $B$ if and only if the domains of all its
constituents are contained in $B$. The Taylor coefficients are
unchanged, since the elimination decisions are unchanged.
This proves the assertion for the perturbative step.

Consider next a treatment step with $j<i$. Every metaspin
created in this step belongs to $\mland_i$, and hence is either
contained in $B$ or disjoint from $B$. In the former case all
terms defining its local Hamiltonian are retained, and we use
the same treatment unitary. In the latter case the unitary acts
outside $B$. The domain of a diagram contained in $B$ remains
in $B$ upon re-expression, and a domain extending outside $B$
cannot become contained in $B$. The same restriction therefore
gives the expansion after treatment. This completes the induction.
\end{proof}

\begin{lemma}\label{lem: comparison with free boxes}
Let $m$ be created at scale $i$. Assume the bounds
of Proposition~\ref{pro: main inductive bounds} through scale
$i+\frac12$ for terms with domains contained in $m$.
For $p=2,3$ there exists
a unitary $W_p$ on $J_p(m)$ such that
\begin{equation}\label{eq: comparison with free boxes}
    \|W_p^\dagger\overline H_p(m)W_p-H_p(m)\|
    \leq C\delta KL_i
       \left(\frac{\gamma}{\delta\varepsilon}\right)^{L_{i+1}}.
\end{equation}
In particular, for $\gamma$ sufficiently small for given
$\varepsilon,\delta$, on $\mathrm{LLA}(m)$ we have
\begin{equation}\label{eq: gaps of both local Hamiltonians}
    \operatorname{gap}(H_p(m))\geq\varepsilon^{aL_i},
    \qquad p=2,3.
\end{equation}
\end{lemma}

\begin{proof}
Take $B=J_p(m)$ in Lemma~\ref{lem: restriction to an interval}.
Absolute convergence at each of the finitely many steps follows
from the coefficient bounds and \eqref{eq: summability diagram weights}.
Indeed, for a triad $t$ the weight $\delta^{\|t\|}/t!$ is the
product of the corresponding weights of its three constituents.
By the definition of $H_p(m)$, the terms of the restricted
expansion omitted from $H_p(m)$ are perturbation diagrams at
scale $i+\frac12$ of order at least $L_{i+1}$. For each such
diagram $f$,
\[
    B(f)=\frac{\delta^{\|f\|}}{f!}
          \left(\frac{\gamma}{\delta\varepsilon}\right)^{|f|}.
\]
Summing first over diagrams containing a given site, using
\eqref{eq: summability diagram weights}, and then over the sites
in $J_p(m)$ gives \eqref{eq: comparison with free boxes}.
We can make its right-hand side at most
$\varepsilon^{aL_i}/2$, uniformly in $i$. Weyl's inequality
and \eqref{eq: LLA boxes} now give
\eqref{eq: gaps of both local Hamiltonians}.
\end{proof}

\subsubsection{Locality and the choice of eigenvectors}

Let us specify the labelling of the eigenvalues that we use
throughout. For each $m$, fix a configuration on
$J_2(m)\backslash J_1(m)$ and order the eigenvalues of $H_2(m)$
in the corresponding sector in increasing order. Assign them
in this order to a fixed enumeration of the configurations on
$J_1(m)$. We do this separately in every sector. In particular,
the labelling is preserved under multiplication of the Hamiltonian
by a positive number.

We record two facts concerning the application of
Section~\ref{sec: inductive bounds} to the local event
\eqref{eq: preceding local good event}.

\begin{lemma}\label{lem: local induction and phases}
Let $\theta\in\mathrm{NR}_{<k}(J)$.
\begin{enumerate}
    \item The conclusions of Proposition~\ref{pro: main inductive bounds}
    apply to diagrams through scale $k$ and triads at scales
    $i<k$ with domains contained in $J$, and to treatments
    of metaspins in $\mland_k$ contained in $J$.
    The same radii $R_j$ can be used for the local
    continuations at scales $j\leq k$. In particular,
    \eqref{eq: gaps of both local Hamiltonians} holds for every
    $m\in\mland_k$ contained in $J$.
    \item The \textcolor{black}{generalized-spin energies and the coefficients} of diagonal
    diagrams are independent of the phases of the eigenvectors.
    The absolute values of the generator coefficients are
    independent of these phases as well.
    For these quantities a local continuation agrees with the
    original expression at every other point of the good set
    in its domain.
\end{enumerate}
\end{lemma}

\begin{proof}
For the first assertion, consider the dependencies in the
induction of Section~\ref{sec: inductive bounds}. The domains
of the constituents of a concatenation or a triad are contained
in its domain. The same holds for the precursor and the
metaspins in a re-expression. For a truncated energy difference
we use \eqref{eq: active implies full metaspin}. Finally, an old
metaspin whose energy enters $H_2(m)$ is contained in $J_2(m)$,
since the endpoints of $J_2(m)$ do not bisect any old metaspin.
Thus all the preceding conditions used in this induction are
local to $J$. This also applies to the proof of stability, which
can be carried out with only the disorder in $J$ varying.

At a treatment step, the coefficient bounds up to the preceding
half-integer scale are already available. By
Lemma~\ref{lem: comparison with free boxes}, the event
$\mathrm{LLA}(m)$ implies $\mathrm{NR}_{\mathrm{III}}(m)$
before any derivative of the new unitary is estimated. The
induction and its stability argument therefore apply at the next
integer scale as well. This proves the first assertion and shows
in particular that the event \eqref{eq: preceding local good event}
depends only on the disorder in $J$.

For the second assertion, change the phases of the columns of
$U(m)$, replacing it by $U(m)P$ with $P$ diagonal and unitary
on $J_2(m)$. Immediately after treatment this amounts to
conjugation by $P$ in the new basis. By
\eqref{eq: active implies full metaspin}, a diagram term either
commutes with $P$ or has domain containing $J_2(m)$. In the
latter case its matrix unit is multiplied by a phase under
conjugation. The same holds for triads, since the energy
differences are unchanged. Conjugation respects each ordered
product in a concatenation, so the assertion propagates term
by term.

At a later treatment of $m'$, the support of $P$ is either
disjoint from $J_2(m')$ or contained in it. In the former case
$P$ commutes with the new unitary. In the latter case the local
Hamiltonian changes to $P^\dagger H_2(m')P$ and we can take
$P^\dagger U(m')$ as its diagonalizing unitary. This respects
the collar sectors and absorbs the change of basis. Any further
choice of column phases is of the same form as before.
Thus diagonal coefficients and energies are unchanged.

On a continuation neighbourhood the eigenvalues stay simple,
so the order in each sector is preserved. At another good point
in this neighbourhood the continued eigenvectors and those
chosen there agree up to the changes of basis just described.
This proves the second assertion.
\end{proof}

\subsubsection{Lipschitz estimates on the non-resonance set}
\label{subsubsec: Lipschitz on good set}

We will compare values of a function at two points of
$\mathrm{NR}_{<k}(J)$. The segment joining the points need
not belong to this set. It is useful to make the following
elementary observation.

\begin{lemma}\label{lem: two point elementary}
Let $f$ be a function on a subset $\mathscr S$ of a cube,
with $|f|\leq M$ on $\mathscr S$. Assume that at each point
of $\mathscr S$ the function admits a differentiable continuation
to a ball of radius $R$ in the supremum distance, with
$|\nabla f|_1\leq M'$ there. Then, for $\theta,\theta'\in\mathscr S$,
\[
    |f(\theta')-f(\theta)|
    \leq\max\{M',2M/R\}\,d_\infty(\theta,\theta').
\]
\end{lemma}

\begin{proof}
If $d_\infty(\theta,\theta')<R$, apply the mean value inequality
to the continuation at $\theta$ along the segment joining the points.
Otherwise, bound the left-hand side by $2M$.
\end{proof}

The gain in applying this observation to a diagram $f$ comes from
the fact that the radius needed is the one at its last modification
scale $j_*(f)$. This radius may be small, but its inverse grows
at most exponentially in $|f|$. Recall that $j_*(f)$ was defined
in Section~\ref{subsec: last modification scale}.

For an interval $B$ write
\[
    d_B(\theta,\theta')=\|\theta|_B-\theta'|_B\|_\infty .
\]
We denote by $e(f)$ the coefficient of a diagonal diagram at its
extraction scale. In particular, $e^{(k)}(f)=e(f)$ as long as
$f$ belongs to $\mathcal D^{(k)}$.

\begin{lemma}\label{lem: two point coefficients}
Fix $A>0$. For $\gamma$ sufficiently small for given
$\varepsilon,\delta,A$, the following holds. Let
$\theta,\theta'\in\mathrm{NR}_{<k}(J)$. For any
$f\in\mathcal D^{(k)}$ with $I(f)\subseteq J$,
\begin{equation}\label{eq: two point coefficient}
    |e(f;\theta')-e(f;\theta)|
    \leq
    \frac{\delta^{\|f\|}}{f!}\varepsilon^{A|f|}
    d_{I(f)}(\theta,\theta').
\end{equation}
Moreover, for any $x\in J$ and $u\geq0$,
\begin{equation}\label{eq: sum last modification}
    \sum_{\substack{f\in\mathcal D^{(k)}\\
                    x\in I(f)\subseteq J,\ |f|\geq u}}
    \frac{\delta^{\|f\|}}{f!}\varepsilon^{A|f|}
    \leq C\delta\,\varepsilon^{Au}.
\end{equation}
In particular the constant on the right-hand side is independent
of $k$.
\end{lemma}

\begin{proof}
Set $j=j_*(f)$. The coefficient at extraction is the coefficient
at scale $j$, since it has been carried over unchanged in the
meantime. Both restrictions of the disorder to $I(f)$ satisfy
the preceding conditions needed at scale $j$. By
Lemma~\ref{lem: local induction and phases} and
\eqref{eq: inductive bound derivative V}, we can apply
Lemma~\ref{lem: two point elementary} in the cube associated
with $I(f)$, with
\[
    M=B(f),\qquad
    M'=\ell_p(I(f))B(f)\varepsilon^{-b_*|f|},
    \qquad R=R_j.
\]
Indeed, for the derivatives on this cube we keep in each
$\theta_x$ only the coordinates belonging to $\theta|_{I(f)}$.
A direction in the restricted group extends by zero to the full
group with the same norm. Hence the bound on $M'$ involves
only the number of sites in $I(f)$.
By \eqref{eq: stability radius perturbative}--\eqref{eq: cumulative stability radii}
and \eqref{eq: last modification scale bound}, we have
\[
    R_j^{-1}\leq\varepsilon^{-C M_j}
                  \leq\varepsilon^{-C'|f|}.
\]
Indeed, all scales entering the minimum defining $R_j$ have
$L_i\leq M_j$, and the polynomial factors in $i$ and $L_i$
are absorbed by increasing $C$. We use $R_0^{-1}=0$.
Since $\ell_p(I(f))\leq 2K|f|$, we obtain, for some $C_1$,
\[
    \max\{M',2M/R_j\}
    \leq B(f)\varepsilon^{-C_1|f|}
    =
    \frac{\delta^{\|f\|}}{f!}
    \left(\frac{\gamma}{\delta\varepsilon^{1+C_1}}\right)^{|f|}.
\]
This proves \eqref{eq: two point coefficient} upon taking
$\gamma\leq\delta\varepsilon^{1+C_1+A}$.

For the second assertion, group the diagrams according to
$\|f\|=w$ and $j_*(f)=j$. Every such diagram belongs to
$\mathcal G^{(j)}$ and
\[
    M_j\leq\frac{1+\beta}{\beta}|f|
        \leq\frac{1+\beta}{\beta}w.
\]
There are at most $C(1+\log w)$ possible values of $j$.
By Proposition~\ref{prop: diagram counting}, the sum in
\eqref{eq: sum last modification} is therefore at most
\[
    C\varepsilon^{Au}\sum_{w\geq1}
       (1+\log w)(C_{\mathrm{comb}}\delta)^w
    \leq C'\delta\varepsilon^{Au}.
\]
\end{proof}

We will often use the following consequence. Suppose that
$\theta,\theta'\in\mathrm{NR}_{<k}(J)$ agree in every coordinate
except possibly those of $\theta|_B$, where $B\subseteq J$ is
an interval. Then for any collection
$\mathscr H$ of diagrams in $\mathcal D^{(k)}$ with
$I(f)\subseteq J$ and $|f|\geq u$, and any fixed numbers
$|c_f|\leq1$, we have
\begin{equation}\label{eq: variation diagonal subcollection}
    \left|\sum_{f\in\mathscr H}c_f
       \big(e(f;\theta')-e(f;\theta)\big)\right|
    \leq C\delta\,\ell_p(B)\varepsilon^{Au}
       d_B(\theta,\theta').
\end{equation}
Indeed, a changed field $h_x$ can enter $e(f)$ only if $x\in I(f)$,
and a changed amplitude $\xi_I$ only if $I\subseteq I(f)$.
Thus only diagrams meeting $B$ contribute, and for each of them
$d_{I(f)}(\theta,\theta')\leq d_B(\theta,\theta')$. We sum
\eqref{eq: sum last modification} over $x\in B$.

\subsubsection{Dilation variables}
\label{subsubsec: dilation variables}

For a single site we vary only the field $h_x$. For a metaspin
$m$ we dilate all the disorder in $J_3(m)$. To treat
both cases together, let $B$ be an interval and put $n=\ell_p(B)$.
We denote the coordinates to be varied by $\Theta(B)$ and their
number by $d(B)$, setting
\begin{equation}\label{eq: dilation coordinates}
    \Theta(B)=
    \begin{cases}
       (h_x),& B=\{x\},\\
       \theta|_B,& n\geq2,
    \end{cases}
    \qquad
    d(B)=
    \begin{cases}
        1,& n=1,\\
        n+n(n+1)/2,& n\geq2.
    \end{cases}
\end{equation}
Indeed, there are $n(n+1)/2$ nonempty subintervals of $B$.
In particular, $d(B)\leq 2\ell_p(B)^2$. We set
\begin{equation}\label{eq: dilation variable}
    r_B=\|\Theta(B)\|_\infty,\qquad
    \omega=\Theta(B)/r_B .
\end{equation}
We disregard the null set where $r_B=0$. Varying $r_B$ means
keeping $\omega$ and all coordinates outside $\Theta(B)$ fixed.
In particular, we keep $\xi_{\{x\}}$ fixed when $B=\{x\}$.
For a larger interval, every $\xi_I$ with $I\not\subseteq B$
stays fixed, even if $c(I)\in B$. For a metaspin $m$ we write
$r_p(m)=r_{J_p(m)}$ for $p=2,3$. Both intervals have length
at least two by Section~\ref{subsec: construction collars}.
The indices $r(t),s(t)$ of a triad will always refer to the
offsets of its gap diagrams.

Write $\Theta(B)=(u_1,\ldots,u_d)$, with $d=d(B)$. On the
region where the maximum is attained uniquely at $u_j$, we
have $\omega_j=1$ and
\[
    \prod_{i=1}^d du_i
       =r_B^{d-1}\,dr_B\prod_{i\ne j}d\omega_i .
\]
Consequently, conditionally on $\omega$ and the remaining
coordinates of $\theta$, \textcolor{black}{the variable $r_B$ has probability density}
\begin{equation}\label{eq: radial law}
    \textcolor{black}{r\mapsto d\,r^{d-1},\qquad 0\leq r\leq1.}
\end{equation}
For disjoint intervals the vectors $\Theta(B)$ use disjoint
sets of independent coordinates. The changes of variables
can therefore be made simultaneously and the conditional
densities multiply.

The usefulness of dilating the entire restriction $\theta|_B$
comes from the homogeneity of \eqref{eq: free box Hamiltonian}.
Writing the dependence on the disorder explicitly, we have
for $s>0$
\[
    H_B(s\,\theta|_B)=s\,H_B(\theta|_B).
\]
The same homogeneity holds for the local Hamiltonians in the
construction.

\begin{lemma}\label{lem: dilation homogeneity}
Let $m$ be a metaspin and $p=2,3$. Under a common dilation
by $s>0$ of the disorder in $J_p(m)$, the diagonal entries of
\[
    \mathcal E_p(m):=U(m)^\dagger H_p(m)U(m)
\]
are multiplied by $s$. Here and below $U(m)$ is extended by the
identity when $p=3$. We compare two points at which the construction
is defined and the spectra used in choosing the eigenvectors are
simple, with the same landscape and the labelling specified above.
\end{lemma}

\begin{proof}
The argument giving the diagonalization of $H_4(m)$ in
Section~\ref{sec: Hamiltonians} applies also to $H_3(m)$.
In fact the terms of $H_3(m)-H_2(m)$ are diagonal and commute
with $U(m)$.

We follow the construction restricted to $J_p(m)$ as in
Lemma~\ref{lem: restriction to an interval}. At scale zero each
field in $J_p(m)$ and each amplitude $\xi_I$ with
$I\subseteq J_p(m)$ is multiplied by $s$. Thus all the retained
energies and perturbation coefficients are multiplied by $s$.
If this holds at a given integer scale, each energy difference
is multiplied by $s$. In a triad with $l$ nonempty gaps, the
numerator of $a(t)$ has $1+l$ factors of degree one, and
each denominator product in use has $1+l$ such factors.
Thus $a(t)$ is unchanged. It follows from the formula for
a concatenation that its coefficient is multiplied by $s$.

At a treatment, the local Hamiltonian is therefore multiplied
by $s$. We can use the same eigenvectors, since the ordering
of the eigenvalues in each sector is preserved. This gives the
induction at the next integer scale. The diagonal entries in the
statement are independent of the choices of phases, as in
Lemma~\ref{lem: local induction and phases}.
\end{proof}

\subsubsection{Choice of an integration variable}
\label{subsubsec: choice of an integration variable}

Fix $t=(g,g',g'')\in\mathcal T^{(k)}$. \textcolor{black}{We consider the energy
partition at scale $k$, see Section~\ref{sec: sturcture hamiltonians}.}

We will use the following two kinds of integration variables
for $g$.
\begin{enumerate}
    \item If $\{x\}$ is an element of the partition and
    $x\in\mathcal A(g)$, we can use $h_x$.
    \item If $J_2(m)$ is an element of the partition and
    \begin{equation}\label{eq: admissible dilation}
        \mathcal A(g)\cap J_2(m)\ne\varnothing,\qquad
        \mathcal A(g)\cap(m\backslash J_2(m))=\varnothing,
    \end{equation}
    we can use $r_3(m)$.
\end{enumerate}
We refer to either choice as an \emph{admissible integration
variable} for $g$. We denote by $B$ the corresponding interval
$\{x\}$ or $J_3(m)$, respectively. In both cases $B\subseteq I(g)$
by \eqref{eq: active implies full metaspin}. For a single site,
$r_B=h_x$.

\begin{lemma}\label{lem: existence of an integration variable}
Every $g\in\mathcal G_e^{(k)}$ admits an integration variable.
Moreover, if $J_2(m)$ belongs to the partition and meets
$\mathcal A(g)$, one can find such a variable with $B\subseteq m$.
\end{lemma}

\begin{proof}
Start with any active site, choosing it in $J_2(m)$ for the
second assertion. If the site is a singleton of the partition,
we are done. Otherwise let $J_2(m)$ be the element containing
the site. If \eqref{eq: admissible dilation} holds, we are again
done. If it fails, choose an active site in
$m\backslash J_2(m)$.

If the latter site belongs to another element $J_2(m')$ of the
partition, then $m'$ is strictly contained in $m$. Indeed, a
later metaspin containing $m$ has its energy support either
disjoint from $m$ or containing $J_2(m)$, and the latter would
contradict maximality of $J_2(m)$. Thus $m'$ is older and,
by non-bisection, is contained in the third or fourth collar
of $m$. Repeating the procedure we encounter strictly decreasing
creation scales, which proves both assertions.
\end{proof}

There are two reasons for dilating the disorder in $J_3(m)$.
An interaction reaching from $J_2(m)$ to the exterior of
$J_3(m)$ has to cross the third collar. An interaction reaching
from the exterior of $m$ to $J_3(m)$ has to cross the fourth
collar. In view of \eqref{eq: admissible dilation}, these are
the two ways in which an interaction crossing the boundary of
the dilated interval can contribute to the energy difference.

\subsubsection{Variation of a truncated energy difference}
\label{subsubsec: variation of a truncated gap}

We keep $t=(g,g',g'')$ fixed and put $J=I(t)$. Let
\[
    \Delta=D_{u,v},\qquad 0\leq u\leq r(t),\quad
                            0\leq v\leq s(t),
\]
evaluated on the configurations specified by $\alpha(t)$.
Write $\sigma,\tau$ for these configurations on $J$. Thus they
differ precisely on $\mathcal A(g)$.
The difference $\Delta$ is real, since the collection of
diagrams entering the truncation is invariant under
$f\mapsto f^*$.

For an admissible integration variable $r_B$, set
\begin{equation}\label{eq: principal energy difference}
    G_B=
    \begin{cases}
       h_x(\sigma_x-\tau_x),
                & B=\{x\},\\
       \mathcal E_3(m)(\sigma)-\mathcal E_3(m)(\tau),
                & B=J_3(m).
    \end{cases}
\end{equation}
We also put $\ell_B=0$ for $B=\{x\}$ and
$\ell_B=L_{k(m)}$ for $B=J_3(m)$.
For fixed angular variables and fixed coordinates outside
$\Theta(B)$, we have on $\mathrm{NR}([t])$
\begin{equation}\label{eq: principal slope}
    G_B=r_B\lambda_B,\qquad
    |\lambda_B|\geq\varepsilon^{a\ell_B},
\end{equation}
with the same $\lambda_B$ at all good points on the ray.
Indeed, in the single-site case $|\lambda_B|=2$. In the
metaspin case the configurations on $J_3(m)$ are distinct by
\eqref{eq: admissible dilation}. We use
\eqref{eq: gaps of both local Hamiltonians}, the homogeneity
of Lemma~\ref{lem: dilation homogeneity} and $r_B\leq1$.
In particular, to define $\lambda_B$ it suffices to take
$G_B/r_B$ at any good point on the ray. No non-resonance
condition at $r_B=1$ is needed.

\begin{lemma}\label{lem: variation in one admissible variable}
Let $r_B$ be any admissible integration variable for $g$.
Let $\theta,\theta'\in\mathrm{NR}([t])$ differ only in this
variable, with respective values $r,r'$. For any fixed $A>0$
and $\gamma$ sufficiently small for given $\varepsilon,\delta,A$,
\begin{equation}\label{eq: variation remainder}
    \big|\Delta(\theta')-\Delta(\theta)
             -\lambda_B(r'-r)\big|
    \leq C\delta\,\ell_p(B)\,
       \varepsilon^{A\ell_B/(2K)}|r'-r|.
\end{equation}
Consequently, for $\delta,\varepsilon$ sufficiently small
and $\gamma$ sufficiently small for given $\varepsilon,\delta$,
\begin{equation}\label{eq: radial separation}
    |\Delta(\theta')-\Delta(\theta)|
    \geq \tfrac12\varepsilon^{a\ell_B}|r'-r|.
\end{equation}
\end{lemma}

\begin{proof}
For $B=\{x\}$ we vary $h_x$ alone, keeping $\xi_{\{x\}}$ fixed.
The single-site energy $h_x Z_x$ is the only term of
$E_{\mathrm m}^{(k)}$ that varies, and its contribution to
$\Delta$ is $G_B$. Apply
\eqref{eq: variation diagonal subcollection} with $u=0$
to the remaining terms of \eqref{eq: truncated denominators},
using that each diagonal diagram contributes its coefficient
times a fixed number in $\{0,1,-1\}$.

Let now $B=J_3(m)$ and $i=k(m)$. We first identify the
contribution $G_B$ in $\Delta$. The entire metaspin $m$ is
contained in $I(g)$ and hence in every truncation interval
under consideration. Immediately after the treatment of $m$,
the terms of $\mathcal E_3(m)$ consist of $E(m)$ and the
diagonal terms in $H_3(m)-H_2(m)$. They all remain in the
diagonal Hamiltonian up to scale $k$. Indeed, by maximality
of $J_2(m)$ at scale $k$, every later metaspin has energy
support disjoint from $m$. To see this, recall that every
later metaspin meeting $m$ contains it entirely in $J_1$
or in a single one of its subsequent collars. Containment
in its $J_2$ is excluded by maximality.

It follows that these terms give exactly $G_B$ in the
truncated difference, with terms having zero difference
understood to be omitted. No other term of
$E_{\mathrm m}^{(k)}$ depends on $\theta|_B$.
Indeed, the boundaries of $J_3(m)$ do not bisect any
metaspin present before the creation of $m$, and we have
just dealt with all later metaspins.

We claim that every remaining diagonal diagram $f$ meeting
$B$ and contributing to the difference satisfies
\begin{equation}\label{eq: order across dilation boundary}
    |f|\geq L_i/(2K).
\end{equation}
First suppose that $I(f)\not\subseteq B$. If $I(f)$ meets
an active site in $J_2(m)$, it contains a complete one-sided
component of the third collar. Otherwise it meets an active
site outside $m$, by \eqref{eq: admissible dilation}, and
contains a complete one-sided component of the fourth collar.
\begin{MBLred}
In either case the component is on a side where the diagram extends beyond the outer interval of the collar, and is therefore not truncated.
\end{MBLred}
Either component has physical length at least $L_{i+1}$,
by the construction of the collars and
\eqref{eq: comparison lengths intervals}. Hence
\eqref{eq: physical length bound diagrams} gives the claim.

If $I(f)\subseteq B$ and $f$ was already in $\mathcal D^{(i)}$
or was extracted at scale $i$, its term was included in
$H_3(m)$ and has already been accounted for. A diagram
extracted later with domain contained in $B$ cannot have
been carried over unchanged through the treatment of $m$,
since its domain meets $J_3(m)$. Its last modification scale
is therefore at least $i+1$. By
\eqref{eq: last modification scale bound},
\[
    |f|\geq\frac{\beta}{1+\beta}L_{i+1}
          =\beta L_i\geq L_i/(2K),
\]
where we used \eqref{eq: beta counting} and $K>2$.
This proves \eqref{eq: order across dilation boundary}.

We can now apply \eqref{eq: variation diagonal subcollection}
with $u=L_i/(2K)$ to the remaining diagrams. The two restrictions
to $B$ are $r\omega$ and $r'\omega$, with $\|\omega\|_\infty=1$.
Thus $d_B(\theta,\theta')=|r'-r|$ and we obtain
\eqref{eq: variation remainder}. Finally, take $A>2Ka$.
Using $\ell_p(J_3(m))\leq KL_i$, we can make the coefficient
on the right-hand side of \eqref{eq: variation remainder}
at most $\varepsilon^{a\ell_B}/2$ in both cases. Together with
\eqref{eq: principal slope} this proves \eqref{eq: radial separation}.
\end{proof}

\subsubsection{Integration on the non-resonance set}
\label{subsubsec: integration on the non-resonance set}

We explain how to use \eqref{eq: radial separation} to estimate
an integral restricted to the non-resonance set. For the proof
of \eqref{eq: class probability I} we need only one integration
variable. With a view to \eqref{eq: class probability II}, we
give the argument for several variables.

\begin{lemma}\label{lem: integration on a subset}
Let $\mathscr S\subseteq[0,1]^n$ be a Borel set and let
$F:\mathscr S\to\mathbb R^n$ be a Borel function. Assume that
there exist an invertible real $n\times n$ matrix $T$ and a
constant $b>0$ such that, for all $r,r'\in\mathscr S$,
\begin{equation}\label{eq: inverse Lipschitz}
    \|r'-r\|_\infty
    \leq b\big\|T^{-1}\big(F(r')-F(r)\big)\big\|_\infty.
\end{equation}
Then, for any nonnegative Borel function $\varphi$ on $\mathbb R^n$,
\begin{equation}\label{eq: integration on a subset}
    \int_{\mathscr S}\varphi(F(r))\,dr
    \leq\frac{b^n}{|\det T|}
        \int_{\mathbb R^n}\varphi(y)\,dy.
\end{equation}
\end{lemma}

\begin{proof}
Put $f=T^{-1}F$. If $Q$ is a cube of side $l$ with sides
parallel to the coordinate axes, any two points of $f^{-1}(Q)$
are at distance at most $bl$ in the supremum distance. Hence
$f^{-1}(Q)$ is contained in a cube of side $bl$. Covering a
Borel set $D$ by countably many such cubes $Q$ and taking the
infimum over the coverings gives
\[
    \operatorname{Leb}(f^{-1}(D))\leq b^n\operatorname{Leb}(D).
\]
Taking $D=T^{-1}D'$ proves \eqref{eq: integration on a subset}
for the indicator of $D'$. The general case follows by monotone
convergence.
\end{proof}

One way of checking \eqref{eq: inverse Lipschitz} is to write
$F(r)=Tr+G(r)$ and show that
\[
    \big\|T^{-1}\big(G(r')-G(r)\big)\big\|_\infty
    \leq\tfrac12\|r'-r\|_\infty,\qquad r,r'\in\mathscr S.
\]
Then we can take $b=2$. It is important here that the estimate
holds for any two points of $\mathscr S$. In several variables
it would in general be insufficient to compare only points
differing in one coordinate, since the intermediate points
obtained by changing one coordinate at a time need not belong
to $\mathscr S$.

For disjoint intervals $B_1,\ldots,B_n$, we can apply the lemma
to the variables $r_{B_1},\ldots,r_{B_n}$, keeping the angular
variables and the remaining disorder fixed. By \eqref{eq: radial law},
the resulting upper bound for the conditional integral acquires
a factor at most $\prod_{j=1}^nd(B_j)$. In particular, no
factor counting the connected components of $\mathscr S$ occurs.

\begin{corollary}\label{cor: single truncated small gap}
Let $\Delta$ be any of the truncated energy differences considered
in Section~\ref{subsubsec: variation of a truncated gap}, and let
$r_B$ be any admissible integration variable for $g$. For $\eta>0$,
\begin{equation}\label{eq: single truncated small gap}
    \Proba\big(\mathrm{NR}([t])\cap\{|\Delta|<\eta\}\big)
    \leq 4d(B)\eta\varepsilon^{-a\ell_B}.
\end{equation}
\end{corollary}

\begin{proof}
Fix the angular variables and all coordinates outside $\Theta(B)$. Let
$\mathscr S$ be the set of $r_B\in(0,1]$ for which
$\mathrm{NR}([t])$ holds. We can assume that $\mathscr S$ is
nonempty. By \eqref{eq: principal slope} and
\eqref{eq: variation remainder}, the lemma applies with
$n=1$, $F=\Delta$, $T=\lambda_B$ and $b=2$. Taking for
$\varphi$ the indicator of $(-\eta,\eta)$, we find
\[
    \int_{\mathscr S\cap\{|\Delta|<\eta\}}
        d(B)r_B^{d(B)-1}\,dr_B
    \leq \frac{4d(B)\eta}{|\lambda_B|}.
\]
We use \eqref{eq: principal slope} once more and integrate over
the remaining variables.
\end{proof}

\subsubsection{Proof of Proposition~\ref{prop: class probability I}}

Fix an admissible integration variable $r_B$ for $g$, which
exists by Lemma~\ref{lem: existence of an integration variable}.
By \eqref{eq: class denominator invariance} the union in
\eqref{eq: class probability I} reduces to a single event.
If $\mathrm{NR}_{\mathrm I}(t)$ fails, at least one of the
at most six nonconstant factors in the two products
\eqref{eq: denominator operators 1 and 2} has absolute value
smaller than $\varepsilon^{|g|/3}$. Applying
\eqref{eq: single truncated small gap} to these factors, and
using $\ell_B\leq L_k\leq |g|$ and
$d(B)\leq2\ell_p(B)^2\leq2K^2L_k^2$, we find
\begin{align*}
    \Proba\big(\mathrm{NR}([t])\cap\mathrm{NR}_{\mathrm I}(t)^c\big)
    &\leq 48K^2L_k^2\varepsilon^{|g|/3-aL_k}\\
    &\leq 48K^2L_k^2\varepsilon^{(1/3-a)|g|}.
\end{align*}
Finally, $|t|\leq |g|+|g'|+|g''|\leq3|g|$. Since $a<1/3$,
we obtain \eqref{eq: class probability I}, for instance with
$c=(1/3-a)/6$, upon taking $\varepsilon$ small enough.
\hfill$\square$

\section{Determining Integration Variables}
\label{sec: determining integration variables}

Let $t=(g,g',g'')\in\mathcal T^{(k)}$ for some $k\geq 0$ and
assume that $g$ is non-crowded. We keep $t$ fixed throughout
this section. We use the terminology introduced in
Section~\ref{subsec: equivalence relation}. In particular, when
speaking of descendants and of fully overlapping diagrams, we
always refer to the tree $\tree(g)$.

\subsection{Probabilistic or Inductive Bounds for Denominators}
\label{subsec: probabilistic or inductive bounds}

We divide the denominators occurring in the expansion of $a(t)$
into those for which we will use the inductive bounds and those
which we will estimate probabilistically. More precisely, in
\eqref{eq: compact generator coefficient} we will use the inductive
bounds for the two gap diagrams $g',g''$, expand $v(g)$ and keep
the factor $R(t)$. This explains why we consider the descendants
of $g$ only, and why we include $g$ itself in the following
definition.

Let $\mathcal S(g)$ be the set of all $A$-diagrams that are
descendants of $g$, together with $g$ itself. Given an $A$-diagram
$f$, we denote by $t(f)$ the triad of which $f$ is the central
diagram. We set $t(g)=t$. For a $V$-diagram $f$ different from
$g$, we set $t(f)=f$. Thus, if $f,f'$ are colleagues, they are
adjacent if and only if
\begin{equation}\label{eq: active spins of adjacent colleagues}
    \mathcal A(t(f),t(f')):=
    \big(\mathcal A(f)\cap I(t(f'))\big)
    \cup\big(\mathcal A(f')\cap I(t(f))\big)
    \ne\varnothing.
\end{equation}
Recall that $\mathcal A(t(f))=\mathcal A(f)$, whereas $I(t(f))$
may be larger than $I(f)$.

We partition $\mathcal S(g)$ as
\[
    \mathcal S(g)=\mathcal S_{\mathrm{ind}}(g)
                    \sqcup\mathcal S_{\mathrm{pro}}(g),
\]
where the subscripts stand for inductive and probabilistic,
respectively. To define $\mathcal S_{\mathrm{ind}}(g)$, we first
mark some of the $A$-diagrams in $\tree(g)$ according to the
following rules.
\begin{enumerate}
    \item \emph{Crowded diagrams.}
    We mark every crowded $A$-diagram.

    \item \emph{Internal incorporations.}
    Let $\widehat e$ be obtained by re-expressing $e$ at a
    metaspin $m$ with $I(e)\subseteq m$, so that
    $I(\widehat e)=m$. We mark all $A$-diagrams that are
    descendants of $\widehat e$, including $\widehat e$ itself
    if it is an $A$-diagram.

    \item \emph{Subsequent treatments.}
    We mark an $A$-diagram $f$ at scale $j$ if there exists
    $m\in\mland_k$ such that
    \begin{equation}\label{eq: marking subsequent treatment}
        j\leq k(m),\qquad m\subseteq I(g),\qquad
        I(f)\cap J_3(m)\ne\varnothing.
    \end{equation}
    We include the case $j=k(m)$ since the treatment takes
    place after the concatenations with triads at scale $j$.

    \item \emph{Fully overlapping diagrams.}\label{item: marking full overlap}
    Let $d$ be fully overlapping. We mark all $A$-diagrams
    adjacent to $d$. If $d$ is itself an $A$-diagram, we also
    mark $d$.
    Moreover, if a $V$-diagram $v$ is adjacent to $d$, we mark
    every $A$-diagram $f$ that is a descendant of $v$ and for which
    \begin{equation}\label{eq: marking inside a V diagram}
        I(t(f))\cap I(d)\ne\varnothing.
    \end{equation}
\end{enumerate}
Finally, whenever $f$ is marked, we mark all $A$-diagrams that
are descendants of $t(f)$. In particular, this rule applies to
the descendants of either of the two gap diagrams of $t(f)$.
We let $\mathcal S_{\mathrm{ind}}(g)$ consist of all the marked
diagrams and set
\[
    \mathcal S_{\mathrm{pro}}(g)
      =\mathcal S(g)\backslash\mathcal S_{\mathrm{ind}}(g).
\]
In particular, $g\in\mathcal S_{\mathrm{pro}}(g)$.

\begin{remark}\label{rem: marking and pruning}
All the above conditions are tested on the original tree. In
particular, a diagram witnessing full overlap may itself be
marked or be a gap diagram.
\end{remark}

\begin{remark}
The last part of rule~\ref{item: marking full overlap} will be
used when following an active
spin through several concatenations. If the term carrying this
spin occurs as the $V$-diagram of a concatenation, marking the
$A$-diagrams adjacent to a fully overlapping colleague does
not suffice. Moreover, the spin may belong to a gap diagram
of $t(f)$ without belonging to $I(f)$. This explains the
occurrence of $I(t(f))$ in \eqref{eq: marking inside a V diagram}.
\end{remark}

\subsection{Main Result}
\label{subsec: integration variables main result}

We will associate to each $f\in\mathcal S_{\mathrm{pro}}(g)$
an \textcolor{black}{admissible} integration variable $r_B$ in the sense of
Section~\ref{subsubsec: choice of an integration variable}.
Recall that the \textcolor{black}{energy partition} is taken at
the scale of $f$. We may take $r_B=h_x$ if $B=\{x\}$
belongs to this partition and $x$ is active for $f$. We may
take $r_B=r_3(m)$, with $B=J_3(m)$, if $J_2(m)$ belongs to
the partition and, as in \eqref{eq: admissible dilation},
\[
    \mathcal A(f)\cap J_2(m)\ne\varnothing,\qquad
    \mathcal A(f)\cap(m\backslash J_2(m))=\varnothing.
\]
In both cases $B\subseteq I(f)$.

\begin{proposition}\label{prop: six group assignment}
There exists a partition of $\mathcal S_{\mathrm{pro}}(g)$
into six sets,
\[
    \mathcal S_{\mathrm{pro}}(g)
        =\bigsqcup_{j=1}^6\mathcal S'_j(g),
\]
with the following properties. For any $1\leq j\leq 6$, we
can order the elements of $\mathcal S'_j(g)$ as
$f^j_1,\ldots,f^j_{\textcolor{black}{n_j}}$ and choose intervals
$B^j_1,\ldots,B^j_{\textcolor{black}{n_j}}$ such that
\begin{enumerate}
    \item $r_{B^j_i}$ is an admissible integration variable for
    $f^j_i$ for every $1\leq i\leq \textcolor{black}{n_j}$,
    \item either
    \[
        \min B^j_i>
        \max\bigg(\bigcup_{l<i}I(t(f^j_l))\bigg)
        \qquad\text{for all }2\leq i\leq \textcolor{black}{n_j},
    \]
    or
    \[
        \max B^j_i<
        \min\bigg(\bigcup_{l<i}I(t(f^j_l))\bigg)
        \qquad\text{for all }2\leq i\leq \textcolor{black}{n_j}.
    \]
\end{enumerate}
\end{proposition}

In particular, within each of the six sets, the intervals
$B^j_i$ are mutually disjoint. The second item gives somewhat
more. For $l<i$, both the truncated energy differences associated
with $t(f^j_l)$ and the event $\mathrm{NR}([t(f^j_l)])$ of
\eqref{eq: preceding local good event} depend only on
$\theta|_{I(t(f^j_l))}$. None of these coordinates belongs to
$\Theta(B^j_i)$, so a variation of $r_{B^j_i}$ leaves both the
energy differences and the event unchanged. This allows us to
integrate successively in the reverse order.

\subsection{Diagrams that Are Not Fully Overlapping}
\label{subsec: diagrams not fully overlapping}

Let $\mathcal V_{\mathrm{nfo}}=\mathcal V_{\mathrm{nfo}}(g)$ be
the set of non-gap diagram descendants of $g$ that are not fully
overlapping. We will compare the positions of two such diagrams
$f,f'$ whenever $t(f),t(f')$ are not in hierarchical relation.
For this purpose we regard $t(g)$ as an ancestor of every vertex
of $\tree(g)$. Notice that if $f'$ is a descendant of a gap
diagram of $t(f)$, then $t(f')$ is a descendant of $t(f)$,
even though $f'$ is not a descendant of $f$.

\begin{lemma}\label{lem: left and right of a diagram}
Let $f,f'\in\mathcal V_{\mathrm{nfo}}$ be such that
$t(f),t(f')$ are not in hierarchical relation. The following
inequalities are equivalent.
\begin{enumerate}
    \item $\min I(f)<\min I(f')$,
    \item $\max I(f)<\max I(f')$,
    \item $\min I(t(f))<\min I(t(f'))$,
    \item $\max I(t(f))<\max I(t(f'))$.
\end{enumerate}
If they do not hold, they hold with $f$ and $f'$ interchanged.
\end{lemma}

\begin{proof}
We cannot have $I(f)\subseteq I(t(f'))$. Indeed, if $f'$ is
a $V$-diagram, $f'$ itself would witness full overlap of $f$.
Otherwise the same would hold with the diagram children of
$t(f')$ as witnesses. Likewise $I(f')\not\subseteq I(t(f))$.
In particular, neither of the two intervals $I(t(f)),I(t(f'))$
contains the other. If the former starts to the left of the
latter, it also ends to its left. In this case
\[
    \min I(f)<\min I(t(f')),\qquad
    \max I(t(f))<\max I(f'),
\]
which proves the claim.
\end{proof}

If the inequalities of Lemma~\ref{lem: left and right of a diagram}
hold, we say that $f$ is to the left of $f'$ and $f'$ to the
right of $f$. We say that $f,f'$ are \emph{weakly adjacent} if
$I(t(f))\cup I(t(f'))$ is an interval. Clearly, two adjacent
diagrams are weakly adjacent. On the other hand, two weakly
adjacent diagrams need not even be colleagues.

\begin{lemma}\label{lem: three weakly adjacent diagrams}
Let $f_1,f_2,f_3$ be non-gap diagrams such that no two of
$t(f_1),t(f_2),t(f_3)$ are in hierarchical relation. If every
two of the diagrams are weakly adjacent, then at least one of
them is fully overlapping. In particular, this holds if
\[
    I(t(f_1))\cap I(t(f_2))\cap I(t(f_3))\ne\varnothing.
\]
\end{lemma}

\begin{proof}
Choose one of the three intervals with leftmost left endpoint
and one with rightmost right endpoint. If these are distinct,
their union is an interval and covers the third one. If they
are the same, this interval covers both others. The assertion
now follows as in the proof of
Lemma~\ref{lem: left and right of a diagram}.
\end{proof}

\begin{corollary}\label{cor: number of adjacent diagrams}
At most two diagrams adjacent to a given diagram $d$ are not
fully overlapping. If $d$ itself is not fully overlapping, at
most one of them is to its right and at most one to its left.
\end{corollary}

\begin{proof}
If three diagrams are adjacent to $d$, choose the extremal
intervals among the three as in the preceding proof. Together
with $I(t(d))$ they cover any remaining interval, since they
intersect $I(t(d))$. All these diagrams are colleagues.
For the second assertion, two diagrams to the right of $d$
and adjacent to it would both contain $\max I(t(d))$ in
their triad domains. We conclude by
Lemma~\ref{lem: three weakly adjacent diagrams}. The argument
on the left is the same.
\end{proof}

\subsection{Decomposing $\mathcal S_{\mathrm{pro}}(g)$}
\label{subsec: decomposing S pro}

We write
\[
    \mathcal S_{\mathrm{pro}}(g)
       =\mathcal S_1(g)\sqcup\mathcal S_2(g).
\]
A diagram $f\in\mathcal S_{\mathrm{pro}}(g)$ belongs to
$\mathcal S_1(g)$ if it shares an active spin with a colleague,
i.e., if there exists a colleague $f'$ such that
$\mathcal A(f)\cap\mathcal A(f')\ne\varnothing$. All other
elements of $\mathcal S_{\mathrm{pro}}(g)$ belong to
$\mathcal S_2(g)$. In particular, $g\in\mathcal S_2(g)$.
Observe that, by rule~\ref{item: marking full overlap}, neither $f\in\mathcal S_{\mathrm{pro}}(g)$
nor any diagram adjacent to $f$ is fully overlapping.

For both sets we will start from a spin $x$ belonging to
$\mathcal A(t(f),t(f'))$ for two adjacent diagrams $f,f'$.
There is a difficulty in passing from such a spin to an
integration variable. Even if $x$ is active for $f$ and belongs
to an element $J_2(m)$ of the partition of
Section~\ref{subsubsec: choice of an integration variable},
$r_3(m)$ need not be admissible for $f$. We will use the fact
that in this case the \emph{whole} of $m$ is contained in
both $I(t(f))$ and $I(t(f'))$.

\begin{lemma}\label{lem: intersection with J2}
Let $m$ be a metaspin with $k(m)=i$. For $j\geq i+1$ and
$z\in\mathcal G^{(j)}\cup\mathcal T^{(j)}$ we have
\begin{equation}\label{eq: intersection with J2}
    I(z)\cap J_2(m)\ne\varnothing
       \quad\Longrightarrow\quad m\subseteq I(z).
\end{equation}
\end{lemma}

\begin{proof}
We first note two facts. For $f\in\mathcal G^{(j)}$, $j\geq i+1$,
we have
\begin{equation}\label{eq: activity in J3}
    \mathcal A(f)\cap J_3(m)\ne\varnothing
       \quad\Longrightarrow\quad m\subseteq I(f).
\end{equation}
Indeed, the proof of \eqref{eq: active implies full metaspin}
applies also with $J_3(m)$ in place of $J_2(m)$. At scale
$i+1$ every surviving perturbation diagram meeting $J_3(m)$
contains $m$ in its domain. In a concatenation every active
spin comes from the $V$-diagram or the central diagram of
one of the triads. Finally, any metaspin created later and
intersecting $m$ contains $m$.

Next, for a gap diagram $q$ extracted at scale $l\leq i$,
\begin{equation}\label{eq: old gap in J3}
    I(q)\cap J_2(m)\ne\varnothing
       \quad\Longrightarrow\quad I(q)\subseteq J_3(m).
\end{equation}
\begin{MBLred}
Otherwise $I(q)$ would contain the third collar on a side where it extends beyond $J_3(m)$. This side is not truncated, and hence
\end{MBLred}
\[
    L_{i+1}\geq L_{l+1}>|q|
    \geq\ell_h(I(q),l)\geq\ell_h(I(q),i)\geq L_{i+1}.
\]
Here we used the extraction condition, \eqref{eq: bound length of I}
and \eqref{eq: monotonicity hybrid length}. The last inequality
follows from the construction of the collars in
Section~\ref{subsec: construction collars} and
\eqref{eq: additivity hybrid length}, since neither boundary
of the component bisects a metaspin at scale $i$.

We now prove \eqref{eq: intersection with J2} by induction on
$j$, first for diagrams and then for triads at the same scale.
For diagrams at scale $i+1$ the claim was already observed
above. Suppose it holds for diagrams through scale $j$, and
let $z$ be a triad at scale $j$ whose domain meets $J_2(m)$.
We are done if the central diagram meets $J_2(m)$. Otherwise
a gap diagram $q$ meets $J_2(m)$. If its extraction scale
is larger than $i$, we apply the induction hypothesis at that
scale. In the other case, $I(q)\subseteq J_3(m)$ by
\eqref{eq: old gap in J3}. Since every nonempty gap diagram
contains an active spin of the central diagram in its domain,
we conclude by \eqref{eq: activity in J3}.

The assertion for diagrams at scale $j+\frac12$ now follows
by taking unions of the domains of the colleagues. In passing
to scale $j+1$ the only intervals added are newly created
metaspins, each of which is either disjoint from $m$ or
contains $m$. This concludes the induction.
\end{proof}

\begin{MBLred}
For a site $x$ and an integer scale $j$, let ${\color{black}q_j(x)}$ be the generalized spin whose energy support is the element of the energy partition at scale $j$ containing $x$. If ${\color{black}q_j(x)}$ is a metaspin, its underlying interval thus includes its third and fourth collars.
\end{MBLred} We record the following two consequences.
\begin{enumerate}
    \item If $f,f'$ are adjacent at scale $j$ and
    $x\in\mathcal A(t(f),t(f'))$, then, by
    Lemma~\ref{lem: intersection with J2},
    \begin{equation}\label{eq: common interval of colleagues}
        {\color{black}q_j(x)}\subseteq I(t(f))\cap I(t(f')).
    \end{equation}
    \item If $f\in\mathcal G_e^{(j)}$ and $x\in\mathcal A(f)$,
    there exists an admissible integration variable $r_B$ for
    $f$ with
    \begin{equation}\label{eq: integration in W}
        B\subseteq {\color{black}q_j(x)}.
    \end{equation}
    For a single site we take $h_x$. Otherwise this is the
    second assertion of Lemma~\ref{lem: existence of an integration variable}.
\end{enumerate}
Notice that $B$ need not contain $x$. Even if we have to choose
$B$ in the fourth collar of $m$, it is still contained in the
intersection in \eqref{eq: common interval of colleagues}.

\subsection{Integration Variables for Diagrams in $\mathcal S_1(g)$}
\label{subsec: integration variables S1}

We partition $\mathcal S_1(g)$ as
$\mathcal S_{1,\mathrm l}(g)\sqcup\mathcal S_{1,\mathrm r}(g)$.
A diagram $f\in\mathcal S_1(g)$ belongs to $\mathcal S_{1,\mathrm l}(g)$
if it is to the left of at least one colleague with which it
shares an active spin. Otherwise it belongs to
$\mathcal S_{1,\mathrm r}(g)$.

Given $f\in\mathcal S_{1,\mathrm l}(g)$, choose a colleague $\widetilde f$
to its right and a spin $x\in\mathcal A(f)\cap\mathcal A(\widetilde f)$.
Denoting the scale of $f$ by $j$, we choose, by
\eqref{eq: common interval of colleagues} and
\eqref{eq: integration in W}, an admissible variable $r_{B(f)}$
for $f$ with
\begin{equation}\label{eq: shared active spin interval}
    B(f)\subseteq {\color{black}q_j(x)}\subseteq I(t(f))\cap I(t(\widetilde f)).
\end{equation}
If several choices are possible, we simply make one. We order
the elements of $\mathcal S_{1,\mathrm l}(g)$ as $f_1,\ldots,f_p$
so that, writing $B_i=B(f_i)$,
\[
    \min B_i\leq\min B_{i+1},\qquad 1\leq i<p.
\]
Similarly, for $f'\in\mathcal S_{1,\mathrm r}(g)$ we use a
colleague to its left. We order the resulting diagrams
$f'_1,\ldots,f'_q$ by non-increasing $\max B(f'_i)$.

\begin{proposition}\label{prop: integration variables S1}
With the above choices,
\begin{align*}
    \min B(f_i)&>\max\bigg(\bigcup_{l<i}I(t(f_l))\bigg),
                       &&2\leq i\leq p,\\
    \max B(f'_i)&<\min\bigg(\bigcup_{l<i}I(t(f'_l))\bigg),
                       &&2\leq i\leq q.
\end{align*}
\end{proposition}

\begin{proof}
We only prove the first claim, the proof of the second one
being analogous. Let $\widetilde f_i$ be the colleague used in
\eqref{eq: shared active spin interval} for $f_i$. Assume by
contradiction that for some $l<i$ we have
$y:=\min B_i\leq\max I(t(f_l))$. Since $\min B_l\leq y$ and
$\widetilde f_l$ is to the right of $f_l$, we have
\[
    \min B_l\leq y\leq\max I(t(f_l))<\max I(t(\widetilde f_l)).
\]
By \eqref{eq: shared active spin interval} applied to $f_l$
and $f_i$, we obtain
\[
    y\in I(t(f_l))\cap I(t(\widetilde f_l))\cap
          I(t(f_i))\cap I(t(\widetilde f_i)).
\]
None of the four diagrams is fully overlapping.

Among the four vertices $t(f_l),t(\widetilde f_l),t(f_i),t(\widetilde f_i)$
we can find three that are pairwise not in hierarchical
relation. Indeed, if the two pairs belong to the same
concatenation, there are at least three distinct colleagues,
since $f_l\ne f_i$ and both $\widetilde f_l,\widetilde f_i$ are to the right of
their respective partners. If the concatenations are not in
hierarchical relation, we may take any three vertices. Finally,
if one concatenation is a proper descendant of the other, it
is a descendant of at most one member of the pair at the
latter concatenation. We take the other member and the pair at
the former concatenation. In all cases we get a contradiction
with Lemma~\ref{lem: three weakly adjacent diagrams}.
\end{proof}

\subsection{Integration Variables for Diagrams in $\mathcal S_2(g)$}
\label{subsec: integration variables S2}

We now partition $\mathcal S_2(g)$ as
$\mathcal S_{2,\mathrm l}(g)\sqcup\mathcal S_{2,\mathrm r}(g)$.
Every $f\in\mathcal S_2(g)$ different from $g$ is adjacent to
at least one colleague by \eqref{eq: locality constraint diagrams}.
We put $f$ in $\mathcal S_{2,\mathrm l}(g)$ if it is to the
left of at least one such colleague, and in
$\mathcal S_{2,\mathrm r}(g)$ otherwise. By convention we put
$g$ in $\mathcal S_{2,\mathrm l}(g)$.

\begin{lemma}\label{lem: persistence of an active spin}
Let $f\in\mathcal S_2(g)$, $f\ne g$, and let $f'$ be adjacent
to $f$ at scale $j$. Let $x\in\mathcal A(t(f),t(f'))$.
For every diagram descendant $e$ of $g$ of which $f$ and
$f'$ are descendants, we have
\[
    x\in\mathcal A(e).
\]
Moreover, if $e$ is at integer scale $l$, then
${\color{black}q_l(x)}={\color{black}q_j(x)}$.
\end{lemma}

\begin{proof}
By \eqref{eq: active spins of adjacent colleagues} and since
$f\in\mathcal S_2(g)$, $x$ is active for exactly one of $f,f'$. If $x$ were active for a third colleague $d$, then
$d$ would be fully overlapping by
Lemma~\ref{lem: three weakly adjacent diagrams}, since
$f,f'$ are not fully overlapping. But $d$ would be adjacent
to $f$, in contradiction with $f\in\mathcal S_{\mathrm{pro}}(g)$.
Thus, in the product of matrix units at this concatenation,
exactly one factor is off-diagonal at $x$. Since the product
is nonzero, $x$ is active for the resulting diagram.

Let us follow this diagram up to $g$. As long as $x$ remains
active, the diagram cannot occur as a gap diagram. A passage
to the next scale without modification preserves activity, as
does the passage from the central diagram to its triad. We
consider successively the two remaining operations.

\emph{Concatenation.} Let $u$ be the colleague carrying the
two original diagrams at a subsequent concatenation. Assume
that $x$ is still active for $u$. For $x$ to cease to be
active, there must be another colleague $d$ for which
$x\in\mathcal A(d)$. Now
\[
    x\in I(t(f))\cap I(t(f'))\cap I(t(d)),
\]
and no two of $t(f),t(f'),t(d)$ are in hierarchical relation.
Indeed, the first two are descendants of $t(u)$, a colleague
of $t(d)$. Hence $d$ is fully overlapping by
Lemma~\ref{lem: three weakly adjacent diagrams}. Moreover $d$ is
adjacent to $u$. If $u$ is an $A$-diagram, $u$ and hence $f$
are marked. If $u$ is a $V$-diagram, $f$ is a descendant of
$u$ and $x\in I(t(f))\cap I(d)$. By
\eqref{eq: marking inside a V diagram}, $f$ is again marked.
Both alternatives lead to a contradiction.

\emph{Treatment.} Consider the transition from scale
$i+\frac12$ to scale $i+1$, with $j\leq i<k$. We claim that
$x\notin J_2(m)$ for every metaspin $m$ created in this
transition. Otherwise the diagram carrying $x$ meets $J_3(m)$
and, since it survives, is re-expressed at $m$. In particular
$m\subseteq I(g)$. If $x\in I(f)$, this contradicts
\eqref{eq: marking subsequent treatment}. If $x\notin I(f)$,
then $x$ belongs to the domain of a gap diagram $q$ of $t(f)$.
Its extraction scale is less than $j$, so
\eqref{eq: old gap in J3} implies $I(q)\subseteq J_3(m)$.
Since $I(q)$ meets $\mathcal A(f)$, we again obtain
$I(f)\cap J_3(m)\ne\varnothing$, a contradiction.

It follows that the element of the energy partition containing
$x$ does not change in this transition. Also, the restrictions
on the labels in a re-expression imply that the two labels at
$x$ are unchanged, since $x$ lies outside $J_1(m)$ for every
newly created $m$. This proves both assertions by induction
along the path to $g$.
\end{proof}

\begin{corollary}\label{cor: descendants of gap diagrams}
If $f\in\mathcal S_{\mathrm{pro}}(g)$ is a descendant of a
gap diagram, then $f\in\mathcal S_1(g)$.
\end{corollary}

\begin{proof}
Otherwise take a colleague $f'$ adjacent to $f$. The gap
diagram is an ancestor of the concatenation involving $f,f'$.
By Lemma~\ref{lem: persistence of an active spin} it has an
active spin, which is impossible.
\end{proof}

We order the diagrams in $\mathcal S_{2,\mathrm l}(g)$ by
putting $f$ before $f'$ if $f$ is a proper descendant of $f'$
or if $f$ is to the left of $f'$. By
Corollary~\ref{cor: descendants of gap diagrams}, when neither
diagram is a descendant of the other, $t(f),t(f')$ are not in
hierarchical relation either. To see that this defines a
strict total order, it suffices to order the diagrams by
non-decreasing $\max I(t(f))$, putting descendants before
ancestors in case of equality. Indeed, domains are nested
along a branch, and equality is impossible for two diagrams
that are not in hierarchical relation, by
Lemma~\ref{lem: left and right of a diagram}. In particular,
$g$ comes last. We denote the resulting list by $f_1,\ldots,f_p$.

Similarly, we order the elements $f'_1,\ldots,f'_q$ of
$\mathcal S_{2,\mathrm r}(g)$ by non-increasing $\min I(t(f'_i))$,
again putting descendants before ancestors in case of equality.

\begin{proposition}\label{prop: integration variables S2}
For every $3\leq i\leq p$ there exists an admissible
integration variable $r_{B(f_i)}$ for $f_i$ such that
\[
    \min B(f_i)>\max\bigg(\bigcup_{l\leq i-2}I(t(f_l))\bigg).
\]
Similarly, for every $3\leq i\leq q$ there exists an admissible
integration variable $r_{B(f'_i)}$ for $f'_i$ such that
\[
    \max B(f'_i)<\min\bigg(\bigcup_{l\leq i-2}I(t(f'_l))\bigg).
\]
\end{proposition}

\begin{proof}
We prove the first claim. The second follows by interchanging
left and right. Let $u,v,w$ be three consecutive diagrams in
the list $f_1,\ldots,f_p$, in this order. We write
\[
    a_f=\min I(t(f)),\qquad b_f=\max I(t(f)).
\]
Since the sequence of right endpoints is non-decreasing, it
suffices to find an admissible variable $r_{B(w)}$ for $w$
with $\min B(w)>b_u$.

Let $u',v'$ be the colleagues adjacent to $u,v$, respectively,
and to their right. They exist since neither $u$ nor $v$ is
equal to $g$. They are unique by
Corollary~\ref{cor: number of adjacent diagrams}. Put
\[
    d=\begin{cases}
        w,&\text{if $v,w$ are not in hierarchical relation},\\
        v',&\text{if $v$ is a proper descendant of $w$}.
    \end{cases}
\]
These are the only two possibilities. In either case $d$ is
to the right of $v$, and $t(d),t(v)$ are not in hierarchical
relation. We claim that
\begin{equation}\label{eq: separation by two positions}
    a_d>b_u.
\end{equation}

Assume to the contrary that $a_d\leq b_u$. We distinguish two
cases.
\begin{enumerate}
    \item If $u,v$ are not in hierarchical relation, then
    \[
        a_u<a_v<a_d\leq b_u<b_v<b_d.
    \]
    In particular, neither $I(t(u))$ nor $I(t(d))$ contains the
    other, so that $t(u),t(d)$ are not in hierarchical relation.
    The three intervals $I(t(u)),I(t(v)),I(t(d))$ contain $b_u$,
    contradicting Lemma~\ref{lem: three weakly adjacent diagrams}.

    \item If $u$ is a proper descendant of $v$, then $t(u')$
    is also a descendant of $v$, since $v$ is an ancestor of
    the concatenation involving $u,u'$. In particular, no two
    of $t(u),t(u'),t(d)$ are in hierarchical relation.
    By adjacency and the fact that $u'$ is to the right of $u$,
    $b_u\in I(t(u'))$. Also $a_d\leq b_u\leq b_v<b_d$.
    Hence $b_u$ belongs to all three intervals, again
    contradicting Lemma~\ref{lem: three weakly adjacent diagrams}.
\end{enumerate}
Here we used that none of $u,u',v,v',w$ is fully overlapping.
This proves \eqref{eq: separation by two positions}.

If $d=w$, we may take any admissible integration variable for
$w$, since $B(w)\subseteq I(w)\subseteq I(t(w))$. Otherwise
$v$ is a proper descendant of $w$. Let $j$ be the scale of
$v$ and choose
\[
    x\in\mathcal A(t(v),t(v')).
\]
Both $v$ and $v'$ are descendants of $w$. Hence, denoting the
scale of $w$ by $l$, we have $x\in\mathcal A(w)$ and
${\color{black}q_l(x)}={\color{black}q_j(x)}$ by Lemma~\ref{lem: persistence of an active spin}.
By \eqref{eq: integration in W} at scale $l$ and
\eqref{eq: common interval of colleagues} at scale $j$, we can
choose an admissible variable for $w$ with
\[
    B(w)\subseteq {\color{black}q_l(x)}={\color{black}q_j(x)}
        \subseteq I(t(v'))=I(t(d)).
\]
Thus in both cases $\min B(w)\geq a_d>b_u$.
\end{proof}

Finally, we decompose $\mathcal S_{2,\mathrm l}(g)$ as
$\mathcal S_{2,\mathrm l,\mathrm e}(g)\sqcup
 \mathcal S_{2,\mathrm l,\mathrm o}(g)$, where
\[
    \mathcal S_{2,\mathrm l,\mathrm e}(g)
        =\{f_i:i\text{ is even}\},\qquad
    \mathcal S_{2,\mathrm l,\mathrm o}(g)
        =\{f_i:i\text{ is odd}\}.
\]
We proceed analogously for $\mathcal S_{2,\mathrm r}(g)$.

\begin{proof}[Proof of Proposition~\ref{prop: six group assignment}]
Omitting $g$ from the notation, we set
\[
    \mathcal S_{\mathrm{pro}}
    =\mathcal S_{1,\mathrm l}\sqcup\mathcal S_{1,\mathrm r}
     \sqcup\mathcal S_{2,\mathrm l,\mathrm o}
     \sqcup\mathcal S_{2,\mathrm l,\mathrm e}
     \sqcup\mathcal S_{2,\mathrm r,\mathrm o}
     \sqcup\mathcal S_{2,\mathrm r,\mathrm e}
    =:\bigsqcup_{j=1}^6\mathcal S'_j.
\]
For the first two sets the claim follows from
Proposition~\ref{prop: integration variables S1}. For each of
the remaining four sets we keep the order introduced above.
For the first diagram of each nonempty set we take any
admissible variable, which exists by
Lemma~\ref{lem: existence of an integration variable}. For
every subsequent diagram, all its predecessors in the same
set precede it by at least two positions in the original list.
We conclude by Proposition~\ref{prop: integration variables S2}.
\end{proof}

\section{The Cost of the Marked Diagrams}
\label{sec: cost of marked diagrams}

Let $t=(g,g',g'')\in\mathcal T^{(k)}$ with $g$ non-crowded, as
in Section~\ref{sec: determining integration variables}. We assume
$\beta\geq 1/2$. We will use $C_K$ for constants depending only
on $K$, which may change from one occurrence to the next.

\subsection{The pruned tree}

\textcolor{black}{We will recursively expand $v(g)$ using the
expressions for the coefficients derived in Sections~\ref{sec: Hamiltonians}
and~\ref{sec: generators}. This expansion follows the tree $\tree(g)$.
By stopping at a vertex, we mean that we apply the inductive bound of
Proposition~\ref{pro: main inductive bounds} to its coefficient without
expanding it further.}

{\color{black}We construct a pruned tree $\tree_P$ from
$\tree(g)$ as follows. Starting from the root $g$, we proceed
recursively according to the following rules.
\begin{enumerate}
    \item At a triad $t(f)$ with $f\in\mathcal S_{\mathrm{ind}}(g)$,
    we stop, i.e.\@ we retain the triad as a leaf and erase all
    its proper descendants.
    \item At a diagram $\widehat e$ obtained by internal
    incorporation, we likewise stop, irrespective of its
    position in the tree.
    \item At a diagram $\widehat e$ obtained by re-expression
    at which we do not stop, we retain its precursor $e$ as a
    child and add, as further children, one auxiliary leaf for
    each incorporated metaspin $m$. Such a leaf has domain $m$,
    order zero and carries no denominator.
    \item In all other cases, we retain all children of the
    original tree.
\end{enumerate}
We denote by $P$ the set of leaves of $\tree_P$, including the
auxiliary leaves. The purpose of the auxiliary leaves is to
ensure that the domain of every non-leaf vertex is the union
of the domains of its children.}

Let $P_{\mathrm{nc}}$ consist of the triads in $P$ with
non-crowded central diagram, and $P_{\mathrm{int}}$ of the
diagram leaves in $P$ at which we stopped because of an internal
incorporation. The latter may occur also on a gap branch. We put
\begin{equation}\label{eq: cost of marked diagrams}
    F(g)=\sum_{z\in P_{\mathrm{nc}}}|z|
             +\sum_{z\in P_{\mathrm{int}}}|z|,
    \qquad D(g)=|g|-\ell_h(I(g),k).
\end{equation}
\textcolor{black}{To explain the definition of $F(g)$, observe that,} by \eqref{eq: inductive weight} and
\eqref{eq: reduced inductive weight}, the leaves in these two
sets give rise to a factor $\varepsilon^{-F(g)}$ in the bound
on $v(g)$. For a triad with crowded central diagram we use
\eqref{eq: inductive bound A crowded}, and for a diagram at
scale zero we use the initial bound. Neither gives rise to such
a factor. Notice also that the first sum in
\eqref{eq: cost of marked diagrams} includes the orders of both
gap diagrams of each of its triads.

\begin{proposition}\label{prop: cost of marked diagrams}
For every $g$ as above,
\begin{equation}\label{eq: cost by deficit}
    F(g)\leq C_K D(g)\leq C_K(1-\beta)|g|.
\end{equation}
In particular, for $\beta$ sufficiently close to one, depending
only on $K$, we have $F(g)\leq |g|/2$.
\end{proposition}

For the proof we use two further prunings. First, in $\tree_P$
we stop also at every fully overlapping $V$-diagram occurring
as a colleague in a concatenation. Let $P^*$ be the leaves of
the resulting tree. Next, we replace each triad in $P^*$ by
its central diagram and its nonempty gap diagrams, all taken
as leaves. We denote the resulting leaf family by $Q$ and
write $Q=Q_{\mathrm{diag}}\sqcup Q_{\mathrm{meta}}$ for its
decomposition into diagram and auxiliary leaves. These two
operations are used only for estimating \eqref{eq: cost of marked diagrams}.

For ${\color{black}u}\in Q_{\mathrm{diag}}$ let $j({\color{black}u})$ be its scale, using
the extraction scale for a gap diagram. Set
\[
    p_{\color{black}u}=\begin{cases}
        |{\color{black}u}|_{\mathrm r},&\text{if ${\color{black}u}$ is a crowded $A$-diagram},\\
        |{\color{black}u}|,&\text{otherwise},
    \end{cases}
    \qquad l_{\color{black}u}=\ell_h(I({\color{black}u}),j({\color{black}u})).
\]
By \eqref{eq: bound length of I} and
\eqref{eq: bounds reduced order}, $p_{\color{black}u}\geq l_{\color{black}u}$. We have
\begin{equation}\label{eq: cover and order of Q}
    I(g)=\bigcup_{{\color{black}u}\in Q}I({\color{black}u}),\qquad
    |g|=\sum_{{\color{black}u}\in Q_{\mathrm{diag}}}p_{\color{black}u}.
\end{equation}
Indeed, the first equality follows by taking unions at each
vertex, with $I({\color{black}u})=m$ for an auxiliary leaf corresponding to
$m$. For the second, orders are unchanged at a re-expression
and add up at a concatenation. At a triad we use the reduced
order of its centre precisely when the centre is crowded, in
which case the centre is a leaf of the last tree.

\subsection{Two consequences of the bound on the hybrid length}

We count a site belonging to $n$ leaves of $Q$ with multiplicity
$n-1$ in the overlap. Thus we set
\[
    N_Q(x)=\sum_{{\color{black}u}\in Q}\mathbf 1_{\{x\in I({\color{black}u})\}},\qquad
    R_Q=\sum_{x\in I(g)}(N_Q(x)-1).
\]
We will also need to distinguish the following intervals. For
each diagram leaf ${\color{black}u}$ take the partition
$\mathcal M_{j({\color{black}u})}(I({\color{black}u}))$ used to compute $l_{\color{black}u}$. For an auxiliary
leaf take the single interval $m$ associated with it. Denote
\textcolor{black}{the collection of all these generalized spins, with repetitions,} by
$\mathcal C$. We write $\mathcal C_{<}$ for those members of
$\mathcal C$ that are strictly contained in an element of
$\mathcal M_k(I(g))$. Each member of $\mathcal C$ is contained
in exactly one element of this last partition, since all the
metaspins present at earlier scales still belong to $\mland_k$.

\begin{lemma}\label{lem: geometric bounds for the pruned tree}
Writing $D=D(g)$, we have
\begin{align}
    \sum_{{\color{black}u}\in Q_{\mathrm{diag}}}(p_{\color{black}u}-l_{\color{black}u})
       +\sum_{{\color{black}u}\in Q_{\mathrm{meta}}}w(I({\color{black}u}))&\leq D,
                       \label{eq: pruned deficits}\\
    R_Q&\leq 4KD,\qquad
    \sum_{{\color{black}q'}\in\mathcal C_{<}}w({\color{black}q'})\leq 4D.
                       \label{eq: pruned overlap and strict parts}
\end{align}
\end{lemma}

\begin{proof}
At a concatenation, the hybrid length of the union is bounded
by the sum of the hybrid lengths of the colleagues. The same
holds at a triad, using monotonicity
\eqref{eq: monotonicity hybrid length} to evaluate its gap
diagrams at their extraction scales. At an unchanged passage
between scales the hybrid length cannot increase.

Consider now an expanded re-expression $e\mapsto\widehat e$
at scale $i$, with metaspins $m_1,\ldots,m_s$. All these
incorporations are external. With $M=\bigcup_{\nu=1}^s m_\nu$,
we have
\begin{align*}
    \ell_h(I(\widehat e),i+1)
    &\leq \ell_h(I(e)\backslash M,i)
              +\sum_{\nu=1}^s w(m_\nu)\\
    &=\ell_h(I(e),i)
       -\sum_{\nu=1}^s
          \big(\ell_h(I(e)\cap m_\nu,i)-w(m_\nu)\big)\\
    &\leq \ell_h(I(e),i)-\sum_{\nu=1}^s w(m_\nu).
\end{align*}
For the equality we used that no old metaspin is bisected by
the boundaries of the $m_\nu$. For the last inequality we used
item~2 of Lemma~\ref{lem: geometric treatment}, since
$L_{i+1}\geq 2w(m_\nu)$. Adding these inequalities along the tree
gives
\[
    \ell_h(I(g),k)+\sum_{{\color{black}u}\in Q_{\mathrm{meta}}}w(I({\color{black}u}))
        \leq \sum_{{\color{black}u}\in Q_{\mathrm{diag}}}l_{\color{black}u}.
\]
Together with \eqref{eq: cover and order of Q} this proves
\eqref{eq: pruned deficits}.

Let $S=\sum_{{\color{black}q'}\in\mathcal C}w({\color{black}q'})$. We just proved that
$S\leq |g|+D$. Retain one copy of each maximal interval in
$\mathcal C$. By non-bisection these intervals partition $I(g)$,
and their total weight is at least $\ell_h(I(g),k)$, by
subadditivity. Hence the discarded intervals have total weight
at most $2D$. Their physical lengths add up to $R_Q$, since
partitioning each leaf has left all multiplicities unchanged.
As $\ell_p({\color{black}q'})\leq 2Kw({\color{black}q'})$, this proves the bound on $R_Q$.

For ${\color{black}q}\in\mathcal M_k(I(g))$, set
$S_{\color{black}q}=\sum_{{\color{black}q'}\in\mathcal C:\,{\color{black}q'}\subseteq {\color{black}q}}w({\color{black}q'})$.
If ${\color{black}q}$ itself occurs in $\mathcal C$, the total weight of the
strictly smaller intervals in ${\color{black}q}$ is at most $S_{\color{black}q}-w({\color{black}q})$.
\textcolor{black}{Otherwise ${\color{black}q}$ is a metaspin} and its strict subintervals in
$\mathcal C$ predate ${\color{black}q}$ by non-bisection and the construction
of the collars. With $i=k({\color{black}q})$ we get
\[
    S_{\color{black}q}\geq\ell_h({\color{black}q},i)\geq L_{i+1}\geq 2w({\color{black}q}).
\]
Here we used subadditivity at scale $i$ and the length of one
\begin{MBLred}
side of the fourth collar that is full because the creation of ${\color{black}q}$ did not trigger the stopping rule. Thus in either case the weight of
\end{MBLred}
the strictly smaller intervals is at most $2(S_{\color{black}q}-w({\color{black}q}))$.
Summing over ${\color{black}q}$ gives the bound $2(S-\ell_h(I(g),k))\leq4D$.
\end{proof}

\subsection{Subsequent treatments and fully overlapping diagrams}

Let $\mathcal F$ consist of the fully overlapping centres of
triads in $P^*$ and the fully overlapping $V$-colleagues at
which we stopped. Let $\mathcal H$ consist of the centres of
triads in $P^*$ satisfying \eqref{eq: marking subsequent treatment}.

\begin{lemma}\label{lem: fo and future costs}
We have
\[
    \sum_{d\in\mathcal F}p_d\leq D(g)+2R_Q,\qquad
    \sum_{f\in\mathcal H}p_f\leq5D(g).
\]
\end{lemma}

\begin{proof}
For $d\in\mathcal F$ and $x\in I(d)$, a diagram witnessing
full overlap at $x$ is either contained in another leaf or
covered by the leaves descending from it. In either case,
$x$ belongs to a second leaf of $Q$. Here it is important that
we retained the gap diagrams when passing from $P^*$ to $Q$
and that we included the auxiliary leaves in the covering.
Since $n\leq2(n-1)$ for $n\geq2$, we obtain
\[
    \sum_{d\in\mathcal F}l_d
        \leq\sum_{d\in\mathcal F}\ell_p(I(d))\leq2R_Q.
\]
We conclude by \eqref{eq: pruned deficits}. In particular,
this argument includes crowded fully overlapping centres at
their reduced order.

Let $f\in\mathcal H$ be at scale $j$, and take $m$ as in
\eqref{eq: marking subsequent treatment}, with $i=k(m)$.
We claim that $I(f)\subseteq m$. Otherwise, by item~2 of
Lemma~\ref{lem: geometric treatment} and additivity at the
boundaries of $m$,
\[
    L_{i+1}\leq \ell_h(I(f)\cap m,i)
    \leq\ell_h(I(f),i)\leq l_f\leq |f|<L_{j+1}\leq L_{i+1}.
\]
Since $m$ had not yet been created at scale $j$ and
$m\subseteq I(g)$, every member of $\mathcal M_j(I(f))$
belongs to $\mathcal C_{<}$. Hence $\sum_{f\in\mathcal H}l_f
\leq4D(g)$ by \eqref{eq: pruned overlap and strict parts}.
Adding \eqref{eq: pruned deficits} proves the claim.
\end{proof}

We now consider the case in which \eqref{eq: lower bound norm diagram}
cannot be applied to a $V$-colleague.

\begin{lemma}\label{lem: small V colleague}
Let $v$ be a $V$-colleague at scale $j$ with $|v|<L_j$.
Every $A$-diagram $f$ adjacent to $v$ satisfies
\eqref{eq: marking subsequent treatment}.
\end{lemma}

\begin{proof}
By \eqref{eq: lower bound norm diagram}, $I(v)$ meets an active
spot $s$ at scale $j$. Since $g$ is the central diagram of a
triad, $I(g)$ avoids the active spots at scale $k$. On the
other hand $I(v)\subseteq I(g)$. By
Section~\ref{subsec: admissible landscapes}, $s$ must therefore
have been included in $J_0(m)$ for some metaspin $m$ with
$j\leq i=k(m)<k$. We have $m\subseteq I(g)$ by
Lemma~\ref{lem: intersection with J2} applied to $g$.

Now $I(v)$ meets $J_0(m)$ and
$\ell_h(I(v),i)\leq |v|<L_j\leq L_{i+1}$. Item~1 of
Lemma~\ref{lem: geometric treatment} yields $I(v)\subseteq J_1(m)$.
By adjacency $I(t(f))$ meets $J_1(m)$. If this intersection
occurs through a gap diagram $q$, its extraction scale is less
than $j$, so that $I(q)\subseteq J_3(m)$ by \eqref{eq: old gap in J3}.
Since $I(q)$ meets $\mathcal A(f)$, we obtain in all cases
$I(f)\cap J_3(m)\ne\varnothing$.
\end{proof}

\subsection{Proof of Proposition~\ref{prop: cost of marked diagrams}}

Write $D=D(g)$. At each additional stop $v$ in passing from $P$
to $P^*$, the orders of the leaves of $P$ below $v$ add up to
$|v|$, counting auxiliary leaves with order zero. Thus the
contribution of all removed leaves to \eqref{eq: cost of marked diagrams}
is at most $\sum_{d\in\mathcal F}p_d$.

Next, let ${\color{black}u}\in P_{\mathrm{int}}\cap P^*$ be obtained at the
treatment of a metaspin $m$ with $k(m)=i$. Then
$p_{\color{black}u}=|{\color{black}u}|\geq L_{i+1}$ and $l_{\color{black}u}=L_i/2$, as shown
in Section~\ref{subsec: proofs diagrams triads}. Hence
$p_{\color{black}u}\leq2(p_{\color{black}u}-l_{\color{black}u})$, and their total cost is at most $2D$.
An internal incorporation which is itself the centre of a
triad is necessarily crowded, since $\beta\geq1/2$.

For any triad $t(f)\in P^*$ at scale $j$ we have
\begin{equation}\label{eq: cost triad centre}
    |t(f)|\leq p_f+2L_j\leq(1+2/\beta)p_f\leq5p_f.
\end{equation}
Thus Lemma~\ref{lem: fo and future costs} takes care of all
triads with $f\in\mathcal F\cup\mathcal H$.

Let $\mathcal B$ be the set of centres of the remaining triads
in $P_{\mathrm{nc}}\cap P^*$. For each $f\in\mathcal B$ there
is a fully overlapping diagram $d$ such that either $f$ is
adjacent to $d$, or $f$ is a descendant of a $V$-colleague
adjacent to $d$ and \eqref{eq: marking inside a V diagram}
holds. Indeed, a mark inherited from a proper ancestor would
have prevented $t(f)$ from being a leaf of $P$. In either case
$d\in\mathcal F$. To see this, the concatenation at which $d$
occurs is still expanded in the tree with leaves $P^*$, since
it is a proper ancestor of $t(f)$. If $d$ is an $A$-diagram, its
triad is stopped by full overlap. If $d$ is a $V$-diagram, we
stop at $d$ itself in passing to $P^*$.

In both cases, denoting the scales of $f,d$ by $j,s$,
respectively, we have
\[
    I(t(f))\cap I(t(d))\ne\varnothing,\qquad
    j\leq s,\qquad p_d\geq\beta L_s.
\]
Indeed, for an $A$-diagram $d$ the last inequality follows
from the elimination window and \eqref{eq: bounds reduced order}.
A $V$-diagram $d$ can occur only in the case of direct
adjacency, and then $|d|\geq L_s$ by
Lemma~\ref{lem: small V colleague}, since $f\notin\mathcal H$.

We can now treat both cases at once. Since each gap has order
less than $L_j$, we have
\[
    |t(f)|< L_{j+1}+2L_j\leq4L_s\leq8p_d,\qquad
    |t(d)|\leq5p_d,
\]
where $t(d)=d$ in the $V$-case. Thus $\ell_p(I(t(f)))\leq16Kp_d$
and $\ell_p(I(t(d)))\leq10Kp_d$. For fixed $d$, all the
intervals $I(f)$ corresponding to this $d$ lie in the
$16Kp_d$-neighbourhood of $I(t(d))$. Consequently
\[
    \ell_p\bigg(\bigcup_{f\in\mathcal B}I(f)\bigg)
       \leq 42K\sum_{d\in\mathcal F}p_d.
\]
Since the centres $f\in\mathcal B$ are distinct leaves of $Q$,
their total physical length exceeds the length of their union
by at most $R_Q$. Hence
\begin{align*}
    \sum_{f\in\mathcal B}|t(f)|
    &\leq 5\sum_{f\in\mathcal B}p_f
     \leq5\bigg(D+\sum_{f\in\mathcal B}\ell_p(I(f))\bigg)\\
    &\leq5\bigg(D+R_Q+42K\sum_{d\in\mathcal F}p_d\bigg)
     \leq C_K D.
\end{align*}
In the second inequality we used \eqref{eq: pruned deficits}.
Combining the estimates and using $\ell_h(I(g),k)>\beta|g|$
proves \eqref{eq: cost by deficit}.
\hfill$\square$

 \section{Bounding Matrix Elements}
\label{sec: bounding matrix elements}

Let $t=(g,g',g'')\in\mathcal T^{(k)}$ for some $k\geq0$ and
assume that $g$ is non-crowded. Our aim is to bound $|v(g)|$
in terms of the factors $R(t(f))$ associated with certain
descendants $f$ of $g$. We will then reduce the proof of
\eqref{eq: class probability II} to estimating the probability
that a product of such factors, including $|R(t)|$, is large.

There are two issues to be addressed. First, we want to retain
in this product precisely the denominators for which we have
determined integration variables in
Section~\ref{sec: determining integration variables}. This will
be achieved by expanding the vertices of the tree $\tree_P$
introduced in Section~\ref{sec: cost of marked diagrams} into
their children, and using the inductive bounds at the leaves.
Second, we need to know how many different products we obtain
as $t$ varies over its equivalence class. For this we will use
the tree $\tree_{\mathrm{rel}}(g)$ of
Section~\ref{subsec: equivalence relation}.

We make the same assumptions as in
Proposition~\ref{prop: class probability I} and choose $\beta$
sufficiently close to one so that
$F(g)\leq |g|/2$ by Proposition~\ref{prop: cost of marked diagrams}.
We omit the scale superscripts on the coefficients.
In particular, for a gap diagram $q$ we write
$v(q)$ for its coefficient at its extraction scale $j(q)$.
As usual, we count different occurrences of the same diagram
or triad separately.

\subsection{Main Result}
\label{subsec: main bound on matrix elements}

We introduce the random variables
\begin{align}
    Y(g)&=
    \prod_{\substack{f\in\mathcal S_{\mathrm{pro}}(g)\\f\ne g}}
              |R(t(f))|,
        \label{eq: product Y diagram}\\
    \widehat Y(t)&=|R(t)|Y(g)
      =\prod_{f\in\mathcal S_{\mathrm{pro}}(g)}|R(t(f))|.
        \label{eq: product Y triad}
\end{align}
An empty product is equal to one. Recall the convention $t(g)=t$.
The product $Y(g)$ contains the factors coming from the
expansion of $v(g)$. The additional factor $|R(t)|$ in
$\widehat Y(t)$ comes from \eqref{eq: compact generator coefficient}
when we pass from $g$ to $t$.

\begin{proposition}\label{prop: bound on matrix elements}
On $\mathrm{NR}([g])$ we have
\begin{equation}\label{eq: bound on v by Y}
    |v(g)|\leq
    \frac{1}{g!}\delta^{\|g\|-|g|}\gamma^{|g|}
        \varepsilon^{-F(g)}Y(g).
\end{equation}
Moreover, on $\mathrm{NR}([t])$ we have
\begin{equation}\label{eq: bound on a by Y}
    |a(t)|\leq B(t)\varepsilon^{|g|-F(g)}\widehat Y(t)
             \leq B(t)\varepsilon^{|g|/2}\widehat Y(t).
\end{equation}
\end{proposition}

In particular, for a given $t$, a failure of
$\mathrm{NR}_{\mathrm{II}}(t)$ on $\mathrm{NR}([t])$ implies
\[
    \widehat Y(t)>\frac14\varepsilon^{-|g|/2}.
\]
In the last subsection we will show that it suffices to
consider at most $2^{|g|-1}$ products in taking the union over
the whole class $[t]$.

\subsection{Expansion of Vertices into Their Children}
\label{subsec: expansion into children}

Recall that the operators $V(f)$ and $A(s)$ associated with a
diagram $f$ and a triad $s$, respectively, are multiples of
single matrix units. Thus their norms are the absolute values
of the coefficients $v(f)$ and $a(s)$. It will be convenient
to divide out the weight $B_{\mathrm r}$ defined in
\eqref{eq: reduced inductive weight}. For a diagram or a triad
$z$, we set
\[
    X(z)=
    \begin{cases}
       |v(z)|/B_{\mathrm r}(z),&\text{if $z$ is a diagram},\\
       |a(z)|/B_{\mathrm r}(z),&\text{if $z$ is a triad}.
    \end{cases}
\]
For an empty gap we set $X(\varnothing)=1$.

\begin{lemma}\label{lem: expansion into children}
The following bounds hold.
\begin{enumerate}
    \item If $f$ is obtained by concatenation,
    $f=(f_0,(\zeta_1,t_1),\ldots,(\zeta_n,t_n))$, then
    \begin{equation}\label{eq: expanding a concatenation}
        X(f)\leq X(f_0)\prod_{i=1}^n X(t_i).
    \end{equation}
    \item If $f$ is carried over unchanged or obtained by
    re-expression, and $e$ is its diagram child, then
    \begin{equation}\label{eq: expanding a treatment}
        X(f)\leq X(e).
    \end{equation}
    \item If $s=(f,f',f'')$ is a triad with non-crowded central
    diagram, then
    \begin{equation}\label{eq: expanding a triad}
        X(s)\leq |R(s)|X(f)X(f')X(f'').
    \end{equation}
\end{enumerate}
\end{lemma}

\begin{proof}
Let us start with the first item. The choices $\zeta_1,\ldots,\zeta_n$
of left and right multiplication are part of the diagram $f$.
Thus, in the expansion of the nested commutator, the term
associated with $f$ consists of a single ordered product.
By \eqref{eq: bound coefficient V half scale},
\[
    |v(f)|\leq\frac{1}{n!}|v(f_0)|\prod_{i=1}^n|a(t_i)|.
\]
Both the order and the bare order add up at a concatenation,
and $f!=n!\,f_0!\prod_{i=1}^n t_i!$. Consequently,
\[
    B_{\mathrm r}(f)=
        \frac{1}{n!}B_{\mathrm r}(f_0)
                 \prod_{i=1}^n B_{\mathrm r}(t_i),
\]
which proves \eqref{eq: expanding a concatenation}.

For the second item, we have equality if $f$ is carried over
unchanged. In a re-expression, the labels $\alpha_i$ at the
incorporated metaspins are part of $f$. For this choice of
labels, \eqref{eq: coefficient V after treatment} gives
\[
    |v(f)|=|v(e)|\prod_i |b_i(e,\alpha_i)|\leq |v(e)|.
\]
Since the order, the bare order and the factorial are unchanged,
this yields \eqref{eq: expanding a treatment}.

Finally, let $s=(f,f',f'')$ be a triad at scale $j$. For a
nonempty gap diagram $q$ of $s$, we have
$E^{(j)}(q)=V^{(j(q))}(q)$ by
Section~\ref{sec: Hamiltonians}. Writing $\alpha(q)=(\sigma(q),\sigma(q))$
and $\alpha(s)=(\sigma,\tau)$, we thus have
\[
    \partial_f(E^{(j)}(q))
      =v(q)\big(
          \mathbf 1_{\{\sigma|_{I(q)}=\sigma(q)\}}
          -\mathbf 1_{\{\tau|_{I(q)}=\sigma(q)\}}\big)
\]
on the configurations specified by $\alpha(s)$. In particular,
the absolute value of this difference is bounded by $|v(q)|$.
Hence \eqref{eq: compact generator coefficient} yields
\[
    |a(s)|\leq |R(s)|\,|v(f)|\,|v(f')|\,|v(f'')|,
\]
with factors corresponding to empty gaps omitted. Since $f$
is non-crowded, $|s|=|f|+|f'|+|f''|$ and therefore
\[
    B_{\mathrm r}(s)=B_{\mathrm r}(f)
                     B_{\mathrm r}(f')B_{\mathrm r}(f'').
\]
This proves the third item.
\end{proof}

Notice that in each of the three expansions the labels of
the children have already been specified. In particular, no
sum over configurations is required in iterating the bounds
of Lemma~\ref{lem: expansion into children}.

\subsection{Proof of Proposition~\ref{prop: bound on matrix elements}}
\label{subsec: proof bound on matrix elements}

We use the tree $\tree_P$ with leaf set $P$ and denote its
vertex set by $\mathcal V(\tree_P)$. For a diagram or triad
vertex $z$ of this tree, let
\begin{align*}
    F_g(z)&=\sum_{\substack{q\in P_{\mathrm{nc}}\cup P_{\mathrm{int}}\\
                              q\text{ descendant of }z}}|q|,\\
    Y_g(z)&=\prod_{\substack{s\text{ triad descendant of }z\\
                              s\in\mathcal V(\tree_P)\backslash P}}|R(s)|.
\end{align*}
The subscript $g$ recalls that the pruning is performed with
respect to $g$ throughout. In particular, the marks are kept
fixed when passing to a descendant. Recall also that we
count $z$ among its own descendants.

We claim that, on $\mathrm{NR}([g])$, for every such $z$,
\begin{equation}\label{eq: estimate in the pruned tree}
    X(z)\leq\varepsilon^{-F_g(z)}Y_g(z).
\end{equation}
We first check the claim at the leaves. Every diagram in
$\tree_P$ is at a scale at most $k$, and every triad in
$\tree_P$ is at a scale strictly smaller than $k$. Their domains
are contained in $I(g)$. Hence the inductive bounds apply on
$\mathrm{NR}([g])$ by Lemma~\ref{lem: local induction and phases}.
We distinguish the following cases.
\begin{enumerate}
    \item For a diagram $z$ at scale zero, $z!=1$ and
    $\|z\|=|z|$. Hence $X(z)\leq1$ by
    \eqref{eq: initial coefficient bounds}.
    \item For a triad $z\in P$ with crowded central diagram,
    we have $X(z)\leq1/2$ by
    \eqref{eq: inductive bound A crowded}.
    \item For $z\in P_{\mathrm{nc}}\cup P_{\mathrm{int}}$ we
    use \eqref{eq: inductive bound A non crowded} and
    \eqref{eq: inductive bound V}, respectively. In either
    case,
    \[
        X(z)\leq B(z)/B_{\mathrm r}(z)=\varepsilon^{-|z|}.
    \]
\end{enumerate}
Since $Y_g(z)=1$ at a leaf, this proves
\eqref{eq: estimate in the pruned tree} in all three cases.
Auxiliary metaspin leaves have already been accounted for by
the factors $b_i$ in the proof of
\eqref{eq: expanding a treatment}.

Suppose next that $z$ is not a leaf and that the claim holds
for its diagram and triad children. Denote the collection of
these children by $\mathcal C(z)$. We have
\[
    F_g(z)=\sum_{u\in\mathcal C(z)}F_g(u),\qquad
    Y_g(z)=\bigg(\prod_{u\in\mathcal C(z)}Y_g(u)\bigg)
    \begin{cases}
        1,&\text{if $z$ is a diagram},\\
        |R(z)|,&\text{if $z$ is a triad}.
    \end{cases}
\]
In the second case the central diagram of $z$ is necessarily
non-crowded, since otherwise we would have stopped at $z$.
Applying Lemma~\ref{lem: expansion into children} gives
\eqref{eq: estimate in the pruned tree}.

At the root we have $F_g(g)=F(g)$. Moreover, the triads of
$\tree_P$ that are not leaves are precisely the $t(f)$ with
$f\in\mathcal S_{\mathrm{pro}}(g)$, $f\ne g$. Indeed, a marked
centre stops its triad, and every $A$-diagram below a stopped
vertex is marked, including those on the gap branches. Hence
$Y_g(g)=Y(g)$. This proves \eqref{eq: bound on v by Y}.

We now pass from $g$ to $t$. Since $I(g)\subseteq I(t)$,
$\mathrm{NR}([t])\subseteq\mathrm{NR}([g])$. On
$\mathrm{NR}([t])$ we also have
$X(g')\leq\varepsilon^{-|g'|}$ and
$X(g'')\leq\varepsilon^{-|g''|}$ by the inductive bounds at
the extraction scales, with equality for empty gaps. Applying
\eqref{eq: expanding a triad} once more, we obtain
\begin{align*}
    \frac{|a(t)|}{B(t)}
    &=\varepsilon^{|t|}X(t)\\
    &\leq\varepsilon^{|t|-|g'|-|g''|-F(g)}
             |R(t)|Y(g)
     =\varepsilon^{|g|-F(g)}\widehat Y(t).
\end{align*}
Here we used that $g$ is non-crowded. Notice that neither
$\mathrm{NR}_{\mathrm I}(t)$ nor $\mathrm{NR}_{\mathrm{II}}(t)$
has been used in this step. The second inequality
in \eqref{eq: bound on a by Y} follows from
Proposition~\ref{prop: cost of marked diagrams}. This concludes
the proof of Proposition~\ref{prop: bound on matrix elements}.
\hfill$\square$

\subsection{Dependence on the Equivalence Class}
\label{subsec: class dependence of Y}

We now let $t$ vary over its equivalence class $[t]$. The
following lemma concerns the number of distinct products as
functions of the disorder on the common event
$\mathrm{NR}([t])$. In particular, the choice of representatives
in the lemma is independent of the disorder.

\begin{lemma}\label{lem: number of denominator products}
Let $N(g)$ be the number of triad vertices of
$\tree_{\mathrm{rel}}(g)$. Then
\begin{enumerate}
    \item $|\mathcal S_{\mathrm{pro}}(g)|\leq 1+N(g)\leq |g|$,
    \item there exists a set $\mathcal U([t])\subseteq[t]$ with
    \[
        |\mathcal U([t])|\leq 2^{N(g)}\leq 2^{|g|-1}
    \]
    such that, for every $\widetilde t\in[t]$, there exists
    $s\in\mathcal U([t])$ with
    $\widehat Y(\widetilde t)=\widehat Y(s)$ on
    $\mathrm{NR}([t])$.
\end{enumerate}
\end{lemma}

\begin{proof}
We first verify that
\begin{equation}\label{eq: expanded triads are relevant}
    \{t(f):f\in\mathcal S_{\mathrm{pro}}(g),\ f\ne g\}
    \subseteq
    \{s:s\text{ is a triad vertex of }\tree_{\mathrm{rel}}(g)\}.
\end{equation}
Consider a concatenation giving rise to a diagram $f$ in
$\tree(g)$. Recall that relevance at this concatenation is
defined with respect to $\tree(f)$, whereas the marks are
determined with respect to $\tree(g)$. If a diagram is fully
overlapping as a descendant of $f$, the same witnesses show
that it is fully overlapping as a descendant of $g$. Adjacency
at the concatenation is unchanged. Thus each of the three
conditions for a triad to be irrelevant implies that its
centre is marked. Since the mark extends to all $A$-diagrams
descending from that triad, none of the triads omitted in
forming $\tree_{\mathrm{rel}}(g)$ occurs on the left of
\eqref{eq: expanded triads are relevant}. This proves the
first inequality in item~1.

To prove the second inequality it is enough to count the
leaves of $\tree_{\mathrm{rel}}(g)$. Let $p$ be their number.
The auxiliary metaspin leaves of $\tree_P$ do not occur in
$\tree_{\mathrm{rel}}(g)$.
In $\tree_{\mathrm{rel}}(g)$, a re-expression and an unchanged
passage between scales each have one child. At a concatenation
we keep at least the $V$-diagram, and at a triad we keep at
least its central diagram. Thus every leaf is a diagram at
scale zero, of order at least one. At every vertex
the sum of the orders of the retained children is at most
the order of the vertex. For a triad this uses the fact
that every triad in $\tree_{\mathrm{rel}}(g)$ has non-crowded
central diagram. Hence the orders of the leaves sum to at
most $|g|$, and $p\leq |g|$.

On the other hand, denoting by $d(z)$ the number of children
of a vertex in $\tree_{\mathrm{rel}}(g)$, we have
\[
    p-1=\sum_{z:\,d(z)\geq1}(d(z)-1),
\]
as is seen by counting the edges of the tree. At a
concatenation $d(z)-1$ is precisely the number of retained
triads among the children of $z$. Each triad is the child
of exactly one concatenation. Thus $N(g)\leq p-1$, which
proves item~1. In particular, we do not need a bound on the
number of passages between scales at which a diagram is
carried over unchanged.

Let us now prove item~2. Enumerate the triad vertices of
$\tree_{\mathrm{rel}}(g)$ as $s_1,\ldots,s_{N(g)}$. For
$\widetilde t\in[t]$, write $\widetilde g=\mathsf c(\widetilde t)$
and denote the corresponding vertices of
$\tree_{\mathrm{rel}}(\widetilde g)$ by
$\widetilde s_1,\ldots,\widetilde s_{N(g)}$, using the
identification of Section~\ref{subsec: equivalence relation}.
Let $J(\widetilde t)$ consist of the indices $i$ for which
$\mathsf c(\widetilde s_i)\in\mathcal S_{\mathrm{pro}}(\widetilde g)$.
By \eqref{eq: expanded triads are relevant} and
\eqref{eq: class denominator invariance}, we have
\[
    \widehat Y(\widetilde t)
      =|R(\widetilde t)|\prod_{i\in J(\widetilde t)}|R(\widetilde s_i)|
      =|R(t)|\prod_{i\in J(\widetilde t)}|R(s_i)|.
\]
For each of the at most $2^{N(g)}$ sets $J(\widetilde t)$
which occur, choose one $\widetilde t\in[t]$ giving rise to
it. The set of these representatives has the desired properties.
\end{proof}

Combining Proposition~\ref{prop: bound on matrix elements} and
Lemma~\ref{lem: number of denominator products} with
\eqref{eq: NR II}, we obtain the inclusion
\begin{equation}\label{eq: reduction of class resonance II}
\begin{split}
    &\mathrm{NR}([t])\cap
       \bigcup_{\widetilde t\in[t]}
            \mathrm{NR}_{\mathrm{II}}(\widetilde t)^c\\
    &\qquad\subseteq
       \bigcup_{s\in\mathcal U([t])}
       \left(\mathrm{NR}([t])\cap
       \left\{\widehat Y(s)>\tfrac14\varepsilon^{-|g|/2}\right\}\right).
\end{split}
\end{equation}
Indeed, if $\widetilde t$ gives rise to a resonance on the
left hand side, then
$\widehat Y(\widetilde t)>\tfrac14\varepsilon^{-|g|/2}$,
since $|\mathsf c(\widetilde t)|=|g|$. The same inequality
holds for the representative $s$ supplied by the lemma.
We have divided by $B(\widetilde t)$ separately for each
$\widetilde t$, so that no invariance of the bare order or
the factorial is needed.

It is useful here to have chosen a representative for each
subset which actually occurs. In estimating a term on the
right hand side of \eqref{eq: reduction of class resonance II},
we can thus apply Proposition~\ref{prop: six group assignment}
to the diagram $\mathsf c(s)$ giving rise to the product.
We do not need the marks or the choice of integration variables
to be the same throughout the class.

\section{Probability of Resonances of Type II}
\label{sec: probability of resonances II}

We now prove the second of the two estimates stated in
Section~\ref{subsec: probability of resonances}. We keep the
sequence of landscapes fixed and use the original product law
of the disorder.

\begin{proposition}\label{prop: class probability II}
Let $K>2$, let $\beta$ be sufficiently close to one, depending
on $K$, and assume that
\begin{equation}\label{eq: choice of a for II}
    0<a<\textcolor{black}{\frac{1}{24K}}.
\end{equation}
For $\varepsilon,\delta$ sufficiently small and $\gamma$
sufficiently small for given $\varepsilon,\delta$, there exists
$c>0$ such that, for every $k\geq0$ and every
$t\in\mathcal T^{(k)}$,
\begin{equation}\label{eq: probability II conclusion}
    \Proba\bigg(\mathrm{NR}([t])\cap
        \bigcup_{\widetilde t\in[t]}
        \mathrm{NR}_{\mathrm{II}}(\widetilde t)^c\bigg)
        \leq\varepsilon^{c|t|}.
\end{equation}
The constant $c$ is independent of the scale, the landscape
and the volume.
\end{proposition}

Fix a class $[t]$ in $\mathcal T^{(k)}$. If the central diagram of $t$ is crowded,
the left-hand side of \eqref{eq: probability II conclusion}
vanishes by definition. We may thus assume that the central
diagram of every member of $[t]$ is non-crowded. Let $t=(g,g',g'')$ be any member of the class. We take
$\beta$ sufficiently close to one that $F(g)\leq |g|/2$
by Proposition~\ref{prop: cost of marked diagrams}.

By
\eqref{eq: reduction of class resonance II}, it remains to
estimate a fractional moment of
\[
    \widehat Y(t)=
       \prod_{f\in\mathcal S_{\mathrm{pro}}(g)}|R(t(f))|
\]
on $\mathrm{NR}([t])$. Recall that $t(g)=t$. We will first
estimate the integral of a single factor with respect to any
one of its admissible variables. We will then use
Proposition~\ref{prop: six group assignment} to perform these
integrations successively within each of the six sets.

\subsection{Integration of a single factor}
\label{subsec: integration of a single factor}

For a triad $s$ at any scale, put
\begin{equation}\label{eq: local factor R}
    Z(s)=
    \begin{cases}
        |R(s)|,&\text{on }\mathrm{NR}([s]),\\
        0,&\text{otherwise}.
    \end{cases}
\end{equation}
Both the event in this definition and the truncated energy
differences entering $R(s)$ depend only on $\theta|_{I(s)}$,
by Lemmas~\ref{lem: locality disorder}
and~\ref{lem: local induction and phases}. Thus $Z(s)$ is
unchanged when we vary any of the remaining coordinates.

Let $r_B$ be an admissible integration variable for the central
diagram of $s$. As in Section~\ref{subsubsec: variation of a truncated gap},
we set $\ell_B=0$ if $B$ is a single site and
$\ell_B=L_{k(m)}$ if $B=J_3(m)$. We write $d=d(B)$
and denote by
\[
    \textcolor{black}{\mathrm{d}\mu_B(r)=d\cdot r^{d-1}\,\mathrm{d}r},\qquad 0<r\leq1,
\]
the conditional law of $r_B$ given the angular variables and all
coordinates outside $\Theta(B)$, see \eqref{eq: radial law}.

In the following lemma, the factor $6$ in the exponent comes
from the application of H\"older's inequality to the six sets
of Proposition~\ref{prop: six group assignment}. A further
factor $3$ will come from the three energy differences in
each denominator product. We take $\alpha\leq1/19$ so that
$18\alpha$ stays bounded away from one.

\begin{lemma}\label{lem: one factor fractional moment}
There exists a constant $C$ such that, uniformly in the variables
kept fixed and in $0<\alpha\leq1/19$,
\begin{equation}\label{eq: one factor fractional moment}
    \int_0^1 Z(s)^{6\alpha}\,d\mu_B(r_B)
       \leq C d\,\varepsilon^{-18\alpha a\ell_B}.
\end{equation}
\end{lemma}

\begin{proof}
Let $\mathscr S$ be the set of values of $r_B$ for which
$\mathrm{NR}([s])$ holds, and let $\Delta$ be any of the
truncated energy differences occurring in \eqref{eq: denominator operators 1 and 2}
for $s$. We first show that
\begin{equation}\label{eq: one difference fractional moment}
    \int_{\mathscr S}|\Delta|^{-18\alpha}\,d\mu_B(r_B)
        \leq C d\,\varepsilon^{-18\alpha a\ell_B}.
\end{equation}
Indeed, put $f(r)=\varepsilon^{-a\ell_B}\Delta(r)$ on
$\mathscr S$. By \eqref{eq: radial separation},
\[
    |f(r')-f(r)|\geq\tfrac12|r'-r|,
    \qquad r,r'\in\mathscr S.
\]
On the part of $\mathscr S$ where $|f|>1$ we bound
$|f|^{-18\alpha}$ by one. On the remaining part we apply
Lemma~\ref{lem: integration on a subset} with $n=1$, $T=1$
and $b=2$. We obtain
\[
    \int_{\mathscr S}|f(r)|^{-18\alpha}\,d\mu_B(r)
       \leq 1+2d\int_{-1}^1 |u|^{-18\alpha}\,du
       \leq C d,
\]
which proves \eqref{eq: one difference fractional moment}.
We used the estimate between any two points of $\mathscr S$,
so there is no need to decompose $\mathscr S$ into intervals.
Notice also that the loss associated with a metaspin is raised
to the same power as the inverse energy difference. This is
the reason for rescaling $\Delta$ before performing the integral.

Each product $D_j(s)$ in use consists of three factors
$\Delta_1,\Delta_2,\Delta_3$, some of which may be equal to
one. By H\"older's inequality,
\[
    \int_{\mathscr S}|D_j(s)|^{-6\alpha}\,d\mu_B
    \leq\prod_{i=1}^3
       \left(\int_{\mathscr S}|\Delta_i|^{-18\alpha}
                     \,d\mu_B\right)^{1/3}
    \leq C d\,\varepsilon^{-18\alpha a\ell_B}.
\]
Since $6\alpha\leq1$, the claim follows from
\eqref{eq: denominator operator} and
$(x+y)^{6\alpha}\leq x^{6\alpha}+y^{6\alpha}$ for $x,y\geq0$.
\end{proof}

\subsection{Integration of the product}
\label{subsec: integration of the product}

\begin{lemma}\label{lem: fractional moment of Y}
There exists a constant $C$ such that, uniformly in $t$ as
above and in $0<\alpha\leq1/19$,
\begin{equation}\label{eq: fractional moment of Y}
    \E\left(\mathbf 1_{\mathrm{NR}([t])}\,
                  \widehat Y(t)^\alpha\right)
       \leq C^{|g|}\varepsilon^{-\textcolor{black}{12\alpha aK}|g|}.
\end{equation}
\end{lemma}

\begin{proof}
We first distribute the non-resonance conditions among the
factors of the product. This step is useful since the event
$\mathrm{NR}([t])$ itself may depend on all the variables
with respect to which we intend to integrate. For every $f\in\mathcal S_{\mathrm{pro}}(g)$
the scale of $t(f)$ is at most $k$ and $I(t(f))\subseteq I(t)$.
Hence, by \eqref{eq: preceding local good event},
\[
    \mathrm{NR}([t])\subseteq\mathrm{NR}([t(f)]).
\]
Since $g$ itself occurs in the product, we have the identity
\begin{equation}\label{eq: local indicators in product}
    \mathbf 1_{\mathrm{NR}([t])}\,\widehat Y(t)^\alpha
       =\prod_{f\in\mathcal S_{\mathrm{pro}}(g)} Z(t(f))^\alpha,
\end{equation}
where the left-hand side is understood to be zero outside
$\mathrm{NR}([t])$. Thus, when we integrate one factor, the
conditions needed to estimate each of the other factors will
still be present.

Using the partition of Proposition~\ref{prop: six group assignment}
and H\"older's inequality, we find
\begin{equation}\label{eq: Holder six groups II}
    \E\left(\mathbf 1_{\mathrm{NR}([t])}\,
                       \widehat Y(t)^\alpha\right)
    \leq \prod_{j=1}^6
       \left(\E\left(
          \prod_{f\in\mathcal S'_j(g)} Z(t(f))^{6\alpha}
                \right)\right)^{1/6}.
\end{equation}
Fix a nonempty set in this partition. Denote its elements,
in the order given by the proposition, by $f_1,\ldots,f_n$.
Write
$s_i=t(f_i)$ and let $B_1,\ldots,B_n$ be the corresponding
intervals. In either of the two orderings we have
\begin{equation}\label{eq: no dependence on later variables}
    B_i\cap I(s_l)=\varnothing,\qquad 1\leq l<i\leq n.
\end{equation}
In particular the $B_i$ are disjoint, since
$B_l\subseteq I(f_l)\subseteq I(s_l)$.

We fix the angular variables of all $\Theta(B_i)$ and every
coordinate of $\theta$ that belongs to none of these vectors.
This includes the amplitudes of intervals meeting several $B_i$.
By \eqref{eq: radial law} the conditional
law of $r_{B_1},\ldots,r_{B_n}$ is the product of the measures
$\mu_{B_i}$. We start by integrating with respect to $r_{B_n}$.
By \eqref{eq: no dependence on later variables}, all factors
except the last one, including their indicators, are constant
as functions of this variable. Hence Lemma~\ref{lem: one factor fractional moment}
yields
\[
    \int_0^1\prod_{i=1}^n Z(s_i)^{6\alpha}\,d\mu_{B_n}(r_{B_n})
    \leq C d(B_n)\,\varepsilon^{-18\alpha a\ell_{B_n}}
              \prod_{i=1}^{n-1} Z(s_i)^{6\alpha}.
\]
The same argument now applies to $r_{B_{n-1}}$, and so on.
After integration over the remaining variables, we obtain
\begin{equation}\label{eq: product within one group}
    \E\left(\prod_{i=1}^n Z(s_i)^{6\alpha}\right)
    \leq\left(\prod_{i=1}^n C d(B_i)\right)
        \varepsilon^{-18\alpha a\sum_{i=1}^n\ell_{B_i}}.
\end{equation}

It remains to estimate the two factors on the right-hand side.
All the $B_i$ are contained in $I(g)$, including the interval
assigned to $g$ itself if it belongs to this set. By disjointness
and \eqref{eq: physical length bound diagrams},
\[
    \sum_{i=1}^n \ell_p(B_i)\leq\ell_p(I(g))\leq 2K|g|.
\]
By \eqref{eq: dilation coordinates}, $d(B_i)\leq 2\ell_p(B_i)^2$.
Since $q\leq 2^q$ for every integer $q\geq1$, we obtain, taking
$C\geq1$,
\[
    \prod_{i=1}^n C d(B_i)
    \leq (2C)^n 4^{\sum_i\ell_p(B_i)}
    \leq (8C)^{2K|g|}.
\]

To estimate the loss in powers of $\varepsilon$, let
$B_i=J_3(m)$. \begin{MBLred}
At least one side of all four collars is full by Section~\ref{subsec: construction collars}. The first three layers on this side each have physical length at least $L_{k(m)+1}$. Thus $\ell_p(B_i)\geq3L_{k(m)+1}\geq3\ell_{B_i}$.
\end{MBLred}
For a single site $\ell_{B_i}=0$. We conclude that
\[
    \sum_{i=1}^n\ell_{B_i}\leq\textcolor{black}{\frac13\sum_{i=1}^n\ell_p(B_i)\leq\frac{2K}3|g|}.
\]
Inserting these estimates in \eqref{eq: product within one group}
gives the same upper bound $C_K^{|g|}\varepsilon^{-\textcolor{black}{12\alpha aK}|g|}$
for each of the six expectations in \eqref{eq: Holder six groups II}.
The six powers $1/6$ in that estimate add up to one.
This proves the lemma.
\end{proof}

\subsection{Proof of Proposition~\ref{prop: class probability II}}

We use the set $\mathcal U([t])$ of representatives given by
Lemma~\ref{lem: number of denominator products}. Recall from
\eqref{eq: reduction of class resonance II} that, if the
condition of type II fails for some member of $[t]$ on
$\mathrm{NR}([t])$, then
\[
     \widehat Y(s)>\tfrac14\varepsilon^{-|g|/2}
     \qquad\text{for some }s\in\mathcal U([t]).
\]
Since $\mathrm{NR}([s])=\mathrm{NR}([t])$ for every such $s$,
we obtain by Markov's inequality, for $0<\alpha\leq1/19$,
\begin{align*}
    &\Proba\bigg(\mathrm{NR}([t])\cap
        \bigcup_{\widetilde t\in[t]}
        \mathrm{NR}_{\mathrm{II}}(\widetilde t)^c\bigg)\\
    &\qquad\leq 4^\alpha\varepsilon^{\alpha|g|/2}
        \sum_{s\in\mathcal U([t])}
        \E\left(\mathbf 1_{\mathrm{NR}([s])}\,\widehat Y(s)^\alpha\right)\\
    &\qquad\leq C^{|g|}
             \varepsilon^{\alpha(1/2-\textcolor{black}{12aK})|g|}.
\end{align*}
Here we used $|\mathcal U([t])|\leq 2^{|g|-1}$,
$|\mathsf c(s)|=|g|$ and Lemma~\ref{lem: fractional moment of Y}
applied separately to each representative. In particular, the
partition into six sets and the integration variables may
depend on the representative.

We take $\alpha=1/19$. By \eqref{eq: choice of a for II} the
exponent is positive. Taking $\varepsilon$ sufficiently small,
we can absorb $C^{|g|}$ at the expense of half this exponent.
Finally, each gap diagram has order less than $L_k\leq |g|$,
so that $|t|\leq3|g|$. This gives \eqref{eq: class probability II}
with, for instance,
\[
    c=\frac{1/2-\textcolor{black}{12aK}}{114}.
\]
Together with Proposition~\ref{prop: class probability I} this
proves both estimates of Section~\ref{subsec: probability of resonances},
with the smaller of the two constants $c$.
\hfill$\square$

\section{Counting Equivalence Classes of Diagrams}
\label{sec: counting equivalence classes}

We fix an admissible sequence of landscapes and assume
\eqref{eq: beta counting} and $K>2$. We use the equivalence
relation of Section~\ref{subsec: equivalence relation}. Recall
that the order, the domain and the label of a diagram or a
triad are class functions. In particular, the following
quantities are well defined for $x\in\Lambda_L$ and $w\geq1$.
\begin{align*}
    \widehat N(x,j,w)
      &=\big|\{[g]:g\in\mathcal G^{(j)},\
                     \min I(g)=x,\ |g|=w\}\big|,\\
    \widehat N^{\mathrm T}(x,k,w)
      &=\big|\{[t]:t\in\mathcal T^{(k)},\
              \mathsf c(t)\text{ non-crowded},\
              \min I(t)=x,\ |t|=w\}\big|.
\end{align*}
Here $j\in\frac12\Z_{\geq0}$, $k\in\Z_{\geq0}$ and $w$
is real.

\begin{proposition}\label{prop: counting equivalence classes}
There exists a constant $C$, depending only on $\beta$ and $K$,
such that
\begin{equation}\label{eq: class counts fixed order}
    \widehat N(x,j,w)\leq C^w,\qquad
    \widehat N^{\mathrm T}(x,k,w)\leq C^w.
\end{equation}
Moreover, including also triads with crowded central diagram,
we have
\begin{equation}\label{eq: all triad classes at a scale}
    \big|\{[t]:t\in\mathcal T^{(k)},\ x\in I(t)\}\big|
        \leq C^{L_k}.
\end{equation}
\end{proposition}

The last estimate is the one we will use in summing the
probabilities in \eqref{eq: class probability I} and
\eqref{eq: class probability II}. For the induction, however,
it is important to distinguish between the orders of the
different triads.

There are two differences with the counting problem of
Section~\ref{subsec: counting diagrams}. First, we have no
factor $1/g!$ at our disposal. We will use the fact that the
positions of the relevant colleagues in a concatenation are
strongly constrained. Second, we have to count at fixed order
rather than at fixed bare order. Here we use that every triad
whose class we need to specify in a concatenation has a
non-crowded central diagram. Its order is thus the sum of the
orders of its three constituents. We will see that the same
auxiliary weight as in Section~\ref{subsec: counting diagrams}
can be used to deal with the re-expressions at metaspins.

\subsection{Possible values of the order}

Since orders need not be integers, we first give a bound on the
number of their possible values. \textcolor{black}{Denote by $\mathcal W(u)$
the set of all $w\in[0,u]$ such that there exists a diagram or
a triad of order $w$ at some scale. We include the empty diagram,
of order zero.}

\begin{lemma}\label{lem: possible orders for classes}
For $u\geq1$ we have
\[
    |\mathcal W(u)|\leq\exp\big(C(1+\log u)^2\big).
\]
In particular, $|\mathcal W(4L_k)|\leq\exp(C(k+1)^2)$.
\end{lemma}

\begin{proof}
Every order is a sum, with repetitions, of numbers in the set
\[
    \{1\}\ \cup\ \{\tfrac12 L_i,\ \beta L_i:i\geq0\}.
\]
Indeed, this holds at scale zero. In a concatenation we add
orders, and a re-expression leaves the order unchanged. In
forming a triad, the only additional operation is the replacement
of the order of a crowded centre by
$\max\{\ell_h(I(g),k),\beta L_k\}$. The assertion follows
from the definition \eqref{eq: hybrid length} of the hybrid
length.

Since $L_i=(1+\beta)^i$, at most $C(1+\log u)$ of these
numbers are at most $u$. Each occurs with multiplicity at most
$Cu$, since each is at least $\min\{1/2,\beta\}$. This gives at
most $(1+Cu)^{C(1+\log u)}$ possibilities, as claimed.
\end{proof}

\subsection{From diagrams to triads}

Let $P_j(g)$ and $P_k^{\mathrm T}(t)$ be as in
Section~\ref{subsec: counting diagrams}. They are class functions,
since for the gap diagrams the extraction scales are part of
the definition of equivalence. Fix $D>0$ large enough that
\begin{equation}\label{eq: D for class counting}
    Dc\geq K\log 4+1,
\end{equation}
with $c$ as in \eqref{eq: counting treatment}. We denote by
$M(x,j,w)$ and $M^{\mathrm T}(x,k,w)$ the weighted versions of
$\widehat N(x,j,w)$ and $\widehat N^{\mathrm T}(x,k,w)$, counting
a diagram class with weight $\exp(DP_j(g))$ and a triad class
with weight $\exp(DP_k^{\mathrm T}(t))$.

We will construct a bounded non-decreasing sequence $(B_j)$
such that
\begin{equation}\label{eq: induction for diagram classes}
    M(x,j,w)\leq B_j^w.
\end{equation}
We use $C$ for constants depending only on $\beta$ and $K$
which may change from one occurrence to the next.

\begin{lemma}\label{lem: from diagram classes to triad classes}
Assume \eqref{eq: induction for diagram classes} up to and
including scale $k$. Then
\begin{equation}\label{eq: induction for triad classes}
    M^{\mathrm T}(x,k,w)\leq e^{C(k+1)^2}B_k^w.
\end{equation}
\end{lemma}

\begin{proof}
Let $t=(g,g',g'')$ be one of the triads under consideration.
We specify the orders and the left endpoints of the three
diagrams and, for each nonempty gap, its extraction scale.
An order zero specifies an empty gap. Each order is less
than $4L_k$, and the left endpoints belong to $I(t)$, whose
physical length is at most $8KL_k$ by
\eqref{eq: bound on order triads} and \eqref{eq: physical length triads}.
There are at most $k$ possible extraction scales for each
nonempty gap. By Lemma~\ref{lem: possible orders for classes},
the number of choices of these parameters is at most
$e^{C(k+1)^2}$.

For fixed parameters the classes of the three diagrams
determine $[t]$. The weight of $[t]$ is the product of their
weights. Summing independently over the three classes, and
using the induction hypothesis, we obtain the bound
\[
    B_k^{|g|+|g'|+|g''|}=B_k^w,
\]
since $g$ is non-crowded. This proves the lemma.
\end{proof}

\subsection{Positions and labels of the colleagues}

Let $G=(g_0,(\zeta_1,t_1),\ldots,(\zeta_n,t_n))$ be obtained
by concatenation at scale $k+\frac12$, with $n\geq1$.
Write $t_0=g_0$ and let
\[
    0=i_0<i_1<\cdots<i_m\leq n
\]
be the indices of the relevant colleagues. For $1\leq b\leq m$,
put $x_b=\min I(t_{i_b})$.

\begin{lemma}\label{lem: positions of relevant triads}
For each $2\leq b\leq m$, either $x_b<x_a$ for every $1\leq a<b$
or $x_b>x_a$ for every $1\leq a<b$.
\end{lemma}

\begin{proof}
By \eqref{eq: locality constraint diagrams}, the union
$U=\bigcup_{0\leq i<i_b}I(t_i)$ is an interval. The central
diagram of $t_{i_b}$ is not fully overlapping in $\tree(G)$.
In particular its domain cannot be contained in $U$. Indeed,
each point of $U$ belongs to the domain of $g_0$ or of a
diagram child of one of the preceding triads, and all these
diagrams are in branches distinct from that of $t_{i_b}$.

Thus $I(t_{i_b})$ extends to the left or to the right of $U$.
In the first case we have the first alternative. In the second
case its right endpoint is larger than those of all the
preceding relevant triads. The same holds for the left endpoints.
Indeed, otherwise $I(t_{i_b})$ would contain the domain of
a preceding relevant triad, making its centre fully overlapping
by the same argument. We have excluded $g_0$ from this comparison
since it may be fully overlapping.
\end{proof}

We record how much information is needed in addition to the
classes of the relevant colleagues. Write
\[
    w=|G|,\qquad b_{\mathrm{irr}}=
       \sum_{i:\,t_i\ {\rm irrelevant}}|t_i|
        =w-\sum_{a=0}^m |t_{i_a}|.
\]
Recall the set $E(G)$ defined in
\eqref{eq: irrelevant region and overlap}. Given $w$, the
number $n$, the orientations, the relevant indices and the
corresponding classes, it suffices to specify $E(G)$ and the
restriction of $\alpha(G)$ to $E(G)$. Indeed, taking the union
of $E(G)$ with the domains of the relevant colleagues gives
$I(G)$, and intersecting $E(G)$ with the union of these domains
gives $O(G)$. Outside
$E(G)$ only the relevant matrix units enter the product, in
the order prescribed by their indices and orientations.
Consequently, for fixed $E(G)$ the number of choices of the
remaining label is at most
\begin{equation}\label{eq: class labels on E}
    4^{\ell_p(E(G))}\leq 4^{2K b_{\mathrm{irr}}},
\end{equation}
by \eqref{eq: physical length triads}.

We will also need to estimate the contribution of the irrelevant
triads to the auxiliary weight. By \eqref{eq: counting F},
\eqref{eq: counting P} and \eqref{eq: bound length of I},
$P_j(f)\leq (1+d\beta)|f|$. For a crowded centre $f$ at scale
$k$ we have $|f|<L_{k+1}$ and $|f|_{\mathrm r}\geq\beta L_k$.
Hence, for every triad $s$ at scale $k$,
\[
    P_k^{\mathrm T}(s)\leq A|s|,\qquad
    A=(1+d\beta)(1+\beta)/\beta .
\]
It follows from \eqref{eq: counting concatenation} that
\begin{equation}\label{eq: relevant weight for classes}
    P_{k+\frac12}(G)
       \leq P_k(g_0)+\sum_{a=1}^m P_k^{\mathrm T}(t_{i_a})
                         +A b_{\mathrm{irr}}.
\end{equation}
In particular, we will not have to sum over the classes of the
irrelevant triads, even when counting with the auxiliary weight.

\subsection{Proof of Proposition~\ref{prop: counting equivalence classes}}

At scale zero there are at most $4^w$ diagrams with given left
endpoint and order $w$, and $P_0(g)=(1+d\beta)w$. We choose
\[
    B_0\geq\max\{4e^{D(1+d\beta)},\,4^{2K}e^{DA}\}.
\]
The second term will be used to absorb both
\eqref{eq: class labels on E} and the last term of
\eqref{eq: relevant weight for classes}.

\medskip \noindent\textbf{From scale $k$ to scale $k+\frac12$.}
Assume \eqref{eq: induction for diagram classes} through scale
$k$. The contribution of classes carried over unchanged is
bounded by $B_k^w$. We now count the classes of concatenations
$G$ as above with $\min I(G)=x$ and $|G|=w$. Fix $n\geq1$.
Since each triad has order at least $\beta L_k$,
\begin{equation}\label{eq: number of colleagues in class}
    n\leq w/(\beta L_k).
\end{equation}
We first bound the number of choices of the following data.

\begin{enumerate}
    \item The orientations and the set of relevant indices
    give at most $4^n$ choices. We also specify the orders of
    all $n$ triads, allowing at most $e^{Cn(k+1)^2}$ choices by
    Lemma~\ref{lem: possible orders for classes}. This fixes
    $|g_0|=w-\sum_{i=1}^n |t_i|$. The individual orders of
    irrelevant triads need not be class functions. Specifying
    them can only result in an overcount.

    \item All left endpoints belong to the interval starting
    at $x$ of length $M_0=\lceil 2Kw\rceil$, by
    \eqref{eq: physical length bound diagrams}. We have at most
    $M_0$ choices for $\min I(g_0)$. For $x_1,\ldots,x_m$
    there are at most $2^m\binom{M_0}{m}$ choices. Indeed,
    after choosing the set of $m$ points, we can recover their
    order by successively taking either the smallest or the
    largest remaining point, starting with $x_m$, by
    Lemma~\ref{lem: positions of relevant triads}.

    \item The set $E(G)$ has at most $n-m$ connected components.
    A component $[u,v]$ is specified by the two cuts $u,v+1$.
    Thus we have at most $\sum_{p=0}^{n-m}\binom{M_0+1}{2p}$
    choices, including the empty set.
\end{enumerate}

The product of these bounds is at most
\begin{equation}\label{eq: data for counting classes}
    e^{Cn(k+1)^2}\left(\frac{Cw}{n}\right)^{4n}.
\end{equation}
Indeed, setting $z=\beta n/w\leq1$, we have
\[
    \sum_{r=0}^{2n}\binom{M_0+1}{r}
      \leq z^{-2n}(1+z)^{M_0+1}
      \leq (Cw/n)^{2n}.
\]
For the choice of the $m$ points we use the same estimate
with $n$ in place of $2n$ in the upper limit and in the
exponent of $z^{-1}$. Finally $M_0\leq(Cw/n)^n$ since
$n\leq 2^n$ and $w/n\geq\beta$.

For fixed data we sum over the classes of $g_0$ and the
relevant triads, and over the label on $E(G)$. By
\eqref{eq: class labels on E}, \eqref{eq: relevant weight for classes}
and Lemma~\ref{lem: from diagram classes to triad classes},
this gives at most
\[
    \big(4^{2K}e^{DA}\big)^{b_{\mathrm{irr}}}
       B_k^{|g_0|}
       \prod_{a=1}^m\big(e^{C(k+1)^2} B_k^{|t_{i_a}|}\big)
    \leq e^{Cn(k+1)^2}B_k^w.
\]
Here we used the choice of $B_0$ and monotonicity of $B_j$.
Combining this with \eqref{eq: data for counting classes} gives
\[
    \frac{M(x,k+\frac12,w)}{B_k^w}
       \leq 1+\sum_{1\leq n\leq w/(\beta L_k)}
            e^{Cn(k+1)^2}\left(\frac{Cw}{n}\right)^{4n}.
\]
Putting $u=\beta n L_k/w\in(0,1]$ and using
$u\log(1/u)\leq1/e$, we get
\[
    Cn(k+1)^2+4n\log(Cw/n)
         \leq C'\frac{(k+1)^2}{L_k}\,w.
\]
Since $1+w/(\beta L_k)\leq\exp(w/(\beta L_k))$, we may take
\begin{equation}\label{eq: class counting half step}
    B_{k+\frac12}=B_k\exp\left(C\frac{(k+1)^2}{L_k}\right).
\end{equation}

\medskip \noindent\textbf{From scale $k+\frac12$ to scale $k+1$.}
Fix a precursor class $[g]$. The list of newly created metaspins
$m_1,\ldots,m_q$ at which $g$ is re-expressed is determined
by $I(g)$ and the landscape. Each choice of the labels
$\alpha_1,\ldots,\alpha_q$ gives at most one class, independently
of the representative of $[g]$. Hence, if $q\geq1$, by
\eqref{eq: counting treatment} and \eqref{eq: D for class counting},
\[
    \sum_{[g_\alpha]\text{ from }[g]} e^{DP_{k+1}(g_\alpha)}
       \leq 4^{KqL_k}e^{-DcqL_k} e^{DP_{k+\frac12}(g)}
       \leq e^{-L_k} e^{DP_{k+\frac12}(g)}.
\]
The order is unchanged. If $\min I(g_\alpha)=x$, then
$x\leq\min I(g)\leq x+KL_k$, since every incorporated
metaspin meets $I(g)$. Including also the classes carried
over unchanged, we obtain
\[
    M(x,k+1,w)
      \leq B_{k+\frac12}^w\big(1+(KL_k+1)e^{-L_k}\big).
\]
Every diagram has order at least one, as is seen by following
the $V$-diagram at each concatenation down to scale zero.
Thus we may take $B_{k+1}=B_{k+\frac12}(1+(KL_k+1)e^{-L_k})$.
Together with \eqref{eq: class counting half step} and
\[
    \sum_{k\geq0}\left(\frac{(k+1)^2}{L_k}
                     +(KL_k+1)e^{-L_k}\right)<\infty,
\]
this proves \eqref{eq: induction for diagram classes} with
$\sup_j B_j<\infty$.

\medskip \noindent\textbf{Conclusion.}
The weights are at least one. Thus the first bound in
\eqref{eq: class counts fixed order} follows at once. For the
second one we apply \eqref{eq: induction for triad classes}
and use $(k+1)^2\leq C L_k\leq Cw$ for a triad with non-crowded
central diagram.

Finally, consider all triads $t=(g,g',g'')$ at scale $k$
with $x\in I(t)$. We proceed as in the proof of
Lemma~\ref{lem: from diagram classes to triad classes}, allowing
the three left endpoints to lie within distance $8KL_k$ of
$x$. We need not fix the order of $t$. Even for a crowded
centre we have
\[
    |g|+|g'|+|g''|<L_{k+1}+2L_k<4L_k.
\]
The number of classes is therefore bounded by
$e^{C(k+1)^2}(\sup_j B_j)^{4L_k}\leq C_1^{L_k}$.
This proves \eqref{eq: all triad classes at a scale}.
\hfill$\square$

\begin{corollary}\label{cor: sum over classes at a scale}
Under the assumptions of Proposition~\ref{prop: class probability II},
for $\varepsilon$ sufficiently small, we have, uniformly in $x$
and $k$,
\[
    \sum_{\substack{[t]:\,t\in\mathcal T^{(k)}\\ x\in I(t)}}
       \Proba\bigg(\mathrm{NR}([t])\cap
          \bigcup_{\widetilde t\in[t]}
          \big(\mathrm{NR}_{\mathrm I}(\widetilde t)^c
             \cup\mathrm{NR}_{\mathrm{II}}(\widetilde t)^c\big)\bigg)
       \leq \varepsilon^{c' L_k}
\]
for some $c'>0$ independent of the landscape and the volume.
\end{corollary}

\begin{proof}
Let $c>0$ be a common exponent in \eqref{eq: class probability I}
and \eqref{eq: class probability II}. Since $|t|\geq\beta L_k$,
the sum is bounded by $2C^{L_k}\varepsilon^{c\beta L_k}$
by \eqref{eq: all triad classes at a scale}. We may thus take
$c'=c\beta/2$.
\end{proof}

\section{Summing over landscapes}
\label{sec: summing over landscapes}

So far, the sequence of landscapes has been kept fixed. We now
take the union over the admissible sequences of
Section~\ref{subsec: admissible landscapes}. We keep the assumptions
of Proposition~\ref{prop: class probability II} and consider
\begin{MBLred}
all sequences reaching the scale under consideration.
\end{MBLred}

\subsection{Counting the restrictions to an interval}

Let $Q$ be an interval and $k\geq0$ an integer. We associate to a
sequence of landscapes the following data.
\begin{enumerate}
\item For each $m\in\mland_k$ meeting $Q$, we record $k(m)$ and
the five intervals $J_0(m),\ldots,J_4(m)$, including their parts
outside $Q$.
\item At each integer and half-integer scale $j$ from $0$ through
$k+\frac12$, we record the nonempty intersections $s\cap Q$,
$s\in\spot_j$. \textcolor{black}{Adjacent spots are recorded separately.} For the at most
two spots meeting the endpoints we also record whether they
extend beyond the respective endpoints. We omit the orders.
\end{enumerate}

\begin{lemma}\label{lem: count local histories}
The number of possible values of these data is at most
\[
       \exp\big(C(\ell_p(Q)+L_k)\big).
\]
Moreover, the number of metaspin landscapes consisting of
metaspins contained in a given interval of length $N$ is at most
$e^{CN}$, uniformly in the scale.
\end{lemma}

\begin{proof}
\begin{MBLred}
Enlarge $Q$ by $\lceil KL_k\rceil$ sites on either side, stopping at the physical endpoints, and denote the length of the resulting interval by $N$.
\end{MBLred} All metaspins
in the first item are contained in this interval. Those of
creation scale $i$ are disjoint and have physical length at
least $L_i$, by the construction of the collars. There are at
most $N/L_i$ of them. In spatial order their left and right
endpoints, for each of the five intervals, form ten
non-decreasing lists. Thus the number of choices at scale $i$
is at most
\begin{equation}\label{eq: local endpoints count}
  \sum_{0\leq p\leq C N/L_i}\binom{N+p}{p}^{10}
  \leq \exp\left(C'\frac{N}{L_i}(1+\log L_i)\right)
  \qquad (L_i\leq N).
\end{equation}
Indeed, for $p\geq1$ use $\binom{N+p}{p}\leq(e(N+p)/p)^p$
and the monotonicity of $p\log(e(N+p)/p)$.
Since $\sum_{i\geq0}(1+\log L_i)/L_i<\infty$, the product
is bounded by $e^{CN}$. Applied directly in the original interval
when all metaspins are contained in it, this proves the last
assertion of the lemma.

At integer scale $i\geq1$ there are at most $C N/L_i$ active
spots meeting $Q$. Indeed, in the preceding step, after the
fusions of collared spots the intervals $J_4$ are disjoint.
\begin{MBLred}
Each has length at least $L_i$, since the preceding transition was completed without triggering the stopping rule. In particular, no active spots at integer scale $i$ can exist if $L_i>L$.
\end{MBLred}
Each surviving active spot lies in its corresponding $J_4$.
At most two of these disjoint intervals can meet $Q$ without
being contained in it. We can therefore use
\eqref{eq: local endpoints count} also for the integer scales.

There is no corresponding lower bound on the physical length
of a newly activated spot at a half-integer scale. To count these
spots, fix the data already recorded. For each integer scale $i$, let $\mathcal P_i$
consist of the maximal nonempty members, with respect to
inclusion, of the collection
\[
   \{s\cap Q:s\in\spot_i\}\ \cup\
   \{J_0(m)\cap Q:m\in\mland_i\}\ \cup\
   \{\{x\}:x\in Q\}.
\]
This gives a partition of $Q$. An active spot meeting an earlier core $J_0(m)$
contains $m$ by \eqref{eq: compatibility m and s}. The same
holds for the core of a subsequent treatment meeting $J_0(m)$,
by compatibility of the spot just before treatment. Thus the
indicated maximal intervals are disjoint.

The partition $\mathcal P_{i+1}$ is coarser than $\mathcal P_i$.
Indeed, each active spot at scale $i$ is contained in a surviving
spot or in the core of a new metaspin, and all old cores are
retained. By the same argument every half-step spot, restricted
to $Q$, is a union of consecutive members of $\mathcal P_i$
and lies in a single member of $\mathcal P_{i+1}$.

Consider a member of $\mathcal P_{i+1}$ containing $r$ members
of $\mathcal P_i$. The half-step spots in it are specified by
marking their first and last members, giving at most $4^r$
choices. For $r\geq2$ the sum of these $r$'s over all members
and all $i<k$ is bounded by
\[
   2\sum_{i<k}(\#\mathcal P_i-\#\mathcal P_{i+1})
       \leq 2\ell_p(Q).
\]
For $r=1$ there is a choice only if the member is the
restriction of an active spot at scale $i+1$ or of a core
created at scale $i$. The total number of these is at most
$\sum_{i<k} C N/L_i\leq C'N$. Finally, the spots at $k+\frac12$
can be encoded directly by marking their endpoints in $Q$.
The extra boundary indications cost at most $4^{2k+2}$.
Combining the bounds proves the lemma.
\end{proof}

\subsection{Probability of a resonance}

For a nonempty interval $Q$ let $\mathcal B_k(Q)$ denote the
union, over all admissible sequences of landscapes and all
$t\in\mathcal T^{(k)}$ with $I(t)=Q$ for the sequence in
question, of the events
\begin{equation}\label{eq: failure over all landscapes}
    \mathrm{NR}([t])\cap
       \big(\mathrm{NR}_{\mathrm I}(t)^c
            \cup\mathrm{NR}_{\mathrm{II}}(t)^c\big).
\end{equation}
Thus all the preceding conditions are evaluated for the same
sequence as the triad being tested.

\begin{proposition}\label{prop: resonance over landscapes}
The event $\mathcal B_k(Q)$ depends only on the disorder in $Q$.
For some $b>0$ and $\varepsilon$ sufficiently small,
\begin{equation}\label{eq: resonance over landscapes}
   \sum_{Q:\,x\in Q}\Proba(\mathcal B_k(Q))
        \leq \varepsilon^{b L_k}
\end{equation}
uniformly in $x$ and $k$.
\end{proposition}

\begin{proof}
We first check that for a fixed $Q$ the data of
Lemma~\ref{lem: count local histories} suffice to determine the
events in \eqref{eq: failure over all landscapes}.
Compare two sequences having the same data. For diagrams with
domain contained in $Q$, the elimination conditions use only
intersection with and containment in the recorded active spots.
The order of an active spot is never used in these tests. A
concatenation or triad contained in $Q$ has all its constituents
in $Q$. At a treatment, the decision to remove, carry over or
re-express such a term is determined by the recorded metaspins.
If a re-expression would extend outside $Q$, the resulting term
cannot enter a later diagram contained in $Q$, since each new
domain contains the domains of its constituents. The test for retention of
a diagonal diagram uses the recorded $J_2$'s. A metaspin energy
contributing to a difference in $Q$ comes from a metaspin
contained in $Q$, by \eqref{eq: active implies full metaspin}.
All terms defining its local Hamiltonian are then also available
in $Q$. These observations give an induction from scale zero
for the lists and coefficients needed in $Q$, with the labelling
of Section~\ref{subsec: probability of resonances}. By
Lemma~\ref{lem: local induction and phases}, the preceding local
conditions suffice for this induction and the two tests in
\eqref{eq: failure over all landscapes} are independent of the
choice of phases. Thus the events in that formula are determined
by the recorded data and $\theta|_Q$. In particular, even if an
interval $I$ has $c(I)\in Q$, its amplitude $\xi_I$ does not
enter these events unless $I\subseteq Q$.

In particular, in taking the union defining $\mathcal B_k(Q)$
we can keep one deterministic representative sequence for each
possible value of the data. The estimates for this sequence
are taken with respect to the original product law.

By \eqref{eq: physical length triads} and
\eqref{eq: bound on order triads}, we need only consider
$\ell_p(Q)\leq 8KL_k$. For each such $Q$ there are at most
$\exp(C_K L_k)$ representatives. For a given representative,
Corollary~\ref{cor: sum over classes at a scale} bounds the
probability of the union in \eqref{eq: failure over all landscapes}
over all triads of domain $Q$ by $\varepsilon^{c'L_k}$.
There are at most $(1+8KL_k)^2$ intervals to consider at $x$.
Taking $\varepsilon$ sufficiently small proves
\eqref{eq: resonance over landscapes}.
\end{proof}

\begin{corollary}\label{cor: disjoint landscape tests}
For prescribed pairwise disjoint intervals $Q_1,\ldots,Q_p$
and integer scales $k_1,\ldots,k_p$,
\[
   \Proba\left(\bigcap_{i=1}^p\mathcal B_{k_i}(Q_i)\right)
       \leq\varepsilon^{b\sum_{i=1}^p L_{k_i}}.
\]
\end{corollary}

\begin{proof}
The events depend on disjoint sets of independent variables.
\end{proof}

\section{A joint bound for the probabilities of landscapes}
\label{sec: joint landscape probabilities}

{\color{black}
In Section~\ref{subsec: admissible landscapes} we described how to
construct a sequence of landscapes, given the newly activated spots at
each scale and the outcomes of the treatments of the treatable spots.
We have so far left open how these two ingredients are determined by
the disorder.

Our aim is to choose them in such a way that all the non-resonance
conditions of Section~\ref{sec: inductive bounds} are satisfied throughout
the construction. At the same time, we want active spots and metaspins
to be sufficiently rare. It is the latter requirement that we address
in the present section.

Let us first explain how we intend to proceed. The precise prescription
will be given in Section~\ref{sec: random sequence of landscapes}.

Suppose that the construction has been carried out up to scale $k$.
In the transition from scale $k$ to scale $k+\frac12$, we have to
ensure that the non-resonance conditions of types I and II hold for
all triads used in the perturbative rotation. We therefore check these
conditions for the candidate triads of Section~\ref{subsec: triads}.
Whenever a condition fails for a triad $t$, we declare its domain
$Q=I(t)$ resonant. We then activate new spots so as to cover all these
resonant intervals. In this way, the corresponding central diagrams
are excluded from perturbative elimination.

In the transition from scale $k+\frac12$ to scale $k+1$, we have to
ensure that the non-resonance condition of type III holds for every
newly created metaspin. To this end, we allow the treatment of a spot
to succeed only if the corresponding level-spacing conditions for the
original Hamiltonian, introduced in Section~\ref{sec: probabilistic estimates},
are satisfied.

We thus have two sources of randomness in the construction of the
landscapes.
\begin{enumerate}
\item The activation of new spots due to the failure of a
non-resonance condition of type I or II.
\item The failure of a treatment due to anomalously small level spacings.
\end{enumerate}
Probability estimates for the first have been obtained in
Section~\ref{sec: summing over landscapes}, whereas those for the second
follow directly from the LLA assumption.

There is, however, a considerable difference between estimating the
probability of a resonance and estimating the probability of the
presence of an active spot. Indeed, an active spot at scale $k$ may
have arisen from a large number of resonances at different scales,
through repeated applications of the fusion and enlargement rules of
Section~\ref{subsec: admissible landscapes}. Moreover, spots may be
enlarged because their collars contain large metaspins, which have
themselves arisen from earlier active spots.

The purpose of the present section is to show that the probability
estimates on resonances and level spacings suffice to control this
entire procedure. We formulate two sufficient conditions on the
activation and treatment of spots and prove our estimates for any
admissible sequence of landscapes satisfying these conditions. In
Section~\ref{sec: random sequence of landscapes} we verify that the
sequence constructed there indeed satisfies them.

Throughout this section, we keep the assumptions of
Section~\ref{sec: summing over landscapes} and take $K\geq100$.
}

\subsection{\textcolor{black}{Newly activated spots}}
\label{subsec: newly activated spots}

{\color{black}
Consider the transition from scale $k$ to scale $k+\frac12$ and write
$R=L_k$. Recall from Section~\ref{subsec: activation spots} that
newly activated spots form a collection of pairwise disjoint intervals.
We denote a newly activated spot by $C$. Its order is given by
\[
    \sord{C}=\max\{\lceil R\rceil,\ell_p(C)\}.
\]
We stress the distinction between newly activated spots $C$ and active
spots $s\in\spot_{k+1/2}$. The latter are obtained by adding the newly
activated spots to the collection $\spot_k$ of old active spots and
fusing overlapping spots. In particular, a single active spot at scale
$k+\frac12$ may contain several newly activated spots as well as
several old active spots.

\medskip\noindent\textbf{From resonant intervals to newly activated spots.}
In the construction of Section~\ref{sec: random sequence of landscapes},
we start from the resonant intervals $Q$ introduced above. Each such
interval is enlarged, if necessary, so as to contain every old metaspin
that it intersects. We then take the connected components of the
intersection graph of the resulting intervals. The union of the
intervals in each component constitutes one newly activated spot $C$.

Recall from \eqref{eq: failure over all landscapes} that $\mathcal B_k(Q)$
is the event that a non-resonance condition of type I or II fails for a
triad with domain $Q$, for some admissible sequence of landscapes
satisfying the preceding non-resonance conditions for that triad.
By Corollary~\ref{cor: disjoint landscape tests}, for pairwise disjoint
intervals $Q_1,\ldots,Q_p$,
\[
    \Proba\left(\bigcap_{i=1}^p\mathcal B_k(Q_i)\right)
       \leq\varepsilon^{bRp}.
\]
The important observation is that each resonant interval, even after
the enlargement described above, has length at most a constant times
$R$. Hence a long newly activated spot must contain many resonant
intervals. Moreover, sufficiently many of these intervals can be
chosen disjointly. This will allow us to obtain a probability bound
that is exponentially small in the order of the newly activated spot.

\medskip\noindent\textbf{Conditions on activation and treatment.}
Fix $A\geq1$. We consider admissible sequences of landscapes satisfying
the following two conditions at every step of the construction.
\begin{enumerate}
\item \textbf{Activation.} No newly activated spot $C$ is contained
in a single old active spot $s\in\spot_k$. For every newly activated spot
$C$ there exist pairwise disjoint nonempty intervals $Q_1,\ldots,Q_p
\subseteq C$ such that
\begin{equation}\label{eq: activation probability condition}
      \sord{C}\leq A R p,\qquad
      \mathcal B_k(Q_i)\text{ occurs for }1\leq i\leq p .
\end{equation}
\item \textbf{Failure of treatment.} Whenever the treatment of a spot
fails, the proposed metaspin $m$ satisfies $\mathrm{LLA}(m)^c$, with
$\mathrm{LLA}(m)$ as defined in \eqref{eq: LLA boxes}.
\end{enumerate}
In Section~\ref{sec: random sequence of landscapes} we will verify
the first condition with $A=32K$.

Note that the intervals $Q_i$ in \eqref{eq: activation probability condition}
are the domains of the full triads, including their gap diagrams. It
would not suffice to require that the domains of their central diagrams
be contained in $C$, since the corresponding resonance events could
then depend on the disorder outside $C$.

\medskip\noindent\textbf{A local event for the activation of a spot.}
We would like to deduce from \eqref{eq: activation probability condition}
a bound on the probability that a given interval $C$ is a newly
activated spot. We will in fact need slightly more. We want an event
depending only on the disorder in $C$, whose occurrence is necessary
for $C$ to be a newly activated spot.

Indeed, the event that $C$ is a newly activated spot need not itself
depend only on the disorder in $C$. For instance, whether $C$ is part
of a larger newly activated spot may depend on resonances outside $C$.

For a fixed nonempty interval $C$, let $\mathcal D_k(C)$ denote the
event that there exist pairwise disjoint nonempty intervals
$Q_1,\ldots,Q_p\subseteq C$ satisfying \eqref{eq: activation probability condition}.
Here we use $\sord{C}=\max\{\lceil R\rceil,\ell_p(C)\}$ whether or
not $C$ is actually activated.
}

\begin{lemma}\label{lem: new intervals local}
{\color{black}
The event $\mathcal D_k(C)$ depends only on the disorder in $C$.
For some $b_0>0$ and $\varepsilon$ sufficiently small,
\[
       \Proba(\mathcal D_k(C))\leq\varepsilon^{b_0\sord{C}}.
\]
}

\end{lemma}

\begin{proof}
{\color{black}
The first assertion follows from the locality of the events
$\mathcal B_k(Q)$, established in Proposition~\ref{prop: resonance over landscapes}.

Write $v=\sord{C}$. Since $\ell_p(C)\leq v$, there are at most
$\binom vp$ choices for the left endpoints of the intervals $Q_i$.
Each such interval has length at most $8KR$ on $\mathcal B_k(Q_i)$.
Hence, by Corollary~\ref{cor: disjoint landscape tests},
\[
    \Proba(\mathcal D_k(C))\leq
       \sum_{v/(AR)\leq p\leq v}
          \binom{v}{p}(8KR)^p\varepsilon^{bRp}.
\]
}

Since $v/p\leq AR$, each summand is bounded by
$(C_{A,K}R^2\varepsilon^{bR})^p$. Summation gives the claim
for $\varepsilon$ sufficiently small.
\end{proof}

\subsection{\textcolor{black}{Joint presence of active spots and metaspins}}
\label{subsec: joint presence}

{\color{black}
We have obtained an exponential bound on the probability of activating
a new spot. We now turn to the active spots and metaspins present at
an arbitrary scale.

For active spots, the natural quantity in terms of which to express
the probability bound is their order. Recall that the order keeps
track of the orders of the spots that have been fused to produce the
spot in question, as well as the lengths added in certain enlargement
procedures.

For a metaspin $m$, we will express the probability bound in terms of
its creation scale $k(m)$. Indeed, its creation requires the presence
of a treatable spot at scale $k(m)+\frac12$, and the order of such a
spot is at least $L_{k(m)}/2$ by \eqref{eq: lower bound spot order}.

We will obtain stretched-exponential bounds in these quantities.
The loss from exponential to stretched-exponential bounds is related
to the fact that the fusion of spots with intersecting collars may
increase the order by more than the sum of the orders of the
constituent spots.
}

For finite collections $S,M$ \textcolor{black}{of active
spots and metaspins, respectively,} let $\mathcal E_j(S,M)$ denote the
event that there exists an admissible sequence satisfying the
two conditions of Section~\ref{subsec: newly activated spots} through scale $j$, with
$S\subseteq\spot_j$ and $M\subseteq\mland_j$. \textcolor{black}{At $j=k+\frac12$ only the activation
condition applies to the current step.} Active spots are prescribed with their orders,
metaspins with their creation scales and all five intervals.
We impose no condition on the other objects present at scale $j$.
Put
\[
    c_j=c_*\big(1+(1+\beta)^{-j\alpha/2}\big),\qquad
    j\in\tfrac12\Z_{\geq0}.
\]

\begin{proposition}\label{prop: local landscape witnesses}
For some $0<\alpha<1$ and $c_*>0$, and $\varepsilon$
sufficiently small, if the intervals of all objects in $S,M$
are pairwise disjoint, then
\begin{equation}\label{eq: joint landscape probabilities}
 \Proba\big(\mathcal E_j(S,M)\big)
 \leq \varepsilon^{
        c_j\sum_{s\in S}\sord{s}^{\alpha}
       +(c_*/4)\sum_{m\in M}L_{k(m)}^\alpha}.
\end{equation}
The constants are uniform in the scale and the prescribed
collections. In particular the same estimate holds for joint
presence in any random sequence for which the two conditions
hold almost surely.
\end{proposition}

{\color{black}
\medskip\noindent\textbf{Local events.}
The main difficulty in proving \eqref{eq: joint landscape probabilities}
is that the presence of two disjoint active spots need not be
independent. For instance, the presence of a spot requires that it
has not fused with other spots to form a larger spot, a requirement
which involves the landscape outside the spot.

We circumvent this difficulty in the same way as for newly activated
spots in Section~\ref{subsec: newly activated spots}. We construct
larger events that depend only on the disorder in the respective
intervals. More precisely, we prove the following two assertions
simultaneously by induction on the scale.
\begin{enumerate}
\item \textbf{Active spots.} For each prescribed active spot $s$ there
exists an event $\mathcal A_j^*(s)$, depending only on the disorder
in $s$, such that
\[
  \mathcal E_j(\{s\},\varnothing)\subseteq\mathcal A_j^*(s),
  \qquad
  \Proba(\mathcal A_j^*(s))\leq\varepsilon^{c_j\sord{s}^\alpha}.
\]
\item \textbf{Metaspins.} For each prescribed metaspin $m$ of creation
scale $i$ there exists an event $\mathcal M^*(m)$, depending only on
the disorder in its core $J_0(m)$, such that
\[
  \mathcal E_{i+1}(\varnothing,\{m\})\subseteq\mathcal M^*(m),
  \qquad
  \Proba(\mathcal M^*(m))\leq\varepsilon^{(c_*/4)L_i^\alpha}.
\]
\end{enumerate}
Since metaspins remain present at all subsequent constructed scales,
these two assertions imply \eqref{eq: joint landscape probabilities}
by independence of the disorder in disjoint intervals.

Note that for a metaspin we require the event to depend only on the
disorder in its core, rather than in the entire metaspin. This stronger
locality property will be useful when dealing with spots having bad
collars.

\medskip\noindent\textbf{Outline of the induction.}
Suppose that the two assertions have been established through scale
$k$. We briefly describe how we will prove them at the next two scales.
\begin{itemize}
\item[$\bullet$] \textbf{Activation of new spots.} An active spot at scale
$k+\frac12$ is obtained by fusing old active spots and newly activated
spots. We use the induction hypothesis for the former and
Lemma~\ref{lem: new intervals local} for the latter. Within each of
these two families the spots are disjoint. The two families may,
however, overlap with one another, so that we cannot simply multiply
all the probability estimates.

\item[$\bullet$] \textbf{Fusion of spots with intersecting collars.} The constituent
spots are disjoint and we can therefore multiply the probability
estimates for their local events. We will choose $\alpha$ sufficiently
small that the increase in order due to the gaps between the spots can
be accommodated by the concavity of $u\mapsto u^\alpha$.

\item[$\bullet$] \textbf{Spots with bad collars.} Recall that a spot with a bad
collar is enlarged to its entire collared interval. Such an enlargement
may be considerable. We will show that it requires a large fraction
of the collar to be occupied by old metaspins. The induction hypothesis
for metaspins then provides the additional small probability needed
to account for the enlargement.

\item[$\bullet$] \textbf{Failed treatments.} In this case the probability bound
follows directly from the second condition of
Section~\ref{subsec: newly activated spots} and the LLA assumption.

\item[$\bullet$] \textbf{Successful treatments.} The creation of a metaspin requires
the presence of its core as an active spot at scale $k+\frac12$.
We use the bound already established for this active spot, without
imposing any further requirements on the collars or on the outcome
of the treatment.
\end{itemize}
Before carrying out the induction, we establish the estimate on the
length occupied by old metaspins that is needed in the third case.
}

\subsection{Length occupied by metaspins}

{\color{black}
The collars of an active spot are constructed using the hybrid length
introduced in Section~\ref{sec: landscapes}. Their hybrid length is
therefore controlled, whereas their physical length can be much larger
if they contain large metaspins.

We will need to estimate the probability that a significant fraction
of a prescribed set of sites is occupied by metaspins. To use this
estimate in conjunction with the induction hypothesis for active spots,
it is important that the event we consider depend only on the
disorder in the prescribed set.
}

Assume that item~2 of Section~\ref{subsec: joint presence} has been proved for a set of creation scales.
For a finite set $D$ of $N\geq1$ sites, let $V(D)$ be the
largest number of sites of $D$ covered by a disjoint family of
metaspins from these scales, with $J_0(m)\subseteq D$ and
$\mathcal M^*(m)$ occurring for every member. Only the cores
are required to be contained in $D$.
\textcolor{black}{In particular, $V(D)$ depends only on
the disorder in $D$.}

\begin{lemma}\label{lem: coverage by metaspins}
If $K^\alpha\leq2$, then, for $h=1/2$ or $1/4$,
\[
     \Proba\big(V(D)\geq hN\big)
        \leq\varepsilon^{(h c_*/32)N^\alpha}.
\]
\end{lemma}

\begin{proof}
Put $b_1=c_*/8$. For a metaspin of physical length $q$ we have
$\Proba(\mathcal M^*(m))\leq\varepsilon^{b_1q^\alpha}$, since
$q\leq K L_{k(m)}$. For a given left endpoint of $J_0(m)$
there are at most $Cq^C$ prescriptions of length $q$, counting
the endpoints and creation scales, since $L_{k(m)}\leq q$.

Set $t=(b_1/2)\log(1/\varepsilon)N^{\alpha-1}$. For each
realization choose a maximizing family and expand its product
of factors $1+(e^{t\ell_p(m\cap D)}-1)$. Bound the expansion
by the sum over all disjoint subfamilies for which the required
events hold. Using independence on each subfamily and then
dropping disjointness in the numerical sum gives
\[
    \E e^{t V(D)}
    \leq\exp\left(N\sum_{q\geq1}
        C q^C(e^{t\min(q,N)}-1)\varepsilon^{b_1q^\alpha}\right).
\]
Since $t\min(q,N)\leq (b_1/2)\log(1/\varepsilon)q^\alpha$
and $e^z-1\leq ze^z$ for $z\geq0$, the sum in the exponent
is at most $ht/2$ for $\varepsilon$ sufficiently small.
Markov's inequality now gives $e^{-htN/2}$.
\end{proof}

\subsection{Proof of Proposition~\ref{prop: local landscape witnesses}}

{\color{black}
\noindent\textbf{Choice of exponents.}
There are two reasons for the particular form of the probability
estimates in Proposition~\ref{prop: local landscape witnesses}.
First, as explained above, we need to accommodate the increase in
order due to fusion across gaps. This determines our choice of
$\alpha$. Second, for a prescribed output of any of the operations
of Section~\ref{subsec: admissible landscapes}, we need to sum over
its possible predecessors. For this purpose we allow the coefficient
$c_j$ in the exponent to decrease slightly at each step, while
remaining bounded away from zero.
}

Choose $0<\alpha<1/2$ sufficiently small that
\begin{equation}\label{eq: exponent for fusions}
    (2+200K)^\alpha-1\leq 1/256.
\end{equation}
In particular $K^\alpha\leq2$. {\color{black}For
$j=k,k+\frac12$ we have
\[
 c_j-c_{j+1/2}
 =c_*\big(1-(1+\beta)^{-\alpha/4}\big)(1+\beta)^{-j\alpha/2}.
\]
Thus for $u\geq R/2$,
\begin{equation}\label{eq: landscape summation margin}
  (c_j-c_{j+1/2})u^\alpha\geq c_4 u^{\alpha/2}
\end{equation}
}with $c_4>0$. \textcolor{black}{The point of
\eqref{eq: landscape summation margin} is that, when passing from one
scale to the next, we can retain a factor $\varepsilon^{c_4u^{\alpha/2}}$
for summation over the possible predecessors of order $u$. This factor
suffices to absorb any polynomial in $u$. Indeed, for} any fixed $B,\lambda>0$ we have
\begin{equation}\label{eq: summing one spot}
   \sum_{u\geq1}(1+u)^B\varepsilon^{\lambda u^{\alpha/2}}
       \longrightarrow 0\qquad\text{as }\varepsilon\downarrow0.
\end{equation}

{\color{black}
\medskip\noindent\textbf{Construction of the local events.}
At scale zero both collections are empty. Suppose the assertions of
Section~\ref{subsec: joint presence} have been proved through scale $k$.

In each of the cases below, we fix an output spot or metaspin and
consider the possible predecessors giving rise to this output. For
fixed predecessors we take the intersection of the appropriate local
events. We then take the union over all possible predecessors, retaining
the geometric and order constraints needed for the estimates.

In doing so, we need only impose necessary conditions for the presence
of the prescribed output. In particular, we can omit conditions expressing
the absence of other spots or metaspins. We will always ensure that
the resulting event depends only on the disorder in the prescribed
interval.
}

{\color{black}
\medskip\noindent\textbf{Activation of new spots.}
Fix a spot $s\in\spot_{k+1/2}$ of order $w$. Denote the old active spots
in the overlap component giving rise to $s$ by $s_1,\ldots,s_p$, and
the newly activated spots by $C_1,\ldots,C_r$. Write
\[
   u_l=\sord{s_l},\qquad v_j=\sord{C_j}.
\]
By the fusion rule of Section~\ref{subsec: activation spots} and
\eqref{eq: lower bound spot order},
\[
   w=\sum_l u_l+\sum_j v_j,\qquad u_l\geq R/2,\quad v_j\geq R.
\]
For fixed predecessors we use the event
\[
 \left(\bigcap_{l=1}^p\mathcal A_k^*(s_l)\right)
 \cap\left(\bigcap_{j=1}^r\mathcal D_k(C_j)\right).
\]
Since all the intervals involved are contained in $s$, this event
depends only on the disorder in $s$.

The events in each of the two intersections are independent. The two
intersections themselves need not be independent. We therefore use
H\"older's inequality. The reason why this suffices is that
Lemma~\ref{lem: new intervals local} gives an exponential bound in
$v_j$, whereas we only need a stretched-exponential bound in the
resulting order $w$.
}

\textcolor{black}{Put
\[
  \tau=\frac{c_k-c_{k+1/2}}{4c_*}=\tau_*R^{-\alpha/2},
  \qquad \tau_*=\frac{1-(1+\beta)^{-\alpha/4}}4.
\]}
By H\"older's inequality the
probability of the intersection is at most
\[
     \varepsilon^{(1-\tau)\textcolor{black}{c_k}\sum_l u_l^\alpha+
                           \tau b_0\sum_j v_j}.
\]
Choose $c_*$ so small that $8c_*\leq\tau_*b_0$.
For $v\geq R$, $\tau b_0v/2\geq \textcolor{black}{c_{k+1/2}}v^\alpha$, since
$1-\alpha\geq\alpha/2$. Also
$(1-\tau)\textcolor{black}{c_k}-\textcolor{black}{c_{k+1/2}}\geq(\textcolor{black}{c_k}-\textcolor{black}{c_{k+1/2}})/2$. By subadditivity
the exponent is therefore at least
\begin{equation}\label{eq: reserve for activations}
   \textcolor{black}{c_{k+1/2}}w^\alpha+
   \frac{c_4}2\sum_l u_l^{\alpha/2}
      +\frac{b_0\tau_*}2 R^{-\alpha/2}\sum_j v_j.
\end{equation}

We give the details of the sum over positions. List the intervals
in order of increasing left endpoint, breaking ties by putting
the old spot first. There are at most $2^{p+r}$ choices for
the types and $\prod_l u_l\prod_j v_j$ choices for the lengths.
The leftmost endpoint is fixed. Read the list from left to right,
keeping the interval extending farthest to the right so far,
and retaining the earlier one in case of equality.
Every subsequent interval starts in the interval currently kept,
since the union is connected by overlaps.

For each interval record all starts read while it is kept,
including the one replacing it, if any. These lists reconstruct
the positions. While an old spot is kept there is at most one
start, since the new interval must extend beyond the old spot.
This gives at most $1+u_l$ choices. While $C_j$ is kept only old
spots can start, at distinct sites. For $a$ starts there are at
most $\binom{v_j}{a}$ choices. Since the sum of these $a$'s is
at most $p$, the total number of choices for the latter lists is
bounded by
\[
    R^p\prod_j\sum_{a=0}^{v_j}\binom{v_j}{a}R^{-a}
       \leq \prod_l(2u_l)\exp\left(R^{-1}\sum_j v_j\right).
\]
For small $\varepsilon$ the exponential is absorbed by half
of the last term in \eqref{eq: reserve for activations}. The
remaining half pays for the sum over $v_j$, since
$R^{-\alpha/2}v_j\geq v_j^{1-\alpha/2}$. By
\eqref{eq: summing one spot}, after taking out
$\varepsilon^{\textcolor{black}{c_{k+1/2}}w^\alpha}$ the sum is bounded by
$\sum_{n\geq1}q_\varepsilon^n$ with $q_\varepsilon\to0$,
where $n=p+r$. This proves the assertion \textcolor{black}{at scale $k+\frac12$}.

\medskip \noindent\textbf{Collars and fusion.}
On each side of the core, in each layer, the successive whole
members of the old maximal partition used in constructing the
collar have total hybrid length at most $L_{k+1}+R\leq3R$.
Indeed the final member has weight at most $R$. Each side of
the first layer may also include the remaining part of an old
metaspin cut by the endpoint of the core. This adds at most
$KR$ sites on either side. Hence the total physical length of
the collars is at most $50KR$, by
\eqref{eq: comparison lengths intervals}.

The gaps between consecutive cores in a fused group have length
at most $100KR$. Indeed, the collared intervals intersect across
each gap. Recomputing the collars of a fused group gives the
same outer endpoints as on its two extreme sides, since the
construction on each side depends only on that endpoint of
the core and the old metaspin landscape on that side.

\medskip \noindent\textbf{Fusion and unchanged spots.}
For a prescribed output active spot of order $w$ obtained by
collar fusion, take the intersection of the local events for
\textcolor{black}{the spots in $\spot_{k+1/2}$ that were fused}. Write their orders
as $u_1,\ldots,u_p$ in spatial order, $p\geq2$. We claim that
\[
       w^\alpha\leq \sum_{i=1}^p u_i^\alpha.
\]
Choose a largest order $U=u_h$. We have
$w\leq U+\sum_{i\ne h}(u_i+100KR)$. By concavity each increment
due to $u_i+100KR$ is at most
\[
   (U+u_i+100KR)^\alpha-U^\alpha
   \leq (2u_i+100KR)^\alpha-u_i^\alpha
   \leq u_i^\alpha,
\]
by $u_i\geq R/2$ and \eqref{eq: exponent for fusions}. This
proves the claim. It holds also for an unchanged spot, with
$p=1$. The probability for fixed predecessors is at most
$\varepsilon^{\textcolor{black}{c_{k+1/2}}\sum_i u_i^\alpha}$ by independence.
For fixed orders the lengths and intervening gaps give at most
$\prod_i C_K(1+u_i)^2$ choices, since the outer left endpoint
is fixed. By \eqref{eq: landscape summation margin} and
\eqref{eq: summing one spot}, the sum over all these cases
is at most $o(1)\varepsilon^{c_{k+1}w^\alpha}$, uniformly in
the prescribed spot as $\varepsilon\downarrow0$.

\medskip \noindent\textbf{Bad collars.}
Let $s_0$ be \textcolor{black}{the unfused spot in $\spot_{k+1/2}$}, of
order $u$, and $D$ the part of the prescribed output outside $s_0$. Put $N=\ell_p(D)$.
Then
\[
   (K-2)R<N\leq50KR,\qquad w=u+N.
\]
At most $24R$ sites of $D$ are singletons in the old maximal
partition, by the bound on the total weight of whole members in the eight
one-sided layers. The other sites lie in disjoint old maximal
metaspins. Each such metaspin has its core in $D$. Indeed, the
outer endpoints of the collars do not bisect old metaspins,
and if $s_0$ cuts a metaspin it avoids its $J_3$ by
\eqref{eq: compatibility m and s}. Since $K\geq100$, this
gives $V(D)\geq N/2$ for creation scales strictly below $k$.
\textcolor{black}{Here we use the locality property
of Section~\ref{subsec: joint presence}. Since the events
$\mathcal M^*(m)$ depend only on the disorder in the cores, the event
$\{V(D)\geq N/2\}$ depends only on the disorder in $D$. We can
therefore intersect it with the independent event
$\mathcal A_{k+1/2}^*(s_0)$.} By
Lemma~\ref{lem: coverage by metaspins} the probability is at most
\[
   \varepsilon^{\textcolor{black}{c_{k+1/2}}u^\alpha+(c_*/64)N^\alpha}.
\]
Since $u\geq R/2$, by concavity and
\eqref{eq: exponent for fusions},
\[
   (u+N)^\alpha-u^\alpha
     \leq (R/2)^\alpha\big((1+100K)^\alpha-1\big)
     \leq N^\alpha/256.
\]
Thus at least $(c_*/128)N^\alpha$ is left after paying for
the increase in order. For fixed $N$ the two added lengths
give at most $N+1$ choices and $u=w-N$ is fixed. Summing gives
again $o(1)\varepsilon^{c_{k+1}w^\alpha}$.

\medskip \noindent\textbf{Failure of treatment.}
For a prescribed active interval due to a failed treatment,
use just the failure of $\mathrm{LLA}(m)$ for the proposed
metaspin. The two boxes lie inside the interval. There are at
most $(1+KR)^{10}$ choices of the recorded endpoints, and the
probability of each failure is at most
$\varepsilon^{a\nu R/2}$ by \eqref{eq: LLA boxes probability}.
By \eqref{eq: order LLA failure}, $w\leq KR$. Taking $c_*$
smaller if necessary so that $2c_*K^\alpha<a\nu/4$, the
sum is at most $o(1)\varepsilon^{c_{k+1}w^\alpha}$.
Combining the three bounds for active outputs proves item~1
at step $k+1$.

\medskip \noindent\textbf{Successful treatment.}
For a prescribed metaspin $m$ of creation scale $k$, its core
$J_0(m)$ \textcolor{black}{belongs to $\spot_{k+1/2}$}. Take the union of its
local events over all possible orders $u\geq R/2$, omitting
the requirements on the collars and on success. This event
is supported on $J_0(m)$ and has probability at most
\[
    \sum_{u\geq R/2}\varepsilon^{\textcolor{black}{c_{k+1/2}}u^\alpha}
       \leq \varepsilon^{(c_*/4)R^\alpha}
\]
for sufficiently small $\varepsilon$. Indeed, half of the
exponent suffices for summation and
$\tfrac12(R/2)^\alpha\geq R^\alpha/4$. This proves item~2.
All earlier creation bounds remain available. Independence of
the local events on disjoint intervals proves
\eqref{eq: joint landscape probabilities} and concludes the
induction.
\hfill$\square$

\subsection{Two consequences}

{\color{black}
We conclude with two consequences of
Proposition~\ref{prop: local landscape witnesses} that will be used
in the next section. The first expresses that it is unlikely for a
large fraction of an interval to be occupied by metaspins. The second
expresses that it is unlikely for a given site to belong to an active
spot at a large scale.
}

\begin{corollary}\label{cor: landscape coverage}
Consider any random admissible sequence satisfying the two
conditions of Section~\ref{subsec: newly activated spots}. Let $\mathscr M$ be the union of
the metaspins created through any given number of steps.
For some $b_2,b_3>0$ and every interval $D$ of length $N\geq1$,
\begin{align}
    \Proba\big(\ell_p(D\cap\mathscr M)\geq N/2\big)
       &\leq \varepsilon^{b_2 N^\alpha},
           \label{eq: landscape covered fraction}\\
    \Proba\big(\exists s\in\spot_k:\ x\in s\big)
       &\leq \varepsilon^{b_3 L_k^\alpha}.
           \label{eq: presence of an active spot}
\end{align}
The bounds are uniform in the number of steps, the position
and the scale.
\end{corollary}

\begin{proof}
Keep only the maximal metaspins, which are disjoint. If those
contained in $D$ cover at least $N/4$ sites, use
Lemma~\ref{lem: coverage by metaspins} with $h=1/4$.
Otherwise one of the at most two maximal metaspins crossing
an endpoint must cover at least $N/8$ sites for the event in
\eqref{eq: landscape covered fraction} to hold. For each length
$q\geq N/8$ there are at most $Cq^C$ prescriptions crossing
a given endpoint. Summing the bounds on the creation events
proves \eqref{eq: landscape covered fraction}. For the other
estimate, there are at most $u^2$ intervals of length at most
$u$ containing $x$. By \eqref{eq: lower bound spot order} and
Proposition~\ref{prop: local landscape witnesses} we obtain
\[
    \Proba\big(\exists s\in\spot_k:\ x\in s\big)
       \leq\sum_{u\geq L_k/2} u^2\varepsilon^{c_*u^\alpha}
       \leq \varepsilon^{b_3 L_k^\alpha}.
\]
\end{proof}

\section{Construction of the Random Sequence of Landscapes}
\label{sec: random sequence of landscapes}

We now specify the activation events and the outcomes of the
treatments left open in Section~\ref{sec: landscapes}. We have
two requirements. At each step the non-resonance conditions
of Section~\ref{sec: inductive bounds} should hold for all the
terms used in the construction of the Hamiltonian. At the same
time, the sequence of landscapes should satisfy the conditions
of Section~\ref{sec: joint landscape probabilities}.

Fix $0<C_0<\infty$ and $\nu>0$. We consider the Hamiltonian
\eqref{eq: hamiltonian} at a given $L$ and $\gamma$ and assume
$\mathrm{LLA}(C_0,\nu)$ as in Assumption~\ref{ass: limited level attraction}.
We fix $K\geq100$, take
$\beta$ sufficiently close to one as in
Proposition~\ref{prop: class probability II}, and fix
$0<a<\textcolor{black}{1/(24K)}$ in \eqref{eq: LLA boxes}. We use
Proposition~\ref{prop: local landscape witnesses} with $A=32K$
and denote by $\alpha$ the exponent in that proposition.
We fix $\delta>0$ sufficiently small, in particular so that
\eqref{eq: smallness delta counting} holds. We can then take
\begin{equation}\label{eq: final choice of gamma}
    \varepsilon=\gamma^{s_*},\qquad
    \gamma^{1/4}\leq\delta\varepsilon,\qquad
    0<\gamma<\gamma_0<1,
\end{equation}
with $s_*>0$ fixed sufficiently small and then $\gamma_0$ sufficiently
small. The threshold $\gamma_0$ may depend on $C_0$ and $\nu$
through \eqref{eq: LLA boxes probability} and is independent of $L$.

Indeed, let $C_1$ be the exponent in the proof of
\eqref{eq: two point coefficient}. Both $C_1$ and $b_*$ in
\eqref{eq: final smallness conditions} can be chosen uniformly for
$\varepsilon\leq1/2$, since the powers of $\varepsilon^{-1}$
used to absorb scale-dependent factors can be chosen at
$\varepsilon=1/2$. It suffices to take
\[
    0<s_*<\min\left\{\frac14,\frac{1-\beta}{4},
                    \frac1{1+b_*},\frac1{1+C_1+32K}\right\}.
\]
This gives \eqref{eq: final smallness conditions} and
$\gamma\leq\delta\varepsilon^{1+C_1+32K}$, as required for
\eqref{eq: two point coefficient} with $A=32K>2Ka$.
Moreover, $\gamma/(\delta\varepsilon)\leq\gamma^{3/4}$, so the
error in \eqref{eq: comparison with free boxes} is at most
$\varepsilon^{aL_i}/2$ uniformly in $i$, since $s_*a<3/4$.

\begin{MBLred}
We apply the recursive rules until the stopping condition is met, if ever. In that case $k_{\max}=k+\frac12$ and the Hamiltonian at that scale is diagonalized globally. Otherwise $k_{\max}=+\infty$.
\end{MBLred}

\subsection{Choice of the activation events}

We start from $(\mland_0,\spot_0)=(\varnothing,\varnothing)$.
Suppose that the sequence of landscapes and the Hamiltonians
have been constructed through scale $k$. To determine the
transition to scale $k+\frac12$, \LastEdit{use the candidate triads
$\mathcal T^{(k)}_0$ defined in Section~\ref{subsec: triads}.
They depend only on the landscape through scale $k$.}
Throughout, containment in the elimination conditions includes equality.

For $t\in\mathcal T^{(k)}_0$ we check
\eqref{eq: NR I} and, if this condition holds, \eqref{eq: NR II}.
Both tests use only data available at scale $k$. Let $\mathcal Q_k$
be the collection of distinct intervals $Q=I(t)$ for which at
least one such triad fails one of the two tests. In particular,
if $t=(g,g',g'')$, we use the full interval
\[
       Q=I(g)\cup I(g')\cup I(g'').
\]
For every $Q\in\mathcal Q_k$ set
\begin{equation}\label{eq: completion for activation}
   \widehat Q=Q\cup
      \bigcup_{\substack{m\in\mland_k\\m\cap Q\ne\varnothing}}m.
\end{equation}
\LastEdit{Each $\widehat Q$ contains every metaspin of $\mland_k$ that it meets, by the non-bisection rule. Thus the intervals to be declared active satisfy the compatibility requirement of Section~\ref{subsec: transition half scale}.}
Group the intervals $\widehat Q$ into the connected components
of their intersection graph. For each component take the union
$C$ of its intervals. There is one half-step activation event
for $C$, with order
\begin{equation}\label{eq: actual activation order}
     \textcolor{black}{\sord{C}}=\max\{\lceil L_k\rceil,\ell_p(C)\}.
\end{equation}
In particular, the grouping precedes the assignment of orders.
We add these spots to $\spot_k$ and carry out the fusions of
Section~\ref{subsec: transition half scale}. This determines
$\spot_{k+1/2}$ and hence $\mathcal T^{(k)}$.

There are no further activation events in the transition to
scale $k+1$. We determine the treatable spots as in
Section~\ref{subsec: transition full scale}. \begin{MBLred}
If the stopping rule is triggered, no treatment tests are performed and the construction ends at $k+\frac12$.
\end{MBLred} For each such
spot $s$ let $m$ be the metaspin that would be created upon
successful treatment. The event of successful treatment for this proposal is
\begin{equation}\label{eq: successful actual treatment}
   \mathrm{LLA}(m)=\mathrm{LLA}_2(m)\cap\mathrm{LLA}_3(m).
\end{equation}
These are the two tests of \eqref{eq: LLA boxes} for the
original Hamiltonian with free boundary conditions. On failure
we use \eqref{eq: order LLA failure}.

\subsection{Verification of the conditions}

\begin{proposition}\label{prop: actual random landscapes}
The above prescription determines a measurable admissible
sequence of landscapes. At every \textcolor{black}{constructed} scale $j$ the disorder belongs
to $\mathscr N_j$ of \eqref{eq: cumulative NR set} for the
sequence so obtained. Moreover, the two conditions of
Section~\ref{sec: joint landscape probabilities} hold for this
sequence.
\end{proposition}

\begin{proof}
We first check admissibility. In fact, at each step an active
spot contains every metaspin of the current landscape that it
meets. This is true initially. If two metaspins intersect,
one contains the other. Consequently, each $\widehat Q$ in
\eqref{eq: completion for activation} contains every old metaspin
it meets. Indeed, a metaspin meeting one of the intervals added
to $Q$ either lies in that interval or contains it and hence
meets $Q$ itself.

This property is preserved under unions and passage to the
interval hull. In the latter case a metaspin meeting only the
gap between two intervals is contained in the gap. It is also
preserved when a spot is enlarged to $J_4(s)$, since the outer
endpoints of the collars do not bisect old metaspins. In
particular, an old metaspin meeting a newly created one is
contained in its core or in one of its four collars. The
intervals $J_4(s)$ of the distinct spots after collar fusion
are disjoint. Hence a newly created metaspin is disjoint from
all surviving active spots and from the other metaspins created
in the same step. \LastEdit{This proves the non-bisection rule and the stronger compatibility condition}
\eqref{eq: compatibility m and s}. The orders are those of
Section~\ref{sec: landscapes}, so
Lemma~\ref{lem: lower bound spot order} applies.

We next prove by induction that all the triads used up to
the current step satisfy the conditions of types I and II,
and that all metaspins created so far satisfy both
\eqref{eq: successful actual treatment} and the condition of
type III. The assertions are empty at scale zero. Suppose they
hold through scale $k$. Then
\begin{equation}\label{eq: actual preceding conditions}
       \mathrm{NR}_{<k}(J)\quad\text{holds for every interval }J
\end{equation}
by \eqref{eq: preceding local good event}.

Consider the sequence with the same history through $k$ and
no new half-step activations at $k$. This is an admissible
choice for computing the candidates. If a continuation is
needed, one may take no further activations and let all
subsequent treatments fail. Admissibility here is the geometric
notion of Section~\ref{subsec: admissible landscapes}.
In particular \eqref{eq: actual preceding conditions} still
holds for the candidates, since it involves only the preceding
steps. Thus, for every $Q\in\mathcal Q_k$,
\begin{equation}\label{eq: actual bad test}
       \mathcal B_k(Q)\quad\text{occurs}
\end{equation}
by \eqref{eq: failure over all landscapes}. This is the point
at which we use the union over the sequences of landscapes in
Section~\ref{sec: summing over landscapes}.

Passing from $\mathcal T^{(k)}_0$ to $\mathcal T^{(k)}$ can
only remove central diagrams together with their triads.
Indeed, the half-step spots enter only in the last elimination
condition. For every remaining central diagram, the choices
of gaps, the denominators and the coefficients in the tests
are unchanged. If a candidate $t$ fails a test, then, putting $Q=I(t)$,
we have
\[
     I(\mathsf c(t))\subseteq Q\subseteq\widehat Q\subseteq C
     \subseteq s
     \qquad\text{for some }s\in\spot_{k+1/2}.
\]
Thus its central diagram is excluded from perturbative elimination. Hence all $t\in\mathcal T^{(k)}$
satisfy \eqref{eq: NR I} and \eqref{eq: NR II}.

We have proved membership in $\mathscr N_{k+1/2}$. We may
therefore use the bounds of
Proposition~\ref{pro: main inductive bounds} through this
half step. \begin{MBLred}
If the sequence terminates here, there is nothing further to verify at this step. Otherwise we continue as follows.
\end{MBLred} For each successful treatment,
Lemma~\ref{lem: comparison with free boxes} and
\eqref{eq: successful actual treatment} now give
\[
       \operatorname{gap}(H_2(m))\geq\varepsilon^{aL_k}.
\]
This is precisely \eqref{eq: NR III}. We thus obtain membership
in $\mathscr N_{k+1}$, completing the induction. In particular,
the comparison with the free boxes uses only bounds available
before the treatment in question.

We check the hypotheses of
Proposition~\ref{prop: local landscape witnesses}. Each new
interval $C$ contains the central domain of a candidate,
which avoids all old active spots. Hence $C$ is not contained
in an old active spot. For $Q\in\mathcal Q_k$ we have
\[
    \ell_p(Q)\leq 8KL_k,\qquad
    \ell_p(\widehat Q)\leq 10KL_k .
\]
The first inequality follows from
\eqref{eq: physical length triads} and
\eqref{eq: bound on order triads}. For the second, at most
two maximal old metaspins meeting $Q$ can extend beyond its
endpoints, each of length at most $KL_k$.

Choose a maximal disjoint subfamily
$\widehat Q_1,\ldots,\widehat Q_p$ among the completed intervals
forming $C$. Every other completed interval in the component
intersects a chosen one. The union of a chosen interval and
all those intersecting it has length at most $30KL_k$. Hence
\[
     \ell_p(C)\leq30KL_kp,\qquad \textcolor{black}{\sord{C}}\leq32KL_kp.
\]
The original $Q_1,\ldots,Q_p$ are disjoint subintervals of
$C$ and satisfy \eqref{eq: actual bad test}. This proves
\eqref{eq: activation probability condition}. The second
condition follows from \eqref{eq: successful actual treatment}.

Finally, the choices can be made measurably. We use the
ordering of eigenvalues in each sector specified in
Section~\ref{subsec: probability of resonances}. For a simple
eigenvalue, apply its spectral projection to the first vector
in a fixed ordered basis for which the result is nonzero, and
normalize. This is measurable, since the projection is a
polynomial in the matrix with coefficients given by the
distinct eigenvalues, namely
\[
      P_i=\prod_{j\ne i}\frac{H_2(m)-\lambda_j\mathbf 1}
                                    {\lambda_i-\lambda_j}.
\]
The construction can equivalently be carried out in each sector
separately. By Lemma~\ref{lem: local induction and phases} the
tests are independent of these phase choices. In applying the
local estimates at a given point we can always take the local
eigenvectors to agree with the chosen ones at that point.

At fixed $L$ and through any finite number of steps there are
at most countably many histories, diagrams and triads. For a
given history, the sums for the perturbation, including at the
half steps, converge absolutely by \eqref{eq: inductive bound V}
and \eqref{eq: summability diagram weights}. The same holds
for the diagonal diagrams by \eqref{eq: summability diagonal weights}
and for the generators by the estimate in
Proposition~\ref{prop: final local bounds} below, which uses
only the bounds already verified for the given history.
Thus the tests at the next step are measurable. Determining
$\mathcal Q_k$ involves at most countable unions, and the
geometric operations on the resulting intervals involve only
finite sets. This proves measurability by induction.
\end{proof}

\subsection{Two estimates on the random sequence}

Let
\[
   \mathscr M_k=\bigcup_{m\in\mland_k}m
\]
be the union of \textcolor{black}{all the metaspins} created through scale
$k$, including those subsequently contained in active spots. \begin{MBLred}
For this union only, after termination retain the last collection of metaspins, without defining any further landscape.
\end{MBLred}
By Proposition~\ref{prop: actual random landscapes} we may apply
Corollary~\ref{cor: landscape coverage}. Thus for every interval
$D$ we have
\begin{equation}\label{eq: actual covered length}
   \Proba\big(\ell_p(D\cap\mathscr M_k)\geq\ell_p(D)/2\big)
      \leq \varepsilon^{b_2\ell_p(D)^\alpha}.
\end{equation}
We also have, for some $b_4>0$,

\begin{equation}\label{eq: actual active sites}
   \Proba\big(\exists s\in\spot_k\cup\spot_{k+1/2}:\ x\in s\big)
       \leq \varepsilon^{b_4 L_k^\alpha}.
\end{equation}
Indeed, \begin{MBLred}
on sequences reaching scale $k$, the half step is always completed, and
\end{MBLred} an active spot at scale $k$ is contained in one at
$k+\frac12$. For a given order $u$ there are at most $u^2$
intervals of length at most $u$ containing $x$. By
\eqref{eq: lower bound spot order} and
\eqref{eq: joint landscape probabilities}, the probability
on the left-hand side of \eqref{eq: actual active sites} is
therefore bounded by
\[
   \sum_{u\geq L_k/2}u^2\varepsilon^{c_*u^\alpha}
   \leq \varepsilon^{c_* (L_k/2)^\alpha/2}
         \sum_{u\geq1}u^2\varepsilon^{c_*u^\alpha/2}.
\]
This proves \eqref{eq: actual active sites} for $\varepsilon$
sufficiently small. Both estimates are uniform in the volume
and the scale.

\begin{MBLred}
In these probability statements, presence at a scale requires that the sequence reach that scale. For the union of all metaspins created before termination (or over the infinite sequence), the same coverage estimate holds by monotone convergence, using the local witnesses of Proposition~\ref{prop: local landscape witnesses}.
\end{MBLred}

\begin{MBLred}
\medskip \noindent\textbf{Probability of termination.}
For some $b_5>0$ independent of $\gamma$ and $L$,
\begin{equation}\label{eq: probability global stop}
    \Proba(k_{\max}<+\infty)\leq\varepsilon^{b_5 L^\alpha}.
\end{equation}
Indeed, finish the collar fusions in the terminating step and let
$s$ be the resulting core with $J_4(s)=\Lambda_L$. The collar
length bound in the proof of
Proposition~\ref{prop: local landscape witnesses} gives
$\ell_p(s)\geq L-50KL_k$. The argument for fusion and unchanged
spots applies to this intermediate core before any size restriction
or treatment. It uses only \textcolor{black}{the local witnesses at scale $k+\frac12$},
the gap bound and independence. Thus for each prescribed core and
order $w$ the probability is at most $\varepsilon^{c_*w^\alpha}$.

If $L_k\leq L/(100K)$, then $w\geq L/2$. There are at most $L^2$
intervals and at most $C(1+\log L)$ such scales. If
$L_k>L/(100K)$, termination requires a half-step active spot,
since there are no full-step activations. By
\eqref{eq: actual active sites} and a union bound over the sites,
\[
 \Proba(k_{\max}<+\infty)
 \leq C(1+\log L)L^2\sum_{w\geq L/2}\varepsilon^{c_*w^\alpha}
      +L\sum_{k:\,L_k>L/(100K)}\varepsilon^{b_4L_k^\alpha}.
\]
Use half of each exponent to sum the series, which are uniformly
bounded for $\varepsilon\leq1/2$. The remaining powers are at most
$\varepsilon^{bL^\alpha}$ for some $b>0$. Decreasing $b$ absorbs
the prefactors uniformly in $L$ for $\varepsilon$ sufficiently
small. This proves \eqref{eq: probability global stop}.
\end{MBLred}

\subsection{The random set $\mathcal R$}\label{subsec: the random set}

The event that a given metaspin is created may depend on the
disorder outside it, since it matters whether a fusion takes
place. We use the local events $\mathcal M^*(m)$ constructed in
the proof of Proposition~\ref{prop: local landscape witnesses}.
For every proper interval $I$ of $\Lambda_L$ set
\begin{equation}\label{eq: local events for the exceptional set}
   \mathsf B_I=\bigcup_{m:\,J_4(m)=I}\mathcal M^*(m),
   \qquad
   \mathsf B_{\Lambda_L}=\{k_{\max}<+\infty\}.
\end{equation}
The union runs over all possible prescriptions of $m$, including
its creation scale. Each event in the union depends only on
$\theta|_{J_0(m)}$, hence $\mathsf B_I$ depends only on
$\theta|_I$. Set
\[
   \mathcal R=\bigcup_{I:\,\theta\in\mathsf B_I}I .
\]
Every metaspin actually created is contained in $\mathcal R$.
On termination we have $\mathcal R=\Lambda_L$.

For $|I|=q$ there are at most $Cq^C$ prescriptions in the union,
as in the proof of Lemma~\ref{lem: coverage by metaspins}.
For each such prescription of creation scale $i$ we have
$L_i\leq q\leq KL_i$ and
\[
    \Proba(\mathcal M^*(m))\leq\varepsilon^{(c_*/4)L_i^\alpha}
       \leq\varepsilon^{(c_*/8)q^\alpha},
\]
since $K^\alpha\leq2$. Summing and using
\eqref{eq: probability global stop} for the full chain gives,
for some $b_6>0$ and all intervals $I$,
\begin{equation}\label{eq: local event probability}
    \Proba(\mathsf B_I)\leq\varepsilon^{b_6|I|^\alpha}
                          =\gamma^{s_* b_6|I|^\alpha}.
\end{equation}
This proves part~\textup{(i)} of
Theorem~\ref{thm: many-body localization} for any $0<c\leq s_* b_6$.

\section{Proof of the main result}
\label{sec: proof of the locality statement}

We construct the diagonalizing unitary, prove the locality bound
\eqref{eq: weighted locality} and then identify the terms of
the diagonal Hamiltonian in~\eqref{eq: structure of the diagonal Hamiltonian}.
Throughout we use the set $\mathcal R$ of
Section~\ref{subsec: the random set}.

\subsection{Constructing the Diagonalizing Unitary}
\label{subsec: constructing the diagonalizing unitary}

Recall that $U^{(k+\frac12)}$ denotes the product of the
unitaries $U(m)$ associated with the metaspins created in the
transition from scale $k+\frac12$ to scale $k+1$. We set
\begin{equation}\label{eq: partial diagonalizing unitaries}
     W_0=\mathbf 1,\qquad
     W_{k+1}=W_k e^{-A^{(k+\frac12)}}U^{(k+\frac12)}.
\end{equation}
Indeed, by Section~\ref{sec: Hamiltonians},
\[
    H^{(k+1)}=(U^{(k+\frac12)})^\dagger
       e^{A^{(k+\frac12)}}H^{(k)}e^{-A^{(k+\frac12)}}
       U^{(k+\frac12)}.
\]
It follows by induction that
\begin{equation}\label{eq: partial diagonalization}
       W_k^\dagger H W_k=H^{(k)}=E^{(k)}+V^{(k)},
\end{equation}
where $E^{(k)}$ is diagonal in the joint eigenbasis of
$Z_1,\ldots,Z_L$.

We first give bounds on the local terms of the generators
and on the perturbation. Set
\[
    \kappa=\frac1{8K},\qquad \lambda=\kappa\log(1/\gamma),
    \qquad q=\frac{\gamma}{\delta\varepsilon}<1,
\]
and define
\begin{equation}\label{eq: weighted generator sum}
    a_k=\sup_{y\in\Lambda_L}
    \sum_{\substack{t\in\mathcal T^{(k)}\\y\in I(t)}}
       e^{\lambda\ell_p(I(t))}
       \|A^{(k+\frac12)}(t)\|.
\end{equation}

\begin{proposition}\label{prop: final local bounds}
For the sequence of landscapes of
Section~\ref{sec: random sequence of landscapes}, we have
\begin{equation}\label{eq: final bound on generators}
    a_k\leq C(1+k)^2 L_k^3\gamma^{\beta L_k/2},
    \qquad \textcolor{black}{\sum_{k+\frac12\leq k_{\max}}a_k\leq C_1}
\end{equation}
\textcolor{black}{uniformly in $L$ and $0<\gamma<\gamma_0$.} Moreover,
\begin{equation}\label{eq: final bound on perturbation}
    \spot_k=\varnothing\quad\Longrightarrow\quad
    \|V^{(k)}\|\leq CL q^{L_k}.
\end{equation}
\end{proposition}

\begin{proof}
By Proposition~\ref{prop: actual random landscapes} the
bounds of Proposition~\ref{pro: main inductive bounds} apply
at every step. By \eqref{eq: inductive bound V},
\[
    \|V^{(k)}(g)\|
       \leq\frac{\delta^{\|g\|}}{g!}q^{|g|}.
\]
In particular the sum of the norms is finite by
\eqref{eq: summability diagram weights}. If $\spot_k$ is
empty, $|g|\geq L_k$ for all $g\in\mathcal G^{(k)}$ by
\eqref{eq: lower bound norm diagram}. Summing first over
diagrams containing a fixed site and then over sites yields
\[
     \|V^{(k)}\|\leq
       q^{L_k}\sum_{y\in\Lambda_L}
       \sum_{\substack{g\in\mathcal G^{(k)}\\y\in I(g)}}
           \frac{\delta^{\|g\|}}{g!}
       \leq 2C_{\mathrm{comb}}\delta L q^{L_k}.
\]
This proves \eqref{eq: final bound on perturbation}.

For the generators, both \eqref{eq: inductive bound A crowded}
and \eqref{eq: inductive bound A non crowded} yield
\[
    \|A^{(k+\frac12)}(t)\|
       \leq\frac{\delta^{\|t\|}}{t!}q^{|t|}.
\]
Using $\ell_p(I(t))\leq 2K|t|$ and
\eqref{eq: final choice of gamma}, we obtain
\begin{align*}
    e^{\lambda\ell_p(I(t))}\|A^{(k+\frac12)}(t)\|
    &\leq \frac{\delta^{\|t\|}}{t!}
       \left(\frac{\gamma^{3/4}}{\delta\varepsilon}\right)^{|t|}
     \leq \frac{\delta^{\|t\|}}{t!}\gamma^{\beta L_k/2}.
\end{align*}
Here the last inequality uses $|t|\geq\beta L_k$.

It remains to sum $\delta^{\|t\|}/t!$ over $t$ such that
$y\in I(t)$. For $t=(g,g',g'')$ this weight is the product
of the corresponding weights of $g,g',g''$, with weight one
for an empty gap. All the nonempty constituents have their
left endpoints within distance $8KL_k$ of $y$, by
\eqref{eq: physical length triads} and
\eqref{eq: bound on order triads}. For a fixed left endpoint
the sum of the weights is at most $2C_{\mathrm{comb}}\delta$
for the central diagram and $2kC_{\mathrm{comb}}\delta$ for
each nonempty gap diagram, by
\eqref{eq: summability diagram weights} and
\eqref{eq: summability diagonal weights}. Dropping the remaining
constraints on the three diagrams gives
\[
   \sum_{\substack{t\in\mathcal T^{(k)}\\y\in I(t)}}
        \frac{\delta^{\|t\|}}{t!}
     \leq C L_k(1+C k L_k)^2.
\]
This proves the first bound in \eqref{eq: final bound on generators}.
For the second, use $\gamma^{\beta L_k/2}\leq\gamma_0^{\beta L_k/2}$
in this bound and sum over $k$, recalling that $\gamma_0<1$ and
$L_k=(1+\beta)^k$.
\end{proof}

\begin{MBLred}
For every completed half step set $W_{k+\frac12}=W_k e^{-A^{(k+\frac12)}}$. Thus $W_j^\dagger H W_j=H^{(j)}$ at every constructed scale. On an infinite sequence, no metaspins can be created once $L_{k+1}>L$, since any collar construction at such a scale triggers termination. The generator bound therefore implies convergence of $W_j$ in norm to a unitary $W_\infty$, for fixed $L$. Moreover, on an infinite sequence there are no active spots at sufficiently large scales: a half-step spot would trigger termination when $L_{k+1}>L$. Hence \eqref{eq: final bound on perturbation} implies $\|V^{(k)}\|\to0$. The limit $W_\infty^\dagger H W_\infty$ is diagonal.
\end{MBLred}

\begin{theorem}\label{thm: locality of the diagonalizing unitary}
Under the assumptions of Section~\ref{sec: random sequence of landscapes},
every partial product \textcolor{black}{$W_j$ at a constructed scale $j$}
satisfies \eqref{eq: interval decompositions} and
\eqref{eq: weighted locality} in place of $U$, with $c=\kappa$
and $C$ independent of $j$, $L$, $\gamma$ and $I$.
The same bounds hold for the measurable diagonalizing unitary $U$
constructed below.
\end{theorem}

\begin{MBLred}

\medskip \noindent\textbf{Final diagonalization.}
On $\{k_{\max}=+\infty\}$ set $U=W_\infty$. On $\{k_{\max}<+\infty\}$ choose a measurable diagonalizing unitary $T$ of $H^{(k_{\max})}$, using ordered eigenvalues and an orthonormal basis in each eigenspace obtained by projecting a fixed basis and applying Gram--Schmidt. Set $U=W_{k_{\max}}T$. This gives exact diagonalization and measurability. No metaspin, derivative estimate or diagram count is required for $T$. By \eqref{eq: probability global stop}, this global rotation is needed only on a stretched-exponentially rare event.
\end{MBLred}

\subsection{Locality of the Diagonalizing Unitary}
\label{subsec: locality of the diagonalizing unitary}

\begin{MBLred}
We first fix the disorder and consider a partial product $W_j$ at a constructed scale. Put $\mathscr M$ equal to the union of metaspins created through that scale. For the limit on an infinite sequence we use the union over all scales.
\end{MBLred}
In treating a spot we allow an observable to spread throughout the
corresponding metaspin. We first prove decay in the number of sites
outside $\mathscr M$ over which the observable has spread. We can
then use $\mathscr M\subseteq\mathcal R$.

\textcolor{black}{The argument below is a variant of the
standard proof of Lieb--Robinson bounds.
We give the short proof since we want to control directly
a norm on local decompositions of observables, allowing for unrestricted
propagation within each connected component of $\mathscr M$.}

\medskip \noindent\textbf{A norm on local decompositions.}
Fix an interval $I$. Given an interval $J\supseteq I$, let
$\widehat J$ be obtained by adjoining to $J$ all the connected
components of $\mathscr M$ meeting $J$. The result is again an
interval, and all the sites added belong to $\mathscr M$. Let
\[
   \mathcal J_I=\{J\supseteq I:\ J\text{ is an interval and }
                                     \widehat J=J\}.
\]
In particular, each metaspin is either contained in $J$ or
disjoint from $J$ for every $J\in\mathcal J_I$. For
$J\in\mathcal J_I$ set
\[
     w_I(J)=\exp\big(\lambda\ell_p(J\backslash(I\cup\mathscr M))\big).
\]
For any operator $B$ define
\begin{equation}\label{eq: norm on local decompositions}
     \|B\|_{I,\mathscr M}
        =\inf_{B=\sum_{J\in\mathcal J_I}B_J}
                    \sum_{J\in\mathcal J_I}w_I(J)\|B_J\|,
\end{equation}
where $B_J$ is supported in $J$. This is a norm. Indeed,
homogeneity and the triangle inequality follow by taking
decompositions, and
\begin{equation}\label{eq: comparison of decomposition norms}
    \|B\|\leq\|B\|_{I,\mathscr M}
             \leq w_I(\Lambda_L)\|B\|.
\end{equation}
If $O$ is supported in $I$, we can use the single interval
$\widehat I$, for which $w_I(\widehat I)=1$. Hence
$\|O\|_{I,\mathscr M}=\|O\|$.

\begin{lemma}\label{lem: locality through covered intervals}
For every operator $O$ supported in $I$ we have
\begin{equation}\label{eq: weighted bounds for conjugation}
    \max\big\{\|\textcolor{black}{W_j}^\dagger O \textcolor{black}{W_j}\|_{I,\mathscr M},
               \|\textcolor{black}{W_j} O \textcolor{black}{W_j}^\dagger\|_{I,\mathscr M}\big\}
       \leq \exp\left(4\sum_{\textcolor{black}{k+\frac12\leq j}}a_k\right)\|O\|.
\end{equation}
The same bound holds if $\mathscr M$ is replaced throughout
by any larger set of sites.
\end{lemma}

\begin{proof}
Consider first a treatment unitary $U(m)$ and a decomposition
as in \eqref{eq: norm on local decompositions}. For every
$J\in\mathcal J_I$, either $U(m)$ commutes with $B_J$ by
disjointness of their supports, or $U(m)$ is supported in $J$.
In both cases the conjugated operator is still supported in $J$
and has norm $\|B_J\|$. Taking the infimum and applying the same
argument to the inverse, we see that conjugation by $U(m)$ in
either direction is an isometry for
$\|\cdot\|_{I,\mathscr M}$.

Consider next a perturbative rotation at scale $k$. Let
$A=\pm A^{(k+\frac12)}$, with either choice of the sign, and
write $A=\sum_t A(t)$, where we take
\[
     A(t)=\pm\tfrac12\big(A^{(k+\frac12)}(t)
                         -A^{(k+\frac12)}(t)^\dagger\big).
\]
The sum is unchanged since the full generator is anti-Hermitian.
Each $A(t)$ is anti-Hermitian, supported in $I(t)$, and
$\|A(t)\|\leq\|A^{(k+\frac12)}(t)\|$.

Fix $J\in\mathcal J_I$ and put
\[
   A_J=\sum_{t:\,I(t)\subseteq J}A(t),\qquad
   \Phi(u)B=e^{uA}Be^{-uA},\qquad
   \Phi_J(u)B=e^{uA_J}Be^{-uA_J}.
\]
For $0\leq u\leq1$ let $F(u)$ be the operator norm of
the linear map $\Phi(u)$ with respect to $\|\cdot\|_{I,\mathscr M}$. It is finite and
continuous by \eqref{eq: comparison of decomposition norms}.
For $B_J$ supported in $J$, $\Phi_J(v)B_J$ is supported in
$J$ and has operator norm $\|B_J\|$.

Differentiating $\Phi(u-v)\Phi_J(v)B_J$ with respect to $v$
and integrating from $0$ to $u$, we obtain
\begin{equation}\label{eq: boundary Duhamel formula}
 \begin{split}
   \Phi(u)B_J={}&\Phi_J(u)B_J\\
    &+\sum_{\substack{t:\, I(t)\cap J\ne\varnothing\\
                             I(t)\not\subseteq J}}
       \int_0^u \Phi(u-v)[A(t),\Phi_J(v)B_J]\,dv .
 \end{split}
\end{equation}
Here we omitted the terms with $I(t)\cap J=\varnothing$,
whose commutators vanish. The sum converges absolutely by
\eqref{eq: final bound on generators} for fixed $L$.

For every term of the sum, $I(t)\cup J$ is an interval.
The commutator is supported in $J'=\widehat{I(t)\cup J}$.
Since the enlargement adds only sites in $\mathscr M$, we have
\[
     w_I(J')\leq w_I(J)e^{\lambda\ell_p(I(t))}.
\]
Using this single interval in
\eqref{eq: norm on local decompositions} gives
\[
   \|[A(t),\Phi_J(v)B_J]\|_{I,\mathscr M}
     \leq 2w_I(J)e^{\lambda\ell_p(I(t))}\|A(t)\|\,\|B_J\|.
\]
Every interval $I(t)$ in \eqref{eq: boundary Duhamel formula}
contains at least one of the two endpoints of $J$. Thus
\[
   \sum_{\substack{t:\, I(t)\cap J\ne\varnothing\\
                         I(t)\not\subseteq J}}
          e^{\lambda\ell_p(I(t))}\|A(t)\|\leq 2a_k.
\]
In particular this bound is independent of the length of $J$.
We conclude that
\[
    \|\Phi(u)B_J\|_{I,\mathscr M}
        \leq w_I(J)\|B_J\|
           \left(1+4a_k\int_0^u F(u-v)\,dv\right).
\]
Summing over $J$, taking the infimum over the decompositions
of $B$ and then the supremum over $B\ne0$, we obtain
\[
          F(u)\leq 1+4a_k\int_0^u F(v)\,dv .
\]
The right-hand side equals one at $u=0$ and its derivative
is at most $4a_k$ times itself. It follows that
$F(1)\leq e^{4a_k}$.

This estimate holds for both signs of the generator. Applying
it successively to all the perturbative rotations and using
the isometry property of the treatment rotations proves
\eqref{eq: weighted bounds for conjugation} in both orders of
the product. The only requirement on $\mathscr M$ in the proof
was that it contain all the treatment intervals.
\end{proof}

\begin{proof}[Proof of Theorem~\ref{thm: locality of the diagonalizing unitary}]
Apply Lemma~\ref{lem: locality through covered intervals} with
$\mathcal R$ in place of $\mathscr M$. For either conjugate $B$
of $O$ by a partial product, \eqref{eq: final bound on generators}
gives
\begin{equation}\label{eq: uniform bound on conjugation}
    \|B\|_{I,\mathcal R}\leq e^{4C_1}\|O\|.
\end{equation}
On an infinite sequence the same bound holds in the limit by
\eqref{eq: comparison of decomposition norms}. On termination
$\mathcal R=\Lambda_L$, so even after the final rotation $T$ we
can use the single interval $\Lambda_L$ with weight one.

With this choice of set the weight is
$w_I(J)=\gamma^{-\kappa\ell_{\mathcal R}(J\setminus I)}$.
We can choose a decomposition of $B$ of cost at most
$2e^{4C_1}\|O\|$ measurably for fixed $O$. Indeed, fix a value
of $\mathcal R$ and enumerate a countable dense set of tuples of
operators supported in the respective proper intervals of
$\mathcal J_I$. For each tuple take the term on $\Lambda_L$ to
be $B$ minus the sum of the tuple. The cost is continuous in the
tuple and in $B$. For $O\ne0$, \eqref{eq: uniform bound on conjugation}
therefore allows us to take the first tuple satisfying the stated
bound. For $O=0$ take all terms zero. There are only finitely many
values of $\mathcal R$.

Taking the two decompositions and setting all unused terms to
zero gives \eqref{eq: interval decompositions}. Bounding the
maximum by the sum of the two norms gives
\eqref{eq: weighted locality} with $C=4e^{4C_1}$.
\end{proof}

\subsection{The diagonal Hamiltonian}

\begin{proof}[Completion of the proof of Theorem~\ref{thm: many-body localization}]
It remains to prove part~\textup{(iii)}. For any interval $J$,
\eqref{eq: hamiltonian} and the bounds on the interactions give
\[
    \|H_J\|\leq |J|\left(1+\sum_{r\geq1}\gamma^r\right)
        \leq C|J| .
\]
On termination there is only one component $B=\Lambda_L$ and
we take $D_B=U^\dagger H U$. This gives the required bound.

Consider an infinite sequence. After the last treatment, or from
the start if there are no treatments, the generalized-spin energies
in \eqref{eq: diagonal part decomposition} are fixed. Their maximal
energy supports \eqref{eq: energy support} partition the chain.
Indeed, a treatment replaces precisely the supports contained in
$J_2(m)$ by that interval and leaves all others disjoint from it.
Each $J_2(m)$ is contained in a single component of $\mathcal R$.
Consequently the energies outside $\mathcal R$ are exactly the
$h_xZ_x$ with $x\notin\mathcal R$. For a metaspin of creation
scale $i$, \eqref{eq: comparison with free boxes} gives
\[
    \|E(m)\|=\|H_2(m)\|
       \leq \|H_{J_2(m)}\|+C\delta K L_i q^{L_{i+1}}
       \leq C'|J_2(m)| .
\]
Here $q\leq\gamma^{3/4}$, so the error is bounded uniformly in
$i$. The sum of the norms of the generalized-spin energies in
any one component $B$ is thus at most $C|B|$.

We next bound the diagonal diagrams, keeping the full length
of each domain. By \eqref{eq: inductive bound V} at extraction,
\eqref{eq: physical length bound diagrams} and
\eqref{eq: final choice of gamma}, every $f\in\mathcal D^{(k)}$
satisfies
\[
   \gamma^{-\kappa|I(f)|}\|E^{(k)}(f)\|
   \leq \frac{\delta^{\|f\|}}{f!}
          \big(\gamma^{-2K\kappa}q\big)^{|f|}
   \leq \frac{\delta^{\|f\|}}{f!}\gamma^{|f|/2}.
\]
As in the proof of \eqref{eq: sum last modification}, at fixed
bare order $\|f\|=w$ there are at most $C(1+\log w)$ possible
scales $j_*(f)$ of last modification. For a given value $j$ of this scale we use
\eqref{eq: assumed diagram counting} for $\mathcal G^{(j)}$.
Thus, uniformly in $k$ and $x$,
\begin{equation}\label{eq: weighted diagonal diagrams}
   \sum_{\substack{f\in\mathcal D^{(k)}\\x\in I(f)}}
       \gamma^{-\kappa|I(f)|}\|E^{(k)}(f)\|
   \leq C\sum_{w\geq1}(1+\log w)(C_{\mathrm{comb}}\delta)^w
   \leq C' .
\end{equation}

After the last treatment the sets of diagonal diagrams increase
and the coefficients already extracted remain unchanged by
\eqref{eq: propagation diagonal coefficients}. At fixed $L$,
\eqref{eq: weighted diagonal diagrams} gives absolute convergence
of the limiting sum. Since $\|V^{(k)}\|\to0$, this sum together
with the generalized-spin energies equals $U^\dagger H U$.

Group the limiting diagonal diagrams by their domain $I$ and
take the self-adjoint part of each sum. This leaves the total
unchanged. For $I\not\subseteq\mathcal R$ call the resulting
operator $D_I$. For each component $B$, let $D_B$ be the sum of
the generalized-spin energies in $B$ and all the grouped terms
with $I\subseteq B$. The latter contribute at most $C'|B|$ to
its norm by summing \eqref{eq: weighted diagonal diagrams} over
$x\in B$. All these operators are measurable, being obtained by
sums and limits of the measurable terms of the construction.
This proves \eqref{eq: structure of the diagonal Hamiltonian} and
\eqref{eq: bounds on the diagonal Hamiltonian} with exponent
$\kappa$. Together with \eqref{eq: local event probability} and
Theorem~\ref{thm: locality of the diagonalizing unitary}, we obtain
all three assertions with
\[
     c=\min\{s_* b_6,\kappa\}.
     \qedhere
\]
\end{proof}

\subsection{Length occupied by $\mathcal R$}

\begin{proof}[Proof of Corollary~\ref{cor: coverage of exceptional set}]
Fix an interval $D$ of length $N$.
Let $V$ be the largest number of sites of $D$ covered by a
disjoint family of intervals $I$ for which $\mathsf B_I$ occurs.
Then $|D\cap\mathcal R|\leq2V$. Indeed, take a minimal subfamily
covering $D\cap\mathcal R$. In order of increasing left endpoints
the right endpoints also increase, and any two nonconsecutive
intervals are disjoint, since otherwise the intervening intervals
would be redundant. Hence the odd and even members separately
form disjoint families.

We use the argument of Lemma~\ref{lem: coverage by metaspins}
with $t=(c/2)\log(1/\gamma)N^{\alpha-1}$. Expand the product of
$1+(e^{t|I\cap D|}-1)$ over a maximizing family and bound the
expansion by the sum over all disjoint subfamilies with occurring
events. By independence, \eqref{eq: law of the exceptional set}
and the bound $Nr$ on the number of intervals of length $r$
meeting $D$, we obtain
\[
   \E e^{tV}
   \leq \exp\left(N\sum_{r\geq1}
         r(e^{t\min(r,N)}-1)\gamma^{c r^\alpha}\right)
   \leq e^{tN/8}.
\]
Indeed, $t\min(r,N)\leq(c/2)r^\alpha\log(1/\gamma)$, so the
sum is bounded by $t\sum_{r\geq1}r^2\gamma^{c r^\alpha/2}\leq t/8$
upon decreasing $\gamma_0$. By Markov's inequality,
\[
   \Proba\big(|D\cap\mathcal R|\geq N/2\big)
   \leq \Proba(V\geq N/4)
   \leq e^{-tN/8}
   =\gamma^{cN^\alpha/16}.
\]
This proves \eqref{eq: coverage of exceptional set} with $c'=c/16$.
\end{proof}

\subsection{Eigenstate correlations and local magnetization}
\label{subsec: proofs for eigenstates}

\begin{proof}[Proof of Corollary~\ref{cor: eigenstate correlations}]
\textcolor{black}{We use the standard argument relating
locality of the evolution to the generation of correlations.}
Apply \eqref{eq: interval decompositions} to $U^\dagger A U$ and
$U^\dagger B U$, starting from the smallest intervals containing
the respective supports. We compute the connected correlation
of these two operators in the product state $|\sigma\rangle$.
Pairs of terms supported on disjoint intervals give zero.

For a pair of terms whose intervals intersect, let $u$ and $v$
count the sites outside $\mathcal R$ added to the two initial
intervals. The two extensions together cover $I$, so
$u+v\geq\ell_{\mathcal R}(I)$. The contribution of the pair is
bounded by twice the product of the norms. Summing and using
\eqref{eq: weighted locality} for each operator gives
\[
   \big|\langle AB\rangle_\sigma
      -\langle A\rangle_\sigma\langle B\rangle_\sigma\big|
    \leq 2C^2\|A\|\|B\|\,\gamma^{c\ell_{\mathcal R}(I)}
\]
uniformly in $\sigma$. By \eqref{eq: coverage of exceptional set},
\[
    \E\,\gamma^{c\ell_{\mathcal R}(I)}
       \leq \gamma^{c|I|/2}+\gamma^{c'|I|^\alpha}.
\]
This proves \eqref{eq: averaged eigenstate correlations}, with
$c'$ decreased if necessary.
\end{proof}

\begin{proof}[Proof of Corollary~\ref{cor: eigenstate polarization}]
Fix $x\notin\mathcal R$. Since $\mathcal R=\Lambda_L$ on
termination, we have $U=W_\infty$. Every metaspin created in the
construction is contained in $\mathcal R$. Hence all treatment
unitaries commute with $Z_x$.

For an anti-Hermitian $A$, integrating the derivative of
$e^{tA}Z_xe^{-tA}$ gives
$\|[Z_x,e^{-A}]\|\leq\|[Z_x,A]\|$. Expanding the commutator
with the product in \eqref{eq: partial diagonalizing unitaries}
and passing to the limit, we obtain
\[
   \|[Z_x,U]\|
      \leq \sum_{k\geq0}\|[Z_x,A^{(k+\frac12)}]\|
      \leq 2\sum_{k\geq0}a_k
      \leq C\gamma^{\beta/2}.
\]
Indeed, only triads with $x\in I(t)$ contribute to the commutator,
giving the second inequality by \eqref{eq: weighted generator sum}.
For the last inequality, factor $\gamma^{\beta/2}$ out of the
first bound in \eqref{eq: final bound on generators} and sum
using $L_k=(1+\beta)^k$ and $\gamma\leq\gamma_0<1$.

Since $Z_x^2=\mathbf 1$ and $Z_x|\sigma\rangle=\sigma_x|\sigma\rangle$,
\[
   2\big|\langle Z_x\rangle_\sigma-\sigma_x\big|
   =\|(Z_x-\sigma_x\mathbf 1)\psi_\sigma\|^2
   =\|[Z_x,U]|\sigma\rangle\|^2
   \leq C^2\gamma^\beta .
\]
This proves \eqref{eq: eigenstate polarization} with $b=\beta$.
\end{proof}

\bibliographystyle{plain}
\bibliography{MBL_references}

@article{Anderson,
  author = {Anderson, P.~W.},
  title = "{Absence of Diffusion in Certain Random Lattices}",
  journal = {Physical Review},
  volume = {109},
  pages = {1492--1505},
  year = {1958},
  doi = {10.1103/PhysRev.109.1492}
}

@article{Basko2006,
  author = {Basko, D.~M. and Aleiner, I.~L. and Altshuler, B.~L.},
  title = "{Metal-insulator transition in a weakly interacting many-electron system with localized single-particle states}",
  journal = {Annals of Physics},
  volume = {321},
  pages = {1126--1205},
  year = {2006},
  doi = {10.1016/j.aop.2005.11.014}
}

@article{d2016quantum,
  author = {D'Alessio, Luca and Kafri, Yariv and Polkovnikov, Anatoli and Rigol, Marcos},
  title = {From quantum chaos and eigenstate thermalization to statistical mechanics and thermodynamics},
  journal = {Adv. Phys.},
  volume = {65},
  pages = {239--362},
  year = {2016}
}

@misc{DeRoeckEtAl2024,
  author = {{De Roeck}, Wojciech and Giacomin, Lydia and Huveneers, Fran{\c{c}}ois and Pro{\'s}niak, Oskar},
  title = {{Absence of Normal Heat Conduction in Strongly Disordered Interacting Quantum Chains}},
  howpublished = {arXiv:2408.04338 [math-ph]},
  year = {2024},
  eprint = {2408.04338},
  archivePrefix = {arXiv},
  primaryClass = {math-ph},
  doi = {10.48550/arXiv.2408.04338}
}

@article{deutsch,
  author = {J. M. Deutsch},
  title = {Quantum statistical mechanics in a closed system},
  journal = {Physical Review A},
  volume = {43},
  pages = {2046},
  year = {1991}
}

@article{Gornyi2005interacting,
  author = {Gornyi, I.~V. and Mirlin, A.~D. and Polyakov, D.~G.},
  title = "{Interacting electrons in disordered wires: Anderson localization and low-T transport}",
  journal = {Physical Review Letters},
  volume = {95},
  pages = {206603},
  year = {2005},
  doi = {10.1103/PhysRevLett.95.206603}
}

@article{Huse2014,
  author = {Huse, David A. and Nandkishore, Rahul and Oganesyan, Vadim},
  title = {Phenomenology of fully many-body-localized systems},
  journal = {Physical Review B},
  volume = {90},
  pages = {174202},
  year = {2014},
  doi = {10.1103/PhysRevB.90.174202}
}

@article{Imbrie2016a,
  author = {Imbrie, John Z.},
  title = "{On Many-Body Localization for Quantum Spin Chains}",
  journal = {Journal of Statistical Physics},
  volume = {163},
  pages = {998--1048},
  year = {2016},
  doi = {10.1007/s10955-016-1508-x}
}

@article{Imbrie2016b,
  author = {Imbrie, John Z.},
  title = "{Diagonalization and Many-Body Localization for a Disordered Quantum Spin Chain}",
  journal = {Physical Review Letters},
  volume = {117},
  pages = {027201},
  year = {2016}
}

@article{luitz2017small,
  author = {Luitz, David J. and Huveneers, Fran{\c{c}}ois and {De Roeck}, Wojciech},
  title = "{How a Small Quantum Bath Can Thermalize Long Localized Chains}",
  journal = {Physical Review Letters},
  volume = {119},
  number = {15},
  pages = {150602},
  year = {2017},
  doi = {10.1103/PhysRevLett.119.150602}
}

@article{oganesyan2007localization,
  author = {Oganesyan, Vadim and Huse, David A.},
  title = "{Localization of interacting fermions at high temperature}",
  journal = {Physical Review B},
  volume = {75},
  pages = {155111},
  year = {2007},
  doi = {10.1103/PhysRevB.75.155111}
}

@article{RevModPhys.91.021001,
  author = {Abanin, Dmitry A. and Altman, Ehud and Bloch, Immanuel and Serbyn, Maksym},
  title = "{Colloquium: Many-body localization, thermalization, and entanglement}",
  journal = {Reviews of Modern Physics},
  volume = {91},
  pages = {021001},
  year = {2019},
  doi = {10.1103/RevModPhys.91.021001}
}

@article{rigol,
  author = {Rigol, Marcos and Dunjko, Vanja and Olshanii, Maxim},
  title = {Thermalization and its mechanism for generic isolated quantum systems},
  journal = {Nature},
  volume = {452},
  pages = {854--858},
  year = {2008}
}

@article{Roeck2016,
  author = {{De Roeck}, Wojciech and Huveneers, Fran{\c{c}}ois},
  title = {Stability and instability towards delocalization in many-body localization systems},
  journal = {Physical Review B},
  volume = {95},
  pages = {155129},
  year = {2017},
  doi = {10.1103/PhysRevB.95.155129}
}

@article{Serbyn2013,
  author = {Serbyn, Maksym and Papi{\'c}, Z. and Abanin, Dmitry A.},
  title = "{Local Conservation Laws and the Structure of the Many-Body Localized States}",
  journal = {Physical Review Letters},
  volume = {111},
  pages = {127201},
  year = {2013},
  doi = {10.1103/PhysRevLett.111.127201}
}

@article{sierant2025many,
  author = {Sierant, Piotr and Lewenstein, Maciej and Scardicchio, Antonello and Vidmar, Lev and Zakrzewski, Jakub},
  title = {Many-body localization in the age of classical computing},
  journal = {Reports on Progress in Physics},
  volume = {88},
  number = {2},
  pages = {026502},
  year = {2025}
}

@article{srednicki,
  author = {Srednicki, Mark},
  title = {Chaos and quantum thermalization},
  journal = {Physical Review E},
  volume = {50},
  pages = {888},
  year = {1994}
}

@article{pal2010many,
  title="{Many-body localization phase transition}",
  author={Pal, Arijeet and Huse, David A.},
  journal={Physical Review B},
  volume={82},
  number={17},
  pages={174411},
  year={2010},
  publisher={APS}
}

@article{vsuntajs2020quantum,
  title="{Quantum chaos challenges many-body localization}",
  author={{\v{S}}untajs, Jan and Bon{\v{c}}a, Janez and Prosen, Toma{\v{z}} and Vidmar, Lev},
  journal={Physical Review E},
  volume={102},
  number={6},
  pages={062144},
  year={2020},
  publisher={APS}
}

@article{abanin2021distinguishing,
  title="{Distinguishing localization from chaos: Challenges in finite-size systems}",
  author={Abanin, D.~A. and Bardarson, J.~H. and De Tomasi, G. and Gopalakrishnan, S. and Khemani, V. and Parameswaran, S.~A. and Pollmann, F. and Potter, A.~C. and Serbyn, M. and Vasseur, R.},
  journal={Annals of Physics},
  volume={427},
  pages={168415},
  year={2021},
  publisher={Elsevier}
}

@article{PhysRevB.105.174205,
  title = "{Avalanches and many-body resonances in many-body localized systems}",
  author = {Morningstar, Alan and Colmenarez, Luis and Khemani, Vedika and Luitz, David J. and Huse, David A.},
  journal = {Physical Review B},
  volume = {105},
  issue = {17},
  pages = {174205},
  numpages = {20},
  year = {2022},
  publisher = {American Physical Society},
  doi = {10.1103/PhysRevB.105.174205},
  url = {https://link.aps.org/doi/10.1103/PhysRevB.105.174205}
}

@article{PhysRevB.106.L020202,
  title = "{Bath-induced delocalization in interacting disordered spin chains}",
  author = {Sels, Dries},
  journal = {Physical Review B},
  volume = {106},
  issue = {2},
  pages = {L020202},
  numpages = {5},
  year = {2022},
  publisher = {American Physical Society},
  doi = {10.1103/PhysRevB.106.L020202},
  url = {https://link.aps.org/doi/10.1103/PhysRevB.106.L020202}
}

@article{PhysRevB.105.224203,
  title = "{Challenges to observation of many-body localization}",
  author = {Sierant, Piotr and Zakrzewski, Jakub},
  journal = {Physical Review B},
  volume = {105},
  issue = {22},
  pages = {224203},
  numpages = {18},
  year = {2022},
  publisher = {American Physical Society},
  doi = {10.1103/PhysRevB.105.224203},
  url = {https://link.aps.org/doi/10.1103/PhysRevB.105.224203}
}

@article{Oganesyan2009,
  author = {Oganesyan, Vadim and Pal, Arijeet and Huse, David A.},
  title = {Energy transport in disordered classical spin chains},
  journal = {Physical Review B},
  volume = {80},
  pages = {115104},
  year = {2009},
  doi = {10.1103/PhysRevB.80.115104}
}

@article{DeRoeckHuveneers2014,
  author = {{De Roeck}, Wojciech and Huveneers, Fran{\c{c}}ois},
  title = {Scenario for delocalization in translation-invariant systems},
  journal = {Physical Review B},
  volume = {90},
  pages = {165137},
  year = {2014},
  doi = {10.1103/PhysRevB.90.165137}
}

@article{Thiery2018,
  author = {Thiery, Thimoth{\'e}e and Huveneers, Fran{\c{c}}ois and M{\"u}ller, Markus and {De Roeck}, Wojciech},
  title = {Many-body delocalization as a quantum avalanche},
  journal = {Physical Review Letters},
  volume = {121},
  pages = {140601},
  year = {2018},
  doi = {10.1103/PhysRevLett.121.140601}
}

@article{Znidaric2008,
  author = {{\v{Z}}nidari{\v{c}}, Marko and Prosen, Toma{\v{z}} and Prelov{\v{s}}ek, Peter},
  title = {Many-body localization in the {Heisenberg XXZ} magnet in a random field},
  journal = {Physical Review B},
  volume = {77}, pages = {064426}, year = {2008},
  doi = {10.1103/PhysRevB.77.064426}
}

@article{Bardarson2012,
  author = {Bardarson, Jens H. and Pollmann, Frank and Moore, Joel E.},
  title = {Unbounded growth of entanglement in models of many-body localization},
  journal = {Physical Review Letters},
  volume = {109}, pages = {017202}, year = {2012},
  doi = {10.1103/PhysRevLett.109.017202}
}

@article{Luitz2015,
  author = {Luitz, David J. and Laflorencie, Nicolas and Alet, Fabien},
  title = {Many-body localization edge in the random-field {Heisenberg} chain},
  journal = {Physical Review B},
  volume = {91}, pages = {081103(R)}, year = {2015},
  doi = {10.1103/PhysRevB.91.081103}
}

@article{Kiefer2020,
  author = {Kiefer-Emmanouilidis, Maximilian and Unanyan, Razmik and Fleischhauer, Michael and Sirker, Jesko},
  title = {Evidence for unbounded growth of the number entropy in many-body localized phases},
  journal = {Physical Review Letters},
  volume = {124}, pages = {243601}, year = {2020},
  doi = {10.1103/PhysRevLett.124.243601}
}

@article{SelsPolkovnikov2021,
  author = {Sels, Dries and Polkovnikov, Anatoli},
  title = {Dynamical obstruction to localization in a disordered spin chain},
  journal = {Physical Review E},
  volume = {104}, pages = {054105}, year = {2021},
  doi = {10.1103/PhysRevE.104.054105}
}

@article{DeRoeckHuveneers2015,
  author = {{De Roeck}, Wojciech and Huveneers, Fran{\c{c}}ois},
  title = {Asymptotic localization of energy in nondisordered oscillator chains},
  journal = {Communications on Pure and Applied Mathematics},
  volume = {68}, pages = {1532--1568}, year = {2015},
  doi = {10.1002/cpa.21550}
}

@article{CrowleyChandran2020,
  author = {Crowley, Philip J. D. and Chandran, Anushya},
  title = {Avalanche induced coexisting localized and thermal regions in disordered chains},
  journal = {Physical Review Research},
  volume = {2}, pages = {033262}, year = {2020},
  doi = {10.1103/PhysRevResearch.2.033262}
}

@article{Potirniche2019,
  author = {Potirniche, Ionut-Dragos and Banerjee, Sumilan and Altman, Ehud},
  title = {Exploration of the stability of many-body localization in {$d>1$}},
  journal = {Physical Review B},
  volume = {99}, pages = {205149}, year = {2019},
  doi = {10.1103/PhysRevB.99.205149}
}

@article{GopalakrishnanHuse2019,
  author = {Gopalakrishnan, Sarang and Huse, David A.},
  title = {Instability of many-body localized systems as a phase transition in a nonstandard thermodynamic limit},
  journal = {Physical Review B},
  volume = {99}, pages = {134305}, year = {2019},
  doi = {10.1103/PhysRevB.99.134305}
}

@article{Cao2021,
  author = {Xiangyu Cao},
  title = {A statistical mechanism for operator growth},
  journal = {Journal of Physics A: Mathematical and Theoretical},
  volume = {54}, pages = {144001}, year = {2021},
  doi = {10.1088/1751-8121/abe77c}
}

@article{Weisse2025,
  author = {A. Weisse and R. Gerstner and J. Sirker},
  title = {Operator growth in disordered spin chains: {Indications} for the absence of many-body localization},
  journal = {Physical Review Research},
  volume = {7}, pages = {033018}, year = {2025},
  doi = {10.1103/wgss-nt8t}
}

@article{SlowQuantum2023,
  author = {{De Roeck}, Wojciech and Huveneers, Fran{\c{c}}ois and Meeus, Branko and Pro{\'s}niak, Oskar A.},
  title = {Rigorous and simple results on very slow thermalization, or quasi-localization, of the disordered quantum chain},
  journal = {Physica A: Statistical Mechanics and its Applications},
  volume = {631}, pages = {129245}, year = {2023},
  doi = {10.1016/j.physa.2023.129245}
}

@article{Huveneers2013,
  author = {Fran{\c{c}}ois Huveneers},
  title = {Drastic fall-off of the thermal conductivity for disordered lattices in the limit of weak anharmonic interactions},
  journal = {Nonlinearity},
  volume = {26}, pages = {837--854}, year = {2013},
  doi = {10.1088/0951-7715/26/3/837}
}

@article{Kumar2020,
  author = {Manoj Kumar and Anupam Kundu and Manas Kulkarni and David A. Huse and Abhishek Dhar},
  title = {Transport, correlations, and chaos in a classical disordered anharmonic chain},
  journal = {Physical Review E},
  volume = {102}, pages = {022130}, year = {2020},
  doi = {10.1103/PhysRevE.102.022130}
}

@article{ThermalDisorder2014,
  author = {{De Roeck}, Wojciech and Huveneers, Fran{\c{c}}ois},
  title = {Asymptotic quantum many-body localization from thermal disorder},
  journal = {Communications in Mathematical Physics},
  volume = {332}, pages = {1017--1082}, year = {2014},
  doi = {10.1007/s00220-014-2116-8}
}

@article{Dhar2008,
  author = {Abhishek Dhar and Joel L. Lebowitz},
  title = {Effect of phonon-phonon interactions on localization},
  journal = {Physical Review Letters},
  volume = {100}, pages = {134301}, year = {2008},
  doi = {10.1103/PhysRevLett.100.134301}
}

@article{Basko2011,
  author = {D. M. Basko},
  title = {Weak chaos in the disordered nonlinear {Schr{\"o}dinger} chain: {Destruction} of {Anderson} localization by {Arnold} diffusion},
  journal = {Annals of Physics},
  volume = {326}, pages = {1577--1655}, year = {2011},
  doi = {10.1016/j.aop.2011.02.004}
}

@article{Khemani2017,
  author = {Vedika Khemani and S. P. Lim and D. N. Sheng and David A. Huse},
  title = {Critical properties of the many-body localization transition},
  journal = {Physical Review X},
  volume = {7}, pages = {021013}, year = {2017},
  doi = {10.1103/PhysRevX.7.021013}
}

@article{Doggen2018,
  author = {Elmer V. H. Doggen and Frank Schindler and Konstantin S. Tikhonov and Alexander D. Mirlin and Titus Neupert and Dmitry G. Polyakov and Igor V. Gornyi},
  title = {Many-body localization and delocalization in large quantum chains},
  journal = {Physical Review B},
  volume = {98}, pages = {174202}, year = {2018},
  doi = {10.1103/PhysRevB.98.174202}
}

@article{Panda2019,
  author = {Rajat K. Panda and Antonello Scardicchio and Maximilian Schulz and Scott R. Taylor and Marko {\v{Z}}nidari{\v{c}}},
  title = {Can we study the many-body localisation transition?},
  journal = {EPL},
  volume = {128}, pages = {67003}, year = {2019},
  doi = {10.1209/0295-5075/128/67003}
}

@article{Sierant2020,
  author = {Piotr Sierant and Dominique Delande and Jakub Zakrzewski},
  title = {{Thouless} time analysis of {Anderson} and many-body localization transitions},
  journal = {Physical Review Letters},
  volume = {124}, pages = {186601}, year = {2020},
  doi = {10.1103/PhysRevLett.124.186601}
}

@article{LuitzBarLev2020,
  author = {David J. Luitz and {Bar Lev}, Yevgeny},
  title = {Is there slow particle transport in the {MBL} phase?},
  journal = {Physical Review B},
  volume = {102}, pages = {100202(R)}, year = {2020},
  doi = {10.1103/PhysRevB.102.100202}
}

@article{Chavez2024,
  author = {{Aceituno Ch{\'a}vez}, David and Artiaco, Claudia and {Klein Kvorning}, Thomas and Herviou, Lo{\"i}c and Bardarson, Jens H.},
  title = {Ultraslow growth of number entropy in an {$l$}-bit model of many-body localization},
  journal = {Physical Review Letters},
  volume = {133}, pages = {126502}, year = {2024},
  doi = {10.1103/PhysRevLett.133.126502}
}

@article{Crowley2022,
  author = {Philip J. D. Crowley and Anushya Chandran},
  title = {A constructive theory of the numerically accessible many-body localized to thermal crossover},
  journal = {SciPost Physics},
  volume = {12}, pages = {201}, year = {2022},
  doi = {10.21468/SciPostPhys.12.6.201}
}

@article{Long2023,
  author = {David M. Long and Philip J. D. Crowley and Vedika Khemani and Anushya Chandran},
  title = {Phenomenology of the prethermal many-body localized regime},
  journal = {Physical Review Letters},
  volume = {131}, pages = {106301}, year = {2023},
  doi = {10.1103/PhysRevLett.131.106301}
}

@article{Morningstar2020,
  author = {Alan Morningstar and David A. Huse and John Z. Imbrie},
  title = {Many-body localization near the critical point},
  journal = {Physical Review B},
  volume = {102}, pages = {125134}, year = {2020},
  doi = {10.1103/PhysRevB.102.125134}
}

@article{Ha2023,
  author = {Hyunsoo Ha and Alan Morningstar and David A. Huse},
  title = {Many-body resonances in the avalanche instability of many-body localization},
  journal = {Physical Review Letters},
  volume = {130}, pages = {250405}, year = {2023},
  doi = {10.1103/PhysRevLett.130.250405}
}

@article{Sajid2025,
  author = {Muhammad Sajid and Rozhin Yousefjani and Abolfazl Bayat},
  title = {Thermal avalanches in isolated many-body localized systems},
  journal = {Physical Review B},
  volume = {112}, pages = {155140}, year = {2025},
  doi = {10.1103/fvgj-byp7}
}

@misc{Sirker2026,
  author = {J. Sirker},
  title = {Length-resolved operator growth and path-entropy obstructions to many-body localization},
  howpublished = {arXiv:2606.07774},
  year = {2026}, eprint = {2606.07774}, archivePrefix = {arXiv}
}

@misc{McDonough2025,
  author = {Ben T. McDonough and Marius Lemm and Andrew Lucas},
  title = {Non-perturbatively slow spread of quantum correlations in non-resonant systems},
  howpublished = {arXiv:2510.11831},
  year = {2025}, eprint = {2510.11831}, archivePrefix = {arXiv}
}

@article{Goremykina2019,
  title = {Analytically Solvable Renormalization Group for the Many-Body Localization Transition},
  author = {Goremykina, Anna and Vasseur, Romain and Serbyn, Maksym},
  journal = {Phys. Rev. Lett.},
  volume = {122},
  issue = {4},
  pages = {040601},
  year = {2019},
  doi = {10.1103/PhysRevLett.122.040601},
  eprint = {1807.04285},
  archivePrefix = {arXiv}
}

@article{Morningstar2019,
  title = {Renormalization-group study of the many-body localization transition in one dimension},
  author = {Morningstar, Alan and Huse, David A.},
  journal = {Phys. Rev. B},
  volume = {99},
  issue = {22},
  pages = {224205},
  year = {2019},
  doi = {10.1103/PhysRevB.99.224205},
  eprint = {1903.02001},
  archivePrefix = {arXiv}
}

@article{Dumitrescu2017,
  title = {Scaling Theory of Entanglement at the Many-Body Localization Transition},
  author = {Dumitrescu, Philipp T. and Vasseur, Romain and Potter, Andrew C.},
  journal = {Phys. Rev. Lett.},
  volume = {119},
  issue = {11},
  pages = {110604},
  year = {2017},
  doi = {10.1103/PhysRevLett.119.110604},
  eprint = {1701.04827},
  archivePrefix = {arXiv}
}

\end{document}